\documentclass[11pt]{article}
\usepackage[a4paper,top=25mm,bottom=25mm,left=26mm,right=26mm,headheight=15pt,headsep=9mm]{geometry}
\usepackage{amsmath,amsthm,amssymb,xcolor}
\usepackage{array,booktabs}
\usepackage{soul}
\usepackage{tikz}

\newtheorem{lemma}{Lemma}[section]
\newtheorem{theorem}[lemma]{Theorem}
\newtheorem{corollary}[lemma]{Corollary}
\newtheorem{observation}[lemma]{Observation}
\newtheorem{definition}[lemma]{Definition}

\newtheorem{remark}[lemma]{Remark}
\newtheorem{claim}[lemma]{Claim}
\newtheorem{proposition}[lemma]{Proposition}

\def\cI{\mathcal{I}}
\def\LBL{{\mathbf{Labels}}}
\def\cBDR{\mathcal{BDR}}
\def\cWG{\mathcal{WG}}
\def\cGR{\mathcal{GR}}
\def\EX{\mathbf{excess}}
\def\discarded{\mathbf{d}}
\def\unprocessed{\mathbf{u}}

\definecolor{ink}{RGB}{24,53,82}
\definecolor{sea}{RGB}{0,98,97}
\usepackage[colorlinks=true,linkcolor=ink,citecolor=sea,urlcolor=sea,
 pdftitle={A Strongly Subexponential Algorithm for Bipartite Degree Realization},
bookmarksnumbered=true,bookmarksopen=true,bookmarksopenlevel=0]{hyperref}
\renewcommand{\arraystretch}{1.12}
\newcommand{\topic}[1]{\par\addvspace{6pt}\noindent\textbf{#1}\enspace\ignorespaces}

\makeatletter
\def\@oddhead{\small\color{ink}\rightmark\hfil\thepage}
\makeatother

\begin{document}
\thispagestyle{plain}
\title{A Strongly Subexponential Algorithm
\\
for Bipartite Degree Realization
}

\author{%
Amotz Bar-Noy%
\thanks{City University of New York (CUNY), USA.} \\
{\tt\small amotz@sci.brooklyn.cuny.edu}
\and
Igor Kalinichev%
\thanks{Weizmann Institute of Science, Israel.} \\
{\tt\small igor.kalinichev@weizmann.ac.il}
\and
David Peleg%
\footnotemark[2] \\
{\tt\small david.peleg@weizmann.ac.il}
\and
Dror Rawitz%
\thanks{Bar Ilan University, Ramat-Gan, Israel.} \\
{\tt\small dror.rawitz@biu.ac.il}
}
 
\date{\today}
\maketitle

\begin{abstract}\normalsize
The \emph{bipartite degree realization (BDR)} problem asks whether a sequence $D$
of $n$ nonnegative integers is the degree sequence of some simple bipartite
graph (referred to as a \emph{realizing graph} of $D$). The input leaves the
two sides of the bipartition unspecified. We give a deterministic algorithm
that, given a sequence $D$, determines if it has
a realization or decides that none exists. Its
running time is strongly subexponential, of the form $2^{n^{o(1)}}$. We give a
simple version of the algorithm achieving time complexity $2^{\,2^{O(\sqrt{\log n})}}$ and a more complicated version with
time complexity $2^{\,2^{O((\log n)^{1/3})}}$. We also reduce CNF
satisfiability to BDR in time $2^{O((\log s)^3)}$ for formulas of bit length $s$.
Under polynomial-size CNF-ETH, the faster algorithm is optimal up to a constant
factor in the inner exponent. BDR is then
NP-intermediate. The decision bounds and the reduction have been verified in Lean~4.

\end{abstract}

\begingroup
\setlength{\parskip}{0pt}
\renewcommand{\baselinestretch}{.94}\normalsize
\tableofcontents
\endgroup

\paragraph*{Reading guide.}
Section~\ref{lb:sec:lower} gives a reduction from CNF satisfiability to BDR implying a lower bound under CNF-ETH. Section~\ref{sec:algo-1} gives the first algorithm and its complete proof. For the sharper bound, Sections~\ref{sec:app-plan} and~\ref{sec:app-compression} reduce the problem to a combinatorial lemma on a marked grid. Section~\ref{sec:app-final-algorithm} derives the running time from that lemma. Sections~\ref{sec:app-integer-exchange}--\ref{sec:app-finishing} contain the proof of the lemma. A guide to the notation in the Appendix appears on page~\pageref{guide:notation}.

\section{Introduction}\label{sec:intro}


The \emph{Bipartite Degree Realization (BDR)} problem asks, given an explicitly listed sequence $D=(D_1,\ldots,D_n)$ of nonnegative integers, whether there exists some bipartite graph\footnote{All graphs are finite, simple and undirected.} $G(V^L,V^R,E)$ on $n$ vertices whose degree sequence equals $D$. 

Each occurrence of a degree in $D$ represents a different vertex\footnote{For
example, if $k$ occurs three times in $D$, exactly three vertices of $G$ must
have degree $k$.}. We may therefore label the vertices of $G$ so that
$V^L\cup V^R=\{v_1,\ldots,v_n\}$ and $v_i$ has degree $D_i$. Indeed, for each
$k$ we can match the indices $i$ for which $D_i=k$ to the vertices of degree $k$
in any order.
For each entry $D_i$, the input leaves unspecified whether the corresponding
vertex $v_i$ belongs to the left vertex set $V^L$ or to the right vertex set
$V^R$.
We may assume without loss of generality that all the integers in $D$ fall within
$[0,n-1]$, as a sequence violating this condition can be rejected on reading the
input\footnote{Recall that in a simple graph a vertex can have at most $n-1$
neighbors.}.
We use the binary representation of each entry without leading zeros, writing zero as a single $0$. Our running times are expressed in terms of the number $n$ of entries, assuming that each entry lies in this range\footnote{An out-of-range entry may have arbitrarily many bits, even for fixed $n$. For such inputs we also allow the time needed to read the input.}. We use base-two logarithms.

In the \emph{given partition} variant of the problem, the input includes a partition of $D$ into two subsequences $L$ and $R$. Write $p=|L|$ and $q=|R|$, so that $p+q=n$. We require the vertices in $V^L$ to have degrees $L$ and those in $V^R$ to have degrees $R$. A sequence pair $(L,R)$ admitting such a realization is called \emph{bigraphic}. Gale~\cite{Gale57} and Ryser~\cite{Ryser57} gave a characterization of bigraphic pairs that can be checked in polynomial time.
Throughout the paper we index each side in nonincreasing order and put $L_i=0$ for $i>p$ and $R_j=0$ for $j>q$. This padding does not change the lengths of the sequences. We retain the original indices of the occurrences so that we can assign the degrees to the corresponding vertices when constructing a realization.
The multiplicity of a value is the number of times it occurs. For example, if $7$ occurs $200$ times, a choice of $r$ copies for $L$ leaves $200-r$ copies for $R$.
The Gale--Ryser inequalities reduce the problem to checking whether the largest degrees on each side fit within the capacity of the other.

\begin{theorem}[Gale--Ryser~\cite{Gale57,Ryser57}]
	\label{thm:Gale-Ryser}
Let $L=(L_1,\ldots,L_p)$ and $R=(R_1,\ldots,R_q)$ be sequences of
nonnegative integers with $L_1\ge\cdots\ge L_p$ and
$\sum(L)=\sum(R)$. Then $(L,R)$ is bigraphic if and only if, for
every $1\le\ell\le p$,
	\begin{equation}
		\label{eq:GR}
		\sum_{i=1}^{\ell} L_i \leq \sum_{j=1}^{q} \min\{\ell, R_j\}.
	\end{equation}
\end{theorem}
For a fixed $\ell$, the left-hand side of the inequality counts the edges required by the $\ell$ vertices of largest degree in $V^L$. A vertex of degree $R_j$ in $V^R$ can supply at most $\min\{\ell,R_j\}$ of them. 

A partition $(L,R)$ of $D$ is \emph{balanced} if $\sum(L)=\sum(R)$.
Every bipartite realization induces
a balanced partition of the input.
One can test whether such a partition exists in polynomial time\footnote{Each edge contributes one to the degree sum on each side. Let $\Sigma_D$ be the sum of the entries of $D$. If $\Sigma_D$ is odd, no such partition exists. Otherwise we use a pseudo-polynomial algorithm for Subset Sum to find a subsequence of sum $\Sigma_D/2$, if one exists. The remaining entries then have the same sum. The usual dynamic program records, for each prefix of $D$, which sums between $0$ and $\Sigma_D/2$ can be obtained from its entries. This takes $O(n(\Sigma_D+1))$ time, which is polynomial in $n$ since $\Sigma_D\le n(n-1)$.}.
A sequence of nonnegative integers is called \emph{graphical} if it is the degree sequence of some simple graph. The graph need not be bipartite. In general, even a graphical sequence admitting a balanced partition need not have a bipartite realization\footnote{For example, $D=(3,3,2,2)$ is the degree sequence of the complete graph on four vertices with one edge deleted, and it splits into $L=R=(3,2)$. Suppose that $D$ had a bipartite realization. A vertex of degree three would have all three other vertices on the opposite side. Each of these three vertices could then be adjacent only to the first vertex. Hence the degree sequence would be $(3,1,1,1)$, contradicting the choice of $D$.}.

Note that 
even for a fixed input, one balanced partition may be bigraphic while another fails the very first inequality.
For example, consider the sequence $(4,4,2,2,2,2)$. The balanced partition into two copies of $(4,2,2)$ fails the test of~\eqref{eq:GR} 
already for $\ell=1$.\footnote{The largest row requires four ones, while the three columns can supply at most three ones in that row. Placing both fours together and all four twos on the opposite side gives $K_{2,4}$. Indeed, joining each of the two vertices of degree four to all four vertices on the other side gives each of those four vertices degree two.} The search must retain enough information to distinguish between these balanced partitions.
\paragraph*{The algorithms.}
We say that an algorithm is \emph{strongly subexponential} if its worst-case running time on sequences of length $n$ is $2^{n^{o(1)}}$. In other words, for every fixed $\varepsilon>0$, the same algorithm takes at most $2^{n^\varepsilon}$ time for all sufficiently large $n$.

We give two such algorithms. The first
bound is proved in Section~\ref{sec:algo-1}, while the second
is deferred to the appendix.

\begin{theorem}\label{claim:1}
There is a deterministic procedure $\cBDR$ that decides BDR in time $2^{2^{O(\sqrt{\log n})}}$. In a positive instance a realization can be recovered within this bound.
\end{theorem}

\begin{theorem}\label{claim:1a}
There exists a deterministic algorithm that decides BDR in time $2^{2^{O((\log n)^{1/3})}}$. In a positive instance a realization can be recovered within this bound.
\end{theorem}

The procedure in Theorem~\ref{claim:1a} uses absolute constants in
Lemma~\ref{lem:balanced-grid}. We prove their existence without
computing numerical values for them. Section~\ref{sec:matching}
specifies the search bound of Theorem~\ref{claim:1} explicitly.

Observe that already the running time in Theorem~\ref{claim:1} is strongly subexponential, since
\[
          2^{O(\sqrt{\log n})}=n^{O(1/\sqrt{\log n})}=n^{o(1)}.
\]

\paragraph*{Finding a partition.}
The two proofs share the same high-level approach. We describe it first for
the simpler bound, then indicate what allows the improvement in the appendix.
The choice of a side for one entry can affect many of the
inequalities~{\eqref{eq:GR}}.
We search for a partition together with a path certifying the
Gale--Ryser inequalities. To see how the path arises, suppose that
$L_\ell=x$. The left-hand side of~{\eqref{eq:GR}} is then $\ell x$ plus the total
excess of the entries of $L$ over $x$. As $\ell$ increases, the cutoff $x$ decreases or stays the same. This suggests arranging the comparisons along a monotone path in the
$(x,\ell)$-grid.

For each degree value we record in a label how its copies are divided, the
number and sum of the larger entries on each side, and a portion of the path.
Each comparison uses at most two labels. In the witness graph we join two labels
if they have to be checked together. Once a label has been checked against all
its neighbors, we can discard it. If some bigraphic partition and path admit an
order in which we retain at most $k$ labels between steps, our dynamic program
finds such a partition in time $n^{O(k+1)}$ (Lemma~{\ref{claim:4}}).

To bound the number of labels that the
search must remember at once, we consider a bigraphic partition
maximizing a measure of the discrepancy between the two sides.
If too many labels were needed, we could exchange degrees in a way
that increases this discrepancy while preserving the inequalities.
For the sharper bound we group consecutive degree values into blocks.
On each interval we can list all allocations that avoid a small
balanced set of occurrences. For the maximizing partition we choose
the blocks so that each block and its successor on the same path
together contain such a set. These sets supply corrections to
exchanges involving several rows.

\paragraph*{A matching lower bound.}
We use the deterministic version of polynomial-size
CNF-ETH~{\mbox{\cite[Hypothesis~2.11]{Li}}}. It asserts that for some constants
$c,\rho>0$ no deterministic algorithm decides satisfiability of CNF formulas on
$v$ variables with at most $v^c$ clauses in time $O(2^{\rho v})$. The clauses may
have arbitrary width.

\begin{theorem}\label{lb:thm:lower}
Under polynomial-size CNF-ETH, there exists a constant $\delta>0$
such that no deterministic algorithm decides BDR on sequences of
$n$ entries in time
\[
     \text{$\displaystyle O\left(2^{\,2^{\delta(\log n)^{1/3}}}\right).$}
\]
This holds even for graphical input sequences.
\end{theorem}

The proof rests on the following unconditional reduction, which we give
in Section~{\ref{lb:sec:lower}}.

\begin{lemma}\label{lb:lem:reduction}
Given a CNF formula $F$ of bit length $s$, one can construct,
in deterministic time $2^{O((\log s)^3)}$, a graphical sequence
$D$ of at most $2^{O((\log s)^3)}$ entries such that $D$ has a
bipartite realization if and only if $F$ is satisfiable.
\end{lemma}

\begin{proof}[Proof of Theorem~\ref{lb:thm:lower} assuming Lemma~\ref{lb:lem:reduction}]
Represent a clause by its set of literals. For the formulas in the
hypothesis, $s=O(v^{c+1}\log v)$. Hence both the construction time
and $n$ are at most $2^{C(\log v)^3}$ for some constant $C$.
Choose $\delta=1/(2C^{1/3})$. Then
\[
     \text{$\displaystyle 2^{\delta(\log n)^{1/3}}\le 2^{(\log v)/2}=\sqrt v .$}
\]
A BDR algorithm with the stated running time would therefore decide
satisfiability in time $2^{C(\log v)^3}+O(2^{\sqrt v})=2^{o(v)}$,
contrary to the hypothesis.
\end{proof}

\paragraph*{Encoding the choices.}
The reduction of Lemma~{\ref{lb:lem:reduction}} passes through two
auxiliary problems.

\emph{Walks with prescribed meetings.} For each of $2f$ walks on
the integers we are given the lengths of its $p$ steps, each either
one or three. For each $1\le i<2f$ we are given a set of times
$M_i\subseteq\{1,\ldots,p\}$. All walks start at zero. Can we
choose a sign for each step so that all walks return to zero after
$p$ steps and walks $i$ and $i+1$ have the same height after $k$
steps for every $k\in M_i$? Additional meetings are allowed.

\emph{Allocating row and column sums.} Two zero-one matrices $A$
and $B$ have prescribed sizes $r_A\times c_A$ and $r_B\times c_B$.
We are given one list of $r_A+r_B$ row sums and one of $c_A+c_B$
column sums, all nonnegative integers. Some occurrences are
\emph{pinned} to a specified matrix. An \emph{allocation} divides
each list between the matrices, respecting the pins and the sizes.
It is \emph{balanced} if the row and column totals agree in each
matrix. Does some allocation admit two matrices with exactly
the assigned sums?

Next we describe how to pass from the first problem to the second one.
Each height is a prefix sum of signed step lengths. We encode each
sign by splitting a pair of entries between $A$ and $B$. The
required meetings and returns to zero give equalities between
prefix sums. The Gale--Ryser inequalities force the corresponding
differences to be nonnegative. An extra digit records each step's
contribution to the sum of these differences. Balance forces this
sum to be zero, so each difference vanishes.

Valid walks yield an exact realization. From any bipartite
realization of the final sequence we recover a balanced allocation
and two matrices. The sum of the absolute errors in all their row
and column sums is less than a positive integer $g$ chosen in the
construction. We show that this bound suffices to recover valid
walks.

Reducing CNF satisfiability to walks takes polynomial time. The
main increase in size comes from forcing each pair to split without
fixing its sign. We place the $p$ steps at the leaves of a complete
binary tree of depth $O(\log s)$. Recording the position of a leaf
takes $O(\log s)$ bits per level, or $O((\log s)^2)$ bits in all.
To accommodate this record at each level, we increase the spacing
between groups of steps by a factor of $2^{O((\log s)^2)}$ per
level. These gaps are filled with rows and columns, giving matrix
dimensions of at most $2^{O((\log s)^3)}$. The final reduction
to BDR takes polynomial time in these dimensions.

\paragraph*{Formal verification.}
We have formally verified in Lean~4 the decision parts of
Theorems~{\ref{claim:1}} and~{\ref{claim:1a}}, including their
running-time bounds. For each bound, the formalization proves
the existence of a deterministic Turing machine deciding BDR
within the stated time, measured in transitions of Mathlib's
\texttt{TM2} model.
We have also verified the reduction of Lemma~{\ref{lb:lem:reduction}},
including the time needed to write the sequence, and the lower bound of
Theorem~{\ref{lb:thm:lower}} with polynomial-size CNF-ETH as an explicit
hypothesis\footnote{The Lean sources and instructions for checking the
proofs are available at
\href{https://github.com/oloj-hub/Bipartite-Degree-Realization/tree/main/lean-proofs}
{the formalization repository}.}.

\paragraph*{Consequence for NP-hardness.}
If BDR is NP-hard under deterministic polynomial-time Turing reductions,
then every language in $\mathrm{NP}$ is decidable in deterministic time
$2^{m^{o(1)}}$ on inputs of bit length $m$. Indeed, a reduction makes
$m^{O(1)}$ queries, each of length at most $m^{O(1)}$. Since the input
list is explicit, each query has at most $m^{O(1)}$ entries.
Theorem~\ref{claim:1} answers it in time
$2^{2^{O(\sqrt{\log m})}}=2^{m^{o(1)}}$, and a polynomial factor
does not affect this bound. This implication requires no complexity
hypothesis.

Now assume polynomial-size CNF-ETH. Since CNF satisfiability belongs to
$\mathrm{NP}$ and the formulas in the hypothesis have bit length $m=v^{O(1)}$,
the above simulation would decide their satisfiability in time
$2^{v^{o(1)}}=2^{o(v)}$. Thus BDR is not NP-hard even under deterministic
polynomial-time Turing reductions. Since a proposed partition can be checked in
polynomial time by Theorem \ref{thm:Gale-Ryser}, it follows that BDR belongs to $\mathrm{NP}$. Together with
Theorem~{\ref{lb:thm:lower}}, this shows that BDR is NP-intermediate.

\paragraph*{Related work.}
The BDR problem is listed as
the first open problem in S.~B. Rao's 1981 survey~{\mbox{\cite[p.~430]{Rao81}}},
under the name \emph{potentially bipartite sequences}.
Hammer, Peled and Sun~{\mbox{\cite{HPS90}}} solved the problem for difference
graphs, in which the neighborhoods of any two vertices on the same
side are nested.
Bar-Noy et al.~{\mbox{\cite{BBPR25c}}} treated bipartite cacti, connected
bipartite graphs in which no edge lies on two cycles.

Bessy and Rautenbach~{\mbox{\cite[Theorem~8]{BR}}} gave a polynomial-time
test for a $k$-colorable realization when $k$ and the number of
distinct degrees are fixed. Taking $k=2$ gives a special case of
BDR. Bar-Noy et al.~{\mbox{\cite{BBPR22,BBPR25}}} enumerate balanced partitions,
giving a polynomial-time test when there are polynomially many. Wang~{\mbox{\cite{Wang21}}} proposed a search whose
polynomial-time version may miss a realization.
A sufficient condition of Burstein and Rubin~\cite{BursteinRubin17}
implies that every balanced partition of $D$ is bigraphic whenever
$(\max_i D_i)^2 \leq \frac{1}{2}\sum_i D_i+1$.

If all multiplicities are even, a natural choice is to split the sequence into identical
halves~{\mbox{\cite{BBPR25-tcs}}}. This split may fail even when a bipartite
realization exists. If the sorted positive degrees split
into a prefix and a suffix of equal sum, testing this split suffices
provided the largest degree in each part is at most the size of
the other~{\mbox{\cite[Theorem~13]{BBPR22hl}}}. Mikl\'os~{\mbox{\cite[Theorem~3.2]{Miklos}}}
showed that \emph{every} balanced partition works for degrees in
$[\alpha n,\beta n]$ when $0\le\alpha\le\beta\le1$ and
$\alpha(1-\beta)\ge\beta^2$.

The question of which Gale--Ryser inequalities to check was
studied by Zverovich and Zverovich~{\mbox{\cite{ZZ1992}}} and
Miller~{\mbox{\cite{Miller2013}}}. Our grid draws on Ryser's structure
matrix~{\mbox{\cite[Sec.~2]{Ryser60}}} and Brualdi's work on the convexity
of its rows and columns~{\mbox{\cite[Lemma~4.1]{Brualdi80}}}. Both authors
studied zero-one matrices with prescribed row and column sums.
The Ford--Fulkerson criterion~{\mbox{\cite{FordFulkerson1962,Brualdi2001}}}
characterizes the pairs of lists that can occur as these sums.
Kouteck\'y and Onn~{\mbox{\cite{KouteckyOnn21}}} used shortest paths to
optimize functions of the row and column sums of zero-one matrices.

For the lower bound we use the reduction from CNF-SAT to $3$-SAT~{\mbox{\cite{Karp}}}
and the reduction of Garey, Johnson and Stockmeyer~{\mbox{\cite{GJS}}} to
planar $3$-colorability. We obtain the walks from the visibility
representations of planar graphs studied by Tamassia and
Tollis~{\mbox{\cite{Visibility}}}. The idea of using prefix sums to keep
choices consistent comes from the hardness proofs of Chrobak and
D\"urr~{\mbox{\cite{CD2001}}} and D\"urr, Gui\~nez and Matamala~{\mbox{\cite{DGM2012}}}
in discrete tomography. They studied how to reconstruct a colored
grid given the number of occurrences of each color in each row
and column. Our way of forcing the largest degrees to split equally
between the two sides is related to a congruence argument of
Mikl\'os~{\mbox{\cite[Lemma~4.7]{Miklos}}}.

We first express the Gale--Ryser inequalities in terms of row and column sums of
a zero-one matrix and explain how to construct a realization once a bigraphic
partition is known.

\section{Preliminaries: Gale--Ryser criteria and matrix inequalities}
\label{sec:matrix-inequalities}

Let us revisit the given partition variant of BDR from Section~\ref{sec:intro}. In the algorithm we will need to test a proposed partition. Once we have found a bigraphic partition, we will also need to construct a realizing graph.

Let $L=(L_1,\ldots,L_p)$ and $R=(R_1,\ldots,R_q)$ be the proposed degree sequences on $V^L$ and $V^R$, respectively. We may arrange each sequence in nonincreasing order by relabeling the vertices on that side. Recall that $(L,R)$ is bigraphic if and only if there is a zero-one matrix with row sums $L$ and column sums $R$. Indeed, entry $(i,j)$ of this matrix indicates whether the $i$th vertex of $V^L$ is adjacent to the $j$th vertex of $V^R$. We assume throughout this section that the partition $(L,R)$ is balanced, and denote the common sum of $L$ and $R$ by $M$.

For a sequence or multiset $\mathbf{A}$ of nonnegative integers and an integer $k\ge0$, let $P(\mathbf{A},k)$ be the sum of its $k$ largest entries, padding with zeros if necessary. In particular, $P(\mathbf{A},0)=0$. Write $(a)_+=\max(a,0)$.

The Gale--Ryser criterion of Theorem~\ref{thm:Gale-Ryser} can now be written as
\begin{equation}\label{eq:gr-prefix}
 P(L,i)\le \sum_{b\in R}\min(b,i)
 \qquad\text{for every } 0\le i\le p.
\end{equation}

\paragraph*{Conjugate sequences and Ferrers diagrams.}
To interpret the right-hand side of~\eqref{eq:gr-prefix}, consider the $i$ rows requiring the largest numbers of ones. A column with sum $b$ can supply at most $b$ ones altogether and at most one in each of the selected rows. Its contribution is therefore at most $\min(b,i)$.

We can read off all these bounds from one diagram. Draw $q$ columns of cells, aligned at the top, with $R_j$ cells in column $j$. This is the Ferrers diagram of $R$ in column form. Reading the row lengths from top to bottom gives the \emph{conjugate sequence} $R'$, whose $k$th entry is
\[
 R'_k=\bigl|\{j:1\le j\le q,\ R_j\ge k\}\bigr|,\qquad k\ge1.
\]
We omit trailing zeros. Counting the cells in the first $i$ rows, first by rows and then by columns, gives
\[
 P(R',i)=\sum_{k=1}^i R'_k=\sum_{j=1}^q\min(R_j,i).
\]
In a prefix sum $P(\mathbf{A},i)$ we call the number $i$ of entries being summed the \emph{rank}. We allow ranks from $0$ to $n$, using the empty prefix at rank $0$ and padding the sequence with zeros when necessary. Thus~\eqref{eq:gr-prefix} asks whether $P(L,i)\le P(R',i)$ at every rank $0\le i\le p$.

\begin{figure}[htbp]
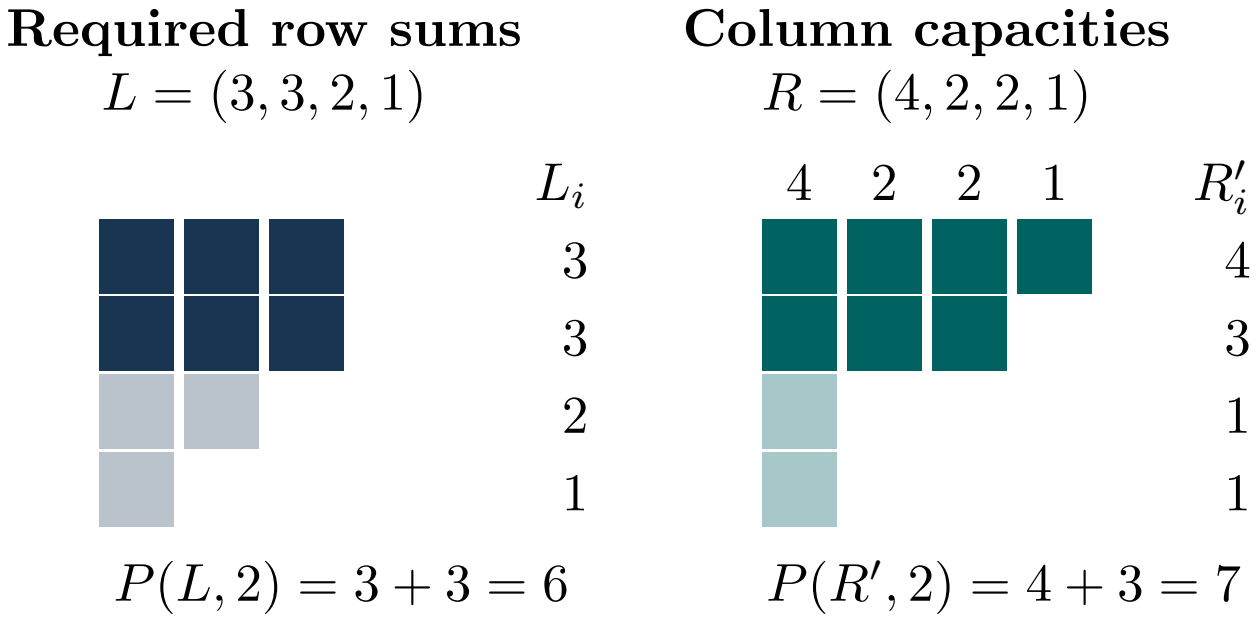

\centering
\begingroup
\setlength{\tabcolsep}{0pt}
\renewcommand{\arraystretch}{1}
\newcommand{\fcell}[1]{\makebox[16pt]{\color{#1}\rule[-3pt]{14pt}{14pt}}}
\newcommand{\fhead}[1]{\makebox[16pt]{$#1$}}
\newcommand{\fcount}[1]{\makebox[29pt][r]{$#1$}}
\newcommand{\frow}[4]{\fcell{#1}&\fcell{#2}&\fcell{#3}&\fcell{#4}}
\small
\begin{tabular}{ccccc}
\multicolumn{4}{c}{\makebox[0pt]{\textbf{Required row sums}}} & \\
\multicolumn{4}{c}{\makebox[0pt]{$L=(3,3,2,1)$}}&\\[5pt]
&&&&\fcount{L_i}\\
\frow{ink}{ink}{ink}{white}&\fcount{3}\\
\frow{ink}{ink}{ink}{white}&\fcount{3}\\
\frow{ink!30}{ink!30}{white}{white}&\fcount{2}\\
\frow{ink!30}{white}{white}{white}&\fcount{1}\\[5pt]
\multicolumn{5}{c}{$P(L,2)=3+3=6$}
\end{tabular}
\hspace{2.5em}
\begin{tabular}{ccccc}
\multicolumn{4}{c}{\makebox[0pt]{\textbf{Column capacities}}} & \\
\multicolumn{4}{c}{\makebox[0pt]{$R=(4,2,2,1)$}}&\\[5pt]
\fhead{4}&\fhead{2}&\fhead{2}&\fhead{1}&\fcount{R'_i}\\
\frow{sea}{sea}{sea}{sea}&\fcount{4}\\
\frow{sea}{sea}{sea}{white}&\fcount{3}\\
\frow{sea!35}{white}{white}{white}&\fcount{1}\\
\frow{sea!35}{white}{white}{white}&\fcount{1}\\[5pt]
\multicolumn{5}{c}{$P(R',2)=4+3=7$}
\end{tabular}
\endgroup
\caption{The Ferrers diagram on the left shows $L$ by rows, and the one on the right shows $R$ by columns. The dark cells illustrate the test at rank two. The first two rows require six ones. Together, all four columns can supply up to seven ones to those rows. At all four ranks the required totals are $(3,6,8,9)$ and the capacities are $(4,7,8,9)$. The two diagrams show counts. Neither is required to be a realizing matrix.}
\label{fig:ferrers}
\end{figure}

Figure~\ref{fig:ferrers} illustrates this comparison.
In the example, only the column of height four reaches the third row. Thus the third entry of $R'$ is one, even though the third entry of $L$ is two. The spare unit of capacity at rank two makes up exactly this difference at rank three.

\paragraph*{Constructing the graph.}
Once the two sides are known, a standard integral flow
construction~\cite{FordFulkerson1962} gives the edges.

\begin{lemma}\label{lem:cut-shortfall}
Given a bigraphic pair $(L,R)$, we can construct a zero-one matrix
with row sums $L$ and column sums $R$ in polynomial time.
\end{lemma}
\begin{proof}
Construct a network with a source, a vertex for each row, a vertex
for each column and a sink. From the source to row $i$ put an arc
of capacity $L_i$, and from column $j$ to the sink put an arc of
capacity $R_j$. Join each row to each column by a directed arc of
capacity one.
Sending one unit along the arc from row $i$ to column $j$ means selecting the edge between the corresponding vertices. Its unit capacity excludes parallel edges.

Since $(L,R)$ is bigraphic, a realizing matrix gives a flow of value
$M$. Conversely, an integral flow of value $M$ saturates every arc
leaving the source and every arc entering the sink. The flows on
the row-to-column arcs therefore give a zero-one matrix with the
prescribed sums. Starting from zero flow, each augmentation increases
the value by at least one, so at most $M\le pq$ augmentations suffice.
\end{proof}

\section{The BDR algorithm}
\label{sec:algo-1}

\subsection{Overview}
\label{sec:overview}

In this section we prove Theorem~\ref{claim:1}.
If we were given the partition $(L,R)$, we could use the Gale--Ryser inequalities to check it, comparing for each $i$ the sum of the $i$ largest degrees in $L$ with the number of edges that the vertices on the other side can supply to these $i$ vertices. The difficulty in making this comparison while choosing the partition is that a single choice can affect many of the sums we have to compare.
To overcome this difficulty, 
we express each test in terms of just two quantities, one computed on each side. This allows us to check a test as soon as the relevant information on the two sides is available.

Suppose, for instance, that we want to obtain an upper bound on the sum of the two largest degrees in $L$. Choose an arbitrary integer $x$ between $0$ and $n$, which we call a \emph{cutoff}. We may think of each degree as consisting of two portions, the portion up to the cutoff and the portion exceeding it. For a degree $a$, these two portions are $\min(a,x)$ and $\max(a-x,0)$, respectively. We call the latter quantity the \emph{excess} of $a$ over $x$.

The portions up to the cutoff of the two largest degrees sum to at most $2x$. Moreover, their excesses sum to at most the total excess of all degrees in $L$. Consequently, the sum of the two largest degrees
satisfies
\[
L_1+L_2 \le
2x+\sum_{a\in L}\max(a-x,0).
\]
For example, consider $L=(5,3,3,1)$. Choosing the cutoff $x=4$ gives the upper bound $2\cdot4+1=9$, while choosing $x=3$ gives $2\cdot3+2=8$, which is the exact sum.

In fact, choosing the cutoff to be the second largest degree always gives equality. Indeed, both of the two largest degrees are at least as large as the cutoff, and every degree outside the first two has zero excess.

More generally, consider the Gale--Ryser inequality~\eqref{eq:gr-prefix} for the $y$ largest degrees in $L$, i.e., with $i=y$. To verify this inequality, it suffices to find a cutoff $x$ for which the resulting upper bound on $P(L,y)$ is at most $\sum_{b\in R}\min(b,y)$. 

\paragraph*{The grid $\cGR$.}
We represent the possible choices on the \emph{Gale--Ryser grid} $\cGR$, whose points are the integer pairs $(x,y)$ with $0\le x,y\le n$. Each point $(x,y)$ represents a comparison at rank $y$ using cutoff $x$. Specifically, we compare the upper bound on the sum of the $y$ largest degrees in $L$ with the capacity of $R$ at rank $y$. The comparison holds if
\[
 xy+\sum_{a\in L}\max(a-x,0)\le\sum_{b\in R}\min(b,y).
\]
As $y$ increases, we would like to be able to decrease $x$ without ever having to increase it again.

A \emph{monotone comparison path} $\Pi$ in $\cGR$ starts at $(n,0)$ and ends at $(0,n)$. At each step it moves one unit to the left or one unit upwards. We call the points at which $\Pi$ changes direction its \emph{turns}. We denote the set of turns and endpoints of $\Pi$ by $\mathcal C(\Pi)$.

A monotone comparison path is \emph{admissible} for $(L,R)$ if the comparison holds at every point of $\mathcal C(\Pi)$. We call a triple $(L,R,\Pi)$ consisting of a balanced partition $(L,R)$ of $D$ and an admissible path $\Pi$ for this partition a \emph{certificate}. In Section~\ref{sec:paths} we show that the comparisons at the turns and endpoints suffice to guarantee all the comparisons along the path, and that a balanced partition is bigraphic if and only if it admits such a path.

\begin{figure}[htbp]
\centering
\begin{minipage}[c]{.44\linewidth}
\centering
\setlength{\unitlength}{1pt}\small
\begin{picture}(184,167)(-19,-17)%
{\color{ink!19}\linethickness{.35pt}%
\multiput(0,0)(0,22){7}{\line(1,0){132}}%
\multiput(0,0)(22,0){7}{\line(0,1){132}}}%
{\color{ink!48}\linethickness{.6pt}%
\multiput(0,0)(4,4){34}{\circle*{1.4}}}%
{\color{ink}\linethickness{.6pt}%
\put(0,0){\vector(1,0){148}}\put(0,0){\vector(0,1){148}}%
\put(156,0){\makebox(0,0){$x$}}\put(-8,144){\makebox(0,0){$y$}}%
\put(0,-10){\makebox(0,0){0}}%
\put(44,-10){\makebox(0,0){2}}\put(88,-10){\makebox(0,0){4}}\put(132,-10){\makebox(0,0){6}}%
\put(-10,44){\makebox(0,0){2}}\put(-10,88){\makebox(0,0){4}}\put(-10,132){\makebox(0,0){6}}}%
{\color{sea}\thicklines\linethickness{1.45pt}%
\put(132,0){\line(-1,0){44}}\put(88,0){\line(0,1){44}}%
\put(88,44){\line(-1,0){88}}\put(0,44){\line(0,1){88}}%
\put(122,0){\vector(-1,0){14}}\put(88,13){\vector(0,1){14}}%
\put(77,44){\vector(-1,0){14}}\put(0,80){\vector(0,1){14}}%
\put(99,25){\makebox(0,0){$\Pi$}}}%
{\color{ink}%
{\color{sea}\put(132,0){\circle*{5}}\put(88,0){\circle*{5}}%
\put(88,44){\circle*{5}}}%
\put(0,44){\circle*{5}}\put(0,132){\circle*{5}}%
\put(44,44){{\color{white}\circle*{6}}}\put(44,44){\circle{6}}%
\put(40,56){\makebox(0,0)[r]{$(2,2)$}}}%
\end{picture}\par\smallskip
\textup{(a)}
\end{minipage}\hfill
\begin{minipage}[c]{.54\linewidth}
\centering
\setlength{\unitlength}{1pt}\small
\begin{picture}(224,167)(-16,-84)%
{\color{ink}\linethickness{.9pt}%
\put(96,68){\makebox(0,0){$B\quad (x<y)$}}%
\qbezier(0,10)(0,54)(96,54)%
\qbezier(96,54)(192,54)(192,10)%
\qbezier(6,8)(14,28)(34,28)%
\qbezier(34,28)(56,28)(62,10)}%
{\color{sea}\linethickness{.95pt}%
\put(96,-76){\makebox(0,0){$A\quad (x>y)$}}%
\qbezier(0,-10)(0,-63)(96,-63)%
\qbezier(96,-63)(192,-63)(192,-10)%
\qbezier(5,-9)(15,-44)(65,-44)%
\qbezier(65,-44)(128,-44)(128,-10)%
\qbezier(65,-10)(73,-25)(94,-25)%
\qbezier(94,-25)(112,-25)(122,-8)}%
{\color{black}\linethickness{.8pt}%
\multiput(10,0)(32,0){6}{\line(1,0){12}}%
\multiput(0,0)(32,0){7}{\circle{20}}%
\put(0,0){\makebox(0,0){$\lambda_0$}}%
\put(32,0){\makebox(0,0){$\lambda_1$}}%
\put(64,0){\makebox(0,0){$\lambda_2$}}%
\put(96,0){\makebox(0,0){$\lambda_3$}}%
\put(128,0){\makebox(0,0){$\lambda_4$}}%
\put(160,0){\makebox(0,0){$\lambda_5$}}%
\put(192,0){\makebox(0,0){$\lambda_6$}}}%
\end{picture}\par\smallskip
\textup{(b)}
\end{minipage}
\caption{(a) The path $\Pi$ for $L=(4,4)$ and $R=(2,2,2,2)$. The solid dots mark its endpoints and turns. At $(2,2)$ the path crosses the diagonal without turning, so no comparison is needed there. (b) Its witness graph $\cWG(L,R,\Pi)$. The straight edges form the public path. The arcs show the contacts in $A=\{(6,0),(4,0),(4,2)\}$ and $B=\{(0,2),(0,6)\}$. The two endpoints $(6,0)$ and $(0,6)$ specify two ordered comparisons on the same edge $\{\lambda_0,\lambda_6\}$.}
\label{fig:gr-paths}
\end{figure}
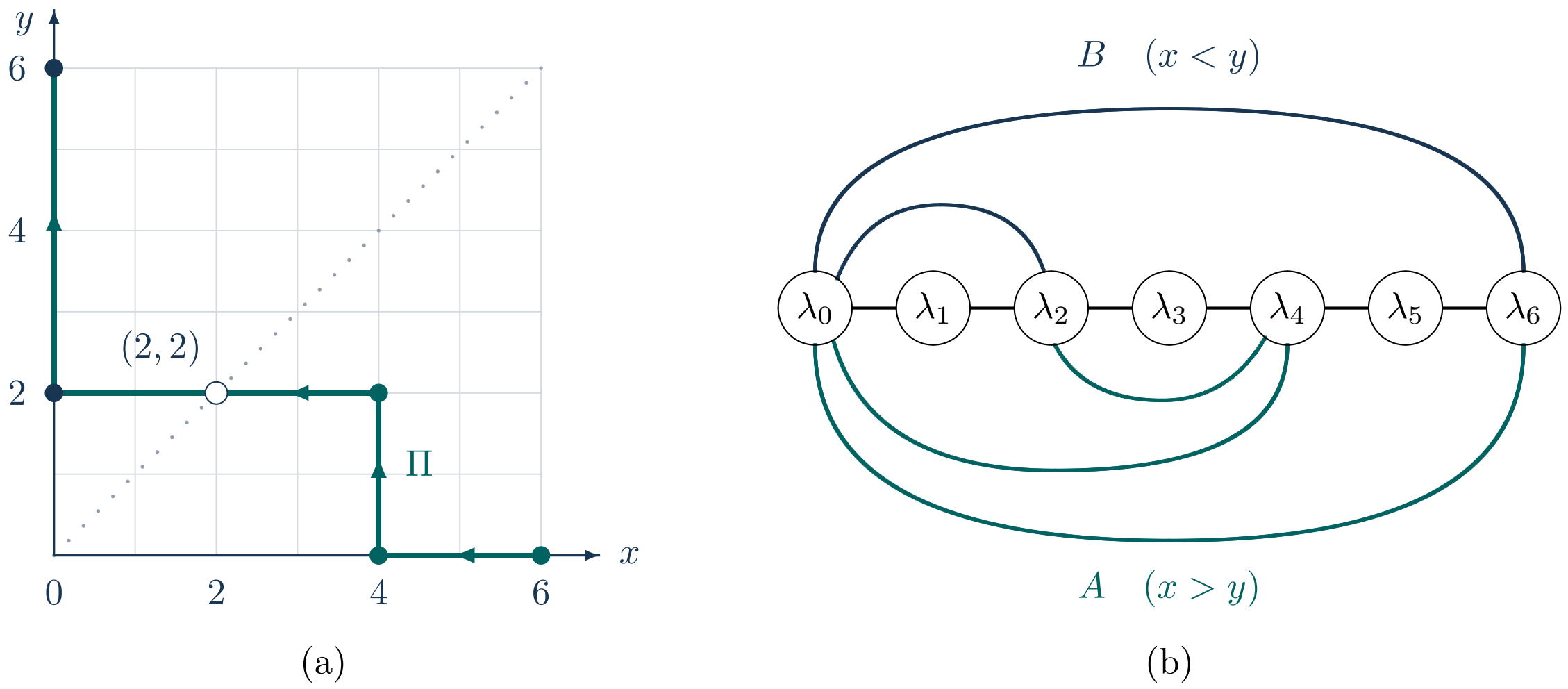

For the bigraphic partition $L=(4,4)$ and $R=(2,2,2,2)$ in our example, the common sum is $8$. At rank $0$ we can lower the cutoff from $6$ to $4$. Keeping this cutoff, we can increase the rank to $2$. The two largest degrees in $L$ now account for the entire sum. We can lower the cutoff all the way to $0$ and then increase the rank to $6$, as shown in Figure~\ref{fig:gr-paths}(a).

\paragraph*{The witness graph $\cWG$.}
We now describe how to find the partition and the path together.
Consider the turn $(4,2)$ in Figure~\ref{fig:gr-paths}(a). The comparison there requires knowing the excess over $4$ in $L$ and the number of edges that $R$ can supply to two vertices.
To access this information, we define a collection of \emph{labels}. We will then obtain the required quantities from the labels defined for $4$ and $2$.

We call each integer $z$ from $0$ to $n$ a \emph{grade} (whether or not it occurs in $D$). 
For each grade, we define a \emph{label} $\lambda_z$, recording $z$, the number of copies of $z$ put on each side, and some additional information about the partition and the path, specified in Section~\ref{sec:search}.

For a given partition $(L,R)$ and comparison path $\Pi$, the \emph{witness graph} $\cWG=\cWG(L,R,\Pi)$ has one vertex for each label $\lambda_0,\ldots,\lambda_n$. Its edges tell us which labels we need to check together. To check how the counts and sums change from one grade to the next, we include the edge $\{\lambda_{z-1},\lambda_z\}$ for every $1\le z\le n$. Since we know the order of the grades in advance, we call the resulting path $\lambda_0,\lambda_1,\ldots,\lambda_n$ the \emph{public path} and its edges the \emph{public edges}.

In addition, each point $(x,y)\in\mathcal C(\Pi)$ with $x\ne y$ specifies a \emph{contact}. We include the edge $\{\lambda_x,\lambda_y\}$ and record the ordered pair $(x,y)$ giving rise to it. For instance, the turn $(4,2)$ specifies the edge $\{\lambda_4,\lambda_2\}$. If two ordered pairs give rise to the same edge, as do the endpoints $(6,0)$ and $(0,6)$ in Figure~\ref{fig:gr-paths}(a), we record both pairs. A turn on the diagonal requires only one label.

It is convenient to separate the contacts into two sets according to their ordered pairs and write $\cWG=\cWG_A\cup\cWG_B$. Both $\cWG_A$ and $\cWG_B$ contain the public path. In $\cWG_A$ we add the contacts arising below the diagonal of $\cGR$, where $x>y$, and in $\cWG_B$ we add those arising above it, where $x<y$. We denote the corresponding two families of contacts by $A$ and $B$, respectively.
Thus, a point of the grid describes a comparison, whereas a vertex of the witness graph stores information about one grade. The same grade may occur as a cutoff in one comparison and as a rank in another.

We have to discover the contacts as we choose the labels. Suppose we choose one label at a time and discard it once we have checked it against all its neighbors. Section~\ref{sec:search} relates the number of labels that must be retained at once to the \emph{pathwidth} of $\cWG$ and gives a dynamic program that finds the labels without knowing the contacts in advance.

For the search to be efficient,
it suffices to find one certificate whose witness graph has small pathwidth in a positive instance. At each threshold we count how many degrees on each side reach that threshold. Among all bigraphic partitions we choose one maximizing the sum of the absolute differences between the two counts over all thresholds. Sections~\ref{sec:tracks}--\ref{sec:equal-gains} show that large pathwidth would allow us to exchange degrees, preserve all the comparisons along the greedy path defined in Section~\ref{sec:paths} and increase this sum. The maximization is used only in the proof.

\subsection{Checking a partition along a monotone path}\label{sec:paths}

 We first express each Gale--Ryser test as a search for a point in one row of the grid. We then show how to join suitable points in successive rows into a single path.

At the start of the algorithm, we reject the input if the sum of its entries is odd or some degree lies outside $[0,n-1]$. Otherwise, we write $\sum(D)=2M$.

For the rest of this subsection, we study how to check a candidate partition. For this analysis\footnote{The algorithm does not choose a partition at this stage. Section~\ref{sec:search} shows how it searches for a partition and a comparison path simultaneously.}, fix any balanced partition $(L,R)$ of $D$. Thus $\sum(L)=\sum(R)=M$.

For any sequence $\mathbf{A}$ put
\[
 \EX(\mathbf{A},x)=\sum_{a\in \mathbf{A}}(a-x)_+,\qquad \mathbf{A}'_x=|\{j\in\{1,\ldots,|\mathbf{A}|\}:\mathbf{A}_j\ge x\}|.
\]
For a cutoff $x$, the quantity $\EX(\mathbf{A},x)$ is the total excess of the entries of $\mathbf{A}$ over $x$. For $x\ge1$, the quantity $\mathbf{A}'_x$ is the \emph{height} of column $x$ when the entries of $\mathbf{A}$ give the row \emph{lengths}, as in the conjugate sequence of Section~\ref{sec:matrix-inequalities}. The cutoff argument gives
\[
 P(L,y)=\min_{0\le x\le n}\{xy+\EX(L,x)\}.
\]
Indeed, the portions of the first $y$ entries up to the cutoff sum to at most $xy$, and their excesses sum to at most $\EX(L,x)$. For $1\le y\le |L|$ take $x=L_y$. Each of the first $y$ entries then contributes $x$ up to the cutoff, and all entries strictly above the cutoff occur among the first $y$ entries. Thus the bound is attained even when there are ties. For $y=0$ take $x=n$, and for $y>|L|$ take $x=0$.

The right-hand side of~\eqref{eq:gr-prefix} at rank $y$ is $M-\EX(R,y)$. Indeed, each entry $R_i$ of $R$ contributes $R_i-(R_i-y)_+=\min(R_i,y)$ to the capacity. Hence the inequality at rank $y$ holds precisely when row $y$ contains an \emph{admissible} point, i.e., a point $(x,y)$ satisfying
\begin{equation}\label{main:3}
 T(x,y)\ge 0,
\end{equation}
where
\begin{equation}\label{eq:gr-slack}
 T(x,y)=M-xy-\EX(L,x)-\EX(R,y).
\end{equation}
The \emph{slack} $T(x,y)$ is the difference between the capacity $M-\EX(R,y)$ available at rank $y$ and the upper bound $xy+\EX(L,x)$ on the demand obtained with cutoff $x$.

The extra ranks $y>|L|$ cause no problem, since the left-hand side of~\eqref{eq:gr-prefix} stays constant and the right-hand side is nondecreasing. Interchanging the sides shows that for a bigraphic partition every column also has an admissible point.

Recall that a function $f$ defined on an interval of consecutive
integers is called \emph{concave} if its successive differences
$f(i+1)-f(i)$ are nonincreasing as $i$ increases.
In particular, if a concave function is nonnegative at both
endpoints of an interval, then it is nonnegative throughout
that interval. We will use this property of $T(x,y)$ when
one of its two coordinates is held fixed.

\begin{proposition}[Separate concavity of $T$]\label{prop:separate-concavity}
The function $T$ is \emph{separately concave} on the Gale--Ryser grid $\cGR$.
That is, for each fixed $y$, the function $x\mapsto T(x,y)$ is
concave on $\{0,\ldots,n\}$, and for each fixed $x$, the function
$y\mapsto T(x,y)$ is concave on the same set.
\end{proposition}
\begin{proof}
Increasing the cutoff from $x-1$ to $x$ decreases the excess of
each entry of $L$ of value at least $x$ by one and leaves all other
excesses unchanged. Hence $\EX(L,x-1)-\EX(L,x)=L'_x$.
The analogous identity for $R$ is $\EX(R,y-1)-\EX(R,y)=R'_y$.
Substituting these identities in the differences obtained from~\eqref{eq:gr-slack} gives
\begin{align*}
 T(x,y)-T(x-1,y)&=L'_x-y &&(1\le x\le n),\\
 T(x,y)-T(x,y-1)&=R'_y-x &&(1\le y\le n).
\end{align*}
For fixed $y$, the horizontal differences are nonincreasing in $x$
because $L'_x$ counts entries at least $x$. Similarly, for fixed $x$,
the vertical differences are nonincreasing in $y$ because $R'_y$
counts entries at least $y$. This proves both assertions.
\end{proof}

Miller~\cite[Theorem~3.4]{Miller2013} uses the same principle of checking the endpoints of an interval of concavity to reduce the number of inequalities that need to be checked in the Gale--Ryser criterion. He credits Zverovich and Zverovich~\cite{ZZ1992} with an earlier reduction for bipartite degree sequences. Here we apply the endpoint argument to both horizontal and vertical segments of a path in $\cGR$.

Recall that a monotone comparison path $\Pi$ is \emph{admissible} for $(L,R)$ if it satisfies~\eqref{main:3} at its endpoints and turns. We now describe a particular rule for constructing such a path.

Starting at $(n,0)$, go as far to the left as possible through admissible points, then as far up as possible through admissible points, and repeat these two operations. Stop upon reaching $(0,n)$ or when neither step is possible. If the procedure reaches $(0,n)$, we call the resulting path the \emph{greedy comparison path} for $(L,R)$, or simply the \emph{greedy path}.

The following lemma shows that whenever an admissible path exists, the greedy rule succeeds.
\begin{lemma}\label{lem:gr-path}
For a balanced partition $(L,R)$ of $D$, the following assertions are equivalent.
\begin{enumerate}
\item[(a)] There exists an admissible comparison path for $(L,R)$.
\item[(b)] The partition $(L,R)$ is bigraphic.
\item[(c)] The greedy rule reaches $(0,n)$, yielding a greedy comparison path for $(L,R)$.
\end{enumerate}
\end{lemma}
\begin{proof}
\emph{(a) implies (b).} Suppose that $\Pi$ is an admissible comparison path for $(L,R)$.
By Proposition~\ref{prop:separate-concavity}, $T$ is concave along
each horizontal or vertical segment of $\Pi$. If both endpoints of
a segment are admissible, then $T$ is nonnegative at both ends and
hence at every point of the segment. Since each maximal segment
begins and ends at a turn or an endpoint of $\Pi$, every point of $\Pi$ is admissible. The path visits every row, so all the Gale--Ryser inequalities hold. Since $(L,R)$ is balanced, it is bigraphic.

\emph{(b) implies (c).} Suppose that the partition $(L,R)$ is bigraphic. Both endpoints are admissible, with equality. Moreover, every row and every column contains an admissible point. To see why the greedy rule cannot get stuck, we use the differences from the proof of Proposition~\ref{prop:separate-concavity} in the two directions in which the path moves. A step to the left reverses the horizontal difference, while a step up uses the vertical difference at $y+1$. Thus, whenever the respective steps lie in the grid, we have
\begin{align*}
 T(x-1,y)-T(x,y)&=y-L'_x,\\
 T(x,y+1)-T(x,y)&=R'_{y+1}-x .
\end{align*}
Suppose we cannot go further to the left from an admissible point $(x,y)$ with $x>0$. Then $T(x-1,y)<0\le T(x,y)$, so $y<L'_x$. In row $L'_x$ the first difference is zero at $x$.
Thus the neighboring points with first coordinates $x-1$ and $x$ have the same value. Along a concave sequence the successive differences are nonincreasing. They are therefore nonnegative before this equal pair and nonpositive afterwards. In particular, $(x,L'_x)$ maximizes $T$ in this row. Since the row has an admissible point, this point is admissible. By concavity in the column, we can go up at least as far as $(x,L'_x)$.

Dually, if we cannot go further up from $(x,y)$ and $y<n$, then $x>R'_{y+1}$. In column $R'_{y+1}$ the second difference is zero at $y$. Hence $(R'_{y+1},y)$ maximizes $T$ in that column and is admissible. By concavity in row $y$, we can go left at least as far as $(R'_{y+1},y)$.

Thus, while $x>0$ and $y<n$, whenever one direction is blocked we can advance in the other. Upon reaching $x=0$ or $y=n$ we can proceed directly to $(0,n)$ by concavity. Since each step decreases $x-y$ by one, the greedy rule reaches $(0,n)$ after $2n$ steps.

\emph{(c) implies (a).} The greedy rule visits only admissible points. In particular, all the turns and both endpoints of the resulting path are admissible.
\end{proof}

The following lemma shows that each maximal vertical or
horizontal segment of the greedy path, with its fixed coordinate
strictly between $0$ and $n$, must reach a point determined by
the conjugate counts of the corresponding degree sequence.
Part (c) reformulates the conclusions of parts (a) and (b)
in a way that will allow us to use them even after interchanging
$L$ and $R$, transposing the grid and reversing the direction
of traversal of the path. This is important because the resulting
path need no longer be greedy.

\begin{lemma}[Segment counts]\label{lem:segment-counts}
Let $(L,R)$ be a bigraphic partition of common sum $M>0$ and let
$\Pi$ be its greedy path from Lemma~\ref{lem:gr-path}.
\begin{enumerate}
\item[(a)] On any maximal vertical segment $\{x\}\times[y_0,y_1]$
with $0<x<n$, we have $y_0<L'_x\le y_1$.
\item[(b)] On any maximal horizontal segment $[x_1,x_0]\times\{y\}$
with $0<y<n$, we have $x_1\le R'_{y+1}<x_0$.
\item[(c)] At a turn, consider an incident maximal segment holding
a coordinate $z$ fixed, with $0<z<n$. Let $\mathbf{A}$ be $L$ for the first
coordinate and $R$ for the second. Somewhere on that segment the
other coordinate has a value $C$ with $\mathbf{A}'_{z+1}\le C\le \mathbf{A}'_z$.
This property persists under interchanging $L,R$, transposing the
grid and reversing the path.
\end{enumerate}
\end{lemma}
\begin{proof}
At the start of the vertical segment, the greedy rule has just
stopped moving left. Thus $T(x-1,y_0)<0\le T(x,y_0)$, giving
$y_0<L'_x$ by the first difference in Lemma~\ref{lem:gr-path}.
Its proof shows that the entire climb to $L'_x$ is admissible,
so $y_1\ge L'_x$. Similarly, the horizontal segment in (b) cannot
be the initial one. It starts after a blocked upward step, so
$T(x_0,y+1)<0\le T(x_0,y)$ gives $R'_{y+1}<x_0$, and the leftward
run reaches at least as far as $R'_{y+1}$.
For (c), on a vertical segment at $x=z$, part (a) lets us take
$C=L'_z\in[L'_{z+1},L'_z]$. On a horizontal segment at $y=z$,
part (b) lets us take $C=R'_{z+1}\in[R'_{z+1},R'_z]$. Transposition with the sides exchanged preserves
the sequence belonging to the fixed coordinate, and reversal preserves
the set of points on the segment. Admissibility is preserved by
\eqref{eq:gr-slack}, even if the transformed path is no longer greedy.
\end{proof}

An admissible path need not have the segment count property.
For example, take $L=(3,3,2)$ and $R=(2,2,2,2)$. The path with
successive endpoints and turns
\[
 (7,0),\ (3,0),\ (3,1),\ (2,1),\ (2,2),\ (0,2),\ (0,7)
\]
has respective values of $T$ equal to $0,0,1,0,2,0,0$ at these points.
Yet its horizontal segment at height one runs from $x=3$ to $x=2$
and misses the interval $[R'_2,R'_1]=[4,4]$. The greedy path goes
directly from $(3,0)$ to $(3,2)$. For the proof of the pathwidth
bound it suffices that one path has the property. The search may
return either path.

\subsection{Finding a partition by dynamic programming}\label{sec:search}
We now let both the partition and the path vary. We first describe how to check a proposed solution using pairs of labels, then give a search that keeps only a bounded number of labels at a time.

We use the following notation from Section~\ref{sec:overview}.
\begin{definition}[Certificate and witness graph]\label{def:certificate}
A certificate $(L,R,\Pi)$ consists of a balanced partition $(L,R)$ of $D$ and a monotone comparison path $\Pi$ satisfying~\eqref{main:3} at every point of $\mathcal C(\Pi)$, the set of its turns and endpoints.
In the witness graph $\cWG=\cWG(L,R,\Pi)$ we identify each vertex $\lambda_z$ with its grade $z$. We retain every comparison but count each edge only once for pathwidth, even if two contacts specify the same edge or the edge is also public. A diagonal comparison adds no edge.
\end{definition}

\paragraph*{The information stored in the label $\lambda_z$ at a grade $z$.}
Let $m_z$ be the multiplicity of $z$ in $D$. The label $\lambda_z$ specifies the number $m_z^L$ of copies of $z$ assigned to $L$, where $0\le m_z^L\le m_z$. The remaining $m_z^R=m_z-m_z^L$ copies go to $R$.
The label also specifies the number $p^{>z}$ and the sum $\sum^{>z}(L)$ of the entries of $L$ strictly larger than $z$, and the corresponding quantities $q^{>z}$ and $\sum^{>z}(R)$ for $R$. All counts are integers in $[0,n]$ and all sums are integers in $[0,M]$. These data determine both excesses, since only entries strictly larger than $z$ contribute to them. In fact,
\[
 \EX(L,z)=\sum\nolimits^{>z}(L)-zp^{>z},\qquad
 \EX(R,z)=\sum\nolimits^{>z}(R)-zq^{>z}.
\]

At $z=n$ the counts and sums above $z$ must all be zero.
For $1\le z\le n$, the entries strictly larger than $z-1$ are precisely those strictly larger than $z$ together with the copies of $z$. Thus the public edge $\{\lambda_{z-1},\lambda_z\}$ checks the four identities
\begin{align*}
 p^{>(z-1)}&=p^{>z}+m_z^L, & \sum\nolimits^{>(z-1)}(L)&=\sum\nolimits^{>z}(L)+zm_z^L,\\
 q^{>(z-1)}&=q^{>z}+m_z^R, & \sum\nolimits^{>(z-1)}(R)&=\sum\nolimits^{>z}(R)+zm_z^R.
\end{align*}
Finally, at grade $0$ we require $\sum^{>0}(L)=\sum^{>0}(R)=M$, since copies of $0$ contribute nothing to either sum.

The rest of the label gives the interval $[\ell_z,u_z]$ of heights visited by $\Pi$ in column $z$. The endpoints are integers and we require
\[
  0\le\ell_z\le u_z\le n,\qquad \ell_n=0,\qquad u_0=n,\qquad
  u_z=\ell_{z-1}\quad(1\le z\le n).
\]
Thus the complete label at grade $z$ is
\[
 \lambda_z=\left(z,m_z^L,m_z^R,p^{>z},\sum\nolimits^{>z}(L),
 q^{>z},\sum\nolimits^{>z}(R),\ell_z,u_z\right).
\]
Only one of the two multiplicities needs to be stored, since $m_z^R=m_z-m_z^L$.
To reconstruct the path, enter column $z$ at height $\ell_z$, climb to $u_z$ and, if $z>0$, step left into the next column at that same height. A column with $\ell_z=u_z$ requires no climb.
These conditions describe exactly a monotone comparison path. When $\ell_z<u_z$, the label at $z$ requests comparisons with grades $\ell_z$ and $u_z$. The labels at $n$ and $0$ also request the comparisons at $(n,0)$ and $(0,n)$, respectively. At both endpoints $T=0$ automatically. We retain both requests even though they use the same undirected edge. This accounts for all turns and endpoints, since each turn is an endpoint of a vertical segment. The labels at $x$ and $y$ suffice to test~\eqref{main:3} at $(x,y)$.

Thus we have only $n^{O(1)}$ choices for each label. Every test involves a single label or the labels at the ends of an edge of $\cWG$. In particular, a label specifies the comparisons it requests even if it does not tell us which other labels will request comparisons with it.

\paragraph*{The number of retained labels.}
Suppose for a moment that we know $\cWG$. If we process the grades in some order, then after each step we need to keep only the labels of processed grades that have a neighbor still to come. Denote by $W$ the set of grades whose labels we keep, and by $\LBL(W)=\{\lambda_z\mid z\in W\}$ the set of retained labels. Each label includes its grade, so we can tell which label belongs to which grade.

For a fixed certificate $(L,R,\Pi)$, we denote by $\lambda_z(L,R,\Pi)$ the label determined by the multiplicities, counts and sums in $L,R$ and the interval of heights visited by $\Pi$ in column $z$. We omit the arguments when the certificate is clear from the context.

For example, in Figure~\ref{fig:gr-paths}(b), after processing $0,1,2$ in this order, we can discard $\lambda_1$. We must keep $\lambda_0$ for its contacts with $4$ and $6$, and $\lambda_2$ for its public neighbor $3$ and its contact with $4$. Thus $W=\{0,2\}$ and $\LBL(W)=\{\lambda_0,\lambda_2\}$.

Recall that a \emph{path decomposition} of a graph $F$ is a sequence of sets of vertices, called bags, such that each vertex occurs in a nonempty interval of bags and the ends of every edge occur together in some bag. The \emph{width} of a path decomposition is the size of its largest bag minus one. The \emph{pathwidth} of $F$, denoted by $\operatorname{pw}(F)$, is the minimum width of a path decomposition of $F$.

\paragraph*{The grade processing order.}
If $\cWG$ has pathwidth at most $k$, there is an order in which at most $k$ labels need to be kept between successive steps. Fix a path decomposition of width at most $k$. Denote by $\sigma$ the \emph{grade processing order} obtained by ordering the grades by the first bag in which they occur, breaking ties arbitrarily.

Consider the first bag containing the next grade $z$ in $\sigma$. Each earlier grade with a neighbor still to come must also occur in this bag. Its interval of bags starts no later than this bag and extends at least to a bag it shares with that neighbor. Since $z$ itself occupies one place, there are at most $k$ such earlier grades.

\paragraph*{The dynamic program.}
We know neither the contacts nor a path decomposition. The idea is to try all possibilities for the grades whose labels we keep. The public path will allow us to tell which other grades have already been processed using very little additional information.

\begin{lemma}\label{claim:4}
In time $n^{O(k+1)}$ we can find a certificate $(L,R,\Pi)$ whose witness graph $\cWG(L,R,\Pi)$ has pathwidth at most $k$, or determine that no such certificate exists.
\end{lemma}
\begin{proof}
Let $U$ be the set of grades already processed and $W\subseteq U$ the set whose labels we keep, with $|W|\le k$. We call the grades in $U\setminus W$ \emph{discarded} and those outside $U$ \emph{unprocessed}. Discarding a grade means that we discard its label from the current state. We still need to know that the grade has been processed.

\smallskip\noindent\textbf{The public neighbor condition.}
The algorithm maintains the invariant that no discarded grade has an unprocessed neighbor on the public path. Equivalently, every processed grade with an unprocessed public neighbor belongs to $W$.

\smallskip\noindent\textbf{Encoding the processed set.}
Although $U$ can be large, it is easy to specify once we know $W$. Deleting $W$ from the public path leaves at most $k+1$ nonempty intervals of consecutive grades. By the public neighbor condition each interval consists either entirely of discarded grades or entirely of unprocessed grades. Indeed, an interval containing both would contain two consecutive grades of different types.

For fixed $W$, denote by $\cI_W(U)$ the sequence of bits in $\{\discarded,\unprocessed\}$ obtained by listing these intervals in increasing order of grade. We give a discarded interval the bit $\discarded$ and an unprocessed interval the bit $\unprocessed$. Thus $U$ is the union of $W$ and the intervals marked $\discarded$.

In the example of Figure~\ref{fig:gr-paths}(b), we have $U=\{0,1,2\}$ and $W=\{0,2\}$. Deleting $W$ leaves the intervals $\{1\}$ and $\{3,4,5,6\}$. Hence $\cI_W(U)=(\discarded,\unprocessed)$. The first bit marks $\{1\}$ as discarded and the second marks $\{3,4,5,6\}$ as unprocessed.

\smallskip\noindent\textbf{The table.}
For each choice of $W$, the interval bits $\cI_W(U)$ and the labels $\LBL(W)$, the table has a Boolean entry indexed by
\[
 \langle U,W,\LBL(W)\rangle.
\]
The entry is true if and only if we can process exactly the grades of $U$ by the rules below and be left with the specified labels. Initially only the entry $\langle\varnothing,\varnothing,\varnothing\rangle$ is true.

In addition to the public neighbor condition, the algorithm maintains the invariant that no discarded label requests a comparison with an unprocessed grade. A future label might request a comparison with a discarded grade, so we must reject such a label when it is introduced.

The dynamic program works as follows.

\smallskip\noindent\textbf{Table processing order $\mathrm{DPO}$.}
Process the entries $\langle U,W,\LBL(W)\rangle$ in increasing order of $|U|$, breaking ties arbitrarily. Thus the table is processed by cardinality, while each sequence of successful transitions determines its own order of grades. From each true entry try every grade $z\notin U$ and each possible label $\lambda_z$. For each choice perform the following two steps.
\begin{enumerate}
\item Check the conditions on $\lambda_z$ alone, including any comparison of $z$ with itself. Check the updates with its public neighbors in $W$ and all comparisons between $z$ and grades in $W$, in either direction. Reject the choice if $\lambda_z$ requests a comparison with a discarded grade.
\item Put $U'=U\cup\{z\}$. Try every subset $W'$ of $W\cup\{z\}$ of size at most $k$. For each grade we are about to discard, require that its public neighbors and all grades requested by its label belong to $U'$. If all checks succeed, set the entry $\langle U',W',\LBL(W')\rangle$ to true, retaining in $\LBL(W')$ the labels of grades in $W'$ from $\LBL(W)\cup\{\lambda_z\}$.
\end{enumerate}

The second rule preserves the public neighbor condition used to encode $U$. It also ensures that no discarded label requests a comparison with a grade that is still unprocessed. A later label might request a comparison in the opposite direction. The first rule rejects such a request.

These two checks cover the two possible directions of a request across the boundary of the processed set. Once a label is discarded, no future test requires its contents. The set $U\setminus W$ tells us which grades have been discarded. Consequently, any two histories reaching the same tuple $\langle U,W,\LBL(W)\rangle$ admit exactly the same continuations. We can therefore represent them by a single Boolean entry and process that entry only once.

\smallskip\noindent\textbf{Recovering a certificate from an accepting computation.}
The dynamic program accepts if the entry $\langle U,W,\LBL(W)\rangle$ with $U=\{0,\ldots,n\}$ and $W=\varnothing$ is true. Consider a sequence of choices leading to this entry. Every required pair of labels was checked when the second grade was processed. Indeed, if the first grade had already been discarded, the public neighbor condition or one of the two checks on requests would have ruled out this sequence.

The chosen labels determine a certificate $(L,R,\Pi)$ as follows. For each $z$, put $m_z^L$ copies of $z$ in $L$ and the remaining $m_z^R$ copies in $R$. The tests on consecutive grades ensure that the counts and sums in the labels agree with this assignment. The tests at grade $0$ give $\sum(L)=\sum(R)=M$. To obtain $\Pi$, visit the columns in order from $n$ down to $0$, climbing from $\ell_z$ to $u_z$ in column $z$ and stepping left at height $u_z$ whenever $z>0$. The endpoint and adjacency tests give a monotone comparison path, and the comparisons at all its turns and endpoints establish admissibility.

Taking $W\cup\{z\}$ just after introducing $z$ and before discarding any labels gives a path decomposition of $\cWG(L,R,\Pi)$. Each grade occurs from its introduction through the step in which it is discarded, every edge is covered, and every bag has size at most $k+1$.

\smallskip\noindent\textbf{Obtaining an accepting computation from a certificate.}
Conversely, suppose that there exists a certificate $(L,R,\Pi)$ such that $\cWG(L,R,\Pi)$ has pathwidth at most $k$. Fix a path decomposition of width at most $k$ and consider the grade processing order $\sigma$ defined above. At each step choose the next grade $z$ in $\sigma$ and its label $\lambda_z(L,R,\Pi)$. Retain exactly the processed grades having an unprocessed neighbor in $\cWG(L,R,\Pi)$. There are at most $k$ such grades, and all checks succeed. Each step increases $|U|$ by one, so the table processing order $\mathrm{DPO}$ visits the corresponding entries in the required sequence. The final entry is therefore true.

\smallskip\noindent\textbf{Running time.}
There are $n^{O(k)}$ choices of $W$ and its set of labels $\LBL(W)$, since $|W|\le k$ and each grade has only $n^{O(1)}$ possible labels. For fixed $W$ there are at most $2^{k+1}$ choices of the interval bits $\cI_W(U)$. For each entry we try polynomially many choices of $z$ and $\lambda_z$ and at most $2^{k+1}$ choices of $W'$. This gives the claimed time bound of $n^{O(k+1)}$. Recording one preceding entry and the newly chosen label when an entry first becomes true allows us to recover the certificate.
\end{proof}

\paragraph*{Double-ladder graphs.}
It remains to show that
whenever the answer is positive, there exists a certificate $(L,R,\Pi)$ such that the witness graph $\cWG(L,R,\Pi)$ has small pathwidth. We first describe the structure that remains when we delete one particular vertex from a witness graph.

Let $X$ and $Y$ be two vertex-disjoint paths, each with a specified order of traversal. We refer to these two ordered paths as the \emph{public paths} and allow either path to be empty. When comparing vertices on the same path, we use $<$ to denote their order along that path.

We call an edge joining a vertex $x$ of $X$ to a vertex $y$ of $Y$ a \emph{contact} and denote it by $xy$. In the application to a witness graph, each such edge arises from a comparison at a turn or an endpoint of $\Pi$. In the general setting, all we need to know about a contact is its two endpoints and the family or families to which it belongs.

A family of contacts is \emph{monotone} if, for any two of its contacts $xy$ and $x'y'$ with $x,x'\in X$ and $y,y'\in Y$,
\[
 x<x'\quad\Longrightarrow\quad y\le y'.
\]
Equivalently, we can list the contacts so that their endpoints occur in nondecreasing order on both $X$ and $Y$. Indeed, sort the contacts by their endpoints on $X$, breaking ties by the order of their endpoints on $Y$. The implication above ensures that the endpoints on $Y$ occur in nondecreasing order throughout the list. Here monotonicity refers to the order of the endpoints of different contacts. For a comparison path $\Pi$ it refers to the directions of the successive steps on the Gale--Ryser grid.

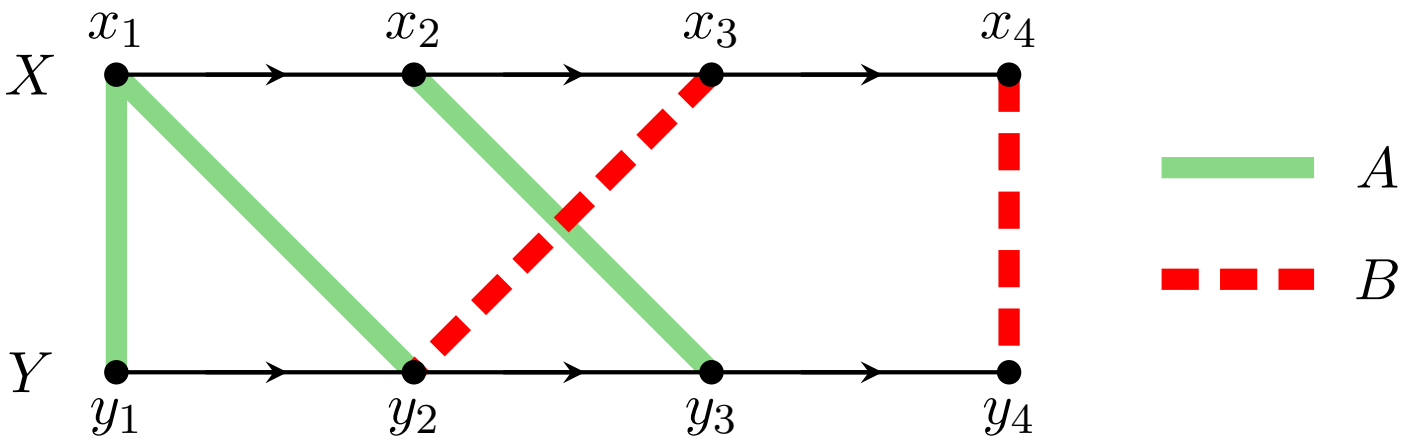
\begin{figure}[!ht]
\centering
\begin{tikzpicture}[x=.7pt,y=.7pt,inner sep=0pt,outer sep=0pt,
  every node/.style={font=\normalsize},
  family A/.style={draw=lightgreencontact,line width=4pt},
  family B/.style={draw=red,line width=4pt,dash pattern=on 7pt off 4pt}]
\definecolor{lightgreencontact}{RGB}{136,216,133}
\path[use as bounding box] (-32,-18) rectangle (352,98);
\draw[family A] (0,0)--(0,80) (0,80)--(80,0) (80,80)--(160,0);
\draw[family B] (160,80)--(80,0);
\draw[family B] (240,80)--(240,0);
\foreach \h in {0,80}{
  \draw[line width=.8pt] (0,\h)--(240,\h);
  \foreach \s in {0,80,160}{
    \draw[->,>=stealth,line width=.8pt] (\s+24,\h)--(\s+46,\h);
  }
}
\foreach \i/\s in {1/0,2/80,3/160,4/240}{
  \fill (\s,80) circle[radius=2.3pt] (\s,0) circle[radius=2.3pt];
  \node at (\s,92) {$x_{\i}$};
  \node at (\s,-12) {$y_{\i}$};
}
\node at (-23,80) {$X$};
\node at (-23,0) {$Y$};
\draw[family A] (281,55)--(322,55);
\draw[family B] (281,25)--(322,25);
\node at (339,55) {$A$};
\node at (339,25) {$B$};
\end{tikzpicture}
\caption{A double-ladder graph $F$. The two public paths $X$ and $Y$ are ordered from left to right. The solid light green contacts form the family $A=\{x_1y_1,x_1y_2,x_2y_3\}$ and the dashed red contacts form the family $B=\{x_3y_2,x_4y_4\}$. Within each family the contacts are listed in the order of their endpoints on both paths. The crossing of $x_2y_3$ and $x_3y_2$ is not a vertex of $F$.}
\label{fig:monotone-contacts}
\end{figure}

We call a graph $F$ consisting of the two public paths $X,Y$ and two monotone families $A,B$ of contacts between them a \emph{double-ladder graph}. A contact may belong to both families, and a vertex may be incident to arbitrarily many contacts. Figure~\ref{fig:monotone-contacts} illustrates the definition.

The following lemma relates double-ladder graphs to witness graphs.
\begin{lemma}\label{lem:diagonal-contacts}
Let $(L,R,\Pi)$ be a certificate.
\begin{enumerate}
\item[(a)] The path $\Pi$ meets the diagonal in exactly one point $(t,t)$. We call $t$ the \emph{diagonal grade}. If $M>0$, then $0<t<n$.
\item[(b)] Deleting grade $t$ and its incident edges from $\cWG(L,R,\Pi)$ yields a double-ladder graph with the remaining contacts of $A$ and $B$ and the ordered public paths
\[
 X=(n,n-1,\ldots,t+1),\qquad Y=(0,1,\ldots,t-1).
\]
For family $A$ the endpoint on $X$ refers to $L$, and for family $B$ it refers to $R$.
\end{enumerate}
\end{lemma}
\begin{proof}
\emph{(a).} Along $\Pi$ the difference $x-y$ decreases by one at every step, from $n$ to $-n$. Hence it vanishes exactly once. By Proposition~\ref{prop:separate-concavity}, admissibility at the endpoints and turns implies admissibility throughout $\Pi$. For $M>0$ we have $T(0,0)=-M<0$ and $T(n,n)=M-n^2<0$, so neither corner can be the diagonal point.

\emph{(b).} The public edges join consecutive grades, so deleting $t$ leaves the grades above and below $t$ on separate paths. Before $\Pi$ reaches $(t,t)$ we have $x\ge t\ge y$, and afterwards $y\ge t\ge x$. A contact incident to $t$ has been deleted. Thus for every remaining contact the two inequalities are strict, placing one endpoint on each path.

Read the remaining contacts of $A$ in the order in which $\Pi$ visits their points. The cutoff $x$ on $X$ is nonincreasing and the rank $y$ on $Y$ is nondecreasing. These are precisely the indicated orders on $X$ and $Y$. For $B$, read the remaining contacts in reverse order along $\Pi$. Now $y$ on $X$ is nonincreasing and $x$ on $Y$ is nondecreasing. Thus each family is monotone. The assertion about $L$ and $R$ follows since the comparison at $(x,y)$ uses $\EX(L,x)$ and $\EX(R,y)$.
\end{proof}

Given a path decomposition of the graph remaining after the deletion, we can restore grade $t$ by adding it to every bag. This increases the width by at most one. If no vertex remains, we use the single bag $\{t\}$. The dynamic program does not need to know $t$ in advance.

\subsection{Large pathwidth gives an ordered grid of tracks}\label{sec:tracks}

In this subsection we study the structure of double-ladder graphs.
We show that large pathwidth forces many disjoint paths to visit the same sequence of subpaths in the same order.

Let $F$ be a double-ladder graph with public paths $X,Y$ and contact families $A,B$. In the application of Lemma~\ref{lem:diagonal-contacts}, the grades on $X$ occur in decreasing numerical order and those on $Y$ in increasing numerical order.

If all the contacts could be listed in a single order respecting the orders on both $X$ and $Y$, we could scan the two paths simultaneously, checking each contact as we reach its endpoints. Between successive steps we would need to keep only the last vertex reached on each path. Each family separately admits such a scan. In Figure~\ref{fig:monotone-contacts}, however, the contact $x_2y_3$ of $A$ must precede the contact $x_3y_2$ of $B$ on account of $x_2<x_3$, whereas $y_2<y_3$ requires the opposite order. Thus the two families together may preclude a single such scan.

\paragraph*{Ordered grids of tracks.}
We show that if the pathwidth of $F$ is sufficiently large, then $F$ contains a large \emph{ordered grid of tracks}. Intuitively, this grid consists of a sequence of disjoint subpaths, called \emph{layers}, taken alternately from $X$ and $Y$. The tracks are vertex-disjoint paths that visit these layers one after another and occur in the same order on every layer. In Section~\ref{sec:swaps} we use this order to identify degrees that can be exchanged between $L$ and $R$. This grid is a subgraph of $F$, whereas the Gale--Ryser grid represents pairs of cutoffs and ranks.

Call a subpath of $X$ or $Y$ a \emph{layer}. An \emph{ordered
$H\times r$ grid of tracks} consists of $H$ layers and $r$ paths called
\emph{tracks}, as follows.
\begin{itemize}\setlength{\itemsep}{2pt}
\item The layers alternate between $X$ and $Y$. On each public path
the layers are disjoint and occur in the order in which they are listed.
\item Each track uses one contact between each two consecutive layers.
We call the boundary between these layers an \emph{interface}.
At each interface the $r$ chosen contacts belong to one family, namely, either $A$ or $B$.
These families alternate from one interface to the next.
\item On an interior layer a track uses the interval joining the endpoints
of its two contacts on that layer. On either end layer it uses just the
endpoint of its one contact there. On every layer the last vertex of
track $j$ precedes the first vertex of track $j+1$, for $1\le j<r$.
\end{itemize}
Thus if the first interface uses $A$, the next uses $B$, the third uses $A$, and so on. This choice is common to all tracks.

\begin{figure}[htbp]
\centering
\setlength{\unitlength}{1pt}
\small
\begin{picture}(358,100)(-58,-9)%
{\color{ink!50}\linethickness{.5pt}%
\multiput(0,0)(0,24){4}{\vector(1,0){268}}}%
\put(-10,72){\makebox(0,0)[r]{layer $Y_1$}}%
\put(-10,48){\makebox(0,0)[r]{layer $X_1$}}%
\put(-10,24){\makebox(0,0)[r]{layer $Y_2$}}%
\put(-10,0){\makebox(0,0)[r]{layer $X_2$}}%
\put(281,60){\makebox(0,0){$B$}}%
\put(281,36){\makebox(0,0){$A$}}%
\put(281,12){\makebox(0,0){$B$}}%
\put(40,85){\makebox(0,0){Track $1$}}%
\put(126,85){\makebox(0,0){Track $2$}}%
\put(225,85){\makebox(0,0){Track $3$}}%
{\color{ink}%
\put(40,72){\line(1,-2){12}}\put(126,72){\line(-1,-2){12}}\put(225,72){\line(1,-2){12}}%
\put(77,48){\line(-1,-2){12}}\put(149,48){\line(1,-2){12}}\put(212,48){\line(-1,-2){12}}%
\put(38,24){\line(1,-2){12}}\put(121,24){\line(-1,-2){12}}\put(234,24){\line(-1,-2){12}}}%
{\color{sea}\linethickness{2pt}%
\put(52,48){\line(1,0){25}}\put(114,48){\line(1,0){35}}\put(212,48){\line(1,0){25}}%
\put(38,24){\line(1,0){27}}\put(121,24){\line(1,0){40}}\put(200,24){\line(1,0){34}}}%
{\color{ink}%
\put(40,72){\circle*{4}}\put(126,72){\circle*{4}}\put(225,72){\circle*{4}}%
\put(52,48){\circle*{4}}\put(114,48){\circle*{4}}\put(237,48){\circle*{4}}%
\put(77,48){\circle*{4}}\put(149,48){\circle*{4}}\put(212,48){\circle*{4}}%
\put(65,24){\circle*{4}}\put(161,24){\circle*{4}}\put(200,24){\circle*{4}}%
\put(38,24){\circle*{4}}\put(121,24){\circle*{4}}\put(234,24){\circle*{4}}%
\put(50,0){\circle*{4}}\put(109,0){\circle*{4}}\put(222,0){\circle*{4}}}%
\end{picture}%
\caption{An ordered $4\times 3$ grid of tracks. In this example each public path consists of two consecutive subpaths, namely, $X=X_1X_2$ and $Y=Y_1Y_2$. The arrows indicate the order of traversal of each subpath. Following track $1$ downwards, we move right on layer $X_1$ and left on layer $Y_2$. The three tracks occur in the same order on all four layers.}
\label{fig:ordered-grid}
\end{figure}
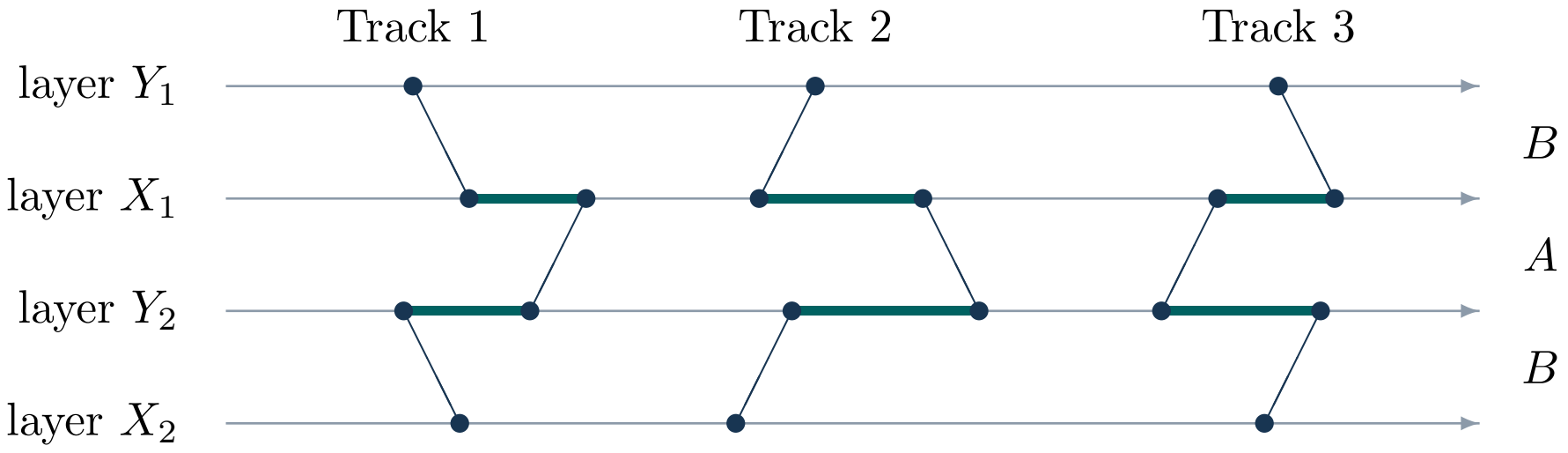

For example, Figure~\ref{fig:monotone-contacts} contains an ordered $3\times 2$ grid of tracks. Take the three layers $(x_1,x_2)$, $(y_1,y_2,y_3,y_4)$ and $(x_3,x_4)$, in this order. The two tracks are
\[
 (x_1,y_1,y_2,x_3)\qquad\hbox{and}\qquad (x_2,y_3,y_4,x_4).
\]
Both use a contact of $A$ to enter the middle layer and a contact of $B$ to leave it. On that layer the first track uses the edge $y_1y_2$ and the second uses $y_3y_4$, preserving the order of the tracks on the two end layers. The contact $x_1y_2$ is unused. Figure~\ref{fig:ordered-grid} illustrates a larger example.

The grid need not be an induced subgraph of $F$. We use only the path edges of its layers and the chosen contacts, which must belong to the specified families. Other edges of $F$ may be present between vertices of the grid.

The following lemma applies to every double-ladder graph, whether or not it arises from a certificate. The restriction on the edges of $F$ is essential. For example, if arbitrary additional edges were allowed, we could make the vertices of $X$ a clique of arbitrarily large size while leaving both contact families empty. The bag intervals of the clique vertices intersect pairwise and hence have a common bag. Thus the pathwidth would be at least $|X|-1$, yet there would be no track between the two paths.

\begin{lemma}\label{claim:5}
Let $H\ge2$ and $r\ge1$ be integers. Let $F$ be a double-ladder graph. If $\operatorname{pw}(F)>100H(r+2)$, then $F$ contains an ordered $H\times r$ grid of tracks.
\end{lemma}

In the sharper algorithm we contract consecutive grades into blocks.
One block may meet arbitrarily many contacts, so the proof below
allows any number of contacts at a vertex and keeps track of their
order when it separates the vertex into copies.

Jel\'{\i}nek and Kyn\v{c}l~\cite[Section~3.4 of the full version]{JelinekKyncl}
obtain a related ordered configuration for $321$-avoiding permutations
by way of walls. Here we give a direct proof with a pathwidth
threshold linear in $Hr$.

\begin{proof}
Suppose that $F$ is a double-ladder graph with $\operatorname{pw}(F)>100H(r+2)$. The proof that $F$ contains an ordered $H\times r$ grid of tracks proceeds in several stages.
We begin by replacing vertices
incident to several contacts by consecutive copies, so that
each copy is incident to exactly one contact. We then divide
the two expanded public paths into rows so that every contact
joins two consecutive rows. We partition the rows into bands
of $H+2$ consecutive rows, allowing the last band to be shorter.
Within each full band, we look for successive groups of
contacts, each containing at least one contact on every
interface of the band. We show that if some band contains
at least $3r+2$ such groups, then we can construct the
required ordered $H\times r$ grid of tracks in $F$.
Otherwise, we use the boundaries between successive groups
to construct small sets of vertices separating the first
row of each full band from its last row. We then use these
separators to construct a path decomposition of $F$ of
width at most $100H(r+2)$, contradicting our assumption
on $\operatorname{pw}(F)$.

\paragraph*{Stage (A): Separating the contacts at a vertex.}
Temporarily omit vertices without contacts, joining consecutive surviving
vertices along each public path. For this construction count one
incidence at each endpoint for each family to which a contact belongs.
Replace every remaining vertex by a path of consecutive copies, one
per incidence. Order \emph{all} its copies by the opposite endpoint,
using the same order at both ends to break ties between contacts with
identical endpoints. A contact belonging to both families gives two
matched pairs of copies, both of which project to the same edge of $F$.

Denote the expanded paths by $\widehat X$ and $\widehat Y$, and the
resulting graph by $\widehat F$. The contacts form a perfect matching
between $\widehat X$ and $\widehat Y$. For a vertex $\hat x$ of
$\widehat F$, let $\pi(\hat x)$ be the original vertex of $F$ from
which it was obtained. We keep the original name of a vertex if it
has just one copy.

We illustrate the first three stages on a small graph in
Figures~\ref{fig:contact-expansion} and~\ref{fig:three-rows}.
In Figure~\ref{fig:contact-expansion}(a), the two contacts
of $x_2$ go to $y_1$ and $y_2$, in this order on $Y$. We therefore
replace $x_2$ by two consecutive copies $x_2^{(1)}$ and $x_2^{(2)}$,
with mates $y_1$ and $y_2$, respectively. In particular,
$\pi(x_2^{(1)})=\pi(x_2^{(2)})=x_2$.

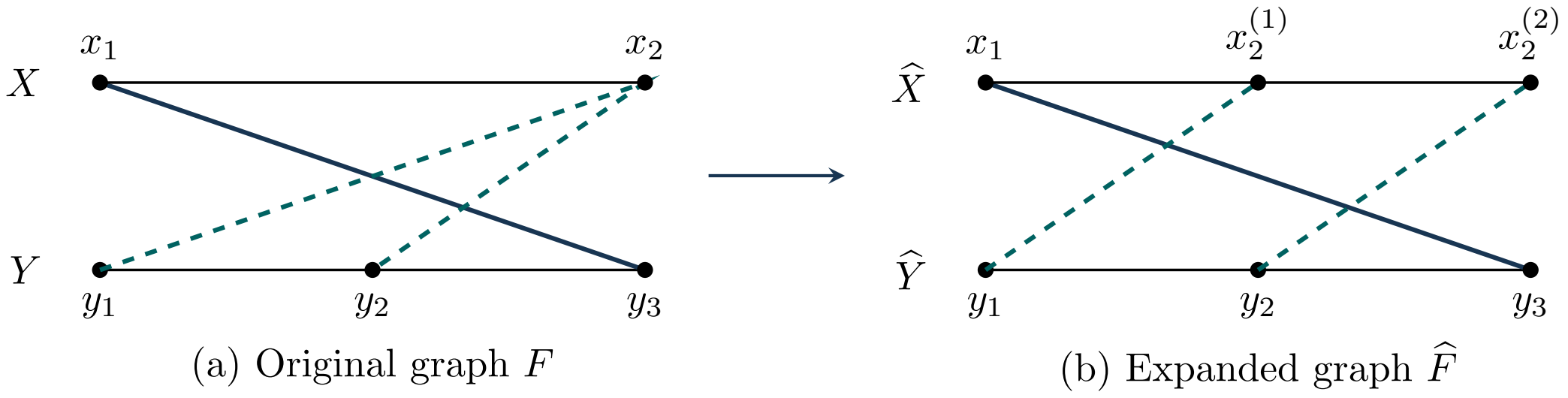
\begin{figure}[!htbp]
\centering
\begin{tikzpicture}[x=1cm,y=1cm,font=\small,
  public/.style={black,line width=.65pt},
  aedge/.style={ink,line width=1.15pt},
  bedge/.style={sea,line width=1.15pt,dashed}]
  \foreach \offset/\pathTop/\pathBottom in {0/X/Y,7.8/{\widehat X}/{\widehat Y}}{
    \begin{scope}[xshift=\offset cm]
      \node[left] at (-.38,1.65) {$\pathTop$};
      \node[left] at (-.38,0) {$\pathBottom$};
      \draw[public] (0,0)--(4.8,0);
      \draw[aedge] (0,1.65)--(4.8,0);
      \foreach \i/\x in {1/0,2/2.4,3/4.8}{
        \fill (\x,0) circle (2pt) node[below=2pt] {$y_{\i}$};
      }
      \fill (0,1.65) circle (2pt) node[above=2pt] {$x_1$};
    \end{scope}
  }
  \draw[public] (0,1.65)--(4.8,1.65);
  \draw[bedge] (0,0)--(4.8,1.65)--(2.4,0);
  \fill (4.8,1.65) circle (2pt) node[above=2pt] {$x_2$};
  \draw[->,>=stealth,ink,thick] (5.36,.83)--(6.56,.83);
  \begin{scope}[xshift=7.8cm]
    \draw[public] (0,1.65)--(4.8,1.65);
    \draw[bedge] (0,0)--(2.4,1.65) (2.4,0)--(4.8,1.65);
    \foreach \i/\x in {1/2.4,2/4.8}{
      \fill (\x,1.65) circle (2pt) node[above=2pt] {$x_2^{(\i)}$};
    }
  \end{scope}
  \node at (2.4,-.85) {(a) Original graph $F$};
  \node at (10.2,-.85) {(b) Expanded graph $\widehat F$};
\end{tikzpicture}
\caption{Separating the two contacts of $x_2$ in Stage~(A).
The solid contact belongs to $A$ and the dashed contacts belong to
$B$. The two copies of $x_2$ occur in the order of their mates on $Y$.
Both public paths are read from left to right.}
\label{fig:contact-expansion}
\end{figure}

Say that two contacts \emph{cross} if their endpoints occur in opposite
orders on the two paths. Crossing contacts have distinct original
endpoints on each path, since our ordering of the copies prevents a
crossing at a shared endpoint. By monotonicity they also belong to
different families. We will use both facts.

\paragraph*{Stage (B): Forming the rows.}
A \emph{row} is a subpath of an expanded path $\widehat X$ or
$\widehat Y$ used in the construction, whereas a \emph{layer} of the
desired grid is a subpath of an original path $X$ or $Y$ obtained
from a portion of a row in Stage~(E1).

Start with the first unused vertex of $\widehat X$ as a row $P_1$
by itself. Suppose we have formed rows $P_1,\ldots,P_i$.
Call the contacts from $P_i$ to unused vertices of the opposite
path the \emph{outgoing contacts} of $P_i$. If there are any, take
as $P_{i+1}$ the shortest prefix of the unused portion of that
path containing all their opposite endpoints. Thus the last vertex
of $P_{i+1}$ receives a contact from $P_i$.

After each step all contacts from the rows already formed to unused
vertices leave the last row. Indeed, the new row received all outgoing
contacts of its predecessor. Each vertex of the new row has just
one contact. If it was not received from the predecessor, it leads to
an unused vertex, since no earlier row can still reach the new row.
If $P_i$ has no outgoing contact, the two prefixes used so far
are matched to one another. We call the resulting sequence of rows
$P_1,\ldots,P_i$ a \emph{piece}. If any vertices remain, start a new
piece, numbering its rows afresh. Thus every contact joins two
consecutive rows of one piece. Within a piece, denote the set of
contacts between $P_i$ and $P_{i+1}$ by $E_i$.

The first row of each piece has just one outgoing contact. Every outgoing
contact of the next row crosses the contact received at its last vertex.
Indeed, its endpoint in that row comes earlier, while its opposite
endpoint comes after the preceding row. The same reasoning applies at
each step. All outgoing contacts cross the same incoming contact and
so must belong to the other family, by monotonicity. Starting with the
single contact in $E_1$, this proves that the contacts in each $E_i$
belong to one family and that the families alternate.

In the example of Figure~\ref{fig:contact-expansion}(b), $P_1$ consists
of $x_1$ alone. Its mate is $y_3$, so we must take all three vertices
of $\widehat Y$ to form $P_2$. The mates of $y_1$ and $y_2$ then
give $P_3$, as shown in Figure~\ref{fig:three-rows}.

\begin{figure}[htbp]
\centering
\setlength{\unitlength}{1pt}
\begin{picture}(314,83)
\small
\put(0,67){\makebox(58,10)[r]{Row $P_1$}}
\put(0,36){\makebox(58,10)[r]{Row $P_2$}}
\put(0,5){\makebox(58,10)[r]{Row $P_3$}}
\put(84,41){\line(1,0){124}}
\put(84,10){\line(1,0){62}}
{\color{ink}\linethickness{1pt}
\put(146,72){\line(2,-1){62}}
\put(181,63){\makebox(0,0){$A$}}}
{\color{sea}\linethickness{1pt}
\multiput(84,10)(0,6){5}{\line(0,1){4}}
\multiput(146,10)(0,6){5}{\line(0,1){4}}
\put(95,25){\makebox(0,0){$B$}}
\put(157,25){\makebox(0,0){$B$}}}
\put(146,72){\circle*{4}}\put(208,41){\circle*{4}}
\multiput(84,41)(62,0){2}{\circle*{4}}
\multiput(84,10)(62,0){2}{\circle*{4}}
\put(221,67){\makebox(90,10)[l]{$\widehat X:\ x_1$}}
\put(221,36){\makebox(90,10)[l]{$\widehat Y:\ y_1,y_2,y_3$}}
\put(221,5){\makebox(90,10)[l]{$\widehat X:\ x_2^{(1)},x_2^{(2)}$}}
\end{picture}
\caption{The three rows of the piece obtained from
Figure~\ref{fig:contact-expansion}(b). The contact $x_1y_3$ in $E_1$
reaches the last vertex of $P_2$. Both contacts in $E_2$ cross it in
the two public path orders, since $x_1$ comes first on $\widehat X$
and $y_3$ comes last on $\widehat Y$. Only the edges within rows
and the contacts are shown.}
\label{fig:three-rows}
\end{figure}
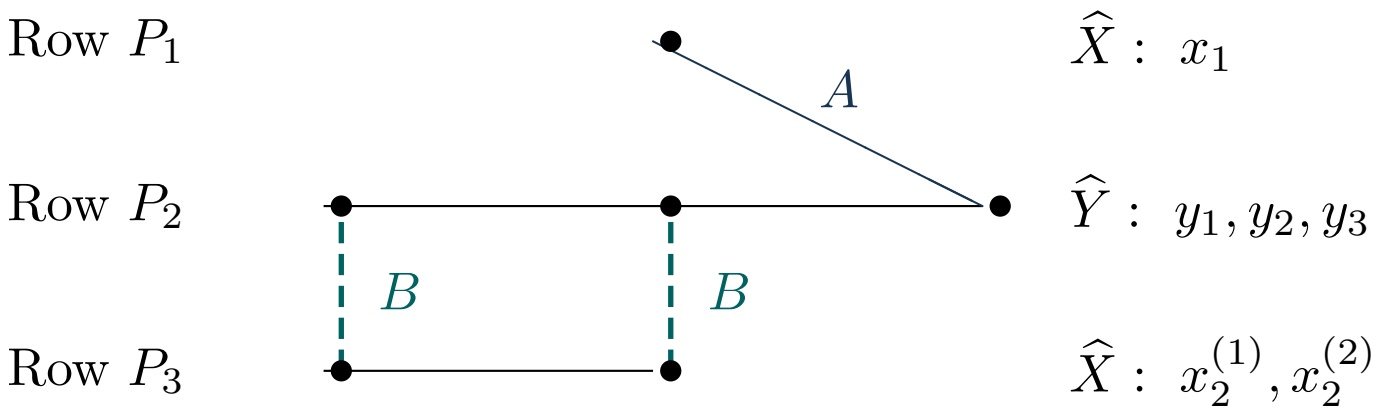

\paragraph*{Stage (C): A common order of the contacts.}
For each row $P_i$ list the incident contacts in the order of their
endpoints on $P_i$. The lists for $P_i$ and $P_{i+1}$ agree on their
common contacts $E_i$, since these contacts belong to one monotone
family. We can therefore merge all the lists of a piece into one
order $e_1,\ldots,e_m$. To see this, add the lists one row at a time.
The new list shares contacts with the preceding row alone. Between
successive shared contacts, insert the new contacts in their listed
order, doing the same before the first and after the last shared contact.
This preserves all the earlier lists.

Call the index $t$ of a contact $e_t$ its \emph{time}, and give
both its endpoints the same time $t$. Times increase strictly
along each row. They allow us to scan all rows of the piece together.
The common order need only agree with the order within each row.
For example, in Figure~\ref{fig:three-rows} the order on $P_2$ gives
\[
 e_1=x_2^{(1)}y_1,\qquad e_2=x_2^{(2)}y_2,\qquad e_3=x_1y_3 .
\]
Thus the contacts on $P_3$ precede the contact on $P_1$ in time,
even though $P_1$ precedes $P_3$ on $\widehat X$. In general the
common order may interleave contacts from different rows on the
same public path.

\paragraph*{Stage (D): Grouping the contacts in each band.}
Divide each piece into successive \emph{bands}
$\mathcal B_1,\mathcal B_2,\ldots$ of $H+2$ rows each, allowing a
shorter last band. Fix a full band $\mathcal B_j$. If its rows are
$P_b,\ldots,P_{b+H+1}$, the contacts on its $H+1$ internal interfaces
are given by $E_b,\ldots,E_{b+H}$.

Scan the common order $e_1,\ldots,e_m$ of the piece. End the first
group as soon as we have seen at least one contact on every internal
interface of the band. Start afresh after each such completion.
Write $t_a$ for the time at which the $a$th group is completed and
put $t_0=0$. Thus the $a$th \emph{complete group} is
\[
 G_a=(e_{t_{a-1}+1},\ldots,e_{t_a}).
\]
The remaining part of the order, if nonempty, misses at least one
internal interface. The groups and their completion times are defined
separately for each full band.

For a separate example, take a full band of four rows later in a piece.
Number the three internal
interfaces $1,2,3$ from top to bottom. Suppose the first seven
contacts in the common order meet interfaces $2,1,2,3,1,3,2$,
respectively, as in Figure~\ref{fig:band-groups}. The first group
ends at $t_1=4$, when we first reach interface $3$. The second ends
at $t_2=7$, when we first reach interface $2$ after time $4$.

\begin{figure}[!htbp]
\centering
\begin{tikzpicture}[x=1.53cm,y=.94cm,font=\small,
  chosen/.style={draw=sea,line width=2.1pt,line cap=round,line join=round}]
  \fill[ink!5] (.55,-3.33) rectangle (4.45,.34);
  \fill[sea!7] (4.55,-3.33) rectangle (7.45,.34);
  \node[ink] at (2.5,1.12) {Group $G_1$};
  \node[sea] at (6,1.12) {Group $G_2$};
  \node[left] at (.36,.64) {Time};
  \foreach \x in {1,...,7} \node at (\x,.64) {$\x$};
  \foreach \y/\i in {0/b,-1/{b+1},-2/{b+2},-3/{b+3}}
    \node[left] at (.36,\y) {$P_{\i}$};
  \draw[black,line width=.65pt] (2,0)--(5,0) (1,-1)--(7,-1)
    (1,-2)--(7,-2) (4,-3)--(6,-3) (1,-1)--(1,-2);
  \draw[black,dotted,thick] (5,0)--(7.68,0) (7,-1)--(7.68,-1);
  \draw[chosen] (2,0)--(2,-1)--(3,-1)--(3,-2)--(4,-2)--(4,-3);
  \draw[chosen] (5,0)--(5,-1)--(7,-1)--(7,-2)--(6,-2)--(6,-3);
  \foreach \x/\y in {1/-1,2/0,3/-1,4/-2,5/0,6/-2,7/-1}{
    \fill (\x,\y) circle (2pt);
    \fill (\x,\y-1) circle (2pt);
  }
  \foreach \x/\y in {2/0,3/-1,4/-2,4/-3}
    \draw[ink,line width=1pt] (\x,\y) circle (4.5pt);
  \draw[ink,dashed] (4.5,.3)--(4.5,-3.33);
  \node[right] at (7.78,-.5) {$1$};
  \node[right] at (7.78,-1.5) {$2$};
  \node[right] at (7.78,-2.5) {$3$};
  \node[right] at (7.56,.64) {Interface};
\end{tikzpicture}
\caption{Two complete groups in a band of four rows. Each vertical
edge is a contact. The thick paths show one track per group, obtained
by selecting one contact on each interface and joining their endpoints
along the rows. The circles mark the last vertex on each row at or
before $t_1=4$, as used in Substage~(E2a). Dotted lines indicate continuations
of rows beyond the part shown.}
\label{fig:band-groups}
\end{figure}
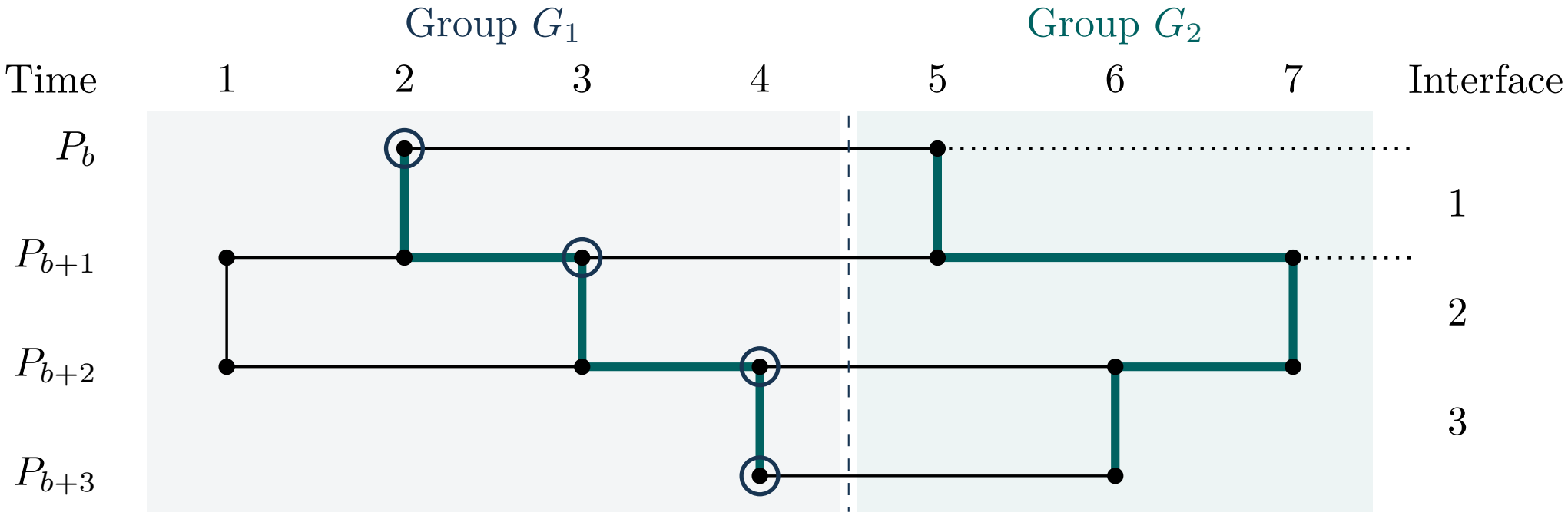

We now distinguish two cases. In the easier case, some full band
has at least $3r+2$ complete groups. This case is handled in Stage~(E1), where we obtain the
required ordered $H\times r$ grid of tracks directly from this band.
In the other case, every full band has at most $3r+1$ complete groups.
This case is handled in Stage~(E2), where we use the group boundaries to construct separators and then use these separators to contradict the assumed lower bound on the pathwidth of $F$.

\paragraph*{Stage (E1): Many complete groups in some band.}
Choose a full band with at least $3r+2$ complete groups. For each of the first $3r+2$
complete groups $G_a$ in the chosen band, select one contact on each
internal interface. Join their endpoints along the rows to form a
track $Q_a$. For example, in Figure~\ref{fig:band-groups} the first
track uses $e_2,e_3,e_4$ and the second uses $e_5,e_7,e_6$, listed
from the top row to the bottom row. On each row all vertices of
$Q_a$ precede all vertices of $Q_{a+1}$, since the groups are
successive in time. When we reunite the copies, however, two
consecutive tracks may share an original vertex. This is why we start
with $3r+2$ tracks in order to obtain $r$ disjoint tracks in $F$.

Keep the middle $H$ rows. The two extra rows ensure that each
retained row has both an incoming and an outgoing interface, so
the strict inequality below applies even to the first and last
retained rows. Fix one such row $P_i$. Let $\hat u_a$ and $\hat v_a$
be the endpoints on $P_i$ of the contacts of $Q_a$ with $P_{i-1}$
and $P_{i+1}$, respectively. Write
\[
              u_a=\pi(\hat u_a),\qquad v_a=\pi(\hat v_a)
\]
for their original vertices. For $a<c$, both $u_a$ and $v_a$ weakly
precede both $u_c$ and $v_c$, since the copies of each original
vertex are consecutive. Moreover,
\[
                        v_a<u_{a+1}.
\]
Indeed, $\hat v_a$ precedes $\hat u_{a+1}$ on $P_i$,
whereas their mates lie in $P_{i+1}$ and $P_{i-1}$,
respectively, in the opposite order on the other path. The contacts
cross, so the two copies come from distinct vertices.

The strict inequality compares one particular endpoint of each of two tracks. To separate their entire intervals, we leave two unused tracks between the ones we keep.
Retain only $Q_3,Q_6,\ldots,Q_{3r}$. For any two consecutive
retained tracks $Q_a,Q_{a+3}$, their intervals on the original path
are strictly separated, since
\[
 \max\{u_a,v_a\}\le v_{a+1}<u_{a+2}
                     \le\min\{u_{a+3},v_{a+3}\}.
\]
Also $v_1<u_2$ places an original vertex strictly before the retained
span in this row, and $v_{3r+1}<u_{3r+2}$ places one strictly after it.
Since all copies of an original vertex are consecutive, these two strictly flanking vertices prevent any vertex of the retained span from having a copy outside this row.
Thus even if copies of a vertex occur in several rows, the retained
spans in different rows on the same path are disjoint and in order.
For each of the middle $H$ rows $P_i$, take as its layer the subpath
of $X$ or $Y$ spanned by the original vertices of the retained tracks
on $P_i$, restoring any omitted vertices between the two ends of the
span. At each end layer shorten each track to the endpoint
of its contact with the adjacent retained layer. This gives
the required grid of tracks in $F$.

\paragraph*{Stage (E2): Few complete groups in every band.}
We may now suppose that every full band has at most $3r+1$ complete
groups. We handle this case in two substages.

\subparagraph*{Substage (E2a): Separating the rows.}
In every band $\mathcal B_j$, including a short last one,
select the first and last vertices of each row as separator vertices.
In a full band, for every completion time $t_a$ and every row $P_i$
of the band, also select the last vertex of $P_i$ whose time is at
most $t_a$. Denote this vertex by $z_i(a)$. It exists since $G_a$
contains a contact incident to $P_i$. For instance, in
Figure~\ref{fig:band-groups} the four vertices $z_i(1)$ have times
$2,3,4,4$, respectively, from top to bottom.
Let $Z_j$ be the set of all vertices selected in $\mathcal B_j$.
Each row contributes at most two ends and one vertex per
complete group. Thus
\[
                         |Z_j|\le (H+2)(3r+3).
\]

Delete all separator vertices temporarily. In a full band no remaining path
confined to the band joins its first row to its last. To see this,
first observe that the path edges between different rows have lost
their endpoints. At each completion time $t_a$, any edge of a row
$P_i$ from a vertex of time at most $t_a$ to one of time greater
than $t_a$ must have $z_i(a)$ as its earlier endpoint. Deleting
$z_i(a)$ therefore prevents any surviving row edge from crossing
this boundary. A contact has the same time at both ends. Thus even
a path that backtracks must stay within a single group of times.

Within a complete group $G_a$, consider the interface of its last
contact $e_{t_a}$. This is the only contact of $G_a$ on that
interface, since otherwise the group would have ended sooner.
If the interface is between $P_i$ and $P_{i+1}$, the endpoints of
$e_{t_a}$ are precisely $z_i(a)$ and $z_{i+1}(a)$, both deleted.
For example, in Figure~\ref{fig:band-groups}, deleting the endpoints
of $e_4$ leaves no contact of $G_1$ on the third interface.
The incomplete group already missed an interface. In either case
a path within the group cannot cross all interfaces of the band.

It follows that each remaining component meets at most two consecutive
bands. Indeed, to reach a third band it would have to cross the
intervening full band. Between the last exit from the first band
and the first entry into the third, it would give just the path we
have excluded.

\subparagraph*{Substage (E2b): Building a path decomposition.}
Consider a remaining component $C$ and let $\mathcal B_j$ be the
first band it meets. By Substage~(E2a), $C$ lies in $\mathcal B_j$ and
possibly $\mathcal B_{j+1}$. A separator adjacent to $C$ can therefore
lie as early as $\mathcal B_{j-1}$ or as late as $\mathcal B_{j+2}$.
Process the bands of a piece in order. At step $j$ keep in every bag
the set
\[
             S_j=Z_{j-1}\cup Z_j\cup Z_{j+1}\cup Z_{j+2},
\]
using empty sets for indices out of range. Include a bag with just
these separator vertices even if there is no component to process at this step.
Every separator vertex occurs at consecutive steps. Edges between separator vertices are covered,
since a contact joins successive rows and a path edge between rows
skips only one row.

At step $j$ process, one at a time, the components whose first band
is $\mathcal B_j$. For each such component $C$, the set $S_j$ already
contains all its neighboring separator vertices. Scan the contacts
$e_1,\ldots,e_m$ of the piece in the common order. At each contact
introduce the endpoints belonging to $C$, retaining the last vertex seen on each row until the next
one on that row has been introduced. At the end of the scan discard
the remaining vertices of the component. Every vertex has a contact,
possibly to a separator vertex. Adjacent surviving vertices on a row
are consecutive in the scan restricted to that row. The first stays
in the bag until the second is introduced, so the scan covers the row
edges as well as the contacts. Each remaining
vertex occurs in one interval of bags. This uses at most $2(H+2)+2$
additional vertices at any time.

Concatenate the decompositions of the pieces, keeping the first and
last vertices of both expanded paths in each piece throughout its
decomposition. Between successive pieces insert a bag containing the
last vertex on each path in the former piece and the first in the
latter. This covers the two joining edges and costs at most four
extra vertices per bag.

Finally replace each copy $\hat x$ by $\pi(\hat x)$ in every bag.
The copies of a vertex form a path, so the intervals of bags for
consecutive copies intersect. Their union is an interval and no bag
grows. For an omitted stretch of a public path, repeat a bag containing
its two ends and traverse the stretch in these repetitions, adding at
most two consecutive vertices at a time. For a tail use a bag containing
its one end. If there are no contacts, traverse the two paths separately.
The four separator sets contribute at most $4(H+2)(3r+3)$ vertices. The scan keeps one vertex per row of two bands and at most two new endpoints. Joining pieces and restoring omitted stretches add at most four and two more vertices, respectively.
The bag size is at most
\[
 12(H+2)(r+1)+2(H+2)+8
 \le 24H(r+1)+4H+8 < 100H(r+2),
\]
where $H+2\le 2H$ since $H\ge2$. This contradicts the assumption that $\operatorname{pw}(F)>100H(r+2)$. Hence some band has at least $3r+2$ complete groups, and the construction in Stage~(E1) yields the required grid of tracks.
\end{proof}

\subsection{Improving a partition by exchanging degrees}\label{sec:swaps}

Our aim is to bound the pathwidth of the witness graph for at least one certificate. Assume throughout this subsection that a bigraphic partition exists. Consider the quantity
\[
                \Phi(L,R)=\sum_{z=1}^n |L'_z-R'_z|.
\]
Thus at each threshold we count by how much one side exceeds the other in the number of entries at least as large as the threshold. Among the bigraphic partitions of $D$ choose one maximizing $\Phi$, and let $\Pi$ be the greedy path of Lemma~\ref{lem:gr-path}. The algorithm need never find a maximizing partition. We use it to prove that the dynamic program will succeed while retaining few labels.

Suppose that after deleting the diagonal grade we find an ordered grid of tracks in the witness graph. We will show first that on a substantial part of each interior layer the sign of $L'_z-R'_z$ is fixed. We can therefore increase $\Phi$ by exchanging degrees between the two sides. We will then see how the order of the tracks helps us preserve the Gale--Ryser inequalities.

\paragraph*{Reading the contacts.}
Name the sides so that an $X$-layer is joined to the following $Y$-layer by contacts of family $A$. If necessary interchange $L,R$, transpose the grid $\cGR$ and read $\Pi$ backwards. This interchanges the contact families and preserves the count property at the end of Section~\ref{sec:paths}. Since the families alternate, four successive layers starting on $Y$ have the form
\[
 Y_0\ \stackrel{B}{\longleftrightarrow}\ X_1\
     \stackrel{A}{\longleftrightarrow}\ Y_1\
     \stackrel{B}{\longleftrightarrow}\ X_2 .
\]
The subscripts are local to this display. Here $Y_0$ denotes the layer on $Y$ immediately preceding $X_1$ in the list of layers. The subscripts need not agree with those in Figure~\ref{fig:ordered-grid}. Grades decrease along $X$ and increase along $Y$. Thus the grades in $Y_0$ are smaller than those in $Y_1$, and the grades in $X_1$ are larger than those in $X_2$. On either kind of interior layer the contact with the preceding layer uses the coordinate for $R$ and the contact with the following layer uses the coordinate for $L$.

Number the layers $1,\ldots,H$ in order. For an interval $I=[a,b]$ of tracks, the \emph{window} on layer $i$ is the shortest subpath of that layer containing the portions of tracks $a,\ldots,b$. Let $w_i(I)$ be the number of grades in this window, including its two ends. Write $I^+=[a-2,b+2]$. In what follows, we say that $I$ has three spare tracks at either end if $4\le a\le b\le r-3$.
Here $a,b$ are track numbers. The width $w_i(I)$ counts grades, including the grades between tracks. Consequently the same interval of tracks may give very different widths on two adjacent layers.

\begin{lemma}\label{claim:6}
Let $(L,R)$ be a bigraphic partition with $M>0$, and let $\Pi$ be
an admissible path with property~\textup{(c)} of Lemma~\ref{lem:segment-counts}.
Let $t$ be its diagonal grade. Suppose that deleting $\lambda_t$ from
$\cWG$ leaves an ordered $H\times r$ grid of tracks with contacts of
family $A$ at every interface from an $X$-layer to the next $Y$-layer.
Let $1<i<H$ and $I=[a,b]$ with $4\le a\le b\le r-3$.
\begin{enumerate}
\item At every grade $z$ in the window of $I$ on layer $i$, we have $L'_z>R'_z$ if the layer lies on $X$, and $L'_z<R'_z$ if it lies on $Y$.
\item The window of $I^+$ on layer $i$ contains at least $w_{i-1}(I)$ occurrences from $R$ and at least $w_{i+1}(I)$ occurrences from $L$.
\end{enumerate}
\end{lemma}
\begin{proof}
We use only the count property and the ordered grid here. Maximality
of $\Phi$ will be needed in Lemma~\ref{claim:7}.
Consider either neighbor $h$ of layer $i$. Write $u_j,v_j$ for the grades on $i,h$, respectively, of the contact on track $j$ at this interface. Let $\mathbf{A}$ be the sequence corresponding to the coordinate on $i$. For $1<j<r$, the segment of $\Pi$ on which this coordinate stays at $u_j$ contains a value $C_j$ of the other coordinate satisfying
\[
                  \mathbf{A}'_{u_j+1}\le C_j\le \mathbf{A}'_{u_j}.
\]
Indeed, $u_j$ lies strictly between $u_{j-1}$ and $u_{j+1}$, so it
is neither $0$ nor $n$. The contact is therefore a turn, and the
count property applies. The segment cannot meet the diagonal, since
its fixed coordinate differs from $t$. Monotonicity places the whole
segment between $v_{j-1}$ and $v_{j+1}$ in the other coordinate.
In particular, the integer $C_j$ is a grade of the opposite layer $h$.

For $z$ in the window of $I$, the two grades $u_{a-1},u_{b+1}$ lie strictly on opposite sides of $z$. 
Let $u_p$ be the smaller of these grades and $u_q$ the larger. Since $u_p<z<u_q$, the count bounds and monotonicity give $C_p\ge \mathbf{A}'_{u_p+1}\ge \mathbf{A}'_z\ge \mathbf{A}'_{u_q}\ge C_q$. This brackets $\mathbf{A}'_z$ even when some entries equal $z$. 
In particular $\mathbf{A}'_z$ lies in layer $h$. In the display above, for $z$ on $X_1$ this puts $R'_z$ in $Y_0$ and $L'_z$ in $Y_1$. For $z$ on $Y_1$ it puts $R'_z$ in $X_1$ and $L'_z$ in $X_2$. This proves the first assertion using just the two neighbors of the layer in question.

The first assertion used counts at $a-1,b+1$. For the second we
need the third spare track at each end. Now $C_{a-2}$ lies between $v_{a-3}$ and $v_{a-1}$, and $C_{b+2}$ between $v_{b+1}$ and $v_{b+3}$. These ranges lie strictly on opposite sides of the entire window of $I$ on $h$. Put $s=\min(u_{a-2},u_{b+2})$ and $t_*=\max(u_{a-2},u_{b+2})$ in numerical order. Both counts lie in $[\mathbf{A}'_{t_*+1},\mathbf{A}'_s]$. Hence
\[
 w_h(I)\le |C_{a-2}-C_{b+2}|
 \le \mathbf{A}'_s-\mathbf{A}'_{t_*+1}
 =\#\{j:s\le \mathbf{A}_j\le t_*\}.
\]
The last quantity counts all occurrences of $\mathbf{A}$ between the two grades, including ties at either endpoint. All these occurrences lie in the window of $I^+$ on $i$.
\end{proof}

\paragraph*{Exchanging two occurrences.}
On an interior layer choose an occurrence in $R$ followed, in the order of the layer, by an occurrence in $L$ at a different grade. Interchange their sides. We call this a \emph{swap} and the distance between their grades its \emph{gain}. The effect on $L$ is given by
\[
\begin{array}{c|ccc}
 &\text{degree given up}&\text{degree received}&\text{change in }\sum(L)\\ \hline
 X& h& h+g_X& g_X\\
 Y& l+g_Y&l&-g_Y
\end{array}
\]
where $g_X,g_Y>0$. A collection of swaps in a window uses pairwise distinct occurrences, all at grades in that window. To preserve the two sums we need equal total gains on $X$ and $Y$.

\begin{lemma}\label{claim:7}
Under the hypotheses on the partition, path and grid in Lemma~\ref{claim:6},
suppose in addition that $(L,R)$ maximizes $\Phi$ among bigraphic
partitions of $D$. Consider two consecutive interior layers $i,i+1$. Take a window of tracks $[a,b]$ on $i$ and a window of tracks $[a',b']$ on $i+1$, each with three spare tracks at either end. Suppose $b'+2\le a$. Then the maximizing partition admits no two collections of swaps in these windows with the same positive total gain.
\end{lemma}
\begin{proof}
Suppose both totals are $\delta>0$. The sums on the two sides are unchanged. A swap on $X$ increases $L'_z-R'_z$ by two at every threshold $h<z\le h+g_X$. By Lemma~\ref{claim:6} this difference was already positive. A swap on $Y$ decreases the difference by two at the thresholds $l<z\le l+g_Y$, where it was negative. The changes add even when several swaps affect a threshold. Thus the increase in $\Phi$ is $4\delta$.

We must still show that the new partition is bigraphic. Write
\[
 \Delta_L(z)=\Delta \EX(L,z)=-\Delta \EX(R,z).
\]
The change $\Delta$ is the new value minus the old one. At every cutoff $z$ the total excess $\EX(D,z)$ is fixed. It equals $\EX(L,z)+\EX(R,z)$, so an increase on either side is exactly offset by a decrease on the other.
Let $[Y_{\min},Y_{\max}]$ and $[X_{\min},X_{\max}]$ be the numerical ranges of the grades in the $Y$-window and the $X$-window, respectively. Thus $Y_{\max}<t<X_{\min}$, where $t$ is the diagonal grade. A swap on $X$ contributes $(h+g_X-z)_+-(h-z)_+$, and a swap on $Y$ contributes $(l-z)_+-(l+g_Y-z)_+$. By this strict separation, $\Delta_L$ vanishes below both windows and above both, equals $\delta$ between them, and lies in $[0,\delta]$ everywhere.

We use just two contacts of the old path. 
More explicitly, only points with $\Delta_L(x)>\Delta_L(y)$ could lose slack, so we locate two contacts that divide the old path into three portions, where on the outer portions $\Delta_L(x)$ vanishes, and on the middle portion $\Delta_L(y)$ is as large as possible. We seek contacts $(x_A,y_A)$ in $A$ and $(x_B,y_B)$ in $B$ satisfying
\[
 x_A>X_{\max},\qquad Y_{\max}<y_A<t,\qquad
 x_B<Y_{\min},\qquad t<y_B<X_{\min} .
\]
Recall that grades decrease along $X$ and increase along $Y$. Since $b'+2\le a$, there is a track strictly between the windows in track order.
\begin{itemize}
\item If $i$ lies on $X$, a track between the windows gives the required $A$ contact. For the $B$ contact use a track after $b$ joining layer $i$ to the preceding $Y$-layer. Such a track exists since $b\le r-3$ and $i$ is interior.
\item If $i$ lies on $Y$, a track between the windows gives the required $B$ contact. For the $A$ contact use a track before $a'$ joining layer $i+1$ to the following $Y$-layer. Here $a'\ge4$ and $i+1$ is interior.
\end{itemize}
On $\Pi$ the first coordinate decreases and the second increases. Up to the $A$ contact and from the $B$ contact onwards, $\Delta_L(x)=0$. Between the contacts, $Y_{\max}<y_A\le y\le y_B<X_{\min}$, so $\Delta_L(y)=\delta$. Consequently at every point of $\Pi$,
\[
                 \Delta T(x,y)=\Delta_L(y)-\Delta_L(x)\ge0 .
\]
The same path still certifies the partition, contradicting maximality.
\end{proof}

\paragraph*{Why the order of the windows matters.}
Consider a bigraphic partition before maximization. Using superscripts in parentheses for multiplicities, take
\[
\begin{aligned}
 L&=(45^{(12)},44,43,\ldots,35,23^{(2)},22,21,\ldots,1),\\
 R&=(46,45,\ldots,24,22^{(12)},21,20,\ldots,12).
\end{aligned}
\]
Indeed, $R_j=L'_j$ for $1\le j\le45$, so we can join each vertex on the left side to an initial segment of the right side. Here $n=91$, $|L|=46$, $|R|=45$, $H=4$ and $r=11$. Both sums are $1234$. In the greedy path the diagonal point is $(23,23)$. The table gives eleven tracks on four layers. Each column lists the successive grades on one track. The underlined entries specify the two swaps considered first.
\[
\begin{array}{c|rrrrrrrrrrr}
\text{track}&1&2&3&4&5&6&7&8&9&10&11\\ \hline
Y_0&1&2&3&4&5&6&7&8&9&10&11\\
X_1&45&44&43&42&41&40&\underline{39}&\underline{38}&37&36&35\\
Y_1&12&13&14&\underline{15}&\underline{16}&17&18&19&20&21&22\\
X_2&34&33&32&31&30&29&28&27&26&25&24
\end{array}
\]
For example, the contacts on track $j$, in the coordinate order of $\Pi$, are $(j,46-j)$, $(46-j,11+j)$ and $(11+j,35-j)$. These are turns, as can also be checked by the two differences in Lemma~\ref{lem:gr-path}.

The windows $[7,8]$ and $[4,5]$ each have three spare tracks at
either end, and $5+2=7$. Let $L$ receive $39$ for $38$ and $15$ for $16$. Each gain is one. The two contacts used in the proof are $(40,17)$ and $(9,37)$, on tracks $6$ and $9$. Here $\Delta_L(z)=1$ for $16\le z\le38$ and is zero elsewhere. The new partition is bigraphic, $\Phi$ increases from $314$ to $318$, and $T(40,17)$ increases from $0$ to $1$.

Start again with the original partition, this time letting $L$ receive $42$ for $41$ and $18$ for $19$. The two gains are still one and $\Phi$ again increases from $314$ to $318$. But now the window on $X_1$ precedes that on $Y_1$. This time $T(40,17)$ decreases from $0$ to $-1$. In fact the sum of the $17$ largest degrees in the new $L$ is $751$, while the opposite side can supply only $750$ edges to these vertices.

\subsection{Finding equal gains in an ordered grid of tracks}\label{sec:equal-gains}

We now isolate the combinatorial question left by Lemma~\ref{claim:7}. It makes no reference to degree sequences. 
The goal is to produce the two equal totals in windows in the prescribed order. We translate occurrences into tokens so that we can state exactly how many swaps the neighboring rows guarantee.

\begin{definition}[Rows, tracks and supply]\label{def:token-rows}
We have $H$ ordered paths, called rows, each on at most $n$ vertices. On each row, tracks $1,\ldots,r$ occupy disjoint nonempty intervals in this order. The window of a track interval $I$, its width $w_i(I)$ and the enlargement $I^+$ are as in Section~\ref{sec:swaps}. Thus the window spans all track intervals indexed by $I=[a,b]$, its width counts both ends, and $I^+=[a-2,b+2]$. Three spare tracks at either end means $4\le a\le b\le r-3$.

At a vertex we may place several tokens of either of two types, $\uparrow$ and $\downarrow$. A swap pairs an $\uparrow$ token with a $\downarrow$ token strictly to its right on the same row. Its gain is the distance between the two vertices. Swaps must use distinct tokens. We assume the following \emph{supply condition}. For every interior row $i$ and every interval $I$ with three spare tracks at either end, the window of $I^+$ on row $i$ contains at least
\begin{equation}\label{eq:track-supply}
 w_{i-1}(I)\ \text{tokens of type }\uparrow
 \qquad\text{and}\qquad
 w_{i+1}(I)\ \text{tokens of type }\downarrow .
\end{equation}
\end{definition}
In the application, an occurrence in $R$ gives an $\uparrow$ token, and one in $L$ gives a $\downarrow$ token. The arrows indicate the neighboring row whose width gives the corresponding bound in Lemma~\ref{claim:6}. A layer gives one row. It has at most $n-t$ grades on $X$ and at most $t$ on $Y$, so the row length bound holds.

We first recall a simple fact about sums. We include the argument for the 1993 Putnam problem A4 given in~\cite[pp.~174--175]{KPV}.

\begin{lemma}\label{lem:two-lists}
Let $a,b$ be positive integers. Let two lists of positive integers have entries bounded by $a$ and $b$, respectively, and lengths at least $b$ and $a$, respectively. Then they have a common positive subset sum.
\end{lemma}
\begin{proof}
Start at zero. Whenever the current sum is nonpositive, add an unused entry of the first list. Otherwise subtract an unused entry of the second list. The sum stays in $[1-b,a]$. There are only $b$ possible nonpositive values from which to add and $a$ possible positive values from which to subtract. Hence some value repeats before we need an unavailable entry. Between the two visits to this value the additions and subtractions have the same positive sum.
\end{proof}

\begin{remark}[Averages in place of maxima]
In fact one can replace the two maxima by the averages, as follows from a result of Sissokho~\cite[Theorem~1.3]{Sissokho}. Let the lists have lengths $p,q$ and totals $A,B$, respectively, and suppose $pq\ge\max\{A,B\}$. If $A=B$, use both full lists. Otherwise, by symmetry, assume $A>B$. Take the entries of the first list positively and those of the second negatively, and append $-(A-B)$.

If there were no common positive subset sum, the resulting sequence would be a minimal zero-sum sequence. Indeed, given a proper nonempty zero-sum subsequence, either it or its complement avoids the appended entry and thus gives a common positive sum. Sissokho's bound on the number of negative entries of a minimal zero-sum sequence would now give $q+1\le\lfloor A/p\rfloor\le q$, a contradiction. We use only the maxima version below.
\end{remark}

We will use the two lists of gains from neighboring rows. The bound on each gain in one list dictates how many gains we need in the other. This explains the crossed roles of the two widths in the proof.

\begin{lemma}\label{lem:equal-gains}
Let $K\ge2$ be an integer and set
\[
\begin{aligned}
 \chi&=1+\lfloor 2\log_K n\rfloor, & \mathsf{T}_0&=1,\qquad \mathsf{T}_j=2\mathsf{T}_{j-1}+8\quad(1\le j\le \chi),\\
 H_0&=2\chi+4, & J&=4KH_0(1+\lfloor\log n\rfloor)^2 .
\end{aligned}
\]
In the setting of Definition~\ref{def:token-rows}, suppose $H\ge H_0$ and $r\ge 6+J(\mathsf{T}_\chi+1)$. Under~\eqref{eq:track-supply} there are two consecutive interior rows $i,i+1$ and windows $[a,b]$ on $i$ and $[a',b']$ on $i+1$ admitting swaps with the same positive total gain. Each window has three spare tracks at either end and $b'+2\le a$.
\end{lemma}
\begin{proof}
Use just the first $H_0$ rows. First we look within a single interval of $\mathsf{T}_\chi$ tracks having three spare tracks at either end. We seek two consecutive rows where the width of each window controls the number of swaps on the other row. The widths need not be comparable.

Start with rows $\chi+2,\chi+3$. At a typical step we have rows $i,i+1$ and an interval $I$ of $\mathsf{T}_j$ tracks. Write $m=w_i(I)$ and $p=w_{i+1}(I)$. For $j\ge1$, split $I$ into two equal parts and remove two tracks from each end of each part. This leaves intervals $I_-,I_+$ of $\mathsf{T}_{j-1}$ tracks whose enlargements partition $I$. Test whether
\begin{equation}\label{eq:width-tests}
\begin{array}{ll}
 w_{i-1}(I_-)\ge p/K, & w_{i+1}(I_+)\ge p/K,\\
 w_i(I_-)\ge m/K,     & w_{i+2}(I_+)\ge m/K .
\end{array}
\end{equation}
If a test fails, take the interval in that test. For a failure on row $i-1$ move to rows $i-1,i$, and for a failure on row $i+2$ move to rows $i+1,i+2$. For either other failure keep the same two rows. In all four cases the product of the widths drops below $mp/K$. For example, in the first case the new product is at most $w_{i-1}(I_-)\,m<mp/K$.
For the two failures that keep the same pair of rows, one factor falls below $m/K$ or $p/K$ while the other cannot increase under restriction to a smaller window. For failure on row $i+2$, the surviving old row has width at most $p$ and the new one has width less than $m/K$.

The product starts at most $n^2$ and remains a positive integer. Since $K^\chi>n^2$, we cannot have $\chi$ failures. The pair can therefore move at most $\chi-1$ times from its initial rows $\chi+2,\chi+3$. It stays within rows $3,\ldots,2\chi+2$, so rows $i-1$ and $i+2$ always exist. When all four tests hold, the supply condition gives at least $p/K$ tokens of type $\uparrow$ in the window of $I_-^+$ on row $i$ and as many of type $\downarrow$ in the window of $I_+^+$ on that row. Every vertex of the first window strictly precedes every vertex of the second, even though their widths need not be equal. Pairing them gives at least $p/K$ swaps of gain at most $m$. On row $i+1$ we obtain at least $m/K$ swaps of gain at most $p$.

There are two difficulties left. We are short of the list lengths in Lemma~\ref{lem:two-lists} by a factor of $K$, and the swaps on our two rows use the same track interval. We resolve both difficulties by repeating the argument on $J$ disjoint starting intervals, leaving a spare track between successive intervals and three at each outer end.

Group the results according to the pair of rows and the two integers $\lfloor\log m\rfloor,\lfloor\log p\rfloor$. 
There are at most $H_0$ choices of the first row and at most $1+\lfloor\log n\rfloor$ choices of each exponent. Dividing $J$ by the product of these three bounds gives $4K$, so some group has at least $4K$ members. Thus on the same two rows we have $4K$ results with
\[
                  m_0\le m<2m_0,\qquad p_0\le p<2p_0
\]
for fixed powers of two $m_0,p_0$. In the first $2K$ intervals in track order use only row $i+1$, and in the last $2K$ only row $i$. On each row take the smallest interval containing all the enlarged intervals $I_-^+\cup I_+^+$ of the trials used there. These are windows in the required order, with a spare track between them. 
On row $i$ each trial supplies at least $p_0/K$ gains, each bounded by $2m_0$. The trials use distinct tokens since the starting intervals are disjoint. Thus we have at least $2K(p_0/K)=2p_0$ gains. Interchanging the roles of the two widths gives at least $2m_0$ gains bounded by $2p_0$ on row $i+1$.
Lemma~\ref{lem:two-lists} completes the proof.
\end{proof}

\subsection{Putting everything together}\label{sec:matching}
We now turn the exclusion of a large grid into a bound on the number of labels the search must keep. This also determines how to choose $K$.

\begin{proof}[Proof of Theorem~\ref{claim:1}]
First perform the preliminary checks of Section~\ref{sec:paths}. If all entries are zero, return the edgeless graph on $n$ vertices. This includes the empty list if it is admitted. We may thus assume that $n\ge2$. Now $M>0$, so $0<t<n$ for every admissible path and both public paths after the deletion are nonempty.

Take $K=2^{\lceil\sqrt{2\log n}\rceil}$ and let $H=H_0$ and $r=6+J(\mathsf{T}_\chi+1)$ as in Lemma~\ref{lem:equal-gains}. If a bigraphic partition exists, choose the maximizing partition and path of Section~\ref{sec:swaps}. After deleting the diagonal grade, the witness graph contains no ordered $H\times r$ grid of tracks. Indeed, if there were such a grid, we could orient the families as in Section~\ref{sec:swaps}, interchanging the sides and transposing and reversing the path if necessary. Lemma~\ref{claim:6} would give the supply condition, and Lemma~\ref{lem:equal-gains} would give precisely the swaps excluded by Lemma~\ref{claim:7}.

By Lemma~\ref{claim:5}, the graph remaining after the deletion has pathwidth at most $100H(r+2)$. Restoring the diagonal grade as described after Lemma~\ref{lem:diagonal-contacts} gives pathwidth at most $100H(r+2)+1$. Procedure $\cBDR$ runs the dynamic program of Lemma~\ref{claim:4} with $k=100H(r+2)+1$. If it fails we reject. Otherwise we recover the partition. Lemma~\ref{lem:cut-shortfall} gives a zero-one matrix with the prescribed sums. Assigning its rows and columns to the corresponding vertices of $V^L$ and $V^R$ gives the realizing graph.

The recurrence gives $\mathsf{T}_j+8=2(\mathsf{T}_{j-1}+8)$. Thus $\mathsf{T}_\chi+8=9\cdot2^\chi$. Increasing $K$ shortens the descent but increases the number $J$ of trials. Our choice makes both $\log K$ and $\chi$ of order $\sqrt{\log n}$.
Since $\chi=O(\sqrt{\log n})$ and $\mathsf{T}_\chi=9\cdot 2^\chi-8$, we have $k=2^{O(\sqrt{\log n})}$. The total time, including the construction of the graph, is therefore
$\displaystyle n^{O(k+1)}=2^{\,2^{O(\sqrt{\log n})}}$.
\end{proof}

\clearpage
\section{A lower bound for BDR under CNF-ETH}\label{lb:sec:lower}

In Section~\ref{sec:algo-1} we looked for a partition of $D$ satisfying
all the Gale--Ryser inequalities. We now use these inequalities
to encode a CNF formula $F$ of bit length $s$ in a single graphical
sequence $D$, as required by Lemma~{\ref{lb:lem:reduction}}.

\paragraph*{Overview of the reduction.}
Think of a walk on the integers starting at zero. We are given the
length of each step and have to decide whether to go up or down.
The height after $k$ steps is a prefix sum. We will arrange that
the slack in a Gale--Ryser inequality measures the difference
between two such prefix sums. This will allow us to require that
two walks meet at a specified time.

There are two difficulties. First, a walk may have to meet both its
predecessor and its successor. To use the same choice in both
comparisons we give each step a pair of degrees. We compare alternate
pairs of walks in two zero-one matrices. Choosing one degree for
the first matrix leaves the other for the second, so the same step
enters the two comparisons with opposite signs.

Second, a realization is free to distribute \emph{all} the degrees.
It might use both members of one pair in the same matrix, or even
change the number of rows preceding a comparison. Most of the proof
is devoted to ruling out these possibilities. We work from the
individual steps outwards. In the converse direction, we recover
the steps from a realizing graph in the following order.
\begin{center}
\begin{tabular}{@{}lp{.69\linewidth}@{}}
\toprule
Section~\ref{lb:app:boards} & A bipartite realization gives two matrices
of the required dimensions, with a small error in their sums.\\
Sections~\ref{lb:sec:strips}--\ref{lb:sec:rough} & Long runs of equal degrees
fix the number of rows and columns used for each walk.\\
Sections~\ref{lb:sec:cores}--\ref{lb:sec:digits} & A tree of intervals keeps
the auxiliary degrees in place. Successive cuts then force every pair
to split.\\
Sections~\ref{lb:sec:walks}--\ref{lb:sec:signs} & The resulting choices
give walks that meet as required and hence a satisfying assignment.\\
\bottomrule
\end{tabular}
\end{center}
The main increase in size occurs in the tree. Each step is
identified by a path of logarithmic length. Recording such a
path uses $O((\log s)^2)$ bits. We use one scale of this many
bits per level of the tree, giving $O((\log s)^3)$ bits in all.
Section~\ref{lb:sec:finish} verifies the bound for the entire construction.

\subsection{Walks with prescribed meetings}\label{lb:sec:walks}

We first describe the problem that supplies the prefix sums.
We are given $2f$ walks, each of $p$ steps. Each walk starts at
zero and must return to zero. For each step we are given its length,
either one or three. For each pair of consecutive walks we are given
the times in $\{1,\ldots,p\}$ at which their heights must agree.
We ask whether we can choose a sign for every step so that all
these requirements hold.

To see how a walk can encode a coloring, read its height modulo
three. A step of length three preserves the color and a step of
length one changes it, whichever sign we choose.

\begin{lemma}\label{lb:lem:walks}
CNF satisfiability reduces in polynomial time to walks with prescribed
meetings. We may take $f$ and $p$ to be powers of two, both at least four.
\end{lemma}
\begin{proof}
Convert the formula to an equisatisfiable 3-CNF. By the reductions
of Garey, Johnson and Stockmeyer~\cite[Theorems~2.1 and~2.2]{GJS}
we obtain in polynomial time a planar graph $G$ that is 3-colorable
if and only if the formula is satisfiable.
Draw each component in polynomial time using a weak visibility
representation~\cite[Theorem~3]{Visibility}. After a rotation, vertices are disjoint
vertical bars and edges are horizontal segments meeting just their
endpoint bars. Place the drawings side by side and replace coordinates
by their ranks to obtain a grid of polynomial size.

Use one walk per row of the drawing. Pad with empty rows to
obtain $2f$ rows, and take $p$ at least four times the number of
columns. Choose the smallest such $f,p$ satisfying the lemma. Number the columns from one.
Column $j$ corresponds to time $4j-2$, leaving four steps between
columns and at least two at each end. If a bar in column $j$ spans
two consecutive rows, require their walks to meet at that time.

An edge spanning $\ell$ grid units occupies $4\ell$ steps on its
row. The first has length one and each of the other $4\ell-1$ has
length three. Outside the edges use unit steps. See Figure~\ref{lb:fig:bars}.

\begin{figure}[htbp]
\centering
\begin{tikzpicture}[x=1cm,y=1cm,font=\small]
  \foreach \x/\t in {0/2,1.65/6,3.3/10}{
    \draw[black!25,densely dashed] (\x,-.28)--(\x,2.25);
    \node[below] at (\x,-.3) {$\t$};
  }
  \foreach \y/\r in {2/1,1/2,0/3}{
    \node[left] at (-.4,\y) {row $\r$};
    \draw[black!20] (-.22,\y)--(3.52,\y);
  }
  \draw[ink,very thick] (0,2)--(1.65,2) (1.65,1)--(3.3,1) (0,0)--(3.3,0);
  \draw[sea,line width=3.6pt,line cap=round] (0,-.12)--(0,2.12)
       (1.65,.88)--(1.65,2.12) (3.3,-.12)--(3.3,1.12);
  \foreach \x/\l in {0/u,1.65/v,3.3/w}
     \node[above,sea] at (\x,2.42) {$\l$};
  \node[left] at (-.4,-.55) {time};
  \begin{scope}[shift={(5.85,0)}]
   \foreach \x/\t in {0/2,1.65/6,3.3/10}
     \node[below] at (\x,-.3) {$\t$};
   \foreach \y/\r in {2/1,1/2,0/3}
     \node[left] at (-.38,\y) {$\r$};
   \draw[sea,line width=1pt] (0,0)--(0,2) (1.65,1)--(1.65,2) (3.3,0)--(3.3,1);
   \foreach \x/\y/\c in {0/0/-2,0/1/-2,0/2/-2,1.65/1/0,1.65/2/0,3.3/0/2,3.3/1/2}
    \node[fill=white,inner sep=2.5pt] at (\x,\y) {$\c$};
   \draw[ink,->] (.3,2)--node[above,font=\scriptsize] {$+2$}(1.45,2);
   \draw[ink,->] (1.87,1)--node[above,font=\scriptsize] {$+2$}(3.08,1);
   \draw[ink,->] (.3,0)--node[above,font=\scriptsize] {$+4$}(3.08,0);
   \node[above] at (1.65,2.42) {Heights on the bars};
  \end{scope}
\end{tikzpicture}
\caption{A triangle on three rows. Vertical segments prescribe equal
heights. On the first row the displacement $+2$ can be obtained as
$-1+3+3-3$. The bottom edge passes below the middle bar, so the
third walk has no meeting at time six.}\label{lb:fig:bars}
\end{figure}
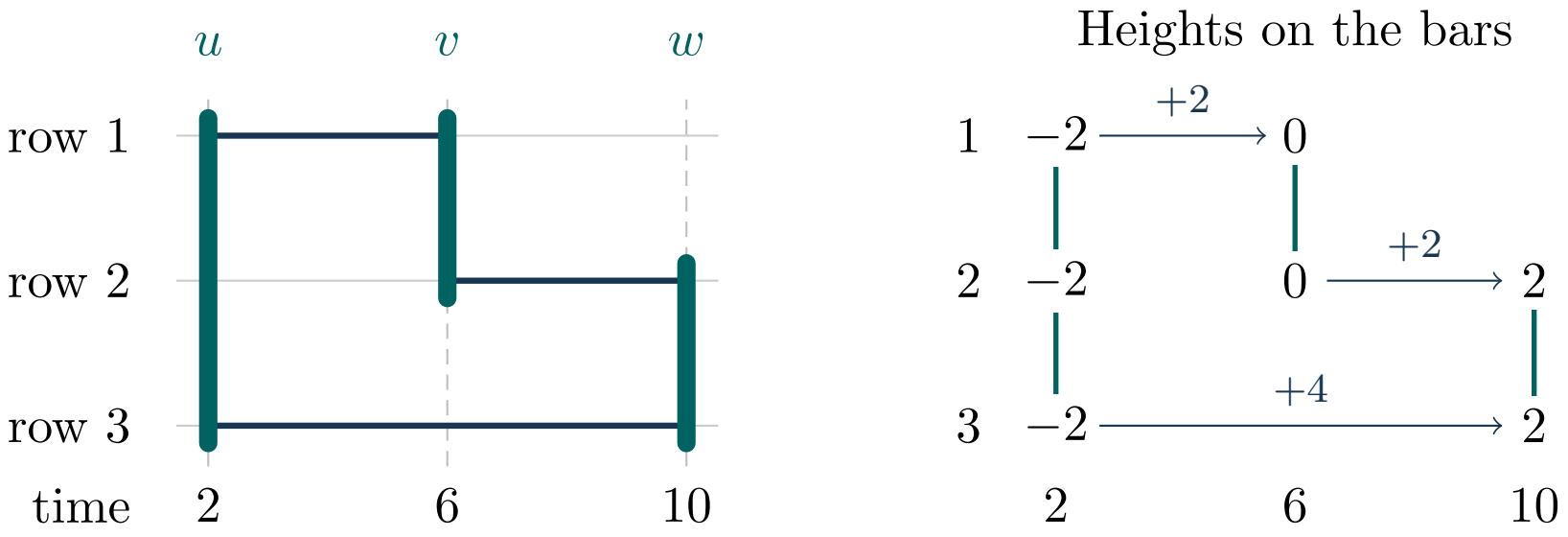

In a solution, all rows crossed by a bar agree on its height.
Color the vertex by this height modulo three. The displacement along
an edge is $\pm1$ modulo three, so its endpoints have different colors.

Conversely, use $-2,0,2$ as heights for the colors of a proper
coloring. Each required displacement along an edge is $\pm2$ or
$\pm4$. A signed unit step and a signed step of length three suffice.
The remaining threes cancel in pairs. Between consecutive bars with
no edge on the row, an even number of at least four unit steps
realizes any of these differences or zero. The even number of
unit steps at each end is at least two, enough to reach the first
height or return from the last. On an empty row cancel all steps
in pairs.
\end{proof}

\subsection{Two matrices and their Gale--Ryser inequalities}\label{lb:sec:matrices}

Recall from Section~\ref{sec:matrix-inequalities} that a bigraphic pair
$(L,R)$ specifies the row and column sums of a zero-one matrix.
How can a single sequence $D$ give rise to \emph{two} matrices?
Suppose that the $2Q$ vertices of largest degree induce a $K_{Q,Q}$
and the remaining vertices form an independent set. Ordering each
side by decreasing degree gives the following adjacency matrix
between the two sides.
\[
 \begin{array}{c|cc}
       &\text{high}&\text{low}\\ \hline
 \text{high}&\text{all ones}& U\\
 \text{low}&V^{\mathsf T}&\text{all zeros}
 \end{array}
\]
Subtracting $Q$ from the high degrees gives the combined list of
row sums of $U$ and $V$. The low degrees give their combined list
of column sums. The choice of sides divides each list between
the two matrices.

\paragraph*{Dividing the two lists.}
We will use two zero-one matrices $A$ and $B$ of given dimensions,
a common list of row sums and a common list of column sums.
An \emph{allocation} distributes the occurrences in each list
between the matrices, giving each matrix the required numbers of
rows and columns. We may \emph{pin} a few occurrences, specifying
the matrix to which each of them must go. We refer to the row and
column sums as the \emph{margins} of a matrix.

In Section~\ref{lb:app:boards} we force the displayed form by a
difference of degree sums. We use the missing edges in the two
off-diagonal rectangles to encode the two matrices, adding rows and
columns to enforce their dimensions. To specify the pins we reserve
the low-order part of each degree. On removing the added rows and
columns, the actual margins may differ slightly from the prescribed
ones. The \emph{total error} is the sum of the absolute differences
over all rows and columns of both matrices.

\begin{lemma}[From two matrices to one sequence]\label{lb:lem:boards}
Let $A,B$ have sizes $r_A\times c_A,r_B\times c_B$, where $r_A>r_B$
and $c_A>c_B$. Suppose the two lists have equal sums, and let $g$ be a positive
integer. All margins are nonnegative multiples of $g$, bounded by
$c_A$ for rows and $r_A$ for columns. There are at most $t$ pins,
where $g>2t(t+1)$.
Pinned columns have positive sums, and a column of sum at least
$r_B+g$ is pinned to $A$.

One can construct a graphical sequence with the following properties.
\begin{enumerate}
\item If an allocation respecting the pins can be realized, the
sequence has a bipartite realization.
\item Any bipartite realization yields an allocation respecting the
pins, with equal prescribed row and column totals in each matrix.
For this allocation there exist zero-one matrices with total error
less than $g$.
\end{enumerate}
The length of the sequence and the construction time are polynomial
in the dimensions of the two matrices and in $t$.
\end{lemma}

The distinction between the two conclusions is useful. We will
construct exact matrices from a solution of the walk problem.
To recover the walks it will suffice to rule out violations of
size at least $g$ in inequalities that use each margin at most once.

\paragraph*{Cuts in a matrix.}
Draw both matrices with their right boundaries at $m=c_A$.
A matrix of width $m-s_0$ and height $r$ thus extends from
$(s_0,0)$ to $(m,r)$. We read the rows from bottom to top
and the columns from left to right. Write a row sum as $m-x$
and a column sum as $y$. We call $x$ the \emph{row coordinate}
and $y$ the \emph{column coordinate}. This convention allows us to
use the same coordinate for a given sum in either matrix. Moreover,
increasing either coordinate by one increases the column total
minus the row total by one. The two totals agree precisely when
\begin{equation}\label{lb:eq:area}
              \sum_{\rm rows}x+\sum_{\rm columns}y=mr .
\end{equation}

Select $u$ rows and $v-s_0$ columns. We call this selection a
\emph{cut} at $(v,u)$. Put the selected rows at the bottom and
the selected columns on the left. The following count applies to
\emph{any} selection, including one made before we know the order
of the actual margins.

\begin{observation}\label{lb:obs:cut}
At a cut $(v,u)$ we have
\begin{equation}\label{lb:eq:defect}
 \sum_{\text{selected rows}} x+\sum_{\text{selected columns}} y-uv
 =
 \#\{\text{zeros at lower right}\}
 +\#\{\text{ones at upper left}\}.
\end{equation}
\end{observation}
\begin{proof}
Start with the $u(m-v)$ entries at lower right. Subtract the
selected row sums and add the selected column sums. The ones at
the intersection of the selected rows and columns cancel.
\end{proof}

We call the count on the right the \emph{defect} of the cut.
A cut of defect zero is \emph{tight}. All entries at lower right
are then ones and all entries at upper left are zeros. If the total error is at
most $E$, using prescribed coordinates in~\eqref{lb:eq:defect}
changes the value by at most $E$.

For example, recall the partition $(4,2,2)\mid(4,2,2)$ of
Section~\ref{sec:algo-1}. Take $m=4$, so $s_0=1$. Selecting
the first row and no columns gives $0-1\cdot1=-1$. With
$(4,4)\mid(2,2,2,2)$ we have $s_0=0$ and the same selection
gives zero. In this case the first row must consist entirely of ones.

\begin{figure}[htbp]
\centering
\begin{tikzpicture}[font=\small,x=.93cm,y=.77cm]
 \begin{scope}[shift={(0,0)}]
  \fill[sea!13] (0,0) rectangle (2.3,2.25);
  \fill[sea!13] (2.3,2.25) rectangle (5,4);
  \fill[ink!8] (0,2.25) rectangle (2.3,4);
  \draw[ink] (0,0) rectangle (5,4);
  \draw[ink,thick] (0,2.25)--(5,2.25) (2.3,0)--(2.3,4);
  \node at (1.15,3.12) {count ones};
  \node at (3.65,1.13) {count zeros};
  \node[below] at (0,0) {$s_0$};
  \node[below] at (2.3,0) {$v$};
  \node[below] at (5,0) {$m$};
  \node[left] at (0,2.25) {$u$};
  \node[left] at (0,4) {$r$};
  \fill[black!75] (2.3,2.25) circle(2.2pt);
 \end{scope}
 \begin{scope}[shift={(7.25,0)}]
  \fill[ink!8] (0,1.25)--(1.6,1.25)--(1.6,2.55)--(3.55,2.55)--(3.55,4)--(0,4)--cycle;
  \foreach \x/\y/\a/\b in {0/0/1.6/1.25,1.6/1.25/3.55/2.55,3.55/2.55/5/4}
    \filldraw[fill=sea!13,draw=sea,thick] (\x,\y) rectangle (\a,\b);
  \draw[ink] (0,0) rectangle (5,4);
  \node at (1.12,3.24) {all zeros};
  \node at (3.82,.65) {all ones};
  \node at (.8,.62) {$1$};
  \node at (2.58,1.9) {$2$};
  \node at (4.28,3.27) {$3$};
  \foreach \x/\y in {1.6/1.25,3.55/2.55}
    \fill[black!75] (\x,\y) circle(2.2pt);
  \node[below] at (0,0) {$s_0$};
  \node[below] at (5,0) {$m$};
 \end{scope}
\end{tikzpicture}
\caption{Rows are read from bottom to top and columns from left to right.
Left, the two contributions to the defect at $(v,u)$. Right, three
successive tiles. When both marked cuts are tight, only the numbered
rectangles remain to be filled.}\label{lb:fig:tiles}
\end{figure}
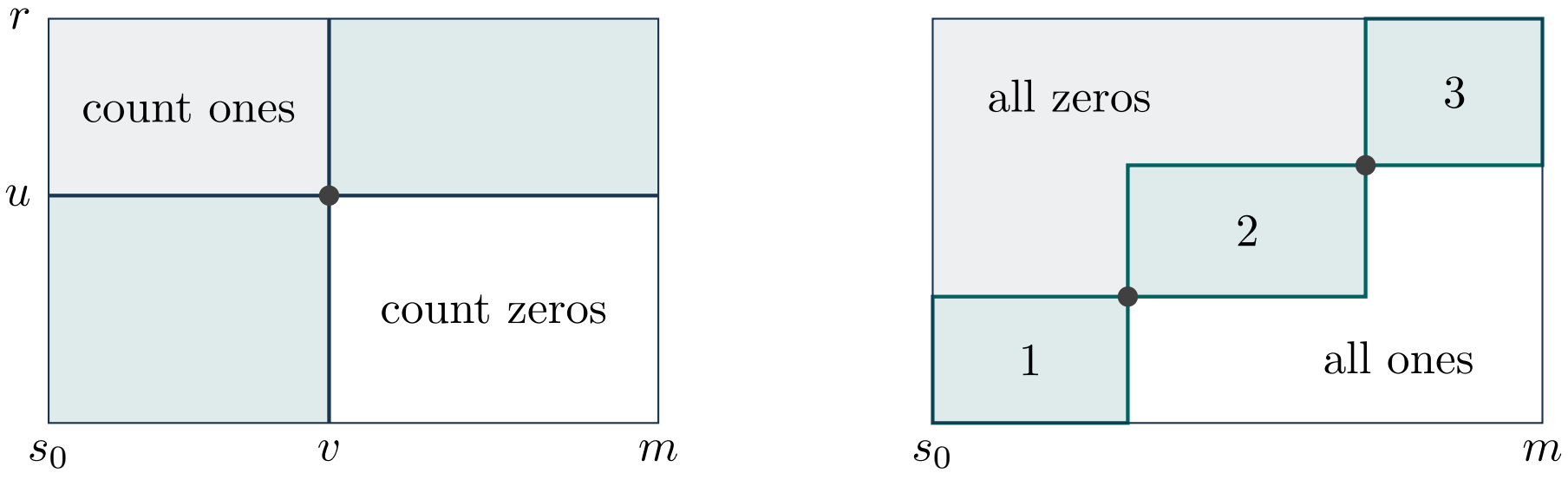

\paragraph*{Joining rectangles.}
A \emph{tile} from $(x_0,y_0)$ to $(x_1,y_1)$ contributes $y_1-y_0$
rows and $x_1-x_0$ columns. Its row coordinates lie in $[x_0,x_1]$
and its column coordinates in $[y_0,y_1]$. The sums required
\emph{inside} the tile are $x_1-x$ for a row and $y-y_0$ for a column.
For example, a horizontal step contributes only columns, all at the
height of the step. A vertical step contributes only rows, all at
its horizontal coordinate.

Join tiles corner to corner from $(s_0,0)$ to $(m,r)$, as in
Figure~\ref{lb:fig:tiles}. Give each row a one in every later column
and a zero in every earlier column, where earlier and later refer
to tiles. A row of coordinate $x$, for example, gets $x_1-x$ ones inside
its tile and $m-x_1$ ones after it. Thus independently realizable
tiles give the required margins. Each cut between consecutive
tiles is tight. By~\eqref{lb:eq:defect} the sum of the preceding
coordinates equals the product of the boundary coordinates.

These initial coordinates will be called \emph{nominal}, and the
division of the occurrences just described the \emph{reference
allocation}. Changing some coordinates to encode the walks gives
the \emph{prescribed} margins. The \emph{actual} margins are those
recovered from a bipartite realization by Lemma~\ref{lb:lem:boards}.

Here is a simple example of what a change can accomplish.
Take two successive $4\times4$ tiles with all internal sums equal
to two. Raise a column sum in the first tile by one and lower a
column sum in the second by one. A row of the second tile having
a one in the latter column has a zero in the former. Interchanging
these two entries realizes the change. The cut between the tiles
now has defect one. Reversing the requested changes would give
defect $-1$ and is impossible.

Order the rows by tile and within a tile by nonincreasing sum.
At a boundary $(v,u)$ all preceding columns have sum at most $u$
and all later columns have sum at least $u$. Hence the slack
in~\eqref{eq:gr-prefix} at rank $u$ is
\[
       \sum_{\text{preceding columns}}y+u(m-v)
                -\sum_{\text{preceding rows}}(m-x),
\]
precisely the expression in~\eqref{lb:eq:defect}. We will arrange
that only these boundary ranks need to be checked.

\begin{lemma}[Checking only the boundaries]\label{lb:lem:inside}
Suppose the coordinates stay in their tile intervals and the two
totals of the matrix agree. Suppose also that every tile is either
individually realizable or has all its internal sums between one
third and two thirds of the opposite dimension. If the slack is
nonnegative at every boundary, the matrix is realizable.
\end{lemma}
\begin{proof}
At local rank $k$ in a tile of height $b$ and width $w$, the change
in slack from its entrance is the sum of the internal column sums,
each capped at $k$, less the demand of the first $k$ local rows. The
earlier columns add nothing and the later columns add equally to
supply and demand. This proves the assertion for a realizable tile.

Under the middle-third condition and for $k\le b/2$, the change
is at least $w\min\{k,b/3\}-2wk/3\ge0$. For $k\ge b/2$ the
remaining increase in supply is at most
$w\max\{2b/3-k,0\}\le w(b-k)/3$, while the remaining demand is
at least $w(b-k)/3$. Thus the slack at rank $k$ is at least the
slack at the exit. Apply Theorem~\ref{thm:Gale-Ryser}.
\end{proof}

\subsection{Comparing the heights of two walks}\label{lb:sec:signs}

We first explain the comparisons assuming that each step gives
one occurrence to each matrix. For now the reader may think of a sequence
of tiles with tight cuts between them. We specify their dimensions
in Section~\ref{lb:sec:cores}.

\paragraph*{Where a step is used.}
Add a stationary walk at each end of the list of walks. Number the
resulting lines $0,\ldots,2f+1$, and give them the names
\[
                 X_0,\ Y_0,\ X_1,\ Y_1,\ \ldots,\ X_f,\ Y_f.
\]
Line $2i$ is the \emph{row line} $X_i$, and line $2i+1$ is the
\emph{column line} $Y_i$. The two stationary lines are $X_0$ and
$Y_f$. We call two consecutive lines an \emph{edge} of the path.
We assign alternate edges to the two matrices.
\[
\begin{array}{c@{\qquad}l}
 A &(X_0,Y_0),\ (X_1,Y_1),\ \ldots,\ (X_f,Y_f)\\
 B &(Y_0,X_1),\ (Y_1,X_2),\ \ldots,\ (Y_{f-1},X_f)
\end{array}
\]
Each matrix treats its edges in the indicated order. Every
nonstationary line occurs once in each matrix.

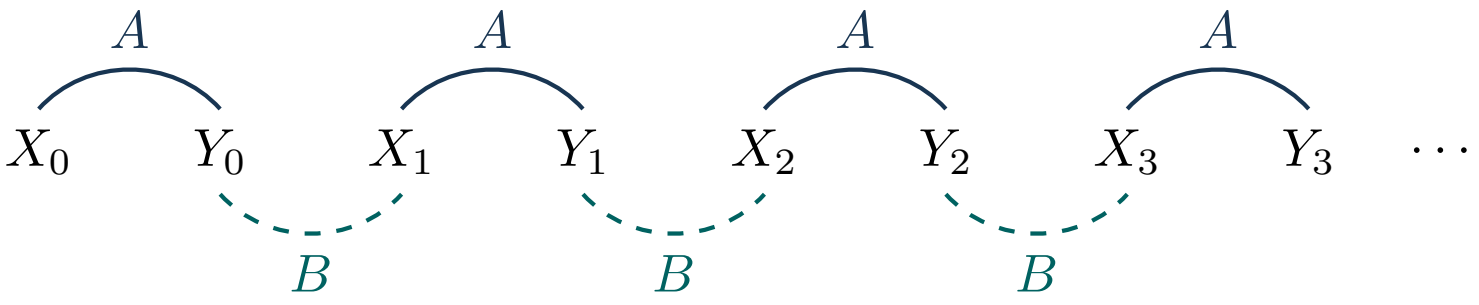
\begin{figure}[htbp]
\centering
\begin{tikzpicture}[x=1.2cm,y=.77cm,font=\small]
 \foreach \i/\l in {0/X_0,1/Y_0,2/X_1,3/Y_1,4/X_2,5/Y_2,6/X_3,7/Y_3}
  \node (p\i) at (\i,0) {$\l$};
 \foreach \i/\j in {0/1,2/3,4/5,6/7}
   \draw[ink,thick] (p\i.north) to[bend left=48] node[above] {$A$} (p\j.north);
 \foreach \i/\j in {1/2,3/4,5/6}
   \draw[sea,thick,dashed] (p\i.south) to[bend right=48] node[below] {$B$} (p\j.south);
 \node at (7.75,0) {$\cdots$};
\end{tikzpicture}
\caption{The two comparisons involving $X_1$. At time $k$ one
occurrence of its $k$th step goes to the rectangle for $(Y_0,X_1)$,
the other to the rectangle for $(X_1,Y_1)$. They have the same
nominal row coordinate.}\label{lb:fig:path}
\end{figure}

The names indicate which margins will record the steps. Give
each row line an interval of row coordinates and each column line
an interval of column coordinates. On either axis the intervals
are disjoint and in line order. The two intervals of an edge specify
a rectangle, called its \emph{core}. In this rectangle mark $p$ tiles
in order, one for each step time. There may be other tiles in between.
A nonstationary line uses the same interval and subdivision in
both of its cores. Hence we can place the two occurrences of a
step at exactly the same coordinate. See Figure~\ref{lb:fig:path}.

Index a step by $j$, specifying both its line and its time. Write
$w_j\in\{1,3\}$ for its length. Provide two occurrences at a common
nominal coordinate $C_j$, one in each of the indicated tiles. Call
these the \emph{pair} for $j$. A stationary line has no pairs.
We will say that a pair \emph{splits} if each matrix gets one member.

\paragraph*{Reading the signs.}
For the moment, change the two coordinates to $C_j\pm w_j$.
If $A$ receives the change $\sigma_j w_j$, where $\sigma_j=\pm1$,
then $B$ receives $-\sigma_j w_j$. Read the step of the walk as
$\sigma_j w_j$ on a row line and $-\sigma_j w_j$ on a column line.
In either matrix the change contributed by the two lines of an edge
is now the step of its first walk minus the step of its second walk.

Return to the triangle of Figure~\ref{lb:fig:bars}. Here is one choice
of signs for steps three through six. The first and last columns of
numbers give heights.
\[
\begin{array}{@{}lcrrrrc@{}}
\toprule
  & \text{Time 2} & \multicolumn{4}{c}{\text{Signed steps}} & \text{Time 6}\\
\midrule
Y_0 & -2 & -1 & +3 & +3 & -3 & 0\\
X_1 & -2 & +1 & +1 & -1 & +1 & 0\\
Y_1 & -2 & +1 & +3 & -3 & +3 & 2\\
\bottomrule
\end{array}
\]
At step six $A$ receives changes $+3,+1,-3$ on these lines.
Its comparison of $X_1$ with $Y_1$ changes by $1-3=-2$.
Matrix $B$ receives the opposite changes, so its comparison of
$Y_0$ with $X_1$ changes by $-3-1=-4$. The same unit step of $X_1$
enters the two comparisons with opposite signs.

\paragraph*{Which differences must vanish?}
Call the end of a marked tile a \emph{test position}. For such a
position $a$ let $J_a$ be the set of steps encountered in its matrix
up to and including that tile. This includes steps of all earlier
edges of that matrix. Let $\varepsilon_a=1$ in $A$ and $-1$ in $B$.
With the changes just described, the defect at $a$ would be
\[
                   d_a=\varepsilon_a\sum_{j\in J_a}\sigma_j w_j.
\]
Along the current edge this is the difference of two walk heights
plus the differences of the final heights on earlier edges.

Require equality at the end of every edge and at every prescribed
meeting. Denote this set of test positions by $\mathcal M$.
Testing the ends makes the contributions of earlier edges
disappear and forces the walks to return to zero.

\begin{observation}\label{lb:obs:meet}
The signs give valid walks if and only if $d_a=0$ at every
$a\in\mathcal M$.
\end{observation}
\begin{proof}
Take differences at successive edge ends in each matrix, starting
from zero. The final heights of adjacent walks must agree. As the
first walk is stationary, all walks end at zero. Hence at a meeting
$d_a$ is just the difference of the two heights there. Conversely,
valid walks make every indicated difference zero.
\end{proof}

Why do we need more than the cut inequalities? In the table above
change just the last $+1$ of $X_1$ to $-1$. Its height at time six
becomes $-2$. It can still reach $2$ at time ten with the steps
$+1,+3,+3,-3$. The walks can return to zero and keep all other
meetings. The missed meeting gives $d_a=0-(-2)=2$. Every required
difference is nonnegative.

\paragraph*{Using the equality of totals.}
Once the required differences are nonnegative, we can force
all of them to vanish by making their sum zero. We can express this sum as a
linear combination of the signed steps. The coefficient of step
$j$ counts the required prefixes containing $j$ in $A$ minus
those containing it in $B$. Thus, if
\begin{equation}\label{lb:eq:frequency}
       m_j=\sum_{\substack{a\in\mathcal M\\j\in J_a}}\varepsilon_a,
       \qquad\text{then}\qquad
       \sum_{a\in\mathcal M}d_a=\sum_j m_j\sigma_j w_j.
\end{equation}
We record this coefficient in an extra digit. Let $N$ be a large
even integer and let $g$ be the unit of the prescribed margins
in Lemma~\ref{lb:lem:boards}. For now we need only
\begin{equation}\label{lb:eq:Dsmall}
           \sum_j(1+|m_j|)w_j<N/4.
\end{equation}
Replace the two changes $\pm w_j$ by
\[
                   \pm\lambda_j,\qquad
                   \lambda_j=g(N+m_j)w_j.
\]
Since the nominal totals agree in $A$, preserving equality
of totals requires
\[
        0=\frac1g\sum_j\sigma_j\lambda_j
          =N\sum_j\sigma_jw_j+\sum_{a\in\mathcal M}d_a .
\]
By~\eqref{lb:eq:Dsmall} the last sum has absolute value less than $N$.
It must therefore vanish, as must $\sum_j\sigma_jw_j$. In the
triangle with the missed meeting, the extra digit contributes
two. No choice of the leading digit can cancel it.

We still have to satisfy the inequalities at positions where no
meeting is required. Either walk may be higher there. Even at a
meeting, the extra digit can make a small negative contribution.
We give the former cuts enough slack to allow any difference of
heights, and the latter just enough to absorb the extra digit.
The last cut in each matrix needs no allowance, by equality of totals.
Specifically, we add the following slack at test position $a$.
\begin{equation}\label{lb:eq:allowance}
 h_a=
 \begin{cases}
 0 & \text{at the last test position of a matrix},\\
 gN/2 & \text{at every other position of $\mathcal M$},\\
 gN^2 & \text{at all remaining test positions}.
 \end{cases}
\end{equation}
To provide it, pin one column in each marked tile, distinct from the
pairs, and change its coordinate by $h_a-h_{\rm prev}$. The previous
value is initially zero in each matrix. The changes telescope, so
the total change on the pinned columns in either matrix is zero.

\begin{lemma}[Comparing the walks]\label{lb:lem:compare}
Suppose each pair has one member in each matrix, all other
occurrences stay in their reference matrices, and the coordinates
are changed as above. If prescribed totals agree in each matrix
and the allocation admits matrices with total error less than $g$,
the chosen signs give valid walks.

Conversely, valid walks give equal prescribed totals and nonnegative
boundary slacks. If every modified tile satisfies the middle-third
condition of Lemma~\ref{lb:lem:inside} and all other tiles are realizable,
the allocation has an exact realization.
\end{lemma}

\begin{proof}
Since the pair members have the same nominal position, all test
positions have unchanged counts. By
Observation~\ref{lb:obs:cut} the defect computed with the prescribed
coordinates is
\begin{equation}\label{lb:eq:test}
            h_a+gN d_a
                   +g\varepsilon_a\sum_{j\in J_a}m_j\sigma_j w_j .
\end{equation}
The absolute value of the last term is less than $gN/4$. At a required
position, $d_a\le-1$ would give a defect less than $-g$, which the
error cannot cover. Thus every required $d_a$ is nonnegative.
Equality of the totals in $A$ gives $\sum_j\sigma_j\lambda_j=0$.
By the digit calculation and~\eqref{lb:eq:frequency} the required
$d_a$'s sum to zero. Apply Observation~\ref{lb:obs:meet}.

Conversely, for valid walks both sums $\sum_j\sigma_jw_j$ and
$\sum_j m_j\sigma_jw_j$ vanish, by the final heights and
\eqref{lb:eq:frequency}. This gives equal totals and zero final slack
in both matrices. At the other required positions~\eqref{lb:eq:allowance}
covers the last term of~\eqref{lb:eq:test}. Elsewhere use $|d_a|<N/4$.
An unmodified tile leaves the boundary slack unchanged. Thus all
boundaries pass and Lemma~\ref{lb:lem:inside} applies.
\end{proof}

\paragraph*{Moving a pair without changing the comparisons.}
We may translate both members of pair $j$ by the same amount $z_j$
if we subtract $z_j$ from the pinned column in each of its two tiles.
When the pair splits, the changes cancel within each tile. If $A$
gets both members it gains an extra $z_j$, and if it gets neither
it loses $z_j$. We will use this freedom to recognize misplaced
degrees by means of~\eqref{lb:eq:area}.

\subsection{Placing the steps in a tree of intervals}\label{lb:sec:cores}

So far we have chosen what each step contributes to a comparison.
We still have to ensure that the two occurrences for a step
are used in their intended comparisons. For example, $A$ might receive both members of the
pair for step five and neither member of the pair for step six.
Even if we could rule this out, one of the many auxiliary rows or
columns could take the place of a step.

We deal with these two difficulties separately. Call the occurrences
of a core outside the pairs its \emph{markers}. We first give every
marker in $A$ a positive weight and every marker in $B$ a negative
weight. Moving any markers would strictly decrease their total
weight in $A$. We will arrange that equality of the row and column
totals precludes such a decrease. Once the markers are fixed, we
use the cuts between steps to force the pairs to split.

Here and in Section~\ref{lb:sec:digits} we assume that each matrix receives its
reference number of core occurrences on each line, and that outside
the cores the number of occurrences of each nominal coordinate in
each matrix is unchanged. We call these the \emph{fixed counts}.
Sections~\ref{lb:sec:strips}--\ref{lb:sec:rough} will force these counts.
Identical unpinned occurrences may always be relabeled.

\paragraph*{How can a large interval have markers of small weight?}
The space left between two steps must itself be filled with rows
and columns. The larger the gap, the more markers we introduce,
and the smaller we would like their individual weights to be.
We use a sequence of scales with the following property. A single
multiplication, modulo a suitable integer, reverses their order.
Thus a large interval can be filled with many markers of small
weight. We bound the sum of their absolute weights by the modulus,
so a loss of weight cannot go undetected.

There are $2fp$ steps. Allow $t=100fp$ pins in the entire
reduction and put
\begin{equation}\label{lb:eq:scales}
  g=4(t+1)^2,\qquad N=t^{12},\qquad d=\log p,\qquad
  H=gN^{2d+6},\qquad \tau=H/N^2 .
\end{equation}
This choice of $N$ implies~\eqref{lb:eq:Dsmall}, since each step occurs
in fewer than $3fp$ required prefixes. We measure nominal distances
on each core line in units of $H$ from an origin common to both matrices.
The quantity $\tau$ bounds all changes from nominal to actual
margins, including the changes of Section~\ref{lb:sec:signs} and the
translations chosen below. We need $\tau<H$ so that these changes
cannot conceal a discrepancy of one unscaled unit.

Use the $d+1$ scales $q_0,\ldots,q_d$ given by
\begin{equation}\label{lb:eq:q}
        q_{-1}=0,\quad q_0=1,\quad
        q_{i+1}=H^2q_i-q_{i-1}\quad(0\le i\le d).
\end{equation}
We use $q_{d+1}$ only as a modulus. Successive scales grow
by factors between $H^2-1$ and $H^2$.

\begin{observation}[Reversing the scales]\label{lb:obs:reverse}
For $0\le i\le d$,
\[
             q_dq_i\equiv q_{d-i}\pmod{q_{d+1}},
             \qquad q_iq_{d-i}\le 2q_d.
\]
\end{observation}
\begin{proof}
The recurrence gives
$q_iq_d-q_{i-1}q_{d+1}=q_{d-i}$, by induction starting at $i=0,1$.
Also $q_iq_{d-i}-q_{i-1}q_{d-i-1}=q_d$, since the left-hand side
is unchanged on increasing $i$ by one. The subtracted product is
at most half the first product by the growth of the scales.
\end{proof}

For an unscaled coordinate $\sum_i b_iq_i$ we take
$\sum_i b_iq_{d-i}$ as its weight, using the coefficients supplied
by the construction. Equivalently, multiply the coordinate by $q_d$ and take
the indicated representative modulo $q_{d+1}$. For instance, when
$d=2$, the coordinate $7q_2-3q_1$ is positive but its weight
$7-3q_1$ is negative. The smaller scale determines the sign here.

\paragraph*{One interval for each node.}
Put the $p$ steps of each walk at the leaves of a complete binary
tree of depth $d$. An internal node supplies the interval between
its two subtrees. The root separates the two halves of the walk,
its children separate the quarters, and so on. A node $s$ levels
above the leaves uses scale $q_s$. Its center involves only
larger scales. Hence, after reversal of the scales, moving a
marker a few units of $q_s$ to either side of the center
determines the sign of its weight.

There is one further constraint. In $A$ we want to move the
row and column coordinates in the \emph{same} direction. If
both centers were midpoints, doing so would violate~\eqref{lb:eq:area}.
We therefore displace the midpoints slightly in opposite directions
on consecutive lines. The difference between the two displacements
will leave just enough room for the markers.

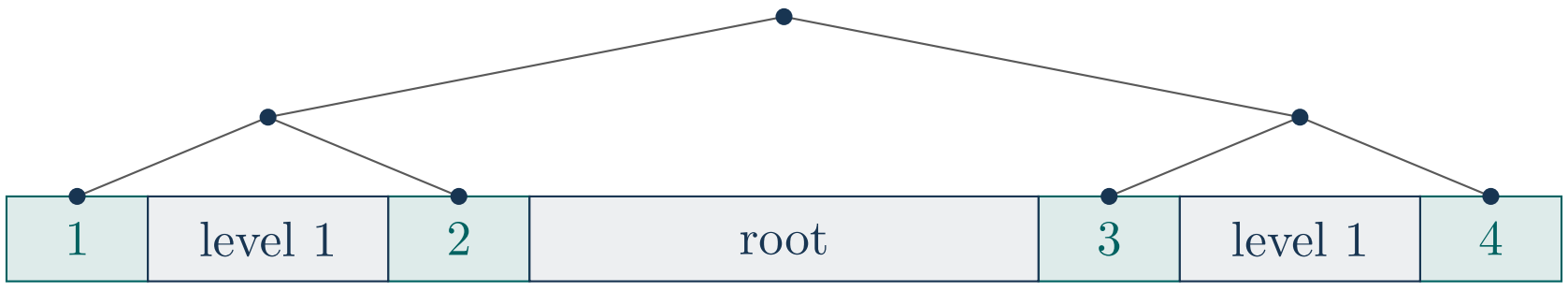
\begin{figure}[htbp]
\centering
\begin{tikzpicture}[font=\small,x=1cm,y=1cm]
 \foreach \x/\y in {0/1,2.7/3.7,7.3/8.3,10/11}{
   \filldraw[sea,fill=sea!13] (\x,0) rectangle (\y,.6);
 }
 \foreach \x/\y in {1/2.7,8.3/10,3.7/7.3}{
   \filldraw[ink,fill=ink!8] (\x,0) rectangle (\y,.6);
 }
 \foreach \x/\j in {.5/1,3.2/2,7.8/3,10.5/4}
   \node[sea] at (\x,.3) {$\j$};
 \node[ink] at (5.5,.3) {root};
 \foreach \x in {1.85,9.15}
   \node[ink] at (\x,.3) {level $1$};
 \draw[black!65] (.5,.6)--(1.85,1.16)--(3.2,.6)
    (7.8,.6)--(9.15,1.16)--(10.5,.6)
    (1.85,1.16)--(5.5,1.87)--(9.15,1.16);
 \foreach \x/\y in {.5/.6,3.2/.6,7.8/.6,10.5/.6,1.85/1.16,9.15/1.16,5.5/1.87}
   \fill[ink] (\x,\y) circle(1.7pt);
\end{tikzpicture}
\caption{The subdivision for four steps, with lengths drawn schematically.
Leaves are numbered by step time. At every level below the root the
two nodes facing the middle gap have consecutive indices.}\label{lb:fig:tree}
\end{figure}

On line $i$, $0\le i\le 2f+1$, write
\[
 \varepsilon_i=(-1)^i,\qquad a_i=16(2f+2-i),\qquad
 \Lambda=10^4p\,a_0^2.
\]
We choose $a_i-a_{i+1}=16$ so that the markers will have to
move about four units of their scale on average. Work for now in unscaled units.
Set the center of the root to zero. At a node of level $s$ with center $C$
and index $b$ from the left on that level, starting at zero, form
the points
\begin{equation}\label{lb:eq:children}
       C-(\Lambda+\varepsilon_i b a_i)q_s,\qquad
       C+(\Lambda+\varepsilon_i(b+1)a_i)q_s .
\end{equation}
At a leaf these are its endpoints. Otherwise they are the centers
of its left and right children. The interval of an internal node
fills the gap from the end of its left subtree to the beginning of
its right subtree. The order of the intervals is the in-order
traversal of the tree, as in Figure~\ref{lb:fig:tree}.

\begin{observation}\label{lb:obs:midpoint}
The interval of a level-$s$ node with center $C$ on line $i$ has midpoint
$C+\varepsilon_i a_i q_s/2$. Write $\ell_i$ for its length at this node. Then
\begin{equation}\label{lb:eq:length}
                 \left|\frac{\ell_i}{2\Lambda q_s}-1\right|
                       <\frac{1}{100a_0}.
\end{equation}
\end{observation}
\begin{proof}
At every lower level the rightmost node of the left subtree and
the leftmost node of the right subtree have consecutive indices.
The right displacement of the former equals the left displacement
of the latter in~\eqref{lb:eq:children}. Thus the two ends move inward
by the same amount from the points in~\eqref{lb:eq:children}, preserving
their midpoint. Each moves by at most
$2\Lambda\sum_{k<s}q_k\le 2\Lambda q_s/(H^2-2)$. The relative error in the
length is at most $pa_0/\Lambda+2/(H^2-2)$, giving~\eqref{lb:eq:length}.
\end{proof}

All the lengths are positive. Match corresponding tree nodes on
the two lines of each edge to form tiles, multiplying coordinates
by $H$ and translating by the respective line origins. For a step $j$ on line $i$,
the nominal leaf center in the original units is
\begin{equation}\label{lb:eq:center}
            C_j=O_i+H\sum_{\ell=1}^d c_{j\ell}q_\ell,
                  \qquad |c_{j\ell}|\le2\Lambda ,
\end{equation}
where $O_i$ is the origin of its line. The coefficients are just
the signed displacements on the path to the leaf, with the scale
factors removed. For example, the second leaf in Figure~\ref{lb:fig:tree}
is reached by going left at the root and right at its left child.
Its center relative to $O_i$, in units of $H$, is
$-\Lambda q_2+(\Lambda+\varepsilon_i a_i)q_1$.

\paragraph*{Filling a tile.}
Consider an edge with first line $i$. Here $\varepsilon_i=1$
in $A$ and $-1$ in $B$, the sign $\varepsilon_a$ at every test
position $a$ on this edge. In a level-$s$ tile the two lines supply, respectively,
$H\ell_{i+1}$ and $H\ell_i$ occurrences. Indeed the number of rows
is the length of the column interval, and vice versa. On \emph{both} lines use the sign of the first line.
Put each occurrence at the unscaled coordinate
\[
                           C+\varepsilon_i kq_s
\]
relative to its own origin, using its own center $C$. At a leaf
reserve one occurrence with $k=0$ on each nonstationary line for its
step. Give every marker a multiplier $k\in\{3,4,5\}$.

\begin{lemma}\label{lb:lem:markers}
The multipliers can be chosen so that every tile is realizable,
with all internal sums between $2/5$ and $3/5$ of the opposite
dimension. Every marker has positive weight in $A$ and negative
weight in $B$. The sum of absolute weights over all core occurrences
is less than $q_{d+1}$.
\end{lemma}
\begin{proof}
Putting all occurrences at the midpoints would give each side half
the area of the tile. Thus we need the same coordinate sum as at the
midpoints. Using Observation~\ref{lb:obs:midpoint} and cancelling
$\varepsilon_i q_s$ gives the single requirement
\[
                 \sum k=\frac H2(a_i\ell_{i+1}-a_{i+1}\ell_i).
\]
This is an integer since $H$ is even. If the two lengths were
equal, the required mean would be $(a_i-a_{i+1})/4=4$. In fact
the difference from four has absolute value
\[
                 \frac{(a_i+a_{i+1})|\ell_{i+1}-\ell_i|}
                      {4(\ell_i+\ell_{i+1})}<\frac1{10}
\]
by~\eqref{lb:eq:length}. Omitting at most two reserved zeros leaves
a required mean strictly between three and five. Start all markers
at four and change the necessary number of them by one in the
appropriate direction.

Every coordinate is within $(a_0/2+5)q_s$ of its midpoint in unscaled
units. By~\eqref{lb:eq:length} this is less than a tenth of the interval
length. Hence Lemma~\ref{lb:lem:inside} applied to this one tile proves
realizability. Even changes of size $\tau$ in the original units leave the
internal sums in the middle third.

For the weight bound, the center uses only scales above $s$. Its
weight has absolute value at most
\[
             2\Lambda\sum_{0\le k<d-s}q_k
                    \le \frac{2\Lambda q_{d-s}}{H^2-2}<q_{d-s}/4 .
\]
Consequently the term $\varepsilon_i kq_{d-s}$ determines the sign
for every marker, and all weights in the tile have absolute value
at most $6q_{d-s}$. There are at most $5H\Lambda q_s$ occurrences in the
tile and fewer than $6fp$ tiles. By Observation~\ref{lb:obs:reverse}
the total absolute weight is at most
$360fpH\Lambda q_d<q_{d+1}$.
\end{proof}

\subsection{Why every pair splits}\label{lb:sec:digits}

We return to the fixed counts of Section~\ref{lb:sec:cores}. The
weight argument would be immediate if we knew that the total
weight contributed by the steps had stayed the same. A pair that
fails to split could otherwise compensate for a misplaced marker.
To exclude this possibility we use the translation $z_j$ at the
end of Section~\ref{lb:sec:signs}.

\paragraph*{Recording the path to a leaf.}
The coordinate of a step in~\eqref{lb:eq:center} is specified by $d$
coefficients. We store each coefficient in a separate digit of
$z_j$, above the two digits already used for the comparisons.
We reserve separate positions for rows and columns. This will
allow us to recover their coordinate sums separately.

Specifically, put $u_j=0$ for a row and $u_j=1$ for a column and set
\begin{equation}\label{lb:eq:shift}
  z_j=gN^2\sum_{\ell=1}^d c_{j\ell}N^{\ell-1+d u_j}.
\end{equation}
The two coordinates of the pair are now $C_j+z_j\pm\lambda_j$.
In each marked tile subtract the translations of the steps of
that tile from the pinned column, in addition to its change
in~\eqref{lb:eq:allowance}. Thus a tile containing steps $j,j'$ changes
its pinned column by $h_a-h_{\rm prev}-z_j-z_{j'}$. The sum of all changes over the two
matrices is zero.

For later use, the sum of the absolute changes, plus the error $g$
allowed by Lemma~\ref{lb:lem:boards}, is less than $\tau$.
Indeed $|z_j|\le 4g\Lambda N^{2d+1}$ and $\lambda_j< 4gN$.
Each translation occurs four times, each $\lambda_j$ twice,
and there are fewer than $3fp$ adjustments of magnitude at most
$gN^2$ from~\eqref{lb:eq:allowance}. The bound follows from
\eqref{lb:eq:scales}. In particular all changes stay inside the
corresponding tiles.

\begin{lemma}\label{lb:lem:fixedmarkers}
Assume the fixed counts stated at the beginning of
Section~\ref{lb:sec:cores}. If the pins are respected and the
prescribed totals agree in each matrix, all markers stay in their
reference matrices. Moreover the nominal coordinate sums of the
members of the pairs in $A$, measured from their line origins,
are unchanged separately for rows and for columns.
\end{lemma}

\begin{proof}
We use the equality of totals in $A$ twice, first to read
the digits of the translations and then to recover the weights.

Compare the prescribed coordinate sum of $A$ with its nominal sum
in the reference allocation. By~\eqref{lb:eq:area} the difference is zero. The part due
to reallocating nominal coordinates is a multiple of $H$, since
the count on each line is fixed. The part due to the numerical
changes has magnitude below $\tau<H$. Hence both parts vanish.

Let $1+\delta_j$ be the number of members of pair $j$ in $A$.
Thus $\delta_j\in\{-1,0,1\}$.
Let $\zeta_j$ be one for the plus member alone, minus one for
the minus member alone and zero if both or neither are present.
The pinned columns subtract exactly one copy of each $z_j$ in $A$,
and their slack adjustments telescope. Consequently
\begin{equation}\label{lb:eq:digits}
                     \sum_j(\delta_j z_j+\zeta_j\lambda_j)=0 .
\end{equation}
Divide~\eqref{lb:eq:digits} by $g$. In base $N$ the two lowest
positions contain the terms involving $\lambda_j$.
The next $d$ positions record the row coefficients and the last
$d$ record the column coefficients. Every signed coefficient sum
has magnitude less than $N/4$, by~\eqref{lb:eq:Dsmall} and
$2fp\cdot2\Lambda<N/4$. Reducing modulo $N$ and dividing successively,
we obtain, for each $\ell$,
\[
          \sum_{j\text{ a row}}\delta_j c_{j\ell}=0,\qquad
          \sum_{j\text{ a column}}\delta_j c_{j\ell}=0.
\]
This proves the assertion about the two nominal sums. Reversing
the scales shows that the weight change due to pairs is zero as well.

By Observation~\ref{lb:obs:reverse}, the weight change of all core
occurrences in $A$ is zero modulo $q_{d+1}$, since their nominal
coordinate sum and the line counts are fixed. Thus the weight
change due to markers is a multiple of $q_{d+1}$. A departing
marker removes a positive weight and an arriving one adds a
negative weight. By Lemma~\ref{lb:lem:markers} any nonempty change
would lie strictly between $-q_{d+1}$ and zero.
\end{proof}

\paragraph*{Following the same cut along the walks.}
We now know that all markers stay in place. Recall that $A$
receives $1+\delta_j$ members of pair $j$. We show that at any given time $k$ the inequalities
for adjacent walks form a chain whose first and last terms are zero.

For a fixed time $k$, let $x_i$ denote the cut coordinate on line $i$
just after its $k$th leaf, or the initial coordinate if $k=0$.
This coordinate is common to the two cores of an interior line.
Set
\[
              F_i(k)=\sum_{j\text{ on the axis of }i}
                            \delta_j(x_i-C_j)_+ .
\]
A surplus copy before the cut contributes its distance to the cut,
and a missing copy contributes the negative of that distance. For example, moving
one copy from position $11$ to position $5$ contributes $3$ at a cut
at $8$ and $6$ at every cut beyond $11$, in unscaled units. This is
why we include earlier lines on the same axis. Their counts are
unchanged line by line, but their coordinate sums need not be. Each such line
contributes $-\sum_j\delta_j C_j$, summed over its own steps, since
$\sum_j\delta_j=0$ there. Thus its origin cancels. On the current
line every distance is a multiple of $H$. It follows that $F_i(k)$
is a multiple of $H$, even if the origins differ modulo $H$.

\begin{lemma}\label{lb:lem:split}
Under the assumptions of Lemma~\ref{lb:lem:fixedmarkers}, if the
allocation admits matrices with total error less than $g$ relative
to the prescribed margins, then every pair splits.
\end{lemma}
\begin{proof}
Use the cut just described on the two lines of edge $i$, the edge
starting at line $i$. In the reference allocation its defect is zero.
Select the occurrences through this boundary by their nominal
positions. If the two counts change by $\alpha,\beta$, the new
defect computed with nominal coordinates is
\begin{equation}\label{lb:eq:move}
                   -\varepsilon_i\big(F_i(k)+F_{i+1}(k)\big)
                       -\alpha\beta .
\end{equation}
Indeed a row at coordinate $C$ added before a boundary $(x,y)$
adds $C$ to the coordinate sum and $x$ to the linear part of the
boundary product. Its net contribution is $-(x-C)$. A column
contributes $-(y-C)$, and changing both counts adds the product
term. On $B$ the changes of multiplicities are opposite to those
on $A$, accounting for $\varepsilon_i$.

The actual defect is nonnegative and differs from~\eqref{lb:eq:move}
by at most $\tau$. Only pairs can move, so
\[
            \varepsilon_i\big(F_i(k)+F_{i+1}(k)\big)
                   \le \tau+(2fp)^2 < H .
\]
The left-hand side is a multiple of $H$, so it is at most zero.
On $A$ we obtain $F_i(k)\le -F_{i+1}(k)$, and on $B$ we obtain
$-F_i(k)\le F_{i+1}(k)$. In path order these inequalities give
\[
            0=F_0(k)\le -F_1(k)\le F_2(k)\le\cdots
                             \le -F_{2f+1}(k)=0 .
\]
The first line is stationary and has no preceding pairs. On the last line the sum includes all column pairs. The fixed
counts cancel the origins, and the column sum in
Lemma~\ref{lb:lem:fixedmarkers} makes the remaining contribution zero.

We have $F_i(k)=0$ for every line $i$ and every time $k$. Now
suppose that $j$ is the first step on some line $i$ with
$\delta_j\ne0$, and let $k$ be its time. The contribution of
earlier lines is independent of $k$, and earlier steps on this
line have zero coefficients. Hence
\[
                 F_i(k)-F_i(k-1)=\delta_j(x_i-C_j)\ne0,
\]
since the leaf center lies strictly before its right endpoint.
This is a contradiction.
\end{proof}

Thus, once the counts are fixed, the only choices left are precisely
the signs of the steps. Lemma~\ref{lb:lem:compare} then recovers the
walks. We turn to the problem of fixing the counts themselves.

\subsection{Separating a core from its endpoint rows}\label{lb:sec:strips}

We still have to position the cores in the two matrices. We will
leave long gaps between successive cores. Recall that a vertical
step gives many rows of a single degree and a horizontal step gives
many columns of a single degree. We use these repeated sums to determine how many rows and columns
belong to each line. There is, however, a difficulty at the endpoints.
Counting the rows on a line will also count the rows of vertical
steps at its ends. What prevents one of these rows from replacing
a row of the core?

Suppose the counts on each line are fixed. Let $\rho_i$ and
$\gamma_i$ be the changes in $A$ in the nominal degree sums on
$X_i$ and $Y_i$, respectively. Writing $\delta(x)$ for the change
in multiplicity at $x$ on the line in question, we have
\[
              \rho_i=-\sum_x x\delta(x),\qquad
              \gamma_i=\sum_y y\delta(y).
\]
The signs differ because a row degree is $m-x$. Since the change
in the count is zero on each line, we can choose a separate origin
for every sum. This will let us ignore arbitrarily many rows at
one endpoint while we count the rows at the other.

We will see in Section~\ref{lb:sec:exact} that neither sum can
decrease by much and that the increases on the two axes nearly
agree. To take advantage of these two facts, attach a wide, low
tile, called a \emph{strip}, at each end of the core. Its columns
all have the same sum. Thus moving columns between the matrices
can change the column total only a little. Moving even one endpoint row can change the row total considerably. We
give the strip two row sums to prevent this change from being
cancelled by a change in the number of strip rows.

\begin{lemma}[Endpoint rows]\label{lb:lem:strips}
Let $U\ge H$ be an upper bound on the core dimensions. We can add one tile at
each end of every core, using one pinned row per tile and the same
extensions on each occurrence of a line. Allow any number of extra
rows at the endpoints of the extended row intervals.

Suppose the pins are respected and the counts on each extended
line, including these extra rows, are fixed in each matrix. If
\begin{equation}\label{lb:eq:balance}
      \rho_i,\gamma_i\ge-2\tau\quad(0\le i\le f),\qquad
      \left|\sum_{i=0}^f(\rho_i-\gamma_i)\right|\le2\tau ,
\end{equation}
then all added multiplicities, including those at the endpoints,
are fixed. In particular the counts on the original core lines
are fixed. The new tile dimensions are polynomial in $f$ and $U$.
\end{lemma}

\begin{proof}
\emph{Adding a strip.}
Extend all intervals first at their lower ends and then at their
upper ends, updating $U$ after each extension. Round $U$ up to a
multiple of $H$ if needed. Set
\begin{equation}\label{lb:eq:strip}
           Q=200(f+1)U^2,\qquad S=Q^2,\qquad w=4QS .
\end{equation}
Use $\epsilon=-1$ at the lower ends and $+1$ at the upper ends.
At the corresponding corner $(a,b)$ attach a tile with other corner
$(a+\epsilon w,b+\epsilon Q)$. Give its $w$ columns the common
coordinate $b+\epsilon Q/2$. Give its $Q$ rows the coordinates
\[
 \begin{array}{ll}
    a+\epsilon(2Q-1)S &\text{for $Q-1$ rows},\\
    a+\epsilon(3Q-1)S &\text{for one pinned row}.
 \end{array}
\]
The mean row coordinate is $a+\epsilon w/2$. Both internal totals
are $wQ/2$, and the uniform column sums $Q/2$ give a realization
by~\eqref{eq:gr-prefix}. All lines on an axis get the same extension.
Replace $U$ by $2w$ for the next bound.

\emph{Removing a strip.}
Consider the last extension still present, with $U$ denoting the
dimension bound \emph{before} that extension. Apart from its uniform
columns, a column line contains at most $2U$ columns in the two
matrices together. Measuring from the uniform coordinate gives
$|\gamma_i|\le 2U(Q/2+U)\le2UQ$. By~\eqref{lb:eq:balance},
\begin{equation}\label{lb:eq:rowbound}
                         |\rho_i|\le 3(f+1)UQ .
\end{equation}
Indeed any one large increase on the row side must be paid for
by the column increases, since the other row sums can decrease
by at most $2\tau$ each.

On a row line let $r$ be the change at the new outer endpoint and
$z$ the change in the number of unpinned rows of the strip. We have
$|z|\le Q$. Use the opposite endpoint as origin so that any extra
rows there have coordinate zero. The old interval has length at most
$U$ and, apart from such extra rows, contains at most $2U$ old rows
in the two matrices. It follows that
\[
       \rho_i=-\epsilon S\big(4Qr+(2Q-1)z\big)+e,\qquad
       |e|\le U(|r|+Q+2U).
\]
Here $e$ includes the distance to $a$ for the $r+z$ net changes.
Dividing by $S$ and using~\eqref{lb:eq:rowbound} gives
\[
           |4Qr+(2Q-1)z|
            \le\frac{3(f+1)UQ+U(|r|+Q+2U)}{Q^2}
            <\frac14\left(1+\frac{|r|}{Q}\right).
\]
If $|r|\ge Q$, the left-hand side is at least $2Q|r|$, which
is impossible. Thus the integer on the left is zero.
Since $\gcd(4Q,2Q-1)=1$ and $|z|\le Q$, both $r$ and $z$ are zero.

Only old rows now contribute, so $|\rho_i|\le2U^2$ on every line.
Applying~\eqref{lb:eq:balance} in the other direction yields
$|\gamma_i|\le 2(f+1)(U^2+\tau)$. Measured from $b$, a change of
one or more uniform columns contributes at least $Q/2$ in absolute
value. All the old columns together can offset at most $2U^2$.
Hence the uniform count is fixed as well.

Removing the fixed occurrences preserves the counts on the old
lines and leaves~\eqref{lb:eq:balance} unchanged. We can therefore
remove the first strip as well. Applying~\eqref{lb:eq:strip} twice
increases the dimensions only polynomially.
\end{proof}

\subsection{Joining the cores}\label{lb:sec:groups}

We now specify the paths of tiles in the two matrices. We choose
the gaps in Section~\ref{lb:sec:rough}. The reader may think of them
for now as much longer than the sides of the rectangles they separate.

\paragraph*{The rectangles.}
Call a core with its two strips an \emph{extended core}. Let $U$
be the common dimension bound after the second extension in
Lemma~\ref{lb:lem:strips}. We give each extended core a large vertical
margin so that its columns will be easy to distinguish from those
of the gaps. Set $T=100U^2$.
Use the extended row interval $[\ell_i,r_i]$ on $X_i$, of width
$w_i=r_i-\ell_i$. On $Y_i$ take an interval $[b_i,c_i]$ of length $T$.
Start the extended column interval at $b_i+T/2$, leaving
at least $T/3$ on either side.
Here and below absolute positions will be specified by the gaps.
The extra space on a column line is filled by vertical steps at
the two endpoints of the row interval. These are exactly the
extra rows allowed by Lemma~\ref{lb:lem:strips}.

We call the extended core together with its two vertical steps
the \emph{rectangle} of the edge. For an edge involving $X_j,Y_i$
the rectangle runs from $(\ell_j,b_i)$ to $(r_j,c_i)$. It contributes
$T$ rows and $w_j$ columns. For instance, the rectangle for
$(Y_i,X_{i+1})$ in $B$ has $w_{i+1}$ columns with coordinates on
$Y_i$. The remaining path consists of gaps of lengths
\[
       K_i=\ell_{i+1}-r_i\quad(0\le i<f),\qquad
       M_i=b_i-c_{i-1}\quad(1\le i\le f).
\]
Take $\ell_0=b_0=0$ and $M_f=g$. The other lengths will be chosen in
Section~\ref{lb:sec:rough}. The two paths of tiles have the following endpoints.
\[
 \begin{array}{c@{\qquad}c@{\quad}c@{\quad}c}
 A &(0,0)&\text{to}&(m,c_f),\\
 B &(\ell_1,0)&\text{to}&(m,c_{f-1}),
 \end{array}
                  \qquad m=r_f .
\]

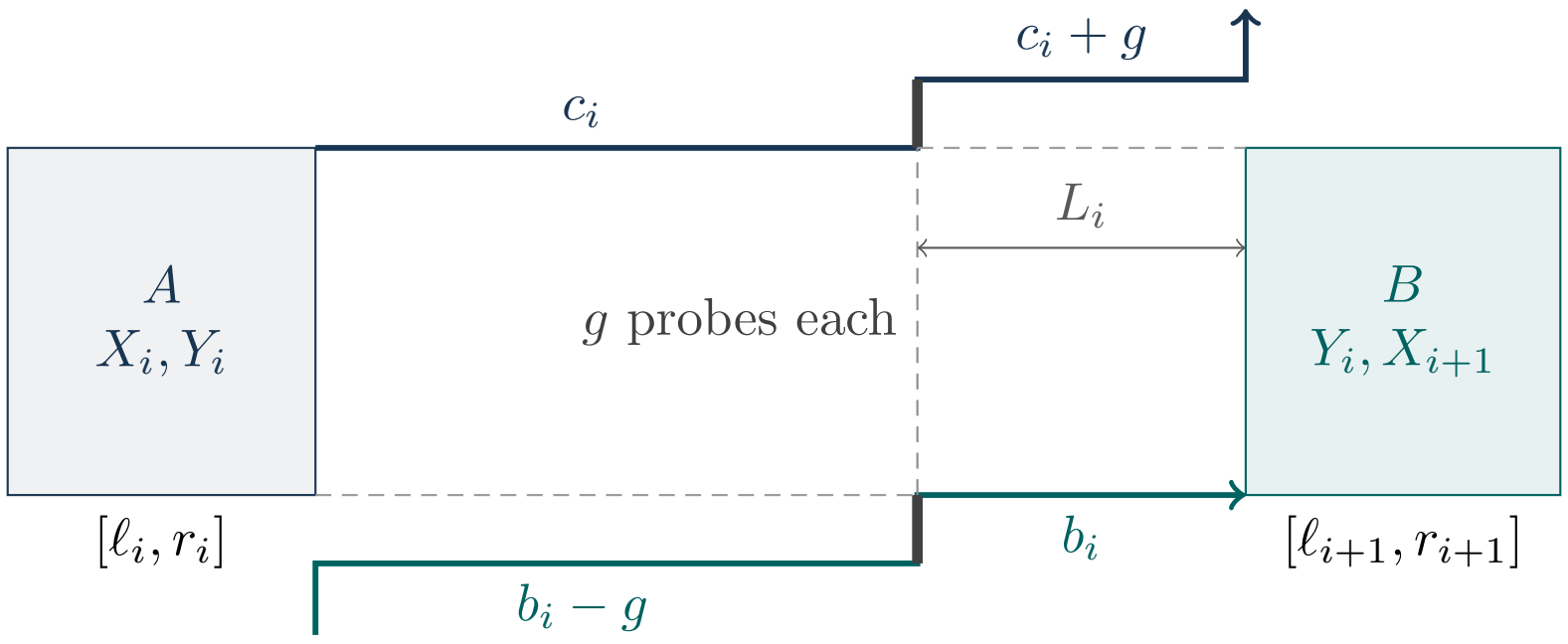
\begin{figure}[htbp]
\centering
\begin{tikzpicture}[x=.91cm,y=.7cm,font=\small]
 \filldraw[ink,fill=ink!7] (0,1.15) rectangle (2.25,4.45);
 \filldraw[sea,fill=sea!9] (9.05,1.15) rectangle (11.35,4.45);
 \node[ink,align=center] at (1.125,2.8) {$A$\\$X_i,Y_i$};
 \node[sea,align=center] at (10.2,2.8) {$B$\\$Y_i,X_{i+1}$};
 \draw[ink,line width=1.1pt,->] (2.25,4.45)--(6.65,4.45)--(6.65,5.1)--(9.05,5.1)--(9.05,5.77);
 \draw[sea,line width=1.1pt,->] (2.25,-.18)--(2.25,.5)--(6.65,.5)--(6.65,1.15)--(9.05,1.15);
 \draw[black!75,line width=2pt] (6.65,4.45)--(6.65,5.1) (6.65,.5)--(6.65,1.15);
 \draw[black!45,densely dashed] (6.65,1.15)--(6.65,4.45);
 \draw[black!40,densely dashed] (2.25,1.15)--(6.65,1.15) (6.65,4.45)--(9.05,4.45);
 \node[above,ink] at (4.2,4.45) {$c_i$};
 \node[above,ink] at (7.85,5.1) {$c_i+g$};
 \node[below,sea] at (4.2,.5) {$b_i-g$};
 \node[below,sea] at (7.85,1.15) {$b_i$};
 \node[left,black!75] at (6.65,2.8) {$g$ probes each};
 \draw[black!65,<->] (6.65,3.5)--node[above] {$L_i$}(9.05,3.5);
 \node[below] at (1.12,1.15) {$[\ell_i,r_i]$};
 \node[below] at (10.2,1.15) {$[\ell_{i+1},r_{i+1}]$};
\end{tikzpicture}
\caption{The two uses of $Y_i$, for $1\le i<f$. In $A$ the
horizontal gap follows the rectangle. In $B$ it precedes it.
The two short vertical steps have the same row coordinate.}\label{lb:fig:gap}
\end{figure}

\paragraph*{The gaps.}
Between $r_i$ and $\ell_{i+1}$ we insert a short vertical step of
$g$ rows at distance $L_i$ from the right end. We call these rows
\emph{probes}. All probes in this gap, on either matrix, have the
same coordinate $\ell_{i+1}-L_i$. Pin one to each matrix that uses
the gap. For an entering height $y$ the path is
\begin{equation}\label{lb:eq:gap}
 (r_i,y)\longrightarrow (\ell_{i+1}-L_i,y)
 \longrightarrow(\ell_{i+1}-L_i,y+g)
 \longrightarrow(\ell_{i+1},y+g).
\end{equation}
This contributes $K_i-L_i$ columns of height $y$ and $L_i$ columns
of height $y+g$. Moving the vertical step changes the probes' degrees
without changing their number. Figure~\ref{lb:fig:gap} shows the two uses of the gap. The position of a pinned probe will be used to detect a shortage
of rows.

On $A$ follow the rectangle for $(X_i,Y_i)$, $0\le i<f$, by
\eqref{lb:eq:gap} at height $c_i$ and then by a vertical step of
$M_{i+1}-g$ rows at $\ell_{i+1}$. On $B$, after the rectangle for
$(Y_{i-1},X_i)$, $1\le i<f$, first take a vertical step of
$M_i-g$ rows at $r_i$, then use~\eqref{lb:eq:gap} at height $b_i-g$.
There is no gap numbered zero on $B$. The paths end with the
rectangles for $(X_f,Y_f)$ and $(Y_{f-1},X_f)$, respectively.

\paragraph*{Where to count.}
For counting purposes, attach the intervening steps to the lines
as follows. The group $X_i$ consists of its rectangle rows together
with the vertical gap rows at $\ell_i$ on $A$ and at $r_i$ on $B$,
when present. The group $Y_i$ consists of its rectangle columns,
its horizontal gap columns and its probes. An occurrence keeps its group even if it changes
matrices. For example, the probes are rows, but they are counted
with the columns of $Y_i$.

At each cut of the order $X_0,Y_0,\ldots,X_f,Y_f$, select
in each matrix all the occurrences of the preceding groups. Recall that a position $(v,u)$
records the preceding column count plus the starting abscissa, and
the preceding row count. Adding the steps gives the following table.
\begin{equation}\label{lb:eq:table}
\begin{array}{@{}lcc@{}}
\toprule
 \text{Cut} & (v_A,u_A)&(v_B,u_B)\\
\midrule
 \text{After }X_0 &(0,c_0)&(\ell_1,0)\\
 \text{After }Y_i,\quad 0\le i<f
       &(\ell_{i+1},c_i+g)&(r_{i+1},b_i)\\
 \text{After }X_i,\quad 1\le i<f
       &(\ell_i,c_i)&(r_i,b_i-g)\\
 \text{After }X_f &(\ell_f,c_f)&(m,c_{f-1})\\
 \text{After }Y_f &(m,c_f)&(m,c_{f-1})\\
\bottomrule
\end{array}
\end{equation}
For example, after $Y_i$, matrix $A$ has finished the horizontal
gap. In $B$ the columns of the rectangle for $(Y_i,X_{i+1})$ have
also been counted, but its rows belong to the next group. Thus the
column counts, measured from the common origin, differ by $w_{i+1}$
and the row counts by $T+g$.

We will use two features of the table.
\begin{enumerate}
\item On $A$ the cut after each $Y_i$ is a tile boundary. On $B$
the cut after each $X_i$ is a tile boundary. On the other matrix
at most one rectangle is split, with its rows counted and its
columns uncounted, or vice versa. Hence the sum of the two reference
defects is at most $Tw_j$ if the split rectangle uses $X_j$.
\item Across an interior $X_i$ the two horizontal coordinates
remain $\ell_i,r_i$. Across an interior $Y_i$ the vertical coordinates
traverse the two intervals $[c_i,c_i+g]$ and $[b_i-g,b_i]$.
\end{enumerate}

\paragraph*{Adding the two defects.}
We want to control changes in counts even before we know which
degrees have moved. The key is to add the defects in the two
matrices. Moving a selected occurrence from $A$ to $B$ then leaves
the sum of selected nominal coordinates unchanged.

At a fixed cut, let $\alpha,\beta$ be the changes on $A$ in the
numbers of preceding rows and columns, respectively. On $B$ the
changes are $-\alpha,-\beta$. Denote the sum of the two actual
defects by $E$ and its reference value by $E_0$. Here and in
Section~\ref{lb:sec:rough} we only use the bound $\tau$ on the total
absolute difference between nominal and actual coordinates.

\begin{observation}\label{lb:obs:pooled}
At every cut of the group order,
\begin{equation}\label{lb:eq:pooled}
        0\le E\le E_0+(v_B-v_A)\alpha+(u_B-u_A)\beta-2\alpha\beta+\tau .
\end{equation}
\end{observation}
\begin{proof}
In~\eqref{lb:eq:defect} the sum of coordinates changes by at most
$\tau$. The two products $uv$ become
$(u_A+\alpha)(v_A+\beta)$ and $(u_B-\alpha)(v_B-\beta)$.
Subtracting the changes in these products gives the bound.
\end{proof}

We will also use a lower bound on the defects at the two ends of a
group. If the actual horizontal coordinates there in one matrix
are $v,v'$, a row of nominal coordinate $a$ in that group contributes
at least
\begin{equation}\label{lb:eq:distance}
                         (v-a)_+ + (a-v')_+
\end{equation}
up to its own error. Indeed, if $a<v$ it needs ones in earlier
columns. If $a>v'$ it must miss some later columns. These counts
are disjoint for distinct rows. For columns the corresponding
bound is the distance of the column height from the interval of
row counts at the two cuts.

\subsection{From approximate counts to exact counts}\label{lb:sec:exact}

We first show that we can tolerate fairly large errors in both
counts. Put $W=100T$. We will prove the following estimate
in Section~\ref{lb:sec:rough}.

\begin{lemma}[Approximate counts]\label{lb:lem:rough}
The lengths $M_i$ for $1\le i<f$ and $K_i,L_i$ for $0\le i<f$
can be chosen so that $M_i-g$, $K_i-L_i$ and $L_i$ in these
ranges all exceed $10^4W^2$. For any allocation of the prescribed
dimensions respecting the pins and admitting matrices with total
error at most $\tau$ relative to the nominal coordinates,
\[
                      |\alpha|,|\beta|\le20W
\]
at all cuts of~\eqref{lb:eq:table}.
\end{lemma}

The dimensions and the error bound $\tau$ already fix the extreme
groups, independently of the estimate on $\alpha,\beta$.
The rows of $X_0$ are all on $A$. Their nominal coordinates are
at most $r_0<\ell_1-\tau$, whereas a row on $B$ must have actual
coordinate at least $\ell_1$. Similarly the columns of $Y_f$ are all
on $A$, since their heights exceed $c_{f-1}+\tau$. Thus the
first cut and the last two cuts in the table are fixed.

The bound $20W$ exceeds the dimensions of every extended core.
Its use is to bound the \emph{defect}. Once the defect is bounded,
a sufficiently frequent coordinate must belong to at least one
of its two possible intervals.

\begin{lemma}[Exact counts]\label{lb:lem:exact}
Under the conditions of Lemma~\ref{lb:lem:rough} all counts
in~\eqref{lb:eq:table} are exact. In particular the numbers of probes
from each gap on the two matrices are fixed.
\end{lemma}
\begin{proof}
Except at the first cut, the differences of the corresponding
coordinates in~\eqref{lb:eq:table} are at most $W$. At the first cut
both discrepancies vanish.
By~\eqref{lb:eq:pooled} the defect sum at any cut is at most
$1000W^2$. By~\eqref{lb:eq:distance} and its column version, a
coordinate occurring more than $2001W^2$ times in a group must
belong to at least one of the two intervals for that group. Otherwise
each copy would contribute at least one to the sum of the defects
and the error at the two cuts, which is at most $2000W^2+\tau$.

\emph{Determining the two intervals.}
For $1\le i<f$ the group $X_i$ has no columns, so the
horizontal coordinate in either matrix is unchanged across $X_i$.
Its two intervals are points. The long vertical steps at $\ell_i$ and $r_i$ force the two
points to be precisely $\ell_i$ and $r_i$, in some order. Across $Y_0$ the initial row counts are $c_0$ and zero.
The heights $c_0,c_0+g$ force all $g$ probes onto $A$.
For $1\le i<f$ the four heights
\[
                       b_i-g,\quad b_i,\quad c_i,\quad c_i+g
\]
all have the required multiplicity. The two intervals have total
length $2g$, the number of probes. As $c_i-b_i=T>2g$, they must be
$[b_i-g,b_i]$ and $[c_i,c_i+g]$, in some order.

\emph{Determining the order.}
Suppose the row counts after $Y_{i-1}$ are correct. If the points
for $X_i$ were interchanged, at this cut we would have $\alpha=0$ and
$\beta=w_i$. As $u_A-u_B=T+g$, inequality~\eqref{lb:eq:pooled} would give
\[
                      E\le Tw_i-(T+g)w_i+\tau<0,
\]
since $w_i\ge H>\tau$. Thus the two points occur in the correct
order. Now consider the cut after $X_i$. If the intervals for $Y_i$
were interchanged we would have $\beta=0$ and $\alpha=-(T+g)$. Since
$v_B-v_A=w_i$, we get exactly the same contradiction.

Starting with $Y_0$ and alternating these arguments determines all
the counts through $Y_{f-1}$. At that last cut the column counts
also follow from the cut after $X_f$, as $X_f$ has no columns.
The probes of any one gap have identical coordinates, hence their
fixed counts suffice.
\end{proof}

\paragraph*{Removing the gaps.}
With the counts fixed, each cut that was tight in the reference
allocation gives a one-sided bound on the change in a sum of
degrees. Consecutive cuts concern opposite matrices. Adding their
bounds leaves just one group.

Recall that $\rho_i$ and $\gamma_i$ measure the changes in the
nominal row and column totals of $A$ on $X_i$ and $Y_i$,
respectively. For the moment include the gap rows and columns in $\rho_i,\gamma_i$,
omitting the probes whose counts are already fixed. Put
\[
        s_i=\sum_{j=0}^i(\gamma_j-\rho_j),\qquad s_{-1}=0 .
\]
On $A$, after $Y_i$, the nominal coordinate sum changes by $s_i$.
On $B$, after $X_i$, it changes by $\rho_i-s_{i-1}$. Since these
are the two families of tight cuts, we obtain
\[
             s_i\ge-\tau,\qquad \rho_i-s_{i-1}\ge-\tau.
\]
Adding the second bound to the first at $i-1$ or at $i$ gives,
respectively, $\rho_i\ge-2\tau$ or $\gamma_i\ge-2\tau$.
At the end $|s_f|\le\tau$ by the total error bound.

\begin{lemma}[Recovering the cores]\label{lb:lem:recover}
Every allocation as in Lemma~\ref{lb:lem:rough} has the fixed counts
required in Section~\ref{lb:sec:cores}.
\end{lemma}
\begin{proof}
Measure column heights on $Y_i$ from the middle of $[b_i,c_i]$.
A gap column leaving $A$ has relative height at least $T/2$.
One entering $A$ has relative height at most $-T/2$. Either move
decreases $\gamma_i$ by at least $T/2$. All other columns on this
line together can contribute at most $2U^2$ in absolute value,
since each matrix supplies at most $U$ of them within distance $U$
of the middle. As $T/2>2U^2+2\tau$, no gap column changes matrices.

The remaining columns are precisely the extended core columns.
All the extra rows, from vertical steps both inside the rectangles
and between them, are at the two endpoints of their row intervals.
The bounds just proved give~\eqref{lb:eq:balance}. Lemma~\ref{lb:lem:strips}
therefore fixes the added multiplicities and the counts on the
original core lines.
\end{proof}

\subsection{Bounding the errors in the counts}\label{lb:sec:rough}

We prove Lemma~\ref{lb:lem:rough}. Why can we not use the many
equal rows of $X_i$ directly to bound an error $\beta$ in the
number of columns? If $\alpha$ is large and has sign opposite to
$\beta$, the term $-2\alpha\beta$ in~\eqref{lb:eq:pooled} can account
for a large defect.

We start in the middle of the path and make its vertical gap much
longer than all the other vertical gaps together. At either end of
this group, $\alpha$ is bounded by counting the rows from the nearer
outer end. This gives a bound on the product term in~\eqref{lb:eq:pooled}
and forces $\beta$ to be small.
To repeat the argument in the two halves we must also bound $\alpha$ at the two new cuts.

Here is the main idea for this second bound. If a matrix is very
short of rows at the new cut, it can keep few columns of the
adjacent horizontal gap. It must replace them with columns from
the far end of the half under consideration. We show that in this
case the number of ones inside the half would be close to a multiple
of a certain integer when counted by columns, and far from every
such multiple when counted by rows. A single pinned probe ensures
the difference.

\paragraph*{The order of the cuts.}
Write $f=2^h$. An interval $[a,b]$ in the subdivision denotes the
consecutive groups
\[
                  Y_a,\ X_{a+1},\ Y_{a+1},\ldots,\ X_b,\ Y_b.
\]
Its bounding cuts are after $X_a$ and after $Y_b$. Start with
$[0,f-1]$ at depth zero. In $[a,b]$ use the middle group
$X_i$, where $i=(a+b+1)/2$. If $b=a+1$, stop. Otherwise remove
$X_i$ and recurse on $[a,i-1]$ and $[i,b]$.

\begin{figure}[htbp]
\centering
\begin{tikzpicture}[x=.88cm,y=.7cm,font=\small]
 \foreach \i in {0,...,7}{
   \node[ink] at (2*\i,0) {$Y_{\i}$};
 }
 \foreach \i in {1,...,7}{
   \node[black!70] at (2*\i-1,0) {$X_{\i}$};
 }
 \foreach \a/\b in {0/6,14/8}{
   \draw[sea,thick,->] (\a,.6)--(\b,.6);
 }
 \foreach \a/\b in {0/2,6/4,8/10,14/12}{
   \draw[sea,thick,->] (\a,-.6)--(\b,-.6);
 }
 \foreach \x/\j in {3/{[0,3]},11/{[4,7]}}{
   \node at (\x,1.05) {$\j$};
 }
 \foreach \x/\j in {1/{[0,1]},5/{[2,3]},9/{[4,5]},13/{[6,7]}}{
   \node at (\x,-1.05) {$\j$};
 }
 \draw[black!75] (6.55,-.32) rectangle (7.45,.32);
\end{tikzpicture}
\caption{Two levels of the subdivision for $f=8$. The upper arrows show the
two children obtained by removing $X_4$. Each arrow runs from the
inherited end to the new end. The lower arrows show the next level
of the subdivision.}\label{lb:fig:split}
\end{figure}
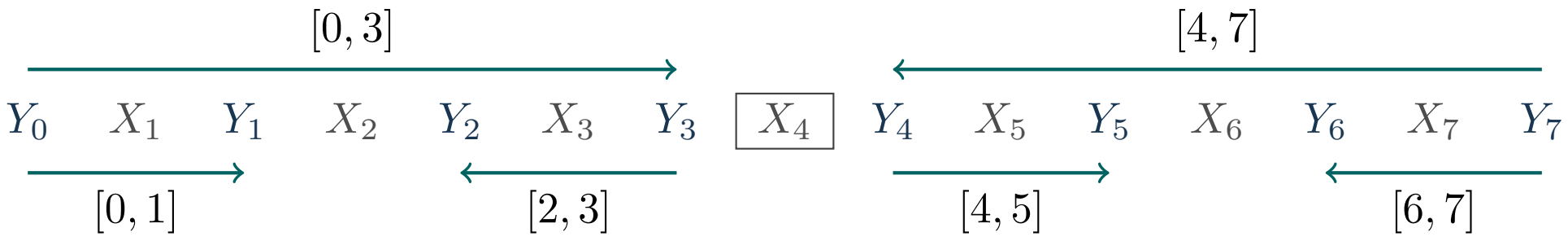

The two children inherit $Y_a$ and $Y_b$, respectively, from the
parent interval. Their other end groups $Y_{i-1}$ and $Y_i$ are
new. For example, when $f=8$ the first split is at $X_4$.
In the left half we next use $X_2$. Its right child $[2,3]$
has inherited end $Y_3$ and new end $Y_2$. Figure~\ref{lb:fig:split}
shows the order in which the two ends will be used.

For $1\le i<f$ give $X_i$ the depth at which it is used.
Give $Y_0$ and $Y_{f-1}$ depth $-1$, and for $0<j<f-1$ give
$Y_j$ the depth of the split at which it becomes a new end. Thus the $X$ depths range from
zero to $h-1$ and the $Y$ depths from $-1$ to $h-2$.

\paragraph*{Choosing the gap lengths.}
We need a middle group $X_i$ to contain many more rows than
all the other groups of its interval together. Similarly, the new
end of a child should supply many more columns than its interior.
Thus both vertical and horizontal lengths decrease with depth.
We make the offsets $L_j$ \emph{increase} with depth. This will
allow us to read the offset at a new end modulo an integer that
divides all the offsets in the interior.

For convenience we use the same ratio for the three choices.
Put $Z=10^6 f(2g+1)$ and $C=Z^h$. For $X_i$ of depth $e$ put
\begin{equation}\label{lb:eq:M}
                    M_i=(CW)^3 Z^{h-1-e}.
\end{equation}
Recall that $M_f=g$. This determines the total number of rows
$R_*=c_f+c_{f-1}$, since every horizontal gap contributes $g$
rows to each matrix using it. For $Y_j$ of depth $e$ put
\begin{equation}\label{lb:eq:K}
                K_j=gR_*^5 Z^{2h-2-e},\qquad
                L_j=gR_*^5 Z^{e+1}.
\end{equation}
All lengths are multiples of $g$ and meet the size requirements
of Lemma~\ref{lb:lem:rough}. We record the properties we will use.

\begin{observation}\label{lb:obs:lengths}
In an interval with middle group $X_i$ the number of rows outside
$X_i$ in that interval, in the two matrices together, plus $20W$,
is at most $M_i/1000$. Also $M_i\ge10^6 f(CW)^2$.

In either child let $K,L$ be the lengths at its new end, and
$K_o,L_o$ those at its inherited end $Y_o$.
\begin{enumerate}
\item $1000\le K_o/K\le C$, and the sum of the $K_j$ strictly
inside the child is less than $K/100$.
\item For $J=(2g+1)L$, every $K_j$ and every offset strictly
inside the child is divisible by $J$. Also $2gL_o<L/100$.
\end{enumerate}
\end{observation}
\begin{proof}
Every descendant vertical gap has length at most $M_i/Z$.
Thus the first count, including $20W$, is at most
$2f(M_i/Z+T+g)+20W$. The asserted bounds follow from
\eqref{lb:eq:M}. The strictly interior horizontal gaps have total
length at most $fK/Z$. The two end depths differ by at least
one and at most $h$, giving the bounds on $K_o/K$ and
$L_o\le L/Z$. If the new end has depth $e$, each interior
offset and every $K_j$ are multiples of $gR_*^5 Z^{e+2}$,
since $e\le h-2$. This is a multiple of $J$ by the choice of $Z$.
\end{proof}

\paragraph*{The column count at a middle group.}
We prove inductively that $|\alpha|,|\beta|\le 10W$ at the bounding cuts of
each interval. For the initial interval use the extreme groups identified
in Section~\ref{lb:sec:exact}. The cut after $X_0$ is fixed.
After $Y_{f-1}$ there is no column discrepancy since $Y_f$ is fixed.
Only the $2T$ rows of $X_f$ remain, so $|\alpha|\le 2T$.

\begin{lemma}\label{lb:lem:middle}
If the induction bounds hold at the ends of $[a,b]$, the column
discrepancy at the cuts just before and just after its middle group
$X_i$ has magnitude at most $2W$.
\end{lemma}
\begin{proof}
The two column discrepancies are the same, since $X_i$ consists
only of rows. At the first cut count rows from the left end of the
interval and at the second count from the right end. In either case
$|\alpha|\le M_i/1000$ by Observation~\ref{lb:obs:lengths}. Write $B_0=M_i/1000$.

All row coordinates in the group lie in $[\ell_i,r_i]$. If $|\beta|>2W$,
the actual horizontal coordinate on either matrix is at distance
at least $|\beta|-W$ from every one of these rows. There are at least
$M_i$ rows in the group. Thus by~\eqref{lb:eq:distance} the sum of
the defects at the two cuts, plus the errors, is at least
$M_i(|\beta|-W)$. On the other hand, by~\eqref{lb:eq:pooled} it is at most
\[
        5W^2+2WB_0+2(W+2B_0)|\beta|<M_i|\beta|/2 .
\]
This contradicts $|\beta|>2W$.
\end{proof}

\paragraph*{What a shortage of rows would imply.}
At a split consider either child, reading from its inherited end
$Y_o$ toward its new end. Call the two bounding cuts the initial
and terminal cuts, respectively. On the left we keep the given
order. On the right we reverse the row and column orders and
replace each entry by its complement. The two contributions to the defect in
Observation~\ref{lb:obs:cut} then exchange roles, so the defects
are unchanged.

For clarity, keep the original coordinates. Write $\eta=1$ on the
left and $\eta=-1$ on the right. In one matrix let $u$ be the actual
original row count at the initial cut and $v$ the actual original
horizontal coordinate at the terminal cut. In the direction being
read, we have the following two differences, before errors.
\begin{equation}\label{lb:eq:oriented}
\begin{aligned}
 \text{Column sum less the number of initial rows}
       &=\eta(y'-u),\\
 \text{Row sum less the number of columns beyond the child}
       &=\eta(v-x').
\end{aligned}
\end{equation}
Here $y'$ and $x'$ are the nominal coordinates of the column and
row. For example, on the right a column in a matrix of height $r$
has complemented sum $r-y'$ and there are $r-u$ initial rows.
Their difference is $u-y'$. The row identity follows in the
same way. For example, on $B$ its complemented sum is $x'-\ell_1$
and there are $v-\ell_1$ columns beyond the child in this direction.

Suppose the terminal row discrepancy has magnitude $\Delta>10W$.
In the direction being read, one matrix has $\Delta$ fewer rows through
the terminal cut than in the reference allocation. Fix this matrix.
At the new end the column heights are close to the intended
row count. The shortage forces almost all these columns out of the
matrix. The inherited end is the only place where enough replacement
columns can be found.

\begin{lemma}\label{lb:lem:shortage}
Suppose the induction bounds hold at the two ends of the parent
and $\Delta>10W$ at the terminal cut of a child. Then the matrix
short of $\Delta$ rows in the indicated direction has the following
properties.
\begin{enumerate}
\item It has gained at least $K/2$ columns of $Y_o$ over the
reference count.
\item It has at most $200CW$ rows in the child and fewer than
$R_*^2$ columns there outside $Y_o$.
\end{enumerate}
\end{lemma}
\begin{proof}
At the initial cut the sum of defects is at most $300W^2$ by
induction and~\eqref{lb:eq:pooled}, also at the exceptional first
cut where both discrepancies vanish. At the terminal cut it is at
most $4W^2+5W\Delta$ by Lemma~\ref{lb:lem:middle}. These bounds concern
both matrices together.

\emph{Losing the new end.}
All column heights of the new end are within $W$ of the reference
row count there in either matrix, by~\eqref{lb:eq:table}. Each such
column retained by the chosen matrix needs at least $\Delta-W$ ones
beyond the terminal cut, up to its own error. Thus it retains at most
\[
                     \frac{5W^2+5W\Delta}{\Delta-W}<10W
\]
of these columns. It originally had at least $K$.

The total number of columns in the child on this matrix has changed
by at most $12W$, by the two bounding column discrepancies.
By Observation~\ref{lb:obs:lengths}, all the strictly interior gaps
together supply fewer than $2K/100$ columns even in the two matrices
combined. The rectangle columns in the entire construction number
at most $2(f+1)T$. Hence fewer than $K/20$ columns are available
outside the end groups. Thus the loss of at least $K-10W$
columns at the new end forces a gain of at least
$K-10W-12W-K/20>K/2$ at the inherited end.

\emph{Few rows can use the inherited end.}
Let $r'$ count the rows of the child assigned to the chosen matrix.
Apart from the at most $2g$ probes at the new end, each row needs
at least $K-2W$ ones through the terminal cut, up to errors.
Indeed, on the left the row coordinate is at most $r_{i-1}$
and $v\ge \ell_i-2W$. On the right it is at least $\ell_{i+1}$ and
$v\le r_i+2W$. Apply~\eqref{lb:eq:oriented}.

At most $300W^2$ ones go to columns before the initial cut.
Inside the child fewer than $10W+K/20$ columns lie outside $Y_o$.
Consequently, if $r'>2g$, the number of ones going to $Y_o$
is at least
\[
       (r'-2g)(K-2W-10W-K/20)-301W^2\ \ge\ (r'-2g)K/2.
\]
Here $K>10^4W^2$ absorbs the initial defect and margin errors.
On the other hand, a column of $Y_o$ has nominal sum at most
$11W$ above the initial row count, by induction. It can take
more ones from the child only by missing earlier rows or by using
its error. There are at most $2K_o+2T\le 3K_o$ such columns, so
\[
                (r'-2g)K/2\le 33W K_o+301W^2 .
\]
Since $K_o/K\le C$, this gives $r'\le200CW$, which also
holds when $r'\le 2g$.

Every column outside $Y_o$ in the child has nominal sum at least
$10^6(CW)^2-12W$ above the initial row count. This follows from
the first intervening vertical gap, $M_{a+1}$ on the left or
$M_b$ on the right, and Observation~\ref{lb:obs:lengths}. Since this excess is greater than $r'$, each
of these columns requires a one from beyond the terminal cut or
a unit of error. The two cut defects and the errors together are
bounded by $305W^2+5W\Delta<R_*^2$, as $\Delta\le R_*$. This proves the
second assertion.
\end{proof}

\paragraph*{Counting the same ones twice.}
Continue to assume $\Delta>10W$. In the chosen matrix, let $V$ count
the ones whose row and column both belong to the child, after
complementation if we are reading from the right. We compare $V$
with multiples of $J=(2g+1)L$. Write $\lVert z\rVert_J$ for the distance
from $z$ to the nearest multiple of $J$.

We can now see why the probes are at distance $L$ from the end
of the gap. Every horizontal gap length is divisible by $J$.
The offsets of the probes in the interior disappear as well.
The new end contributes between one and $2g$ copies of $L$.
For example, if we know only that the number of copies lies
between one and four, working modulo $5L$ leaves the possibilities
$L,2L,3L,4L$. Each is at distance at least $L$ from zero modulo
$5L$. The inherited offset is much smaller and cannot obscure this
distinction.

\begin{figure}[htbp]
\centering
\begin{tikzpicture}[x=1cm,y=.78cm,font=\small]
 \fill[sea!13] (2.7,1.18) rectangle (6.25,2.98);
 \fill[ink!7] (0,1.18) rectangle (2.7,2.98);
 \fill[ink!7] (2.7,2.98) rectangle (6.25,4.16);
 \fill[black!10] (2.7,0) rectangle (6.25,1.18);
 \fill[black!10] (6.25,1.18) rectangle (8.95,2.98);
 \draw[black!60] (0,0) rectangle (8.95,4.16);
 \foreach \x in {2.7,6.25} \draw[black!60] (\x,0)--(\x,4.16);
 \foreach \y in {1.18,2.98} \draw[black!60] (0,\y)--(8.95,\y);
 \foreach \x/\txt in {1.35/initial,4.475/child,7.6/later}
   \node[below] at (\x,0) {\txt};
 \foreach \y/\txt in {.59/initial,2.08/child,3.57/later}
   \node[left] at (0,\y) {\txt};
 \node[sea] at (4.475,2.08) {$V$ ones};
 \foreach \x/\y in {1.35/2.08,4.475/3.57}
   \node[ink] at (\x,\y) {count ones};
 \foreach \x/\y in {4.475/.59,7.6/2.08}
   \node[black!75] at (\x,\y) {count zeros};
 \fill[ink] (2.7,1.18) circle(2pt);
 \fill[ink] (6.25,2.98) circle(2pt);
\end{tikzpicture}
\caption{Estimating the number $V$ of ones in the central rectangle.
The dots are the initial and terminal cuts in the direction being
read. Counting by columns uses the rectangles above and below the
center. Counting by rows uses those to its left and right. All four
corrections are covered by the defects of the two cuts.}\label{lb:fig:inside}
\end{figure}
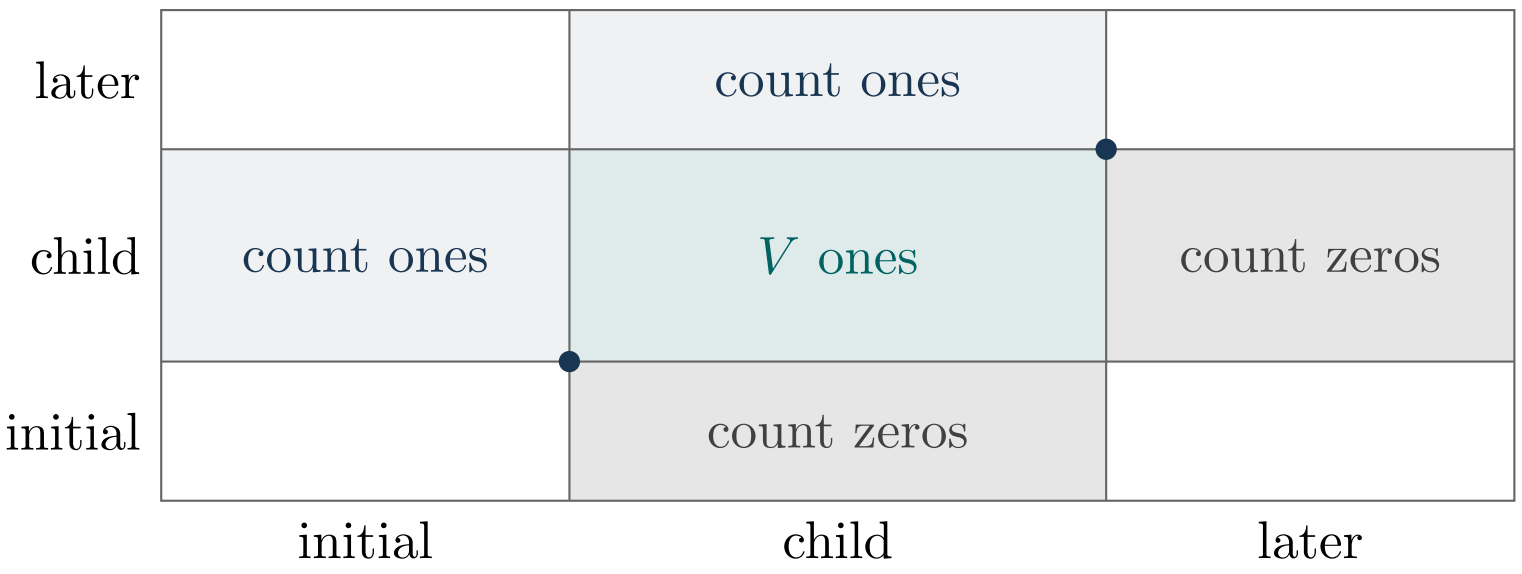

\begin{observation}\label{lb:obs:internal}
For any subset of the columns of the child, their number of ones
in rows of the child differs from $\sum\eta(y'-u)$ by less than
$R_*^2$. For any subset of the rows of the child the corresponding
estimate is $\sum\eta(v-x')$, with the same error bound.
\end{observation}
\begin{proof}
For a column, start with its sum and subtract the number of initial
rows, as in~\eqref{lb:eq:oriented}. We have subtracted too much by one
for each zero in the initial rows. We must also subtract the ones
beyond the terminal cut. For a row the corrections are ones among
the initial columns and zeros beyond the terminal cut. See
Figure~\ref{lb:fig:inside}. In either case the two defects and all
errors together are less than $R_*^2$, as in the proof of
Lemma~\ref{lb:lem:shortage}.
\end{proof}

We first estimate $V$ by columns, since almost all of them come
from a single gap. We then estimate it by rows, where the pinned
probe of the new end makes the difference.

\begin{lemma}\label{lb:lem:residues}
Under the hypotheses of Lemma~\ref{lb:lem:shortage}, let $\nu$ be the
number of probes of the new end in the matrix short of rows. Then
\[
            \lVert V\rVert_J<L/4\qquad\text{and}\qquad
            \lVert V-\eta\nu L\rVert_J<L/4.
\]
\end{lemma}
\begin{proof}
\emph{Counting by columns.}
By Lemma~\ref{lb:lem:shortage} it suffices to count the gap columns
of $Y_o$ up to a small error. Fewer than $R_*^2+2T$ other columns are present and each
can contribute at most $R_*$ ones. The total column count in the
child differs from a multiple of $J$ by less than $R_*$. Indeed
each reference gap contributes a multiple of $J$, there are at
most $2(f+1)T$ rectangle columns and the endpoint discrepancies
cost at most $12W$. Thus the number of retained gap columns of
$Y_o$ is within $3R_*^2$ of a multiple of $J$.

If $o=0$, there is just one horizontal path across that gap,
so this estimate suffices. To deal with the other gaps, suppose
for the next two paragraphs that $o>0$. There are two paths, one
originally in each matrix. Since their heights differ, we need to
estimate their counts separately. Compare the two actual values of
$\eta u$ at the initial cut. Their mean is fixed by the total
number of selected rows.
In the following table the lower path is the one with smaller
values of $\eta y'$.
\[
\begin{array}{@{}lcc@{}}
\toprule
 &\text{Largest $\eta y'$ on the lower path}
 &\text{Mean of the two $\eta u$'s}\\
\midrule
 \text{Left child }(o=a) & b_a & b_a+(T-g)/2\\
 \text{Right child }(o=b)&-c_b &-c_b+(T-g)/2\\
\bottomrule
\end{array}
\]
Choose the matrix with larger $\eta u$, breaking a tie arbitrarily.
It can take fewer than $R_*^2$ columns
from the lower path. Each such column misses an initial row or
uses a unit of error. The upper path supplies only $K_o$ columns
in all. Counting the rectangle columns as well, this matrix has
at most $K_o+R_*^2+2T<K_o+K/2$ columns of $Y_o$. It cannot be the
one in Lemma~\ref{lb:lem:shortage}, whose reference count was at least
$K_o$. Thus our chosen matrix has all but fewer than $R_*^2$ of the
$K_o$ lower columns. Since $J$ divides $K_o$, its upper count is
within $4R_*^2$ of a multiple of $J$ by subtraction.

Temporarily give the gap columns of $Y_o$ their original
left-to-right starting heights, $c_o$ on the $A$ path and
$b_o-g$ on the $B$ path when present. We do this in both
orientations. By~\eqref{lb:eq:gap} restoring the true heights
costs at most $2gL_o$.
Within each path the factor $\eta(y'-u)$ is now constant and
has magnitude at most $R_*$. Replacing both counts by multiples of $J$
therefore costs at most $8R_*^3$. Allowing for all other columns and
the error of Observation~\ref{lb:obs:internal} gives
\begin{equation}\label{lb:eq:columns}
                     \lVert V\rVert_J\le 20R_*^3+2gL_o<L/4.
\end{equation}

\emph{Counting by rows.}
Every row coordinate in the child, apart from probes, lies within $R_*$ of $v$
modulo $J$. Indeed every intervening horizontal length is a multiple
of $J$ and all widths $w_j$ together, plus the endpoint discrepancy,
sum to less than $R_*$. The same applies to a probe of $Y_j$ after
adding back its offset $L_j$.

The offsets strictly inside the child vanish modulo $J$. The
inherited end costs at most $2gL_o$. By~\eqref{lb:eq:oriented} the probes of the
new end contribute a further offset of $\eta\nu L$. There are at most $R_*$ rows. Observation~\ref{lb:obs:internal}
therefore gives
\begin{equation}\label{lb:eq:rows}
                   \lVert V-\eta\nu L\rVert_J\le 2R_*^2+2gL_o<L/4 .
\end{equation}
The strict inequalities in~\eqref{lb:eq:columns} and~\eqref{lb:eq:rows}
use $L\ge gR_*^5$ and $2gL_o<L/100$.
\end{proof}

\begin{proof}[Conclusion of the proof of Lemma~\ref{lb:lem:rough}]
If $\Delta>10W$ at a new cut, Lemma~\ref{lb:lem:residues} and the
triangle inequality give $\lVert \nu L\rVert_J<L/2$. One probe of the new
end is pinned to the chosen matrix, so $1\le \nu\le 2g$. Since
$J=(2g+1)L$, we have $\lVert \nu L\rVert_J\ge L$, a contradiction.

It follows that $|\alpha|\le 10W$ at both new cuts.
Lemma~\ref{lb:lem:middle} gives $|\beta|\le2W$ there. Hence the induction
continues in each child. In a last interval $[a,a+1]$ the middle
group still gives the column bound. Each of its adjacent cuts is
separated from an inherited cut by just one $Y$ group, containing
at most $2g$ probes and no other rows. Thus the row discrepancy
there is at most $10W+2g<20W$. This covers all cuts.
\end{proof}

\subsection{From two matrices to a single degree sequence}\label{lb:app:boards}

We prove Lemma~\ref{lb:lem:boards}. Recall that the two lists
of margins are to be divided between matrices of sizes
$r_A\times c_A$ and $r_B\times c_B$. We must enforce these
dimensions and the placement of at most $t$ pins by means
of the degrees alone.

We first obtain two rectangles of the same height from a single
degree sequence. We then enlarge the two desired matrices to
squares by adding rows and columns. A Gale--Ryser inequality in
each direction will fix the number of original rows and columns
in each square. We use local notation for the added vertices and
their degrees.

\paragraph*{Forcing the two rectangles.}
It is convenient to prescribe the missing edges in the two
high--low rectangles. Let $U,V$ be two lists of length $2Q$ with
equal totals. Suppose
all entries are between $1$ and $Q$, and at least $Q$ entries of
$V$ are ones. Take the single sequence
\begin{equation}\label{lb:eq:graph}
                      (2Q-U)\ \uplus\ (Q-V),
\end{equation}
with subtraction entry by entry. Call the first $2Q$ vertices
high and the others low.

\begin{observation}\label{lb:obs:graph}
The sequence~\eqref{lb:eq:graph} is graphical. In every bipartite
realization the high vertices induce $K_{Q,Q}$ and the low
vertices are independent.
\end{observation}
\begin{proof}
First put a $K_{Q,Q}$ on the high vertices. To get a simple graph
it suffices to realize the remaining high--low margins $Q-U,Q-V$.
Their sums agree. At ranks $k\le Q-1$ at least $Q$ columns of
sum $Q-1$ supply $Qk$, whereas the demand is at most $(Q-1)k$.
At larger ranks the entire sum is available. Apply
Theorem~\ref{thm:Gale-Ryser}.

Now suppose a realization is bipartite. The sum of the high degrees
exceeds that of the low degrees by $2Q^2$. Every high--low edge
cancels in this difference. Thus the number of high--high edges
minus the number of low--low edges is $Q^2$. The most edges a
bipartite graph on $2Q$ vertices can have is $Q^2$, attained only
by $K_{Q,Q}$, proving the assertion.
\end{proof}

The high--low edges are consequently divided between two rectangles
of height $Q$. Complement the entries in each of them. In a rectangle
of width $Q+d$ the new row sums are the assigned entries of $U$
increased by $d$, and the new column sums are the assigned entries
of $V$. The other width is $Q-d$. Thus if we can force $d=0$, the
two squares will have precisely the pooled margins $U,V$.

\paragraph*{Enlarging the two matrices.}
We give each square a row and a column of very large sum, called
its \emph{anchors}. The rows and columns used with the anchors
in the two Gale--Ryser tests will be called their \emph{helpers}.
We first specify how the pins affect the tests.

Assign a charge $h=1$ to each pin of $A$ and $h=t+1$ to each pin
of $B$. Unpinned occurrences have charge zero. Let $\mu_i$ be the
total charge intended for matrix $i$ and put $\mu=\mu_A+\mu_B$.
Thus $2\mu\le 2t(t+1)<g$. A square with total charge $\mu_A$
must contain all the pins of $A$ and none of $B$, since even one
pin of $B$ would contribute more than $\mu_A$.
Take
\[
  T=\mu+1,\qquad S=c_A+c_B+1,\qquad
  M=(10+r_A+r_B+c_A+c_B+\mu)^5,\qquad Q=M^6.
\]
Any larger polynomially bounded $M$ with $Q=M^6$ works as well.
We use four distinct powers
\[
                 X_A=M,\quad X_B=M^2,\quad Y_A=M^3,\quad Y_B=M^4
\]
as labels to keep the helpers with their anchors.

Form the two lists below. Use the first two rows of the table once
for each $i\in\{A,B\}$. Use the third row once per original
occurrence $a$ or $b$, with its own charge $h$.
\begin{center}
\begin{tabular}{@{}lll@{}}
\toprule
 & $U$ (rows) & $V$ (columns)\\
\midrule
Anchor & $Q-TX_i-\mu_i$ & $Q-SY_i$\\
Helpers & $T$ copies of $1+S+c_i+X_i$ & $S$ copies of $1+T+r_i+Y_i$\\
Original & $1+S+a+h$ & $1+T+b-h$\\
Padding & ones up to length $2Q$ & ones up to length $2Q$\\
\bottomrule
\end{tabular}
\end{center}
To check the totals, subtract one from every entry. On each axis
the two anchors contribute $2(Q-1)$ before deductions. The terms
$TX_i$ and $SY_i$ cancel against the helpers. For each $i$ the
helpers and the constant parts of the original entries contribute
$TS+Tc_i+Sr_i$ on either axis, using the intended counts. The
remaining difference is
\[
       \sum a-\sum b+\sum h-(\mu_A+\mu_B)=0.
\]
All entries are
in $[1,Q]$, since a charged column has $b\ge g$.
There are more than $Q$ padding entries on either axis. We output the graphical sequence $D$ of~\eqref{lb:eq:graph}.

\paragraph*{Extending a solution.}
Given the two desired matrices, enlarge each to a square of side
$Q$ with its own anchors and helpers. In each square join every
anchor and helper to all nonpadding vertices on the opposite side.
Give each row helper $X_i$ private padding columns and each column
helper $Y_i$ private padding rows. Give the remaining padding
vertices to their opposite anchors. This gives the indicated sums
before accounting for charges and the deduction $\mu_i$.

For a charged row transfer $h$ padding columns from the row
anchor to that row. For a charged column remove its incidences
with $h$ distinct row helpers. Give each of these helpers a padding
column transferred from the row anchor. The anchor loses exactly
$\mu_i$ incidences. There are enough helpers since $T>\mu$, and
enough padding vertices by the choice of $Q$. Complement both
squares and join their high parts completely. This gives a
bipartite realization of~\eqref{lb:eq:graph}.

\paragraph*{Recovering the allocation.}
Start from a bipartite realization and complement the two
rectangles as above. We first use the four powers of $M$ to
locate the helpers.

\begin{claim}\label{lb:claim:helpers}
Both rectangles are squares. Each contains one anchor on each
axis, together with that anchor's helpers.
\end{claim}
\begin{proof}
Every rectangle contains a padding row, since the whole list has
fewer than $Q$ nonpadding rows. A padding row in a rectangle of
width $Q+d$ has sum $1+d$. Nonnegativity in both rectangles gives
$|d|\le1$.

There are more than $Q/2$ padding vertices on each side of
each rectangle. The two anchors of either kind together miss
fewer than $Q/2$ positions. Hence some padding column meets all
row anchors in its rectangle and some padding row meets all
column anchors there. Their sums are one and $1+d$, respectively.
Thus the rectangle has at most one row anchor and at most $1+d$
column anchors. Both bounds hold with equality since the bounds
over the two rectangles add up to two in either case.

Consider equality of the two totals in this rectangle. Count $1+d$ on every row and one on every column, and add
$Q-1$ for each anchor before deductions. These contributions
agree, since
\[
            Q(1+d)+(Q-1)=(Q+d)+(1+d)(Q-1).
\]
In the remaining difference of totals the coefficient
of $X_i$ is the number of row helpers of type $i$ less $T$ times
the number of row anchors of that type. The coefficient of $Y_i$
is given by the analogous column count with the opposite sign
and $S$ in place of $T$. Each coefficient and the sum of all
remaining terms have absolute value less than $M$. Indeed the
remaining terms are sums of at most $2T+2S+r_A+r_B+c_A+c_B+2$
quantities, each at most $S+T+r_A+r_B+c_A+c_B+2\mu$ in magnitude.
Reducing modulo $M$ and dividing successively proves that every
coefficient is zero. Each family of helpers stays with its anchor.

If the widths differ, consider the rectangle of width $Q-1$.
It has no column anchors or column helpers. Its row anchor of
type $i$ and its $T$ helpers demand
\[
                      Q-1+T(S+c_i)-\mu_i .
\]
Their capacity is at most $Q-1+T(c_A+c_B)$, since each padding
column supplies only one. This contradicts $S=c_A+c_B+1$ and
$T>\mu_i$. Both widths are therefore $Q$.
\end{proof}

We know where the helpers are. We have yet to show that the
row anchor of $A$ is in the same square as its column anchor,
and that the original occurrences are distributed correctly.

\begin{claim}\label{lb:claim:pins}
In the square with row anchor of type $i$, the column anchor also
has type $i$. The square has $r_i$ original rows and $c_i$ original
columns, all pins are correctly placed, and the original prescribed
totals agree.
\end{claim}
\begin{proof}
Suppose the column type is $j$ and the numbers of original rows
and columns are $u,v$. Apply the capacity inequality first to the
row anchor and all its helpers and then to the column anchor and
all its helpers. The respective slacks are
\begin{equation}\label{lb:eq:helpers}
                      T(v-c_i)+\mu_i,\qquad S(u-r_j).
\end{equation}
For example, every nonpadding column can supply $1+T$ to the first
test since $b-h\ge0$ for every original
column. Each padding column supplies one. This gives capacity
$Q+T(S+v)$ against demand $Q+T(S+c_i)-\mu_i$. The column test
is analogous.

Since both slacks are nonnegative and $T>\mu_i$, we have $v\ge c_i$
and $u\ge r_j$. There are exactly $c_A+c_B$ original columns and $r_A+r_B$
original rows, so both inequalities are equalities in both squares.
The column test is tight. Every nonpadding row meets all tested
columns, and each padding row has its sole neighbor among them.

Cancel the auxiliary terms in the equality of totals in the square.
With $u=r_j$ and $v=c_i$ it becomes
\[
                \sum a-\sum b+\sum h-\mu_i=0 ,
\]
where the sums are over original occurrences assigned to this
square. Since the original margins are multiples of $g$ and
$\mu<g$, reduction modulo $g$ gives $\sum h=\mu_i$ and hence
$\sum a=\sum b$. The charge
argument above now places every pin in the square of its intended
row type.

Finally consider the column of sum at least $r_B+g$ pinned to $A$.
It cannot meet any padding row, by tightness of the column test.
Its enlarged sum exceeds $1+T+r_B$, so the square of row type
$A$ cannot have column type $B$. Thus the two types agree in both
squares.
\end{proof}

\begin{proof}[Conclusion of the proof of Lemma~\ref{lb:lem:boards}]
The row test of~\eqref{lb:eq:helpers} has slack $\mu_i$. Each unit
of slack is either a padding column used by an original row or a
missing incidence between an original column and a tested row.
Let $e_a$ count the former for row $a$, and let $\delta_b$ count
the latter for column $b$. Thus $\sum e_a+\sum\delta_b=\mu_i$.
After deleting the added vertices the original submatrix has
margins $a+h-e_a$ and $b-h+\delta_b$. The total absolute error
in this square is at most $2\mu_i$, and the error in both squares
is at most $2\mu<g$.

The length $4Q$ is polynomial in the dimensions and $t$. Once the
charges are assigned, each entry is obtained from the table and
\eqref{lb:eq:graph} by a constant number of arithmetic operations on
$O(\log Q)$-bit integers. This proves the construction time bound.
\end{proof}

\subsection{Putting the reduction together}\label{lb:sec:finish}

Recall the two bounds on the total error. We use the bound
$\tau$ relative to the nominal sums to locate the rows and
columns of each walk. Once we know their positions we can read
off the signs using the smaller error bound $g$ relative to the
prescribed sums.

\begin{proof}[Proof of Lemma~\ref{lb:lem:reduction}]
\emph{The construction.}
Starting with $F$, construct the walks of Lemma~\ref{lb:lem:walks}.
Choose the scales in~\eqref{lb:eq:scales} and~\eqref{lb:eq:q}. Use
the tree of Section~\ref{lb:sec:cores} to construct the cores in
local coordinates. For step $j$ prescribe the two coordinates
$C_j+z_j\pm\lambda_j$, with $z_j$ as in~\eqref{lb:eq:shift}.
Adjust the pinned columns as in Section~\ref{lb:sec:digits}.

By~\eqref{lb:eq:children}, each side of a core has length at most
$6H\Lambda q_d\le6\Lambda H^{2d+1}$. Use the latter bound for
the initial $U$ in Lemma~\ref{lb:lem:strips}. Add the two strips
and extend each rectangle to height $T$. Choose the vertical
lengths by~\eqref{lb:eq:M} and then the horizontal lengths and
probe positions by~\eqref{lb:eq:K}. This fixes the origins on all
lines. Pool the row sums of the two matrices, and similarly
their column sums.

\emph{Obtaining a single list.}
All nominal tiles have equal internal totals. The changes of
coordinates sum to zero over both matrices, so the pooled row and
column totals agree by~\eqref{lb:eq:area}. All coordinates and changes are multiples of $g$.
The changed coordinates stay within their tile intervals.
The widths of the two matrices differ by $\ell_1$ and their heights
by $T+g$. Each of the $2f+1$ cores uses $p$ pinned columns and two
pinned strip rows. Together with at most $2f$ pinned probes, this
gives fewer than $t=100fp$ pins. All pinned columns have positive
sums, and one on $Y_f$ has sum greater than $c_{f-1}+g=r_B+g$.
Thus Lemma~\ref{lb:lem:boards} gives a single graphical sequence $D$.

\emph{If $F$ is satisfiable}, take the corresponding walks and split
each pair according to the sign convention of Section~\ref{lb:sec:signs}.
Leave the other occurrences in their reference matrices. The
translations cancel within every tile. By Lemma~\ref{lb:lem:markers}
and the bound on the changes in Section~\ref{lb:sec:digits}, the
modified tiles satisfy the middle-third condition. The remaining
tiles are individually realizable. Lemma~\ref{lb:lem:compare} gives
two exact matrices and Lemma~\ref{lb:lem:boards} gives a bipartite
realization of $D$.

\emph{If $D$ has a bipartite realization}, Lemma~\ref{lb:lem:boards}
gives an allocation respecting the pins, with equal prescribed totals
in each matrix and total error less than $g$. Consequently the total
error relative to the nominal coordinates is at most $\tau$.
Lemmas~\ref{lb:lem:rough} and~\ref{lb:lem:exact} recover the group counts.
Lemma~\ref{lb:lem:recover} gives the fixed counts on the core lines
and outside the cores. Lemmas~\ref{lb:lem:fixedmarkers}
and~\ref{lb:lem:split} now fix the markers and split every pair.
The translations therefore cancel. Using the error bound $g$
relative to the prescribed sums, Lemma~\ref{lb:lem:compare} gives
valid walks. Hence $F$ is satisfiable.

\emph{Size and construction time.}
There are two contributions to the exponent. First we record the
path to each leaf, using two blocks of $d=\log p$ digits in base
$N$. Since $f$ and $p$ are polynomial in $s$, this gives
$\log H=O((\log s)^2)$. We then use one scale per level of the
tree, with ratio at most $H^2$. Consequently
\[
             \log q_d\le 2d\log H=O((\log s)^3).
\]
In particular the initial $U$ has $O((\log s)^3)$ bits. Adding
the two strips increases the dimensions only polynomially.
In~\eqref{lb:eq:M} and~\eqref{lb:eq:K}, $\log Z=O(\log s)$ and
$h=O(\log s)$, so the extra powers of $Z$ contribute only
$O((\log s)^2)$ bits. The total row count $R_*$, the widths,
and hence the length $n$ in Lemma~\ref{lb:lem:boards} all have
$O((\log s)^3)$ bits.

There are polynomially many tiles in $s$. We visit them in order
and write the sum of each row and column, taking the markers
in a fixed order when assigning their multipliers. All computations,
including the construction in Lemma~\ref{lb:lem:boards}, take time
polynomial in $s$ and the matrix dimensions. Thus the time to
produce the explicitly listed sequence is $2^{O((\log s)^3)}$.
\end{proof}

\clearpage
\phantomsection\label{guide:notation}
\addcontentsline{toc}{section}{Guide to the notation}
\section*{Guide to the notation}
\noindent The public paths are indexed by grades. The appendix first
groups grades into blocks, then selects marks from tracks of blocks.
Each column of the resulting grid has one mark per row.
The rows used for the array are called layers. In that array, time
indexes nested intervals of columns.

\begingroup\small
\renewcommand{\arraystretch}{1.24}
\noindent\begin{tabular}{@{}p{.24\linewidth}>{\raggedright\arraybackslash}p{.72\linewidth}@{}}
\toprule
\multicolumn{2}{@{}l}{\textbf{Certificates and grids}\quad
Sections~\ref{sec:algo-1}, \ref{sec:app-plan} and~\ref{sec:app-compression}}\\
\midrule
$D,L,R,M$ & Input sequence, a balanced partition $(L,R)$ and the common sum of $L$ and $R$.\\
$P(\mathbf{A},k),\mathbf{A}'_z$ & Prefix sum and conjugate count of a sequence $\mathbf{A}$.\\
$T(x,y),\Delta_L(z)$ & Slack at a lattice point and change in the excess of $L$ at grade $z$.\\
$t,X,Y$ & Diagonal grade and the two public paths after its deletion.\\
$A,B$ & Contact families before and after the diagonal.\\
$k,H,r$ & Pathwidth bound, number of layers and number of tracks.\\
$H,q,c_{i,j}$ & Row count, column count and position of mark $j$ on row $i$.\\
$g_w,f_w(s)$ & Total gain of a window and gain up to position $s$.\\
\midrule
\multicolumn{2}{@{}l}{\textbf{Integer exchange}\quad
Sections~\ref{sec:app-integer-exchange} and~\ref{sec:app-signs}}\\
\midrule
$G,F,d,j$ & Tree, path suffix, distinguished edge and anchor edge.\\
$p_u,N_u,\kappa_f,r_f$ & Primary gain, supply, edge capacity and loss.\\
$\mathsf{P},\mathsf{Q},\mathsf{V}$ & Minimum gain on the tree, minimum on the path and gain at its last vertex.\\
$\mathsf{C},\mathsf{R},\mathsf{W},\mathsf{X}$ & Anchor and general loss parameters, diameter bound and size bound for corrections.\\
$\omega_f,z_f,\Lambda$ & Target amount, integral amount and norm cutoff in rounding.\\
$\sigma_u,e_u,b_u$ & Alternating sign, signed correction and its cost.
Write $\operatorname{alt}(e)=\sum_u\sigma_u e_u$.\\
$\theta_u,\xi_u,\eta$ & Vertex phase, alternating phase and fractional part of the phase sum for a correction.\\
$\mathcal H,\mathcal G$ & Subtree used for rounding and finite subgroup in the sign argument.\\
\midrule
\multicolumn{2}{@{}l}{\textbf{Ordering and trajectories}\quad
Sections~\ref{sec:app-heights}, \ref{sec:app-trajectories} and~\ref{sec:app-finishing}}\\
\midrule
$T,B,\psi$ & Integer scale, base $2^T$ and height bound $1+\lceil\log_B n\rceil$.\\
$P_i(I),\ell_i(t)$ & Dyadic gain scale on an interval and selected level at time $t$.\\
$u_i(t),\mu_i(t)$ & Height and minimum height of a neighbor at time $t-1$.\\
$U_v,N_v^0$ & Raw gain bound and count at a visit, before grouping.\\
$s_0,\bar u$ & Number of separated heights requested and their cutoff.\\
$b_j,w_j,\tau_j$ & Height, row and time of the low visit of pair $j$.\\
$\nu,k_j,c_i$ & One-step exponent, two-step exponent and cost of site $i$.\\
$A,\mathsf H,M,J$ & Band parameter, height floor, reference height and smaller middle quartile gap.\\
$Q,A^x,P_0$ & Main trajectory, trajectory from $(x,5T)$ and anchor scale.\\
$X,Y,Z$ & Dyadic terminal bounds for the three determinant tests.\\
\bottomrule
\end{tabular}
\par\medskip
\noindent\textbf{Symbols reused across arguments.}
We use $t$ for the diagonal grade and later for time along a trajectory.
The public paths $X,Y$ share their letters with two terminal bounds.
We write $T(x,y)$ for slack and $T$ for the integer scale.
We use $D$ for the input sequence, $\chi$ for the depth in
Lemma~\ref{lem:equal-gains}, and $\psi$ for the height bound in the trajectory argument.
The grid has $H$ rows, while $\mathsf{H}=\max(A,M+T)$ is a height floor.
\par\endgroup
\clearpage

\appendix
\centerline{\LARGE\bf Appendix}
\section{Appendix: An algorithm with faster running time}

\subsection{Balancing gains on a marked grid}\label{sec:app-plan}

We now prove the sharper bound of Theorem~\ref{claim:1a}, including recovery of a realization.

In Section~\ref{sec:equal-gains} we looked for two consecutive rows on which we could obtain the same positive gain. Suppose instead that three successive rows can gain $2,5,3$, respectively. The middle row can match two units with the row above it and three with the row below it. Since the first and third rows lie on the same public path, this would also preserve the degree sums. What we need is a way to match all the units, respecting the order of the windows in Lemma~\ref{claim:7}.

We will also allow a swap to go in the reverse direction. This gives us a way to correct a gain that is slightly too large. In the proof of Lemma~\ref{claim:7} we used the fact that the change in excess stays between zero and the total gain. We can insist on this property for a whole window even if some individual contributions are negative.

\subsubsection{The combinatorial statement}\label{sec:app-grid-statement}
We specify the supply of tokens and the permissible corrections in each gap, then state the exchange lemma that replaces the two-row argument.

We use $q$ here for the number of columns. The columns are specified by marks on the rows. Their distances may differ from one row to another.

\begin{definition}\label{def:balanced-grid}
A \emph{marked grid} has $H$ rows, numbered from top to bottom. Row $i$ has $q$ marks at integer positions
\[
               0\le c_{i,1}<c_{i,2}<\cdots<c_{i,q}\le n .
\]
The $j$th marks form column $j$. Each row carries at most $n$ tokens of types $\uparrow$ and $\downarrow$ at integer positions in $[0,n]$, possibly with several tokens at the same position. The window $[a,b]$ on row $i$ covers the closed interval $[c_{i,a},c_{i,b}]$. We impose two conditions.
\begin{enumerate}
\item \emph{Supply.} For $2\le a<b\le q-1$ and any neighbor $h=i\pm1$, the window $[a-1,b+1]$ on row $i$ contains at least $c_{h,b}-c_{h,a}$ tokens pointing towards $h$. These are $\uparrow$ tokens for $h=i-1$ and $\downarrow$ tokens for $h=i+1$.
\item \emph{Local balance.} In every open gap between consecutive marks of each row there is a set of $2m$ tokens at distinct positions, for some $m\ge1$, with the following property. In order of position, the first and second tokens form a pair, the third and fourth form a pair, and so on. Each pair has one token of each type, and the sum of the positions of all the $\uparrow$ tokens in the set equals the corresponding sum for the $\downarrow$ tokens. Call such a set a \emph{packet}.
\end{enumerate}
\end{definition}

For example, the types $\uparrow,\downarrow,\downarrow,\uparrow$ at positions $1,2,3,4$ give a packet since $1+4=2+3$. There is no prescribed bound on the number of pairs in a packet. Even if several tokens occupy one position, a packet uses at most one of them.
In the ordered grid of tracks of Section~\ref{sec:equal-gains}, the
width in~\eqref{eq:track-supply} counts both endpoints of a window.
In a marked grid, the supply bound uses the distance
$c_{h,b}-c_{h,a}$ between the two marks on the neighboring row. The extra condition on the gaps will come from grouping consecutive grades into blocks.

\begin{definition}\label{def:balanced-exchange}
A \emph{balanced exchange} uses a nonempty collection of windows in rows $2,\ldots,H-1$ and columns $2,\ldots,q-1$. Windows in the same row are disjoint. In a window $w$ select disjoint pairs of tokens, writing $(x,y)$ for a pair with an $\uparrow$ at $x$ and a $\downarrow$ at $y$, in either order. Define its total gain and its gain up to position $s$, called its \emph{profile}, by
\[
 g_w=\sum_{(x,y)}(y-x),\qquad
 f_w(s)=\sum_{(x,y)}\big((s-x)_+-(s-y)_+\big).
\]
We require $g_w>0$ and $0\le f_w(s)\le g_w$ for $0\le s\le n$.
A pair with $x<y$ contributes zero up to $x$, then increases by one per unit of distance up to $y$, and thereafter contributes $y-x$. For $y<x$ the contribution decreases instead. The bounds apply to the sum of all contributions in the window.

Give $w$ exactly $g_w$ units. All units must be matched in pairs between consecutive rows. A unit of $[a,b]$ in row $i$ may be matched with a unit of $[a',b']$ in row $i+1$ only if $b'+2\le a$.
\end{definition}

The last condition puts the lower window first, with a spare column between the windows. In the example with gains $2,5,3$, one can use windows $[8,9],[5,6],[2,3]$ in this order from top to bottom. As an example of the profile condition, three disjoint swaps in successive intervals with signed gains $4,-1,4$ give successive profile values $0,4,3,7$. The profile stays between zero and seven.

\begin{lemma}[Balanced exchanges on a marked grid]\label{lem:balanced-grid}
There are absolute constants $c>0$ and $T_0$ such that for every integer $T\ge T_0$, every grid of Definition~\ref{def:balanced-grid} admits a balanced exchange provided
\[
             H\ge T^5+2,\qquad q\ge 2^{3000T},\qquad \log n\le cT^3 .
\]
\end{lemma}

The lemma concerns only ordered lists of marked positions and tokens. Section~\ref{sec:app-compression} explains why this is the statement needed for the algorithm. We first give two observations that will be used in its proof.

\subsubsection{Choosing the sign and matching the units}\label{sec:app-sign-choice}
We first show how two packets give a choice between opposite gains. We then express the matching of units by one nonnegative integer for each pair of visits that can exchange units.

\begin{lemma}\label{lem:reversible}
Fix a packet in each of two different gaps of a row. Let $x$ be the position of the first $\uparrow$ in the left packet and $y$ the position of the last $\downarrow$ in the right packet. With tokens from these two packets we can realize either gain $p=y-x$ with a nondecreasing profile or gain $-p$ with a nonincreasing profile.
\end{lemma}
\begin{proof}
The single pair $(x,y)$ gives the first choice. Since each packet has total gain zero, the remaining tokens together give gain $-p$. We show that they can be paired with every $\downarrow$ to the left of its $\uparrow$.

In every prefix of the two packets the number of $\uparrow$ tokens exceeds the number of $\downarrow$ tokens by at most one. This follows from the pairing in the definition of a packet. After removing the two chosen tokens, this excess is nonpositive between $x$ and $y$. Before $x$ there are only $\downarrow$ tokens. After $y$ there are only $\uparrow$ tokens and the excess ends at zero. It is therefore nonpositive throughout. Pairing the two remaining lists in order gives the assertion.
Indeed, by the time the $k$th remaining $\uparrow$ occurs, at least $k$ remaining $\downarrow$ tokens have already occurred. Pairing tokens of the same rank therefore gives the required orientation.
\end{proof}

We call $p$ a \emph{reversible gain}. Several such choices can be made independently if their pairs of gaps are disjoint. Reserving both gaps for each choice avoids any dependence on the number of tokens in a packet.

It will be convenient to allow several visits to a row. A \emph{visit} specifies one window on an interior row, using only interior columns. A graph of visits has an edge only between visits to consecutive rows whose windows have the order and separation in Definition~\ref{def:balanced-exchange}.

In the three-row example the two edges receive the amounts $2$ and $3$. Their sum at the middle visit accounts for its gain of $5$. The next lemma uses exactly this rule at each visit, even if the graph branches.
\begin{lemma}\label{lem:visit-balance}
Suppose the windows of distinct visits on any one row are disjoint. Assign nonnegative integers $z_f$ to the edges of a graph of visits, with at least one $z_f>0$. Suppose that at each visit $w$ we can use disjoint pairs of tokens in its window to obtain
\[
           g_w=\sum_{f\ni w}z_f,\qquad 0\le f_w(s)\le g_w
           \quad(0\le s\le n).
\]
Then there is a balanced exchange.
\end{lemma}
\begin{proof}
Omit visits of gain zero. Divide the units of each remaining visit into groups of sizes $z_f$ indexed by its incident edges. On each edge match the two groups in any bijection. This uses all the units once and obeys the order condition on every matched pair.
\end{proof}

\paragraph*{Plan of the proof.}
Section~\ref{sec:app-integer-exchange} studies the integer equations in Lemma~\ref{lem:visit-balance} when the graph of visits is a tree. Section~\ref{sec:app-heights} associates a height with each of a number of nested intervals on each row. The height measures the size of many available reversible gains. If there is no balanced exchange, we can move to neighboring rows and smaller intervals so that the height drops by more than one every two steps. Section~\ref{sec:app-trajectories} bounds the number of visits to one row and the overlap between two such sequences. Sections~\ref{sec:app-signs} and~\ref{sec:app-finishing} use the integer equations to force a large change of height on a single row and derive a contradiction. Section~\ref{sec:app-final-algorithm} completes the proof of Theorem~\ref{claim:1a}.

\begin{center}\small
\begin{tabular}{@{}rcl@{}}
\toprule
Ingredients & & Consequence\\ \midrule
Grid lemma + block search & $\Longrightarrow$ & Theorem~\ref{claim:1a} (Section~\ref{sec:app-final-algorithm})\\
Tree equations + ordered supplies & $\Longrightarrow$ & Trajectory bounds (Section~\ref{sec:app-trajectories})\\
Phase obstruction on a tree & $\Longrightarrow$ & Determinant tests (Section~\ref{sec:app-signs})\\
Trajectory bounds + determinant tests & $\Longrightarrow$ & Grid lemma (Section~\ref{sec:app-finishing})\\
\bottomrule
\end{tabular}
\end{center}

\subsection{Grouping consecutive grades}\label{sec:app-compression}

The supply estimates of Section~\ref{sec:swaps} give many occurrences of
each type. To apply Lemma~\ref{lem:balanced-grid} we also need a packet
between successive marks. There is a useful alternative when a long
interval of grades contains no packet. The possible ways to distribute
its occurrences between $L$ and $R$ are then few enough to list. We
shall treat such an interval as a single vertex in the dynamic program.

\subsubsection{The possible allocations in a block}\label{sec:app-allocations}
We bound the number of ways to split the occurrences in an interval that contains no small packet. The same bound for every prefix will allow us to generate the list without trying all allocations.

Call an occurrence in $R$ an $\uparrow$ token and one in $L$ a
$\downarrow$ token. For now take the position of a token to be its grade.
Recall that a packet uses distinct positions. In their increasing order,
the first two tokens form a pair, the next two form a pair, and so on.
Each pair has one token of each type, and the sums of the positions of
the two types are equal. These properties are unchanged by reversing
the order and replacing each position $z$ by $n-z$, or by interchanging
the two types.

It suffices to look for packets with few pairs. Call a packet
\emph{small} if its number of pairs is at most
\[
                         h=4\lceil\log(n+2)\rceil .
\]
An \emph{allocation} on an interval of grades specifies, at each grade,
how many of its occurrences go to $L$. The rest go to $R$.

\begin{lemma}\label{lem:app-list-block}
On any interval of grades, all allocations containing no small packet
can be listed in time $n^{O(\log n)}$.
\end{lemma}

\begin{proof}
Order the copies at each grade and always put an initial segment of them
in $L$. Thus an allocation is represented by a subset of the copies.
For a set of copies $C$, a choice on $C$ means the intersection of $C$ with the subset assigned to $L$. Copies outside $C$ are unrestricted in this test and may be assigned differently for different choices.
We first show that there are no $2h$ copies on which the resulting
family of subsets realizes every possible choice. If there were, their
grades would be distinct, since two copies of the same grade cannot be
chosen in reverse order. Pair the $2h$ copies in increasing grade order.
Among the $2^h>hn+1$ ways to take one copy from each pair, two have
the same sum of grades. Discard the pairs on which these two choices
agree. The remaining choices still have equal sums, since we subtracted the same grades on both sides. They now choose opposite members of every remaining pair. At least one pair remains. An allocation putting the first
choice in $L$ and the second in $R$ on all remaining pairs contains a
small packet, a contradiction.

For completeness, suppose that for every set of $j+1$ elements a
family on $N$ elements misses at least one choice on that set.
Then its size is at most $\sum_{a=0}^j\binom Na$.
Split the family according to membership of the last element and
erase that element. The union of the two resulting families still
has the stated property. Their intersection cannot realize every
choice on any $j$ elements, as adjoining the last element would then
violate the original property. The sizes of the union and intersection
add to the original size. Induction and Pascal's identity give the bound,
with $N=0$ or $j=0$ immediate.

In this induction the two terms are $\sum_{a=0}^j\binom{N-1}{a}$ for the union and $\sum_{a=0}^{j-1}\binom{N-1}{a}$ for the intersection. Together they give the asserted sum.
Apply this bound with $N\le n$ and $j=2h-1$. The argument applies
also to any prefix of the copies, read grade by grade. Extend the
surviving allocations one copy at a time in both possible ways,
discarding a violation of the initial segment rule or the appearance
of a small packet. The latter test can enumerate at most $2h$ copies
at a time. A discarded prefix has no valid extension, and at each
stage there are only $n^{O(\log n)}$ surviving prefixes. This gives
the claimed listing time.
\end{proof}

\subsubsection{Searching without knowing the blocks}\label{sec:app-block-search}
We will search for the block boundaries along with the allocation and the path. The main issue is to describe all comparisons involving a block without storing a separate request for each grade in it.

Partition the grades $0,\ldots,n$ into nonempty consecutive intervals,
called \emph{blocks}. For a partition $\mathcal I$ into blocks and a
certificate $(L,R,\Pi)$, write $\cWG_{\mathcal I}$ for the graph obtained
by contracting each block in the witness graph $\cWG$. In particular,
consecutive blocks are adjacent. A turn or endpoint $(x,y)$ of $\Pi$
joins the blocks containing $x$ and $y$ if they are distinct.

\begin{lemma}\label{lem:app-block-search}
There is a deterministic dynamic program taking time $n^{O((k+1)\log n)}$
which returns a bigraphic partition whenever some certificate
has a partition $\mathcal I$ into blocks such that no single block
contains a small packet under the certificate's allocation and
$\cWG_{\mathcal I}$ has pathwidth at most $k$. Every partition returned
by the dynamic program is bigraphic.
\end{lemma}

\begin{proof}
We adapt the dynamic program of Section~\ref{sec:search}. A block can
meet many contacts. To describe all its comparisons with a short label,
we record when each coordinate of $\Pi$ visits the block. This calls
for a small change in the witness graph used in the proof. The dynamic
program chooses the blocks as it goes along. It needs neither their
number nor the diagonal grade $t$ in advance.

\paragraph*{Comparisons at all points.}
The block search tests admissibility at every lattice point of $\Pi$.
By the separate concavity used in Lemma~\ref{lem:gr-path}, this
is equivalent to testing the turns and endpoints.
Add an edge between distinct blocks whenever their product contains
any lattice point of $\Pi$. A path decomposition of $\cWG_{\mathcal I}$
with bags of size at most $k+1$ can be enlarged to cover these edges
with bags of size at most $3(k+1)$.
The enlarged graph is used to justify the space for retained labels. We bound its bag sizes by charging each new entry to a block already present in the original bag.

Consider a maximal horizontal segment at height $y$. List the blocks
met by its first coordinate, in order of traversal. For each block
in this list except the last, add the block of $y$ to every original
bag containing the listed block. The comparison at the end of the
segment already covers the last block. When additions are made, the
bags to which we add the block of $y$ form an interval, since successive
blocks are adjacent. This interval meets the original interval of the
block of $y$ by the comparison at the start of the segment. This is
why we include the first block in the additions even though its
comparison was already covered.

Do the same for vertical segments using the original bags. All
additions for any one block meet its original interval. Moreover, a
block can cause an addition only when a coordinate leaves it. Once
$x$ falls below its lower endpoint it cannot return, and once $y$
exceeds its upper endpoint it cannot return. Thus each
coordinate leaves a given block at most once, so each original bag
entry accounts for at most two additional entries.

\paragraph*{The label of a block.}
Use the integer time $s=n-x+y$ at $(x,y)$. It runs from $0$ to $2n$
in unit steps. For $I=[l,r]$ store its endpoints, an allocation from
Lemma~\ref{lem:app-list-block}, and the counts and sums on each side
strictly above $r$. The counts are integers in $[0,n]$ and the sums are integers in $[0,M]$. Scanning from $r$ down to $l$ gives these data
at every grade in $I$, hence both excesses, and the counts and sums
at grades at least $l$. Check the latter against the entering data of
the next lower block. Check zero entering data at $n$ and both degree
sums equal to $M$ on leaving grade $0$.

The label also gives two nonempty integer intervals $A_I,B_I$ of
times, for $x\in I$ and $y\in I$, respectively. All four endpoints lie in $[0,2n]$. The $A_I$ must
partition $[0,2n]$ in decreasing block order and the $B_I$ in increasing
block order. At the first and last times of $A_I$ we prescribe $x=r,l$,
respectively. At those of $B_I$ we prescribe $y=l,r$, respectively.
Each prescription determines the whole point by the time equation.
For example, prescribing $x=r$ at time $s$ forces $y=s-n+r$. Thus the label fixes entry and exit points even though it leaves the intervening steps open.
Check consistency of coincident prescriptions, membership in the square,
and the exterior points $(n,0),(0,n)$. At each boundary of successive
$A$-intervals require the two prescribed points to differ by one step
to the left. At each boundary of successive $B$-intervals require one
step up. Each boundary test uses only neighboring blocks.

For example, take the path of Figure~\ref{fig:gr-paths} through
$(4,0),(4,2),(0,2)$. For the three blocks below we obtain the
following time intervals, including both endpoints.
\begin{center}\small
\begin{tabular}{@{}lrr@{}}
\toprule
Grade block $I$ & Times $A_I$ for $x$ & Times $B_I$ for $y$\\
\midrule
$[0,1]$ & $[7,12]$ & $[0,3]$\\
$[2,3]$ & $[5,6]$ & $[4,9]$\\
$[4,6]$ & $[0,4]$ & $[10,12]$\\
\bottomrule
\end{tabular}
\end{center}
The $A$-interval of the highest block and the $B$-interval of the
middle block meet only at time four, prescribing $(4,2)$. Even this
one-point visit to a rectangle requires a comparison. If only the
highest block has been processed, its $A$-interval still meets the
time interval $[0,9]$ reserved for the $B$-intervals of the other
two blocks.

\paragraph*{Testing a rectangle.}
For every ordered pair $I,J$, including $I=J$, with
$A_I\cap B_J=[u,v]\ne\varnothing$, one of the two intervals starts
at $u$ and one ends at $v$. Thus the points at both times are prescribed.
Require agreement of all prescriptions at either time and membership
in $I\times J$. Test whether these points can be joined in $I\times J$
by left and up steps using only lattice points with $T(x,y)\ge0$.
The two labels determine all the values of $T$ needed for this
polynomial-time reachability test. Mark the prescribed point at time $u$
as reachable if and only if it is admissible. Process the remaining
points in increasing order of time, marking an admissible point as
reachable if its neighbor to the right or below has already been reached.
Accept the rectangle if and only if the prescribed point at time $v$
is reachable. When $u=v$, this amounts to testing admissibility at the
single prescribed point.

For a complete set of labels these tests suffice. The nonempty
intersections partition time. A path found in $[u,v]$ has exactly
$v-u$ steps by the time equation. Between consecutive intersections
at least one coordinate changes blocks, so the corresponding boundary
test prescribes the connecting step. Both coordinates cannot change
blocks at once, since their prescriptions would require different
steps between the same two points. Thus the local paths concatenate
to form an admissible path $\Pi$ as in Section~\ref{sec:paths}.

\paragraph*{The dynamic program on blocks.}
As in Lemma~\ref{claim:4}, let $U$ be the set of processed grades. We process an entire block at a time. In place of $W$ we keep a collection of at most $3(k+1)-1$ disjoint blocks and their labels. Each maximal interval of grades outside the retained blocks is either wholly discarded or wholly unprocessed. As before, one bit per such interval specifies which is the case. For a discarded interval we retain its endpoints implicitly through the surviving blocks. We can discard all block boundaries inside it.

To see why the table contains enough information, consider one such interval of grades. Its blocks together occupy a single interval of times in each of the two orders. In the first order this is the gap between the $A$-intervals of the two neighboring retained blocks, and in the second it is the gap between their $B$-intervals, read in the opposite order. At the ends use the corresponding boundary of $[0,2n]$. Thus both time gaps are determined by the retained labels. Require empty stretches of grades to have empty time gaps, and each nonempty interval to have at least as many times in each gap as it has grades. Initially only the entry with $U=\varnothing$ and no retained blocks is true. Its two time gaps are both $[0,2n]$.

For instance, in the table above the highest block cannot yet be discarded. Its $A$-interval $[0,4]$ meets the unprocessed $B$-gap $[0,9]$. Every way of subdividing that gap must leave at least one comparison involving this block.
Process the table in increasing order of $|U|$. For each true entry perform the following two steps.
\begin{enumerate}
\item Try any nonempty subinterval $I$ of unprocessed grades as the next block, with each possible label. Its two time intervals must split the corresponding gaps in their respective orders, leaving enough times for the unprocessed portions on either side. Check the label, the exterior and neighbor conditions, and all rectangle tests with retained blocks in both orders, including the test of $I$ with itself. Reject a discarded neighbor. Also reject if $A_I$ meets the $B$-gap of any discarded interval of grades or $B_I$ meets its $A$-gap.
\item Add the grades of $I$ to $U$. From the retained blocks together with $I$ choose any subcollection of at most $3(k+1)-1$ blocks to keep. Each block $J$ being discarded must have no unprocessed neighbor. In addition, $A_J$ must miss the $B$-gap of every remaining unprocessed interval of grades, and $B_J$ must miss its $A$-gap. If the checks succeed, set the resulting entry to true.
\end{enumerate}
When we discard a block, its time intervals concatenate in each order with those of the adjoining discarded grades. This proves by induction the asserted description of the gaps. In particular, all later subdivisions of an unprocessed interval use times within its two gaps. No rectangle test involving a discarded block can become necessary later.

We accept if the entry with all grades processed and no retained blocks is true. Every required neighbor and rectangle test has then been made, so the allocation and the concatenated path certify a bigraphic partition. Conversely, suppose a certificate and a partition into blocks as in the lemma exist. Order the blocks by their first appearance in the enlarged path decomposition and use their actual labels. As in Section~\ref{sec:search}, retain just the processed blocks having a neighbor still to come in the enlarged graph. There are at most $3(k+1)-1$ such blocks. The actual time intervals of the unprocessed blocks fill the corresponding gaps. An intersection forbidden in the second step would therefore give a neighbor still to come. Thus all checks succeed.

Each retained block has $n^{O(\log n)}$ possible labels, including its endpoints. There are at most $3(k+1)$ interval bits. Both the number of table entries and the time to try all choices from one entry are bounded by $n^{O((k+1)\log n)}$. Recording the preceding entry and the new block and its label when an entry first becomes true recovers the partition.

If the table has no accepting history, the algorithm reports failure.
Only after establishing the width bound in Corollary~\ref{cor:app-block-width}
can we interpret failure with that bound as a negative answer to BDR.
\end{proof}

\subsubsection{Ordered contacts after contraction}\label{sec:app-contracted-contacts}

We now choose blocks for the existence proof. Assume that $D$ admits
a bigraphic partition. Take a partition $(L,R)$ maximizing $\Phi(L,R)$
among all such partitions and take its greedy path $\Pi$. As in
Lemma~\ref{lem:diagonal-contacts}, let $(t,t)$ be its diagonal point. Keep
$\{t\}$ as one block. On each of the two public paths
\[
                   X=(n,\ldots,t+1),\qquad Y=(0,\ldots,t-1)
\]
take the longest initial block containing no small packet, and repeat
on the remaining suffix. This is possible since a packet uses distinct
grades. The union of two consecutive blocks on the same path contains
a small packet, since even the first grade of the second block could
not be added to the first. Denote this partition into blocks by
$\mathcal I$.
Thus the same choice of boundaries provides two properties. Each block has an allocation on the short list, and each pair of consecutive blocks supplies a packet for later use.

Delete the block $\{t\}$ from $\cWG_{\mathcal I}$. The remaining
graph consists of two paths of blocks and the contacts between them.
Keep the family of each contact, allowing both families at the same
pair of blocks. Passing from grades to their blocks preserves weak
order on both paths. Thus the two contact families are still monotone,
and Lemma~\ref{claim:5} applies even though a block may now have many
contacts.

We next convert an ordered grid of tracks on the paths of blocks
into a marked grid on the underlying grades.

\begin{lemma}\label{lem:app-marked-rows}
Let $H,q\ge4$. If the paths of blocks have an ordered
$H\times 4(q+2)$ grid of tracks, its
layers give $H$ rows with $q$ marks each satisfying the supply and
local balance conditions of Definition~\ref{def:balanced-grid}.
On each interior row, throughout the span of marks $2$ through $q-1$,
the grades $z$ satisfy $L'_z>R'_z$ on $X$ and $R'_z>L'_z$ on $Y$,
after a possible interchange of the two sides.
\end{lemma}

\begin{proof}
For each contact used by a track choose an actual turn or endpoint
of the indicated family in its pair of blocks. Expand each layer to
the interval of grades in its blocks. The two contact endpoints of
a track on an interior layer are now actual grades. The intervals
joining them remain strictly ordered from track to track, since they
lay in disjoint ranges of blocks. On an end layer use the single
endpoint.

As in Section~\ref{sec:swaps}, name the sides so that family $A$ joins
an $X$-layer to the following $Y$-layer and family $B$ joins a $Y$-layer
to the following $X$-layer. Interchanging the names transposes the
path and reverses its traversal. This preserves the blocks and the
count bounds of Lemma~\ref{claim:6}. On either kind of layer the
occurrences associated with the preceding interface are in $R$,
and those associated with the following interface are in $L$.

Use positions $n-z$ for grades $z$ on $X$ and positions $z$ on $Y$.
These increase in the public path orders. Include all occurrences
on the layer as tokens, at most $n$ in all. For $1\le j\le q$, take
the mark $c_{i,j}$ on row $i$ at any integer position in the interval
of track $4j+1$ there. Between successive marks lie three intervening
tracks. Their ranges of blocks are disjoint and wholly between the
marks, so the open gap contains at least three consecutive whole blocks.
It therefore contains a small packet.

\begin{center}\small
\begin{tabular}{@{}ll@{}}
\toprule
Purpose & Track indices\\ \midrule
Mark in column $j$ & $4j+1$\\
Whole tracks in the next gap & $4j+2,\ 4j+3,\ 4j+4$\\
Flanks used for supply on $[a,b]$ & $4a-1,\ 4b+3$\\
Inner tracks bracketing the marks & $4a,\ 4b+2$\\
\bottomrule
\end{tabular}
\end{center}

For instance, marks $2$ and $3$ lie on tracks $9$ and $13$. The ranges of blocks used by tracks $10,11,12$ lie entirely in the gap, even if the two marks are placed at the facing ends of their track intervals.
To check supply, fix a row $i$ and an adjacent row $i'$. Write
$u_j,v_j$ for the grades of the contact of track $j$ on these two
rows, respectively, and $\mathbf{A}$ for the side corresponding to the
interface on row $i$. The flanking argument of Lemma~\ref{claim:6}
gives a count $C_j$ with
\[
       \mathbf{A}'_{u_j+1}\le C_j\le \mathbf{A}'_{u_j},\qquad
       v_{j-1}\preceq C_j\preceq v_{j+1},
\]
where $\preceq$ is the public path order on the opposite row and
we use only indices with flanks on both sides. In particular this
bound uses the original segment at $u_j$, regardless of how many
grades were contracted into its block.
For this count we use only the contact with the specified neighbor
and the two flanking tracks at that interface. The argument therefore
applies on the first and last rows as well. Only the assertion about
the sign of $L'_z-R'_z$ uses both neighbors.

For $2\le a<b\le q-1$, consider tracks $4a-1$ and $4b+3$. Their
endpoints on row $i$ lie between marks $a-1$ and $b+1$. On row $i'$
their counts bracket the endpoints of tracks $4a$ and $4b+2$, hence
also marks $a$ and $b$. Recall that on $X$ the conversion from
grade $z$ to position $n-z$ preserves absolute distances. It follows that
\[
           |C_{4a-1}-C_{4b+3}|\ \ge\ c_{i',b}-c_{i',a}.
\]
The difference counts only occurrences of $\mathbf{A}$ between the two
endpoints on row $i$, including possible ties at those endpoints.
This gives the required supply in the enlarged window.

Finally, for any grade $z$ between marks $2$ and $q-1$ the two
flanking grades just used with $a=2$, $b=q-1$ strictly bracket $z$.
Thus $\mathbf{A}'_z$ lies between their counts and belongs to the opposite
layer. Applying this to both interfaces of an interior row places
$R'_z$ in the preceding layer and $L'_z$ in the following one. Those
layers are disjoint and ordered. Their grades increase on $Y$ and
decrease on $X$, giving the two strict inequalities.
\end{proof}

\subsubsection{The effect of a balanced exchange}\label{sec:app-visits}

In Section~\ref{sec:swaps} the exchange affected only two layers.
Here each window may send part of its gain to the preceding layer
and the rest to the following one. To check all the comparisons of
$\Pi$, we shall account for each matched unit separately.

\begin{lemma}\label{lem:app-no-exchange}
The rows and marks constructed in Lemma~\ref{lem:app-marked-rows}
admit no balanced exchange.
\end{lemma}

\begin{proof}
Suppose there is such an exchange. For each selected pair consisting
of an $\uparrow$ token at $u$ and a $\downarrow$ token at $v$, move
the first occurrence from $R$ to $L$ and the second from $L$ to $R$.
These moves use disjoint occurrences since the layers are disjoint
and the windows on one row are disjoint. On $X$ the change in the
sum of $L$ is $(n-u)-(n-v)=v-u$. On $Y$ it is $u-v$.
Every matched unit joins one row on each path. Thus the sum of the
window gains $g_w$ on $X$ equals that on $Y$, and both degree sums
remain $M$.

\paragraph*{The change in each comparison.}
Let $F_X$ and $F_Y$ be the sums of the profiles $f_w$ over windows
on the respective paths. Write $\Delta$ for the change made by all
the moves. Since the multiset of all grades is unchanged,
\[
 \Delta_L(z):=\Delta \EX(L,z)=-\Delta \EX(R,z)
   =\begin{cases}
       F_X(n-z) & \text{if } z\ge t,\\
       F_Y(z)   & \text{if } z\le t.
     \end{cases}
\]
Indeed, at $z\ge t$ only the high grades contribute, and each pair
contributes $(n-z-u)_+-(n-z-v)_+$. At $z\le t$ the high pairs
contribute their full gains. A low pair contributes
\[
            (u-z)_+-(v-z)_+=(z-u)_+-(z-v)_+-(v-u).
\]
The constants cancel the high gains. This also gives agreement at $t$.
More explicitly, the constant term from all low pairs is $-\sum_{w\text{ on }Y}g_w$. Every matched unit contributes once on each path, so this is the negative of $\sum_{w\text{ on }X}g_w$.

For a point $(x,y)$ of $\Pi$ put $s_X=n-\max(x,y)$ and
$s_Y=\min(x,y)$. These are the two public path positions.
Before the diagonal both positions are nondecreasing along $\Pi$.
After the diagonal they are nondecreasing if we read $\Pi$ backwards.
In these respective orders the contacts belong to $A$ and $B$,
apart from contacts incident to $t$. We have
\[
 \Delta T(x,y)=\Delta_L(y)-\Delta_L(x)=
 \begin{cases}
    F_Y(s_Y)-F_X(s_X) & \text{if }x\ge y,\\
    F_X(s_X)-F_Y(s_Y) & \text{if }x\le y .
 \end{cases}
\]
These formulas include the parts where one coordinate equals $t$.

\paragraph*{One matched unit.}
Assign each of the $g_w$ units of window $w$ the function
$f_w(s)/g_w$. It is zero before the window, one after it, and lies
in $[0,1]$ everywhere. Its value inside the window need not increase.
For example, in the window with gains $4,-1,4$ each of the seven units has successive values $0,4/7,3/7,1$. The argument below compares each such function with the one assigned to its matched unit.
This assignment is a way of dividing the profile for purposes of the proof. Adding back the $g_w$ identical functions recovers $f_w$ exactly, even when a single swap contributes several units or has negative gain.
Consider two matched units in windows on rows $i$ and $i+1$, called
the upper and lower rows, respectively.

Read the comparisons in the order of increasing public path positions.
For the family joining these rows, take the contact of a track
$4j+1$ with column $j$ strictly between their two windows. Such a
column exists by the order required of matched units. For upper
window $[a,b]$ and lower window $[a',b']$ we have $b'<j<a$.
The endpoints need not coincide with the marks. Their track intervals
lie strictly after track $4b'+1$ on the lower row and strictly before
track $4a+1$ on the upper row. Thus the contact's endpoint
on the lower row is after the lower window, and its endpoint on the
upper row is before the upper window. Up to that contact the upper
unit contributes zero and the lower contributes at least zero by
$f_w(s)\ge0$. From that contact onward the upper contributes at most
one by $f_w(s)\le g_w$, while the lower unit
contributes one. Hence the lower contribution is at least the upper
one throughout this half of the path.

On the other family take the contact of track $4q+1$ joining rows
$i-1$ and $i$. This interface exists since the upper row is interior.
Its endpoint on row $i$ is after the upper window. Its endpoint on
row $i-1$ precedes the entire lower row, since rows $i-1$ and $i+1$
are ordered layers of the same public path. Thus up to this contact
the lower contribution is zero, and afterwards the upper contribution
is one. The upper contribution therefore dominates on this half.

If the upper row lies on $X$, the first comparison is for $x\ge y$
and the second for $x\le y$. If it lies on $Y$, the families are
interchanged. In either case the matched pair of units contributes
a nonnegative amount to $\Delta T$ on both halves. Summing
over the matched units gives $\Delta T(x,y)\ge0$ throughout $\Pi$.
The same path certifies the new partition.

\paragraph*{The change in the potential.}
Each window $w$ changes $L'_z$ only at thresholds in its span of
grades. Summed over $1\le z\le n$, its change is $g_w$ on $X$ and
$-g_w$ on $Y$, since a grade $a$ contributes to exactly $a$ such
counts. On these spans $L'_z-R'_z$ was positive on $X$ and negative
on $Y$ by Lemma~\ref{lem:app-marked-rows}. We have
$\Delta R'_z=-\Delta L'_z$. Applying
$|a+b|-|a|\ge\operatorname{sign}(a)b$ for $a\ne0$ at each affected
threshold gives
\[
                   \Delta\Phi\ge 2\sum_w g_w>0 .
\]
Here the change in the difference of the two counts is $2\Delta L'_z$. On $Y$ the negative original sign cancels the minus sign in $-g_w$. Thus each window contributes at least $2g_w$, even if the sign at an individual threshold changes during the exchange.
This contradicts the choice of $(L,R)$.
\end{proof}

We can now bound the width needed by the block search, conditional only on the marked grid lemma. The extra unit in the width accounts for the diagonal block.
\begin{corollary}\label{cor:app-block-width}
For $H,q,n$ satisfying the numerical hypotheses of
Lemma~\ref{lem:balanced-grid}, every positive instance has a
certificate and a partition $\mathcal I$ into blocks such that no single
block contains a small packet under the certificate's allocation and
the pathwidth of $\cWG_{\mathcal I}$ is at most
$100H(4(q+2)+2)+1$.
\end{corollary}

\begin{proof}
Suppose first that $M>0$. For the maximizing partition and blocks chosen above,
Lemmas~\ref{lem:app-marked-rows} and~\ref{lem:app-no-exchange},
together with Lemma~\ref{lem:balanced-grid}, exclude an ordered
$H\times4(q+2)$ grid of tracks after deletion of $\{t\}$. Apply
Lemma~\ref{claim:5} to the two paths of blocks and restore the
diagonal block in every bag. If $M=0$, take the greedy path through
$(0,0)$ and use singleton blocks. Then $t=0$ and $Y$ is empty. The
remaining graph is a path or is empty. Add the diagonal block
to every bag of a decomposition of width at most one, using a single bag
containing just that block if no vertices remain.
\end{proof}

Readers who wish to see how Corollary~\ref{cor:app-block-width}
gives the sharper running time may take Lemma~\ref{lem:balanced-grid}
as given and proceed directly to Section~\ref{sec:app-final-algorithm}.
The intervening sections prove the lemma.

\subsection{An integer exchange on a tree}\label{sec:app-integer-exchange}

\topic{Setting and goal.}
This section is independent of the size assumptions on the marked grid.
We work on a tree with the data specified in
Section~\ref{sec:app-integer-data}. Our goal is an integer exchange
(Lemma~\ref{claim:B}). With fewer available corrections, we obtain
a necessary condition for failure (Lemma~\ref{claim:C}), used in
Section~\ref{sec:app-signs}.

Suppose we have selected several windows, called \emph{visits}, and
specified which pairs of visits may match units of gain. We consider
the case in which these pairs form the edges of a tree. If we match
$z_f$ units across edge $f$, then visit $u$ must earn exactly
$\sum_{f\ni u}z_f$ units. At $u$ we can repeat a primary change of
gain $p_u$ a bounded number of times. Thus, even on a single edge,
we may need as many units as the least common multiple of the two
gains. The supplies at its endpoints may fall short of this number.
For example, with gains $6$ and $10$ we would need five primary changes at one endpoint and three at the other to match $30$ units. With fewer changes, the equation $2\cdot6=10+2$ illustrates how a correction of $2$ can help with the congruence. The cost condition below is a separate requirement.

We also have smaller changes, which we use to correct the residues of
the required sums modulo the primary gains. A correction can have
either sign. To control the gain on every prefix and suffix of a
window, we will require that the primary changes at a visit earn
considerably more than the total cost of its corrections. In this
section we solve the resulting integer problem.
Section~\ref{sec:app-primary-gains} shows how to arrange the changes
within the windows.

\subsubsection{The data and the conclusion}\label{sec:app-integer-data}

We first describe how much each edge can carry. We then specify which corrections are available and state the two conclusions, one giving an exchange and the other describing what failure would imply.
We use sans serif for the tree parameters and $\mathsf{W}$ for the diameter bound.
We specify seven conditions. The first six define the common setting.
The last supplies additional corrections for Lemma~\ref{claim:B}.

\paragraph*{(S1) Tree, gains and supplies.}
Let $G$ be a tree with $s$ edges and maximum degree at most three.
Each vertex $u$ has a positive integer gain $p_u$ and a positive
integer supply $N_u$. The largest possible primary gain at $u$ is
$p_uN_u$. For an edge $f=uw$ put
\[
   \kappa_f=\min\{p_up_w,p_uN_u,p_wN_w\},\qquad
   r_f=\frac{p_up_w}{\kappa_f}.
\]
We call $\kappa_f$ the \emph{capacity} of $f$ and $r_f$ its \emph{loss}.
We could match $p_up_w$ units on this edge alone if both supplies
were sufficient. The loss is the factor by which the supplies reduce
this amount.
Equivalently, $r_f=\max\{1,p_w/N_u,p_u/N_w\}$. Each endpoint needs as many repetitions as the gain at the opposite endpoint to reach the product $p_up_w$.

\paragraph*{(S2) Numerical bounds.}
Let $\mathsf{P}=\min_u p_u$. We use real parameters satisfying
\begin{equation}
   64\le \mathsf{C}\le \mathsf{R},\qquad \mathsf{R}\ge s+\max_u\log_2 p_u,\qquad
   1\le \mathsf{W}\le \mathsf{X},\qquad \mathsf{P}\ge \mathsf{R}^{100}\mathsf{X} .                         \label{app:1}
\end{equation}
Here $\mathsf{W}$ bounds the diameter of a set of integers. We round required
sequence lengths up when necessary.

\paragraph*{(S3) The path and the anchor.}
We shall use one edge of small loss to control the congruences on the
whole tree. A second such edge will relate them to the smallest gain.
The following conditions allow the first edge to lie on a path whose
gains are all much larger than $\mathsf{P}$.

Fix a path $v_0,\ldots,v_h$, where $h\ge1$. Write $p_i=p_{v_i}$,
and call $v_{i-1}v_i$ edge $i$. Put
\[
             \mathsf{Q}=\min_{0\le i\le h}p_i,\qquad \mathsf{V}=p_h .
\]
Thus $\mathsf{P}\le\mathsf{Q}\le\mathsf{V}$. A vertex attaining the first minimum may lie off the path, and one attaining the second may lie before the suffix used below.
Let $F$ be a nonempty suffix of the path, including the endpoints of
its edges. It contains a distinguished edge $d$ with $r_d\le \mathsf{R}$.
The \emph{anchor} is an edge $j$ anywhere in the tree with $r_j\le \mathsf{C}$
and an endpoint $o$ with $p_o=\mathsf{P}$. The two edges may coincide.
For an edge $f$ off the path let $u$ be its endpoint farther from
the path. Assume
\begin{equation}
 \begin{array}{ll}
 \kappa_f\ge \mathsf{P}p_u/\mathsf{R}
    &\text{off the path},\\
 \kappa_i\ge \mathsf{P}p_{i-1}/\mathsf{R},\quad \kappa_i\ge \mathsf{R}^3\mathsf{V}
    &\text{on the path},\\
 \kappa_i\ge \mathsf{Q}p_{i-1}/\mathsf{R}
    &\text{on $F$},\\
 \kappa_i\ge \mathsf{Q}\mathsf{V}
    &\text{on the path for $i>d$}.
 \end{array}                                                   \label{app:2}
\end{equation}
Thus every capacity is at least $\mathsf{P}^2/\mathsf{R}$, and every capacity in $F$
is at least $\mathsf{Q}^2/\mathsf{R}$. Often the path consists just of $d$, even when
the tree has branches. In this case $\kappa_d\ge p_0p_1/\mathsf{R}$ implies all
the path conditions by \eqref{app:1}. We use a longer path only in
Section~\ref{sec:app-configurations}.

\paragraph*{(S4) Alternating signs.}
Choose signs $\sigma_u\in\{-1,1\}$ opposite at the ends of each edge.

\paragraph*{(S5) Available corrections.}
Fix a family of available corrections, including the zero correction.
A correction specifies an integer $e_u$ and a cost $b_u\ge |e_u|$
at every vertex $u$. Call $u$ \emph{affected} if $b_u>0$, even if
$e_u=0$. Since each edge contributes the same amount at its two ends,
the alternating sum of the required gains vanishes. Accordingly, we
will keep track of the alternating sum of a correction,
\[
                         \operatorname{alt}(e)=\sum_u\sigma_u e_u .
\]
For the zero correction all entries and costs are zero.
For example, opposite contributions at the same vertex may cancel in $e_u$ while both contribute to $b_u$. The signed amount governs the equation, while the cost measures how much primary gain must be set aside.

\paragraph*{(S6) Two sequences at one vertex.}
At one vertex $v$ of $F$ we are given two sequences of positive
integers, one for each sign $\tau\in\{-1,1\}$. Each sequence has at
least $\mathsf{R}^{40}\mathsf{W}$ entries, all at most $\mathsf{X}$. Any subsequence of the
sequence of sign $\tau$, with sum $E$, gives the correction
\[
                      e_v=\sigma_v\tau E,\qquad b_v=E
\]
with all other entries and costs zero. For $E>0$, $\tau$ is the sign
of $\sigma_v e_v=\operatorname{alt}(e)$. The sequence entries themselves are positive.

\paragraph*{(S7) Additional family.}
There is a set of more than $2100\mathsf{C}^2$ distinct integers of diameter
at most $\mathsf{W}$ such that for every ordered difference $q$ of two of them
some available correction satisfies
\begin{equation}
                \operatorname{alt}(e)=q,\qquad \sum_u|e_u|\le \mathsf{X},\qquad
                b_u\le \mathsf{X}\quad\text{for every }u.                \label{app:3}
\end{equation}
The corrections are alternatives. We use only one of them in an
exchange.

For a fixed correction, the incident sum at $u$ must leave remainder $e_u$ modulo $p_u$. Once this holds, subtracting $e_u$ and dividing by $p_u$ determines the required number $h_u$ of primary changes. We still have to check both bounds on this number and the allowance for cost.
\begin{lemma}\label{claim:B}
Under conditions \textup{(S1)--(S7)}, some available correction
admits an \emph{exchange}.
That is, there are nonnegative integers $z_f$ of positive total on
the edges and integers $0\le h_u\le N_u$ at the vertices such that
\begin{equation}
           \sum_{f\ni u}z_f=p_uh_u+e_u,\qquad
           p_uh_u\ge4\mathsf{R} b_u\quad\text{for every }u.              \label{app:4}
\end{equation}
\end{lemma}

The proof also gives information when the additional family is
unavailable. If no exchange is possible, we can detect the obstruction
by assigning a rational number modulo one to each vertex. After
alternating the signs, these numbers are nearly equal throughout the
tree. In Section~\ref{sec:app-signs} we use this fact to test other
families of corrections.

A \emph{phase} is an element of $\mathbb{R}/\mathbb{Z}$. Write
$\|x\|$ for its distance to the nearest integer and $\{x\}$ for its
representative in $[0,1)$. For a rational phase $x$ let
$\operatorname{den}(x)$ be the least positive integer $a$ with $ax=0$
modulo one.
For example, the phase $-1/5$ has representative $4/5$, distance $1/5$ from zero and denominator $5$. The distinction between the representative and the distance matters when choosing the sign of a correction.

\begin{lemma}\label{claim:C}
Assume \textup{(S1)--(S6)} and suppose that no available correction
admits an exchange.
Put $g=\gcd_u p_u$ and $\delta=\mathsf{R}^{28}/\mathsf{P}$. Then $g<\mathsf{C}$ and there are
phases $\theta_u$ with $p_u\theta_u=0$ such that the alternating
phases $\xi_u=\sigma_u\theta_u$ have the following properties.
For every $u$ we have $\|\xi_u-\xi_o\|<16\mathsf{R}/\mathsf{P}^2$, and
$\mathsf{P}/(16\mathsf{C})\le\operatorname{den}(\xi_o)\le \mathsf{P}$.
At the vertex $v$ of \textup{(S6)}, no integer $1\le r\le \mathsf{R}\mathsf{W}$
satisfies $1/(2\mathsf{Q})\le\|r\xi_v\|\le \mathsf{R}^{32}/\mathsf{P}$.
Finally, no available correction with $g\mid \operatorname{alt}(e)$ has both
\[
 100\delta\le\eta:=\Big\{\sum_u\theta_u e_u\Big\}\le1/(64\mathsf{C})
 \quad\text{and}\quad
 b_u\le\eta \kappa_{f_u}/(10^4\mathsf{R})
\]
where the cost bound must hold at every affected vertex $u$ for some
incident edge $f_u$, chosen separately at each such vertex.
\end{lemma}

\subsubsection{A finite rounding argument}\label{sec:app-rounding}
We begin the proof of the necessary condition for failure. The first step is a rounding criterion that handles the congruences at all vertices simultaneously. We will check the supply and cost bounds separately.

\begin{proof}[Proof of Lemma~\ref{claim:C}]
We first ask when a real vector of edge amounts can be rounded to
integers satisfying all the required congruences. Finite Fourier sums
give a sufficient condition in terms of certain linear combinations
of the congruences. We will see that the coefficient vectors of all
the combinations we need lie on one line. This leaves just one
linear form to control when choosing the real amounts.

\paragraph*{Consequences of failure.}
With the zero correction, any nonzero integral vector in the box
$0\le z_f\le \kappa_f/4$ satisfying
\[
                  \sum_{f\ni u}z_f\equiv0\pmod{p_u}
                       \quad\text{for every }u
\]
would give an exchange. Indeed, at most three edges meet $u$, so
their sum is at most $3p_uN_u/4$. We shall repeatedly use the
absence of such a vector. Also,
\begin{equation}
                     \gcd(p_u,p_w)<r_f\qquad(f=uw).           \label{app:5}
\end{equation}
Otherwise $\operatorname{lcm}(p_u,p_w)\le \kappa_f$. Placing this amount
on $f$ alone gives an exchange with the zero correction.

\paragraph*{Linear combinations of the congruences.}
Write the congruence at $u$ as an equality with an extra term $p_u h_u$. Multiplication by a phase of the form $a_u/p_u$ makes this extra term an integer, which disappears modulo one.
Choose phases $\theta_u$ with $p_u\theta_u=0$. Multiplying the
congruence at $u$ by $\theta_u$ and adding over the vertices shows
that every integral solution satisfies
\[
             \sum_{f=uw}(\theta_u+\theta_w)z_f
                         \equiv\sum_u\theta_u e_u\pmod1 .
\]
Call a real vector $\alpha$ on the edges a \emph{dual vector} if
some such choice of phases represents it, that is,
\[
                 \alpha_f\equiv\theta_u+\theta_w\pmod1
                                      \qquad(f=uw).
\]
We allow all real representatives of the edge coordinates. The dual
vectors therefore form an additive group. For a given representation
write
\[
   \xi_u^\alpha=\sigma_u\theta_u,\qquad
   m_f(\alpha)=p_up_w\alpha_f\in\mathbb{Z},\qquad
   \|\alpha\|_{\kappa}=\max_f \kappa_f|\alpha_f| .
\]
The numerator is integral because both $p_u\theta_u$ and $p_w\theta_w$ are integers modulo one. The weighted norm measures the size of a coefficient on the scale of the corresponding edge capacity.
For $f=uw$ we have
$\xi_u^\alpha-\xi_w^\alpha\equiv\sigma_u\alpha_f\pmod1$.
Thus the distance between the two alternating phases is at most
$|\alpha_f|$. Where $\alpha$ vanishes on a connected subtree, the
alternating phases are constant, with denominator dividing the gcd
of the gains on that subtree. This also describes the difference of
the alternating phases in any two representations of the same vector.

If $0<|\alpha_f|<1/2$, then at either endpoint $w$,
\begin{equation}
                   \operatorname{den}(\xi_w^\alpha)
                         \ge p_w/|m_f(\alpha)| .               \label{app:6}
\end{equation}
Indeed, if $a=\operatorname{den}(\xi_w^\alpha)$ and $u$ is the other
endpoint, then $ap_u\alpha_f$ is a nonzero integer. Hence
$1\le ap_u|\alpha_f|=a|m_f(\alpha)|/p_w$.

\paragraph*{Claim (Rounding criterion).}
Consider a tree with $s$ edges and the gains and capacities defined
above. Let $\mathsf{M}$ be any common lower bound on the gains such that
$\kappa_f\ge\mathsf{M}^2/\mathsf{R}$ on every edge. Assume the size
bounds in~\eqref{app:1} with $\mathsf{M}$ in place of $\mathsf{P}$.
Choose the error tolerance $\epsilon$ and the norm bound $\Lambda$
in either of the following ways.
\[
       (\epsilon,{\Lambda})=(1/32,\mathsf{R}^6)
              \quad\text{or}\quad
       (\epsilon,{\Lambda})=(\mathsf{R}^{28}/\mathsf{M},\mathsf{M}/\mathsf{R}^{22}).
\]
The first will give a short nonzero dual vector. The second will let
us round much smaller positive amounts.

The norm depends on the real representatives of the edge coordinates.
We test all representatives meeting the norm bound.
Let $\omega=(\omega_f)$ be a real vector of target amounts on the edges and let $e_u$ be integers
at the vertices. Suppose that for every real dual vector of norm at most
${\Lambda}$ and every choice of its representing phases,
\begin{equation}
                  \alpha\cdot \omega\equiv\sum_u\theta_u e_u\pmod1 .
                                                                 \label{app:7}
\end{equation}
Then there is an integral vector $z$ with
\begin{equation}
       \sum_{f\ni u}z_f\equiv e_u\pmod{p_u},\qquad
                     |z_f-\omega_f|\le\epsilon \kappa_f .               \label{app:8}
\end{equation}

\smallskip\noindent\emph{Proof of the rounding criterion.}
We show that at least one integer vector in the allowed box satisfies all vertex congruences. The random perturbations below prove existence. The algorithm searching for a degree partition never has to sample them.
To prove the claim, round each $\omega_f$ to a nearest integer $\omega_f^0$.
We perturb this integer at random. Taking differences of two
independent choices makes their contribution to the Fourier sum a
squared absolute value. Repeating the perturbation makes the terms
from vectors of large norm small.

Specifically, put $q_0=\lceil \mathsf{R}^3\rceil$ and
$\mathsf{N}_f=\lfloor\epsilon \kappa_f/(2q_0)\rfloor$. Add to $\omega_f^0$ the sum of
$q_0$ independent differences, each of two independent uniform
integers in $\{0,\ldots,\mathsf{N}_f-1\}$. Make the choices independently
on the different edges. Since $\epsilon \kappa_f\ge4q_0$ by
the size bounds and the lower bound on $\kappa_f$, we have
$\mathsf{N}_f\ge\epsilon \kappa_f/(4q_0)$, and every outcome satisfies
\[
             |z_f-\omega_f|\le\tfrac12+q_0(\mathsf{N}_f-1)\le\epsilon \kappa_f .
\]

Put $\mathrm e(x)=\exp(2\pi\mathrm i x)$. For an integer $a$, the
average of $\mathrm e(\theta_u a)$ over the $p_u$ phases with
$p_u\theta_u=0$ is the indicator of $p_u\mid a$, by the finite
geometric sum. Apply this identity at each vertex to
$a=\sum_{f\ni u}z_f-e_u$. Multiply the indicators and take the
expectation. Each $z_f$ occurs at both ends of $f$, giving its
coefficient $\alpha_f$, for which we choose the representative in
$[-1/2,1/2)$. By independence, the probability of satisfying all the
congruences in \eqref{app:8}, multiplied by $\prod_u p_u$, is
\begin{equation}
   \sum_{\theta}\mathrm e\!\left(\alpha\cdot \omega^0-\sum_u\theta_u e_u\right)
       \prod_f\left|\frac1{\mathsf{N}_f}\sum_{a=0}^{\mathsf{N}_f-1}
                            \mathrm e(a\alpha_f)\right|^{2q_0}.
                                                                 \label{app:9}
\end{equation}

To see the exponent $2q_0$, let $U,V$ be two independent uniform choices on one edge. The expectation of $\mathrm e(\alpha_f(U-V))$ is the product of the average for $U$ and its complex conjugate. Each of the $q_0$ repetitions gives one such squared modulus.
When $\|\alpha\|_{\kappa}\le {\Lambda}$, the argument of the first exponential in
\eqref{app:9} differs from an integer by at most
\[
      |\alpha\cdot(\omega^0-\omega)|\le \tfrac12\sum_f|\alpha_f|
                     \le\frac{s{\Lambda}\mathsf{R}}{2\mathsf{M}^2}<\frac14
\]
by \eqref{app:7} and the capacity bounds. Thus each such summand has
nonnegative real part, and the all-zero choice of phases contributes
one. We next bound how much the other summands can cancel. For each remaining term $\kappa_f|\alpha_f|>{\Lambda}$ for some $f$. The geometric sum on
that edge has average of modulus at most
\[
   \frac{1}{\mathsf{N}_f|\sin(\pi\alpha_f)|}
        \le \frac{1}{2\mathsf{N}_f|\alpha_f|}
        \le \frac{2q_0}{\epsilon {\Lambda}}<\frac12 ,
\]
where $\epsilon {\Lambda}\ge \mathsf{R}^6/32$ for either choice of parameters.
The other averages have modulus at most one. There are at most
$2^{(s+1)\max_u\log_2 p_u}\le 2^{(\mathsf{R}+1)\mathsf{R}}$ summands. Hence the sum
of the absolute values of all summands with $\|\alpha\|_{\kappa}>{\Lambda}$ is
at most $2^{(\mathsf{R}+1)\mathsf{R}-2q_0}<1$. The probability is positive, proving
\eqref{app:8}. This proves the rounding criterion.

\subsubsection{One line of short vectors}\label{sec:app-short-vectors}

The next step reduces the many congruences in the rounding criterion to a single direction. We first show that a sufficiently short vector is determined by its coordinate on $d$ whenever we can apply the same bound to the difference of two candidates.
We will apply the rounding criterion on the whole tree and also on
the suffix alone. In the next argument take $({\mathcal H},\mathsf{M})=(G,\mathsf{P})$ or
$({\mathcal H},\mathsf{M})=(F,\mathsf{Q})$. All gains in ${\mathcal H}$ are at least $\mathsf{M}$ and all capacities
are at least $\mathsf{M}^2/\mathsf{R}$. Thus the rounding criterion of
Section~\ref{sec:app-rounding} applies on $\mathcal H$ in both cases.
In particular, $\mathsf{Q}$ is a lower bound on the gains in $F$ even
when the minimum on the full path is attained only outside $F$.
An exchange on $F$ with a correction
supported there extends to $G$ by zeros.

\paragraph*{Propagation from the distinguished edge.}
We show that a dual vector on ${\mathcal H}$ of norm less than $\mathsf{M}/\mathsf{R}^2$ which
vanishes at $d$ vanishes everywhere. Its alternating phases agree
at the ends of $d$, with common value $\zeta$ of denominator less
than $\mathsf{R}$ by \eqref{app:5}. We first show that the phase at the
terminal vertex $v_h$ equals $\zeta$. This holds immediately if
$d=h$. Otherwise \eqref{app:2} bounds the distance by
\[
              \sum_{i>d}|\alpha_i|
                    <\frac{s\mathsf{M}}{\mathsf{R}^2\mathsf{Q}\mathsf{V}}\le\frac{1}{\mathsf{R}\mathsf{V}}.
\]
Since the terminal phase has denominator dividing $\mathsf{V}$, any nonzero
distance would be at least $1/(\mathsf{R}\mathsf{V})$.

The denominator comparison used here is elementary. Two distinct phases with denominators dividing $a$ and $b$ are separated by at least $1/(ab)$, since their difference is a nonzero multiple of $1/(ab)$ modulo one.
Starting at $v_h$, follow the path in decreasing index order in ${\mathcal H}$,
then traverse the remaining edges away from the path. Each time we
reach a new vertex $u$ from one with phase $\zeta$, the intervening
edge $f$ has $\kappa_f\ge \mathsf{M}p_u/\mathsf{R}$ by \eqref{app:2}. Thus the new phase
is at distance less than $1/(\mathsf{R}p_u)$ from $\zeta$, and so equals
$\zeta$. All coordinates of the vector are now integers, and their
absolute values are less than one. This proves the assertion.

\paragraph*{Short vectors in one direction.}
On $G$ there must be a nonzero dual vector $\alpha^0$ of norm at
most $\mathsf{R}^6$. Otherwise \eqref{app:7} holds for $e=0$ and $\omega_f=\kappa_f/8$
with the first parameter pair. Indeed, the only vector to test would be zero, and both sides vanish for every choice of phases representing it. Rounding with error $\kappa_f/32$ gives
a nonzero homogeneous solution in the forbidden box.
Since $\mathsf{R}^6<\mathsf{P}/\mathsf{R}^2$, propagation gives $m_d(\alpha^0)\ne0$.

Let $\gamma$ be any dual vector on ${\mathcal H}$ of norm at most $\mathsf{M}/\mathsf{R}^{22}$.
We can cancel its coordinate at $d$ using integer coefficients, and
we claim that
\begin{equation}
             m_d(\alpha^0)\gamma-m_d(\gamma)\alpha^0|_{\mathcal H}=0 .
                                                               \label{app:10}
\end{equation}
Indeed $|m_d(\gamma)|\le r_d\|\gamma\|_{\kappa}\le \mathsf{R}\|\gamma\|_{\kappa}$,
and similarly $|m_d(\alpha^0)|\le \mathsf{R}^7$. Thus the left side is a
dual vector vanishing at $d$ of norm at most
$2\mathsf{R}^7\|\gamma\|_{\kappa}<\mathsf{M}/\mathsf{R}^2$. Propagation proves \eqref{app:10}.

The cancellation uses the integer numerators on $d$, so the resulting vector is still in the additive group of dual vectors. Arbitrary real coefficients would give no such guarantee.
On the line spanned by $\alpha^0$ in the full tree, choose a dual
vector $\alpha$ with smallest positive integer numerator
$m=m_d(\alpha)$. All dual vectors on this line in $G$ are integer
multiples of $\alpha$, by division with remainder at $d$. Fix
representing phases $\theta_u$ of $\alpha$ for the rest of the proof
and put
\[
          \xi_u=\sigma_u\theta_u,\qquad g=\gcd_u p_u,\qquad
          \delta=\mathsf{R}^{28}/\mathsf{P} .
\]
By \eqref{app:5} on the anchor, $g<\mathsf{C}$.

On $G$ it now suffices for rounding with error $\delta \kappa_f$ that
\begin{equation}
            g\mid \operatorname{alt}(e),\qquad
            \alpha\cdot \omega\equiv\sum_u\theta_u e_u\pmod1 .        \label{app:11}
\end{equation}
In fact, by \eqref{app:10} every dual vector to be tested in
\eqref{app:7} is $k\alpha$ for an integer $k$. Its representing
phases have the form $k\theta_u+\sigma_u\phi$ for a common phase
$\phi$ with $g\phi=0$. The extra term in the phase of the correction
is $\phi \operatorname{alt}(e)$, which vanishes by the divisibility condition.

The distinction between the tree and its suffix enters at this point. A vector on $F$ need not extend to a dual vector on $G$, so the minimality of $m$ on $G$ need not hold on $F$.
On $F$ a short vector need only be a rational multiple of the
restriction of $\alpha$. Since $\alpha^0$ is a nonzero integer
multiple of $\alpha$, \eqref{app:10} still gives
\begin{equation}
                 m\gamma=m_d(\gamma)\alpha|_F
                 \quad\text{if }\|\gamma\|_{\kappa}\le \mathsf{Q}/\mathsf{R}^{22}.
                                                               \label{app:12}
\end{equation}
We will account for the factor $m$ when choosing a correction on $F$.

\subsubsection{Bounding the normalized coordinates}\label{sec:app-normalized-coordinates}

Write $\lambda_f=\kappa_f\alpha_f$, so that choosing $\omega_f=t_f\kappa_f$ gives
$\alpha\cdot \omega=\sum_f t_f\lambda_f$. The absence of a homogeneous
solution limits both the total size of these coefficients and the
extent to which they can cancel. We claim that
\begin{equation}
             \sum_f|\lambda_f|<16,\qquad
             \sum_{\lambda_f<0}|\lambda_f|<1/(2\mathsf{R}).              \label{app:13}
\end{equation}

For each edge the term $t_f\lambda_f$ ranges over an interval of length $|\lambda_f|/16$, whatever its sign. The variables are independent, so the sum fills an interval whose length is the sum of these lengths.
Indeed, as the $t_f$ range independently over $[1/16,1/8]$, the
linear form takes all values in a closed interval of length
$\sum_f|\lambda_f|/16$. If the first bound failed, this interval
would contain an integer. At that value \eqref{app:11} holds with
$e=0$. Since $\delta<1/16$, rounding gives a nonzero homogeneous
solution with $0\le z_f\le \kappa_f/4$, a contradiction.

Let $S_+$ and $S_-$ denote the sums of the absolute values of the
positive and negative coefficients, respectively. Our choice of
orientation gives
\[
                   S_+\ge\lambda_d=m/r_d\ge 1/\mathsf{R} .
\]
If $S_-\ge1/(2\mathsf{R})$, put $a=\min(S_+,S_-)$ and $b=\max(S_+,S_-)$.
Take $t_f=1/8$ on the sign with sum $a$ and on the zero coordinates,
and $t_f=a/(8b)$ on the other sign, breaking a tie arbitrarily.
Then $\alpha\cdot \omega=0$. Since $a\ge1/(2\mathsf{R})$ and $b<16$, all ratios
$t_f$ lie in $[1/(256\mathsf{R}),1/8]$. Again $\delta<1/(256\mathsf{R})$, so rounding
gives the same contradiction. This proves \eqref{app:13}.

In the cancellation argument both signs contribute magnitude $a/8$, since $b\cdot a/(8b)=a/8$. The lower bound on each ratio leaves room to round down without making any edge amount negative.
For ${\mathcal H}=G$ or $F$ write $M_{\mathcal H}=\sum_{f\in {\mathcal H}}\lambda_f$. Because $F$
contains $d$, we have
\[
            m<16\mathsf{R},\qquad 1/(2\mathsf{R})\le M_F<16 .
\]
We will also use bounds on the variation of the alternating phases.
The distance between the phases at any two vertices is at most the
sum of $|\alpha_f|$ along the path joining them. By \eqref{app:2}
and \eqref{app:13},
\[
          \sum_{f\in G}|\alpha_f|<\frac{16\mathsf{R}}{\mathsf{P}^2},\qquad
          \sum_{i=1}^h|\alpha_i|<\frac{16}{\mathsf{R}^3\mathsf{V}}.
\]

\paragraph*{Turning a prescribed phase into an exchange.}
We record how to choose the real amounts when we want the linear
form to have a small positive value $\eta$. Take $({\mathcal H},\mathsf{M})=(G,\mathsf{P})$ or
$(F,\mathsf{Q})$, and let $64\le A\le \mathsf{R}$. Suppose
\[
            \frac1{2A}\le M_{\mathcal H}<16,\qquad
            \frac{100\mathsf{R}^{28}}{\mathsf{M}}\le\eta\le\frac1{64A}.
\]
Set $\omega_f=(\eta/M_{\mathcal H})\kappa_f$ on ${\mathcal H}$. Then $\alpha|_{\mathcal H}\cdot \omega=\eta$, and
the common ratio $\omega_f/\kappa_f$ is between $\eta/16$ and $1/32$.
Suppose a correction supported on ${\mathcal H}$ satisfies \eqref{app:7} for
these amounts and the finer rounding criterion on ${\mathcal H}$. The relative
error is at most $\mathsf{R}^{28}/\mathsf{M}\le\eta/100$. Hence \eqref{app:8} gives
\[
                       \eta \kappa_f/32\le z_f\le \kappa_f/4 .
\]
The lower estimate follows by subtracting at most $\eta/100$ from a ratio of at least $\eta/16$. The upper estimate leaves slack for all three incident edges at a vertex.
These positive amounts give an exchange provided that at each
affected vertex $u$ we can choose an incident edge $f_u$ in ${\mathcal H}$ with
\begin{equation}
                         b_u\le\eta \kappa_{f_u}/(10^4\mathsf{R}).            \label{app:14}
\end{equation}
The purpose of allowing a separate edge $f_u$ at each vertex is that a single sufficiently large incident amount covers the entire local cost. Indeed, $z_{f_u}\ge\eta\kappa_{f_u}/32\ge(10^4/32)\mathsf R b_u$.
The incident sum $S_u=\sum_{f\ni u}z_f$ satisfies
$8\mathsf{R} b_u\le S_u\le3p_uN_u/4$. The first inequality is automatic at
unaffected vertices. Since $|e_u|\le b_u$, we have
\[
        4\mathsf{R} b_u\le S_u-e_u\le (1+1/(8\mathsf{R}))S_u\le p_uN_u .
\]
By \eqref{app:8}, $h_u=(S_u-e_u)/p_u$ is an integer. Thus
\eqref{app:4} holds.

\subsubsection{Excluding a small multiple of a phase}\label{sec:app-phase}

We now use the two sequences at $v$ to rule out a range of small
distances from an integer. If a multiple of $\xi_v$ were in this
range, we could choose the sign of a correction to make the resulting
phase positive. We could then use enough entries to raise that phase
above the rounding error, while still keeping it small enough for the
calculation on $F$.

More precisely, we claim that there is no integer $r$ with
\begin{equation}
           1\le r\le \mathsf{R}\mathsf{W},\qquad
           1/(2\mathsf{Q})\le\|r\xi_v\|\le \mathsf{R}^{32}/\mathsf{P} .                  \label{app:15}
\end{equation}
Suppose there is such an $r$. Let $a$ be the representative of
$r\xi_v$ nearest zero and put $\tau=\operatorname{sgn}a$.
Write $g_F=\gcd_{u\in F}p_u$. By \eqref{app:5} at $d$, $g_F<\mathsf{R}$.

\paragraph*{Choosing the correction.}
We choose a subsequence of the sequence of sign $\tau$ whose sum
$E$ satisfies
\[
                 m g_F r\mid E,\qquad \mathsf{R}^{35}\le E/r\le \mathsf{R}^{36}\mathsf{X} .
\]
The factor $r$ lets us use the representative $a$. The factors
$m$ and $g_F$ account for the possible dual vectors and their
representations on $F$.

Put $K=m g_F r<16\mathsf{R}^2r$. Among any $K$ remaining entries, in their
given order, two of the $K+1$ prefix sums including the empty sum
agree modulo $K$. Select the intervening nonempty group and remove
only its entries. Repeat until the selected sum first reaches
$r\mathsf{R}^{35}$. Since the entries are positive integers, fewer than
$r\mathsf{R}^{35}$ entries have been selected before the last group. There
are enough remaining entries at each step, since
\[
          r\mathsf{R}^{35}+K\le r\mathsf{R}^{36}\le \mathsf{R}^{37}\mathsf{W}\le \mathsf{R}^{40}\mathsf{W} .
\]
Every entry is at most $\mathsf{X}$, so the union of the groups in the original
order gives the required subsequence.

Each selected group has sum divisible by $K$, so their union has the same property. The last group adds at most $K$ entries. Thus the selected sum is at most $(r\mathsf R^{35}+K)\mathsf X$, which gives the upper bound after division by $r$.
Take $e_v=\sigma_v\tau E$, $b_v=E$, with all other entries zero.
Set $\eta=(E/r)|a|$. From \eqref{app:15} and \eqref{app:1},
\[
       \frac{100\mathsf{R}^{28}}{\mathsf{Q}}<\frac{\mathsf{R}^{35}}{2\mathsf{Q}}\le\eta
                   \le\frac{\mathsf{R}^{68}\mathsf{X}}{\mathsf{P}}<\frac1{64\mathsf{R}}.
\]
We use Section~\ref{sec:app-normalized-coordinates} with ${\mathcal H}=F$,
$A=\mathsf{R}$ and $\omega_f=(\eta/M_F)\kappa_f$.

\paragraph*{Checking all representations on the suffix.}
We have set the target using $\alpha$, but the rounding test on $F$ quantifies over every short vector $\gamma$ and every choice of its phases. We check first that changing the representation has no effect, and then that the scalar multiple relating the two vectors is the right one.
Let $\gamma$ be any dual vector on $F$ of norm at most $\mathsf{Q}/\mathsf{R}^{22}$,
with representing phases $\theta_u^\gamma$ and alternating phases
$\xi_u^\gamma$. Write $m'=m_d(\gamma)$. By \eqref{app:12}, the
phases $m\xi_u^\gamma-m'\xi_u$ are constant on $F$, with denominator
dividing $g_F$. Multiplication by $E/m$, an integer divisible by
$g_F$, eliminates this common difference. Moreover $E/m$ is
divisible by $r$, so we may replace $r\xi_v$ by $a$ after factoring
out $r$. Consequently,
\[
 \begin{aligned}
   \theta_v^\gamma e_v
     &=\tau E\xi_v^\gamma
       \equiv \tau m'(E/m)\xi_v
       \equiv \tau m'\frac{E}{mr}\,a \pmod1,\\
   \tau m'\frac{E}{mr}\,a
     &=\frac{m'}{m}\eta
       =\frac{m'}{m}\,\alpha|_F\cdot \omega
       =\gamma\cdot \omega .
 \end{aligned}
\]
This proves \eqref{app:7} for every required representation.

Finally, $|a|\ge1/(2\mathsf{Q})$ gives
\[
        E\le2r\mathsf{Q}\eta\le\frac{\eta \mathsf{Q}^2}{10^4\mathsf{R}^2},
\]
where the last inequality follows from $r\le \mathsf{R}\mathsf{W}\le \mathsf{R}\mathsf{X}$ by \eqref{app:15} and \eqref{app:1} and
$\mathsf{Q}\ge \mathsf{P}\ge \mathsf{R}^{100}\mathsf{X}$. Every edge of $F$ has capacity at least
$\mathsf{Q}^2/\mathsf{R}$, so \eqref{app:14} holds at $v$. Rounding gives an exchange
on $F$, a contradiction. This proves the exclusion \eqref{app:15}.

\subsubsection{The anchor and the additional family}\label{sec:app-anchor}

We next use \eqref{app:15} to show that the coordinate at the anchor
is positive. This will show how large $M_G$ must be in terms of $\mathsf{C}$,
which can be much smaller than $\mathsf{R}$. We will also show that the
denominator at the vertex of minimum gain must be large.

\paragraph*{The anchor coordinate.}
If $m_j(\alpha)<0$, then $|\lambda_j|\ge1/r_j\ge1/\mathsf{C}$, contrary
to \eqref{app:13}. Suppose $m_j(\alpha)=0$. The alternating phases
at the two ends of $j$ agree at a phase $\zeta$ of denominator
$q<\mathsf{C}$, by \eqref{app:5}.

The terminal phase $\xi_{v_h}$ differs from $\zeta$. Otherwise the
propagation argument of Section~\ref{sec:app-short-vectors}, starting
at $v_h$, would give $\alpha_d=0$, whereas $m>0$. Here it applies
since $\|\alpha\|_{\kappa}<16<\mathsf{P}/\mathsf{R}^2$. Thus
$\|\xi_{v_h}-\zeta\|\ge1/(q\mathsf{V})$. The variation along the path is
less than $16/(\mathsf{R}^3\mathsf{V})<1/(2q\mathsf{V})$, so at a vertex of gain $\mathsf{Q}$ on that
path the phase also differs from $\zeta$. Its distance from $\zeta$
is therefore at least $1/(q\mathsf{Q})$. Applying the path bound once more,
and the full tree bound for the upper estimate, gives
\[
                    \frac1{2q\mathsf{Q}}\le\|\xi_v-\zeta\|
                                      <\frac{16\mathsf{R}}{\mathsf{P}^2}.
\]
To separate these two estimates, let $w$ be a path vertex with $p_w=\mathsf Q$. In passing from $w$ to $v$ we lose less than $1/(2q\mathsf V)\le1/(2q\mathsf Q)$ from the lower bound. For the upper bound we can go directly from the anchor to $v$ in the whole tree.
Since $q\zeta=0$ and $16q\mathsf{R}/\mathsf{P}^2<1/2$, multiplication by $q$ gives
\[
             \frac1{2\mathsf{Q}}\le\|q\xi_v\|
                       <\frac{16q\mathsf{R}}{\mathsf{P}^2}\le\frac{\mathsf{R}^{32}}{\mathsf{P}}.
\]
As $q<\mathsf{C}\le \mathsf{R}\mathsf{W}$, this contradicts \eqref{app:15}.

We have proved that $m_j(\alpha)>0$. Thus $\lambda_j\ge1/\mathsf{C}$,
so \eqref{app:13} gives $1/(2\mathsf{C})\le M_G<16$ and
$m_j(\alpha)=r_j\lambda_j<16\mathsf{C}$. In particular
$0<|\alpha_j|<1/2$. By \eqref{app:6} at the endpoint $o$ with
$p_o=\mathsf{P}$, and the variation bound on $G$, we obtain
\begin{equation}
     \|\xi_u-\xi_o\|<16\mathsf{R}/\mathsf{P}^2\quad(u\in G),\qquad
          \mathsf{P}/(16\mathsf{C})\le\operatorname{den}(\xi_o)\le \mathsf{P} .            \label{app:16}
\end{equation}

We can now exclude every available correction satisfying
\begin{equation}
 \begin{split}
   &g\mid \operatorname{alt}(e),\qquad
       100\delta\le\eta=\Big\{\sum_u\theta_u e_u\Big\}\le1/(64\mathsf{C}),\\
   &b_u\le\eta \kappa_{f_u}/(10^4\mathsf{R})
      \quad\text{for some edge $f_u$ incident to each affected $u$}.
 \end{split}                                                    \label{app:17}
\end{equation}
Indeed, choose $\omega_f=(\eta/M_G)\kappa_f$ on $G$. The first line of
\eqref{app:17} gives \eqref{app:11}, since $\alpha\cdot \omega=\eta$.
The second gives \eqref{app:14}. Section~\ref{sec:app-normalized-coordinates}
with ${\mathcal H}=G$ and $A=\mathsf{C}$ now gives an exchange. This completes the proof
of Lemma~\ref{claim:C}.
\end{proof}

We next compare many possible alternating sums at the anchor. Two sums will agree modulo $g$ and have nearby phases. The exclusion just proved will force these phases even closer.
We will use the following consequence of Lemma~\ref{claim:C} twice.

\begin{corollary}\label{cor:app-phase-difference}
Assume \textup{(S1)--(S6)} and suppose no available correction admits
an exchange. Take the phases and parameters of Lemma~\ref{claim:C}.
Suppose that more than $2100\mathsf{C}^2$ distinct
integers lie in an interval of length $\mathsf{J}\le \mathsf{X}$ and that for every
ordered difference $q$ of two of them an available correction
satisfies~\eqref{app:3}. Here $\mathsf{J}$ may exceed $\mathsf{W}$.
Then some such difference $q$ satisfies
\[
       1\le |q|\le \mathsf{J},\qquad g\mid q,\qquad
       1/\mathsf{P}\le\{q\xi_o\}\le10^4\delta .
\]
\end{corollary}
\begin{proof}
Classify an integer $a$ in this set by its residue modulo $g$ and
by the interval containing $\{a\xi_o\}$ in a partition of $[0,1)$
into $\lceil128\mathsf{C}\rceil$ equal half-open intervals. There are at most
$g\lceil128\mathsf{C}\rceil<2100\mathsf{C}^2$ classes. The fractional parts are all
distinct, since $\operatorname{den}(\xi_o)\ge \mathsf{P}/(16\mathsf{C})>\mathsf{X}\ge \mathsf{J}$
by \eqref{app:16} and \eqref{app:1}. Choose two integers from one
class, subtracting in the
order that gives a positive difference of their fractional parts.
Their integer difference $q$ then satisfies
\[
        1\le |q|\le \mathsf{J},\qquad g\mid q,\qquad
        1/\mathsf{P}\le\rho=\{q\xi_o\}<1/(128\mathsf{C}).
\]
The inequality $1/\mathsf{P}\le\rho$ follows from $\operatorname{den}(\xi_o)\le \mathsf{P}$.

In fact $\rho\le10^4\delta$. To see this, take the correction for
$q$ in \eqref{app:3}. Because $\operatorname{alt}(e)=q$, \eqref{app:16} gives
\[
   \Big\|\sum_u\theta_u e_u-q\xi_o\Big\|
       \le \sum_u|e_u|\,\|\xi_u-\xi_o\|
       <\frac{16\mathsf{R}\mathsf{X}}{\mathsf{P}^2}<\frac1{2\mathsf{P}}.
\]
The fractional part $\eta$ of the correction therefore lies between
$\rho-1/(2\mathsf{P})$ and $\rho+1/(2\mathsf{P})$, with no wrap around zero.
If $\rho>10^4\delta$, these bounds give
$100\delta\le\eta\le1/(64\mathsf{C})$. Moreover,
$b_u\le \mathsf{X}\le\eta \mathsf{P}^2/(10^4\mathsf{R}^2)$ at every vertex, so any incident
edge satisfies the cost bound in \eqref{app:17}. This contradicts
Lemma~\ref{claim:C}, proving the upper bound on $\rho$.
\end{proof}

The diameter bound $\mathsf{W}$ now becomes important. It makes the difference found at the anchor small enough to transfer to the vertex $v$ of the two sequences and to use the exclusion of small multiples there.
\begin{proof}[Proof of Lemma~\ref{claim:B}]
Suppose no exchange is possible. Apply Corollary~\ref{cor:app-phase-difference}
to the additional family with $\mathsf{J}=\mathsf{W}$. For the resulting
difference $q$, \eqref{app:16} gives
\[
              \|q\xi_v-q\xi_o\|\le |q|\|\xi_v-\xi_o\|
                                <16\mathsf{R}\mathsf{W}/\mathsf{P}^2<1/(2\mathsf{P}).
\]
Since $1/\mathsf{P}\le\{q\xi_o\}\le10^4\delta$, we obtain
\[
           1/(2\mathsf{Q})\le1/(2\mathsf{P})\le\|q\xi_v\|
                       \le10^4\delta+1/(2\mathsf{P})\le \mathsf{R}^{32}/\mathsf{P} .
\]
Thus $r=|q|\le \mathsf{W}$ satisfies \eqref{app:15}, contradicting
Lemma~\ref{claim:C}.
\end{proof}

\subsection{From the marked grid to an array of heights}\label{sec:app-heights}

\topic{Standing assumptions and goal.}
We construct arrays of heights, derive a descent inequality and prove
an ordering lemma for trees of visits. These results will be used under
the following assumptions.

Suppose that the grid of Definition~\ref{def:balanced-grid} has no
balanced exchange. Fix a sufficiently large integer $T$ and put
\[
                 B=2^T,\qquad \psi=1+\lceil\log_B n\rceil .
\]
We assume that there are at least $T^5+2$ rows and $B^{3000}$ columns.
We will prove that there is an absolute constant $K\ge1$ such that
every such grid without a balanced exchange satisfies $T^2\le K\psi$.
To see why this suffices for Lemma~\ref{lem:balanced-grid}, recall
that $\psi\le 2+(\log_2 n)/T$. The bound $T^2\le K\psi$ therefore gives
\[
     \log_2 n\ge T^3/K-2T\ge T^3/(2K)
     \qquad\text{for }T^2\ge4K.
\]
Thus, for $0<c<1/(2K)$ and sufficiently large $T$, the hypothesis
$\log_2 n\le cT^3$ rules out a grid without a balanced exchange.

It remains to prove the bound $T^2\le K\psi$. If $\psi>T^2$, it holds
immediately since $K\ge1$. We may therefore assume $\psi\le T^2$,
which implies $\log_2 n\le T^3$.

Keep the first $T^5+2$ rows and the first $B^{3000}$ columns. A balanced
exchange in this smaller grid would also work in the original grid.
We use the $T^5$ interior rows as the layers of an array. Its two
outermost layers need only supply heights. The two stocks on a layer
are its $\uparrow$ and $\downarrow$ tokens. A swap of an $\uparrow$
at $x$ and a $\downarrow$ at $y$ has signed gain $y-x$.

Interior rows and columns of the grid exclude the first and last in
their respective orders. An interior layer of the array must have both
neighbors in the array itself. Thus the first and last array layers
are interior grid rows but are excluded from the descent argument.

Our first task is to find many disjoint swaps on a row whose gains are
of comparable size. A wide interval on a neighboring row supplies
many tokens, but they may all point in the same direction. We shall
choose nested intervals so that several separated parts of the larger
interval supply both kinds of tokens. The logarithm of a gain available
many times will serve as the height of the corresponding array entry.

\subsubsection{Supplies at several scales}\label{sec:app-supplies}
We first measure how large a reversible gain can be obtained repeatedly in an interval. We then choose a nested sequence of intervals common to all layers and arrange for copies of the resulting swaps elsewhere in the grid.

\paragraph*{Intervals of columns.}
We will need copies of a sequence of swaps in several places, so that
we can later choose the order of the visits. Use $B^{10}$ consecutive
superblocks, each consisting of $B^5$ panels. In each panel place
$B^8$ initial intervals, keeping ten spare columns between consecutive
intervals throughout the construction and at the two ends of the grid.
Set
\[
              A_0=2^{200},\qquad \mathsf{G}_t=B^2(8A_0)^t .
\]
An initial interval has $\mathsf{G}_{12T}=B^{2438}$ gaps. The required number
of columns is at most $B^{23}(B^{2438}+11)+10<B^{3000}$.
An interval at level $t\ge1$ has $\mathsf{G}_t$ gaps. In its middle half choose
$A_0$ disjoint children of $\mathsf{G}_{t-1}$ gaps each, leaving twenty spare
columns around and between them. This is possible since the middle
half has $4A_0\mathsf{G}_{t-1}$ gaps. Continue down to level zero.
The three divisions serve different purposes. Superblocks separate visits, panels let us put primary swaps on either side of the corrections, and the intervals inside a panel let us use several disjoint copies of a correction.

\paragraph*{Measuring the size of an interval.}
On every row fix one packet in each open gap. For an interval
$I=[a,b]$ in this construction let $W_i(I)=c_{i,b}-c_{i,a}$. Two distinct gaps
in $I$ give a reversible gain on row $i$ by Lemma~\ref{lem:reversible}.
Let $P_i(I)$ be the largest power of two $P'$ for which there are
$\lfloor B^{1/4}\rfloor$ pairs of such gaps with gains in $(P'/2,P']$,
all gaps used by the pairs being distinct. In particular all the
packets in this collection are disjoint.
The width $W_i(I)$ measures the full distance between the extreme marks. The scale $P_i(I)$ measures a distance attainable many times with disjoint pairs. The following comparison explains why the latter can stand in for the former after we restrict attention to the middle of the interval.

Let $I_{\rm mid}$ be the middle half of $I$ extended by ten columns
at each end. Then $P_i(I)$ exists and
\[
                    W_i(I_{\rm mid})\le P_i(I)\le 2W_i(I).
\]
Indeed, pair each gap in the first eighth of $I$ with a different gap
in its last eighth. Each gain spans $I_{\rm mid}$, and there are at
least $B^2/8$ pairs. The gains lie in at most $1+\lceil\log n\rceil$
dyadic intervals $(P'/2,P']$. Since $\log n\le T^3$, one contains
enough pairs. The upper bound follows because no gain exceeds $W_i(I)$.
Every collection of pairs available in a child is also available in
its parent. Thus $P_i$ is nondecreasing under inclusion.

\paragraph*{Choosing nested intervals.}
Work in one initial interval. Starting with this interval at level
$12T$, choose one of the children uniformly at each step. Denote the
resulting interval at level $s$ by $I_s$. We need a choice with the
following two properties.

\begin{enumerate}
\item For each interior layer $i$ and each $s\ge1$, order the children
$J$ of $I_s$ in three ways, by decreasing values of
\[
       P_{i-1}(J),\qquad P_{i+1}(J),\qquad
                       \min_{h=i\pm1}P_h(J),
\]
breaking ties arbitrarily before the choice. Call $(i,s)$ bad if
$I_{s-1}$ is among the first four in any of these orders, and good
otherwise. Declare both outer layers of the array good at every level.
Along every sequence of layers moving at most one layer per level,
at most $T/4$ levels are bad.
For example, the sequence may stay on the same layer for several levels and then move to a neighbor. The bound applies to all such sequences at once.

\item Fix any interior layer $i$ and any power of two $Z$ between
$1$ and $2n$. Call a child $J$ qualifying if $P_{i-1}(J)$ and
$P_{i+1}(J)$ are both at least $Z$. At most $T/4$ levels have the
following property. The chosen child qualifies, but has fewer than
two qualifying siblings to its left or fewer than two to its right.
\end{enumerate}

The first requirement concerns ranks among siblings in three numerical orders. The second concerns positions in column order among siblings that pass a fixed threshold. We will use this distinction when we need swaps on both sides of a smaller interval.
Conditioned on the earlier choices in descending order, the probability
of a bad choice at a specified layer and level is at most $12/A_0$.
For the second property the corresponding bound is $4/A_0$, since
only the first two and last two qualifying children can cause a
failure. For a fixed sequence or a fixed test and a specified set of
levels, these conditional bounds multiply. There are at most
$T^5 3^{12T}$ sequences and $T^{O(1)}$ tests of the second kind.
Taking the union bound also over sets of levels gives a failure
probability at most
\[
              T^{O(1)}3^{12T}2^{12T}(12/A_0)^{T/4}<1 .
\]
For the exponent in this estimate, $\log_2(12/A_0)<-196$, so the last factor is at most $2^{-49T}$. The factors for the possible moves and the subsets of levels together are smaller than $2^{32T}$.
Fix a choice satisfying both properties.

\paragraph*{Skipping bad levels.}
We want each entry to use a good level and to contain the intervals
used one step earlier on its own layer and both neighboring layers.
Put $\ell_i(0)=0$. For $1\le t\le10T$ let $\ell_i(t)$ be the first
good level at $i$ strictly above
$\max_{|h-i|\le1}\ell_h(t-1)$, using only layers of the array.
Then
\[
                         \ell_i(t)\le t+T/4 .
\]
To see this, temporarily declare all levels above $12T$ good. Starting
at $(i,\ell_i(t))$, go back to a layer attaining the maximum in
the definition, staying at $i$ on all intermediate levels. Each
intermediate level is bad there. Repeat until time zero. The resulting
sequence moves by at most one layer per level and contains
$\ell_i(t)-t$ such bad levels. They all lie between $1$ and $12T$.
Restrict the sequence to these levels or extend it by stationary steps
as needed. The first property gives the bound, so no extra levels
were needed.

We distinguish the common time $t$ from the level $\ell_i(t)$ reached on a particular layer. For example, if the largest preceding level is $5$ and levels $6,7$ are bad at $i$ while $8$ is good, the next entry at $i$ uses level $8$.
For times $0,\ldots,10T$ define the heights and, for interior layers
at positive times, the smaller neighboring height by
\[
 u_i(t)=\log_B P_i(I_{\ell_i(t)}),\qquad
 \mu_i(t)=\min_{h=i\pm1}u_h(t-1)\quad(t\ge1).
\]
These quantities are nondecreasing in time and lie in $[0,\psi]$, since
$1\le P_i(I)\le2n$. All heights are multiples of $1/T$, since
$P_i(I)$ is a power of two and $B=2^T$.

\paragraph*{Obtaining swaps.}
Fix $s=\ell_i(t)$ with $t\ge1$ and $i$ interior. The chosen child
$I_{s-1}$ contains both neighbors' intervals for time $t-1$. Since
$(i,s)$ is good, at least four children $J$ satisfy
$P_h(J)\ge B^{\mu_i(t)}$ for both neighbors $h$. Choose four such
children and number them from left to right in column order.
For each of these children
$J=[a,b]$, the supply condition in Definition~\ref{def:balanced-grid}
gives at least
\[
            W_h(J)\ \ge\ P_h(J)/2\ \ge\ B^{\mu_i(t)}/2
\]
tokens pointing toward $h$ on row $i$ in $[a-1,b+1]$. The four
enlarged intervals are disjoint and contained in $(I_s)_{\rm mid}$.

Indeed, in the order by the smaller of the two neighboring scales, the first four children do at least as well as the chosen child. Each therefore meets the common lower bound for both neighbors. We can now use their left-to-right order to prescribe the direction of the swaps.
Take positive swaps from the second enlarged interval to the third,
using distinct $\uparrow$ tokens in the former and distinct
$\downarrow$ tokens in the latter. Keep a most frequent dyadic bin
$(U/2,U]$ of their gains. The gains are at most $P_i(I_s)$, itself a
power of two. Between the first and fourth enlarged intervals we
can take either sign of swaps. Each such swap spans the two inner
intervals, so for each sign we have a sequence of at least
$B^{\mu_i(t)}/2$ disjoint swaps with magnitudes in
\begin{equation}
                         [U/2,\ B^{u_i(t)}].                 \label{app:18}
\end{equation}
The two sequences are alternatives. We will also need a bound for
one specified neighbor $h$. Using the order by $P_h(J)$ alone gives
two strictly separated groups of tokens pointing toward $h$, each
of size at least $B^{u_h(t-1)}/2$, together in a span of width at most
$B^{u_i(t)}$.
The two signs in this construction use the same outer intervals in opposite ways. For a positive gain take an up token on the left, and for a negative gain take it on the right. In either case the other token comes from the opposite interval.

Thus the common threshold for both neighbors gives swaps of both signs,
whereas the order for one specified neighbor gives two groups of tokens
of the same type. In Section~\ref{sec:app-old-corrections} we use these
two groups to form two alternative swaps with a common token.

\paragraph*{The finite catalogue of types.}
Before selecting any representative, form all tuples of the following
three kinds. Each specifies a layer and numerical bounds that are powers
of two in $[1,2n]$. An interval \emph{offers} a tuple if its tokens on
the specified layer realize the indicated bounds. Record every tuple witnessed by the interval.
In particular, any smaller dyadic count is allowed for the same gain bin.
A \emph{primary type} specifies the layer $i$, a dyadic bin $(U/2,U]$ and
a power of two $N^0$ such that there are at least $N^0$ disjoint
positive swaps with gains in the bin. In the preceding construction
round the number in the most frequent bin down to a power of two.
This gives
\begin{equation}
                 U\le B^{u_i(t)},\qquad
                 N^0\ge \frac{B^{\mu_i(t)}}{4(1+\lceil\log n\rceil)} .
                                                               \label{app:19}
\end{equation}

In the count estimate, choosing a most frequent bin costs a factor of at most $1+\lceil\log n\rceil$. Rounding its count down to a power of two costs at most another factor of two.
For corrections we record two further kinds of types.
\begin{itemize}
\item \emph{Two signs.} On a specified layer we have a sequence of swaps of each sign,
disjoint within each sequence. Record a common upper bound on the
magnitudes and a guaranteed count for each sign. In particular, if each sign occurs at least
$B^a/2$ times, rounding the counts down to powers of two gives a
recorded count of at least $B^a/4$ for each sign.
\item \emph{Triples.} On a specified layer we have disjoint triples, each consisting
of two tokens of the same type and one of the opposite type. The
opposite token can be paired with either of the first two. Record
upper bounds on the individual magnitudes and on the absolute
difference of the signed gains, which must be nonzero. Record also
how many triples we can guarantee.
\end{itemize}
Use powers of two between $1$ and $2n$ for all bounds, rounding counts
down and upper bounds up. There are only $T^{O(1)}$ types, since
each records one of $T^5$ layers and a bounded number of powers of
two, and $\log n\le T^3$.

Record all offered types for each initial interval. This catalogue
does not depend on which interval or panel will be chosen.
Section~\ref{sec:app-old-corrections} constructs witnesses for types
already in the catalogue. The auxiliary parameters of that construction
are not fields of a type. Within
each panel discard from consideration all intervals offering some type
that occurs in fewer than $B^5$ intervals of that panel. This excludes
at most $T^{O(1)}B^5<B^8$ intervals. Choose one remaining interval
per panel. In each superblock examine the chosen intervals in panel
order. For every primary type exclude the first and last $B^2$ panels
offering it, or all such panels if there are too few. This excludes at
most $T^{O(1)}B^2<B^5$ panels. Choose one remaining panel.

The two exclusions have different purposes. The first supplies many intervals within a single panel for corrections. The second supplies primary swaps on both sides of that panel. Neither step requires the copies to have identical individual gains.
The array of the chosen interval in this panel is the
\emph{representative} of the superblock. Every correction type there
has copies in at least $B^5$ distinct intervals of its panel. Every
primary type there has copies in at least $B^2$ earlier panels and
at least $B^2$ later panels of the superblock. Copies agree on the
recorded bounds, though their actual gains may differ. Excluding a panel or interval from selection leaves its tokens
available for copies. We now have one representative per superblock.
Section~\ref{sec:app-ordering} will select one of them for the
trajectory arguments.

\subsubsection{Descent}\label{sec:app-descent}
We show that following a neighbor of minimum height backwards in time forces a drop of more than one every two steps. The intermediate height can be larger or smaller than either of the two heights being compared.

Starting at an interior layer at time $t$, move back one step to a
neighbor attaining the minimum in $\mu_i(t)$, breaking ties arbitrarily.
Iterate this rule to form a \emph{trajectory}. We use trajectories
that stay in the interior. Write $v_t$ for the layer visited at time
$t$, $a_t=u_{v_t}(t)$ for its height, and $U_t,N^0_t$ for the primary
parameters in \eqref{app:19}.

\begin{claim}\label{claim:descent}
Assume the grid and size conditions at the start of
Section~\ref{sec:app-heights}, including the absence of a balanced
exchange. In any representative take three consecutive visits at
times $t-2,t-1,t$ of a trajectory on interior layers, with primary
types chosen by the construction of Section~\ref{sec:app-supplies}
at positive times. Then
\begin{equation}
           U_t>B^{a_{t-2}+1},\qquad d_t:=a_t-a_{t-2}>1.       \label{app:20}
\end{equation}
\end{claim}
\begin{proof}
By the rule for choosing the preceding layer, the two supply exponents at times $t$ and $t-1$ are $a_{t-1}$ and $a_{t-2}$, respectively. This shift by one time step is the reason for comparing heights two steps apart.
Suppose $U_t\le B^{a_{t-2}+1}$. Repeat the two primary types at
$t,t-1$ in $B^2$ panels each, placing all copies on the larger row
index before the chosen panel and those on the smaller row index
after it. By \eqref{app:19} the resulting lists have lengths at least
$B^{a_{t-1}}$ and $B^{a_{t-2}+1}$, respectively, since
$4(1+\lceil\log n\rceil)\le B$. Each length is thus at least the
other list's gain bound. Lemma~\ref{lem:two-lists} gives nonempty
sublists of equal sum. Enclose the chosen swaps in one window on
each row. All gains are positive, so each profile is nondecreasing
from zero to its gain. The windows have a spare column between them
in the required order. Matching all units across this edge gives a
balanced exchange, a contradiction. Now $U_t\le B^{a_t}$ gives the
second assertion.
\end{proof}

For example, along the even times the sum $(a_2-a_0)+(a_4-a_2)+\cdots+(a_{2j}-a_{2j-2})$ reduces to $a_{2j}-a_0\le \psi$. The odd times give a second contribution of at most $\psi$.
Summing the increments $d_t$ separately on the two parities of time
gives $\sum_t d_t\le2\psi$. We will also use
\begin{equation}
 u_{v_t}(t-1)\ge u_{v_t}(t-2)\ge a_{t-2},\qquad
                         \mu_{v_t}(t)=a_{t-1}.                 \label{app:21}
\end{equation}
The first inequality is monotonicity in time. For the second,
$v_t$ was one of the neighbors available to $v_{t-1}$ when the
trajectory chose $v_{t-2}$.

\subsubsection{Building the primary gains}\label{sec:app-primary-gains}

We will assign the vertices of a tree to distinct superblocks, one
visit per vertex. Across every edge the larger row index must receive
the earlier superblock. Section~\ref{sec:app-ordering} will supply
this order. We first explain how to realize the data for the integer
exchange of Section~\ref{sec:app-integer-exchange} once the visits
are ordered.

At each visit take one copy of the primary type on each side of the
chosen panel, leaving the entire panel for corrections. Take $N^0$
swaps on each side and pair them term by term. Each pair of swaps
has gain in $(U,2U]$. Throughout the chosen panel at least a third
of this gain has already been earned and at least a third remains,
since the two individual gains differ by a factor of at most two.
The following grouping makes the primary gains equal while preserving
these two bounds.

Each single swap has gain at most $n$, since its positions lie in
$[0,n]$. Thus the sum of the two positive gains is an integer in
$[1,2n]$, as required in the following lemma.

\begin{lemma}\label{lem:app-equal-groups}
Given $N$ integers in $[1,2n]$, where $N$ is at least a sufficiently
large constant times $\log^2 n$, one can form
$\Omega(N/\log^2 n)$ disjoint nonempty groups of $O(\log n)$ terms
each, all with the same sum.
\end{lemma}
\begin{proof}
Draw indices independently and uniformly with replacement. Let $q_j$
be the largest probability of any sum of $j$ draws, with $q_0=1$.
Conditioning on the last draw shows that $q_j$ is nonincreasing.
Take $h=\lceil10\log(2n)\rceil$.
There are at most $4hn+1$ possible sums of $2h$ draws. Thus
$q_{2h}\ge1/(4hn+1)\ge2^{-h}$. Some positive even $j\le2h$ satisfies
$q_j\ge q_{j-2}/2$.

Otherwise repeated strict halving along the even indices would give $q_{2h}<2^{-h}q_0=2^{-h}$. Fix such a $j$. We next remove two kinds of overlap, first repetitions within a representation and then intersections between different representations.
Fix a sum of probability $q_j$. Among its $N^j q_j$ ordered
representations, the fraction with a repeated index is at most
\[
           \binom{j}{2}\frac{q_{j-2}}{Nq_j}<\frac12 .
\]
Indeed, fix the two equal positions and their common index, then
bound the probability for the remaining sum by $q_{j-2}$. Keep
representations with distinct indices. Each one selected rules out
at most $j^2N^{j-1}q_{j-1}$ representations sharing an index with it.
Greedy selection therefore yields at least
$Nq_j/(2j^2q_{j-1})\ge N/(4j^2)$ disjoint groups.
For the latter count there are $j$ choices of a shared index in the selected representation and $j$ choices for its position in the other one. The remaining $j-1$ draws have a prescribed sum, attained in at most $N^{j-1}q_{j-1}$ ways.
\end{proof}

All applications have $N^0\ge B$. Group the paired gains by
Lemma~\ref{lem:app-equal-groups}. Since $\log n\le T^3$, at each
visit $v$ this gives $N_v$ disjoint primary choices of a common gain
$p_v$ satisfying
\begin{equation}
               U\le p_v\le B^{1/10}U,\qquad
                     N_v\ge B^{-1/10}N^0 .                   \label{app:22}
\end{equation}
Each group adds at most $O(\log n)$ paired gains, and each pair contributes at most $2U$. Both this factor and the loss of a factor $O(\log^2 n)$ in the number of choices are absorbed by $B^{1/10}=2^{T/10}$ for large $T$.
We will require estimates that hold throughout the range in
\eqref{app:22}. For example, write $U_v,N_v^0$ and $U_w,N_w^0$ for
the recorded parameters at the endpoints of an edge $vw$. Throughout
these ranges the loss satisfies
\[
 r_{vw}=\max\!\left\{1,\frac{p_v}{N_w},\frac{p_w}{N_v}\right\}
 \le\max\!\left\{1,\ B^{1/5}\frac{U_v}{N_w^0},\,
                      B^{1/5}\frac{U_w}{N_v^0}\right\}.
\]
In particular, along a trajectory
\eqref{app:19}--\eqref{app:22} give
\begin{equation}
 B^{a_{t-2}-2}\le p_t\le B^{a_t+2},\qquad
 N_t\ge B^{a_{t-1}-2},\qquad r_{t-1,t}\le B^{d_t+4}.          \label{app:23}
\end{equation}
For the last inequality use
$r_{t-1,t}=\max(1,p_t/N_{t-1},p_{t-1}/N_t)$.
In the first ratio the numerator is at most $B^{a_t+2}$ and the denominator at least $B^{a_{t-2}-2}$. Subtracting exponents gives $d_t+4$. In the second ratio both bounds use $a_{t-1}$, so the exponent is at most four.
We use these estimates only when the indicated predecessors exist.

\paragraph*{From an integer exchange to a balanced exchange.}
Use the superblock as the window of its visit. At $v$, let $b_v$
bound the sum of the absolute gains of the swaps used for a signed
correction $e_v$ in the chosen panel. Both the prefix and the suffix
contributions of the correction have absolute value at most $b_v$,
because the profile of each individual swap is monotone. Suppose
\eqref{app:4} holds. Use $h_v$ of the primary choices. At every cut
in the panel both the prefix and the suffix have signed gain at least
\[
                      p_vh_v/3-b_v\ge0 .
\]
The suffix gain at a cut $s$ is $g_v-f_v(s)$. Its nonnegativity gives the upper bound on the profile, while the prefix gain gives the lower bound. This is why we reserved primary changes on both sides of the panel.
Before and after the panel only positive swaps contribute new steps.
Hence the profile lies throughout in $[0,g_v]$, where
$g_v=p_vh_v+e_v=\sum_{f\ni v}z_f$. The superblocks give disjoint
windows with the required spacing. Since $\sum_f z_f>0$,
Lemma~\ref{lem:visit-balance} gives a balanced exchange, contrary
to our assumption. Thus \eqref{app:4} is impossible for any ordered
realization of these choices and corrections.

\subsubsection{Using separated packet sizes}\label{sec:app-packet-sizes}

If several gains differ sufficiently in size, the largest one on
which two selections differ determines which total is larger. The
reversibility of the packet pairs then realizes either difference.
This supplies the additional family of corrections in
Lemma~\ref{claim:B}.

Let ${\bar u}$ now denote a height bound. Suppose $s_0\le2T$ entries on
layers of the tree have heights at most ${\bar u}$, separated pairwise by
at least one. Their times are arbitrary. We will obtain \eqref{app:3}
with
\[
 \mathsf{W}=B^{\lceil {\bar u}\rceil+1},\qquad \mathsf{X}\ge \mathsf{W},\qquad
 \mathsf{C}=B^k,\qquad s_0\ge10^4k,\qquad k\ge1 ,
\]
using $\mathsf{W}$ for the diameter parameter of Lemma~\ref{claim:B}.
Consider an ordered realization satisfying the weakened height
requirement of Claim~\ref{claim:app-ordering} below. Thus at least
$s_0/4$ distinct integers occur as
$\lfloor u\rfloor$ for heights $u$ available at the ordered visits
with $u\le\lceil {\bar u}\rceil$. The cutoff applies to the actual height
$u$, since we need $B^u\le B^{\lceil {\bar u}\rceil}$ in the cost estimate
below. Choose exactly $\lceil s_0/4\rceil$ distinct available integer
parts and, for each, a witnessing height $u\le\lceil {\bar u}\rceil$ at an
ordered visit. In increasing order of integer part retain the first,
third, fifth, and so on. We retain at least $s_0/8$ and at most
$s_0$ heights. Consecutive retained integer parts differ by at least two.

For example, if the retained integer parts include $h-2$ and $h$, a height with the first integer part is strictly below $h-1$. This unused unit of separation lets one gain from the larger bin outweigh all the smaller gains combined.
For each retained height choose $\lfloor B^{1/10}\rfloor$ pairs of
gaps witnessing its dyadic bin at its visit. Reserve both packets of
each pair. Each earlier choice rules out at most two candidates in
any one later collection on the same row, since that collection uses
distinct gaps. There are at most $s_0B^{1/10}$ earlier choices and
$2s_0B^{1/10}=o(B^{1/4})$, so the $\lfloor B^{1/4}\rfloor$ available
pairs suffice. This argument is independent of the packet sizes.

Order the chosen pairs in each bin arbitrarily and take any prefix,
possibly empty, in each bin. Choose the signs so that each pair
contributes positively to the alternating sum. A gain in a bin of
integer part $h$ exceeds $B^h/2$, whereas all gains chosen in lower
bins together are at most $s_0B^{1/10}B^{h-1}<B^h/2$. Comparing two
selections at the largest bin where their prefix lengths differ gives
distinct totals. Their number is at least
\[
               (1+\lfloor B^{1/10}\rfloor)^{s_0/8}
                      \ge B^{s_0/80}>2100\mathsf{C}^2 .
\]
Using prefixes matters here. Within a bin one prefix contains the other, so the unmatched gains in that bin all favor the same selection. With arbitrary subsets two large gains in the same bin could nearly cancel.
For an ordered difference cancel the common prefixes and apply
Lemma~\ref{lem:reversible} with the required sign to each remaining
pair. Either sign uses swaps of that sign alone, so the cost of the
pair equals its gain magnitude. Both the diameter of the totals and
the total cost of any difference are at most
$s_0B^{1/10}B^{\lceil {\bar u}\rceil}\le \mathsf{W}$. This proves \eqref{app:3}.

\subsubsection{Ordering the visits simultaneously}\label{sec:app-ordering}

The arguments that follow find a tree of visits within one
representative. Its visits can even use the same array entry several
times. To apply Lemma~\ref{lem:visit-balance}, we must realize the
visits in distinct superblocks in the required order. We show that
one representative suffices for all the subsequent arguments.

\paragraph*{The tests to be preserved.}
The trees will be a single edge, a path with a second path of two
edges attached at one vertex, or three paths sharing their initial
vertex. Each tree has $\mathsf{V}_{\mathrm{tree}}=O(T)$ vertices and a bounded number of
distinguished positions and intervals. Thus there are only $T^{O(1)}$
shapes. Fix a shape and the global numerical parameters of a test.
There will be a bounded number of such parameters, each taking
$T^{O(1)}$ values. For instance, every height is a multiple of $1/T$
in $[0,\psi]$.

\begin{definition}[Tests and their realizations]\label{def:tests}
Root the tree and call its $\mathsf{V}_{\mathrm{tree}}$ vertices \emph{positions}. For a
representative $\varrho$ let $\Gamma(\varrho)$ record its correction
types and, for each layer $i$, the set of available heights
\[
   \mathcal U_i(\varrho)=\{u_i(t):t=0,1,\ldots,10T\},
\]
where $u_i(t)$ is computed in the array of $\varrho$.
Each height is accompanied by the packet pairs in its defining bin.
A \emph{test} fixes the tree, the global parameters and the following data.
\begin{enumerate}
\item A predicate $\alpha_p(\tau,\Gamma(\varrho))$ at each position $p$
on a primary type $\tau$ offered there and the local data of its
representative.
\item A predicate $\beta_f(\tau,\tau')$ at each edge on the two
primary types, requiring in particular that their layers be adjacent.
Bounds involving grouped gains or counts must hold for every choice
in the ranges of~\eqref{app:22}.
\item Optionally, a joint height requirement $(s_0,{\bar u})$ with
$1\le s_0\le 2T$.
\end{enumerate}
A \emph{labeling} in $\varrho$ assigns to each position $p$ a primary
type $\tau_p$ offered by $\varrho$ so that all vertex and edge
predicates hold. Let $i_p$ be the layer specified by $\tau_p$.
If the test includes a joint requirement, the set
$\bigcup_p\mathcal U_{i_p}(\varrho)$ must contain $s_0$ heights
at most $\bar u$ separated pairwise by at least one.

An \emph{ordered realization} assigns distinct superblocks to the
positions and takes each type and its local data from the representative
of its assigned superblock. All predicates must hold. On every edge
the endpoint on the larger layer index has the earlier superblock.
For a joint requirement, at least $s_0/4$ distinct integer parts
$\lfloor u\rfloor$ must be witnessed by heights $u\le\lceil {\bar u}\rceil$
on the assigned layers in their own representatives. A height condition
at a single position can instead be imposed in $\alpha_p$ and is then
preserved in full.
\end{definition}

For example, if a layer is visited twice in the original labeling, the two positions are still distinct vertices of the tree. They receive different superblocks. Equality of their original layers alone gives no equality of their new gains.
Types, layers and heights may change between a labeling and a realization.
The new visits need not form a trajectory. Only the predicates and
the stated joint guarantee may be used to derive a contradiction.
Group the actual gains after ordering and recompute all minima.

\begin{claim}\label{claim:app-ordering}
Fix a test of Definition~\ref{def:tests} with $\mathsf{V}_{\mathrm{tree}}=O(T)$ positions on
the superblocks constructed in Section~\ref{sec:app-supplies}.
Write $S$ for the number of catalogue primary types times $2^{s_0}$,
setting $s_0=0$ in the absence of a joint requirement.
If the test has no ordered realization, at most
$4\mathsf{V}_{\mathrm{tree}}(\mathsf{V}_{\mathrm{tree}}+1)S\le T^{O(1)}B^2$ representatives admit a labeling.
In particular this applies on a grid without a balanced exchange if
every ordered realization gives such an exchange using only the
specified predicates and the weakened joint guarantee.
\end{claim}
\begin{proof}
Choose one such labeling in each representative admitting one. If
there is a joint height requirement, color the possible integer parts
of heights independently and uniformly with $s_0$ colors. Each
labeling has $s_0$ selected heights with distinct integer parts.
The expected number of colors missed by these heights is
$s_0(1-1/s_0)^{s_0}\le s_0/e$. By Markov's inequality the probability
of missing more than $3s_0/4$ colors is at most $4/(3e)<1/2$.
Fix a coloring for which at least half the labelings retain at least
$s_0/4$ colors. In the absence of this requirement keep all labelings
and use the empty color set.

The coloring is shared by all representatives. Distinct colors will therefore certify distinct integer parts even when we assemble the visits from different superblocks.
At each position a state consists of a
primary type and a set of colors to be supplied in its subtree.
The number of states at each position is at most
$S\le T^{O(1)}2^{s_0}\le T^{O(1)}B^2$. Determine the candidate
superblocks for every state from
the leaves up. A candidate must offer the specified type and pass
the test at the vertex. In addition, there must exist a joint
choice of child states satisfying the following conditions. Each must
pass the corresponding edge test and have at least $\mathsf{V}_{\mathrm{tree}}+1$ candidate
superblocks on the required side of the present superblock.
When there is a joint requirement, the child color sets, together with the colors of $\lfloor u\rfloor$
for heights $u\le\lceil {\bar u}\rceil$ available on the present layer,
must cover the specified set. The only height information passed up the tree is the set of colors.
For each position and state flag the first and
last $\mathsf{V}_{\mathrm{tree}}+1$ candidate superblocks, flagging all if there are too few.

We use the candidate sets twice. First we show, from the leaves upwards, that one unflagged labeling supplies a candidate at every position. Then we choose actual superblocks from the root downwards, respecting the order of every edge.
Suppose a retained labeling lies in a superblock that is never
flagged. Give each vertex its type in that labeling and the set of
colors supplied by the selected heights in its subtree, assigning
each selected height to a vertex on its layer. By induction from the
leaves this same superblock is a candidate at every vertex for the
assigned state. Indeed, at a child it is a candidate and unflagged,
so at least $\mathsf{V}_{\mathrm{tree}}+1$ candidates for the child's state lie on either
side. This proves the induction step.

For each candidate we use the child states witnessing its candidacy. The child types can therefore change as we go down the tree, but each chosen edge still passes its prescribed test.
Starting with the root candidate, realize the tree from the top
down. Each child has at least $\mathsf{V}_{\mathrm{tree}}+1$ choices on the required side,
so a superblock different from all previously used ones can always
be chosen. The color sets ensure that at least $s_0/4$ distinct
integer parts remain when the joint height condition is present.

Different children may have overlapping sets of candidates. This causes no difficulty because at most $\mathsf{V}_{\mathrm{tree}}-1$ superblocks have been used before any choice, while each child has at least $\mathsf{V}_{\mathrm{tree}}+1$ alternatives on the required side.
At most $2\mathsf{V}_{\mathrm{tree}}(\mathsf{V}_{\mathrm{tree}}+1)S$ superblocks are flagged, and we retained at
least half the labelings. Thus if more than $4\mathsf{V}_{\mathrm{tree}}(\mathsf{V}_{\mathrm{tree}}+1)S$
representatives admit a labeling satisfying the original tests,
some retained labeling lies in an unflagged superblock. The
construction above then gives an ordered realization with at
least $s_0/4$ distinct integer parts when the joint height
condition is present. This contradicts the absence of an ordered
realization. Hence at most $4\mathsf{V}_{\mathrm{tree}}(\mathsf{V}_{\mathrm{tree}}+1)S\le T^{O(1)}B^2$
representatives admit such a labeling.
\end{proof}

We take the union only over the six types of tests in
Table~\ref{tab:tests}, their tree shapes, their distinguished positions
and the permitted values of the global parameters. These choices
determine all the vertex and edge predicates. Summing over them
excludes at most $T^{O(1)}B^2<B^{10}$ superblocks. We may therefore
work in one representative avoiding all the tests proved impossible
below. In each application we must verify the contradiction using
only the information preserved by the tests. The original trajectory
need not survive, and the estimates for the grouped gains and counts
must hold throughout \eqref{app:22}.

Table~\ref{tab:tests} lists the six applications. Fix the tree shape
and all distinguished positions in each row of the table. Every
edge requires adjacent layers. The two cases involving a high path use the gain,
count and loss tests in Section~\ref{sec:app-configurations}, including
$N_t^0\ge U_{t-1}/B$ at successive visits. The three branched trees
use the common root, anchor and parent--child tests of
Section~\ref{sec:app-trees}. At their second terminal the listed
count is per sign, with magnitudes at most $Y$.

\begin{table}[htbp]
\centering\small
\caption{Data fixed before ordering and conditions used after ordering.}
\label{tab:tests}
\begin{tabular}{@{}>{\raggedright\arraybackslash}p{.26\linewidth}>{\raggedright\arraybackslash}p{.25\linewidth}>{\raggedright\arraybackslash}p{.42\linewidth}@{}}
\toprule
Application and tree & Parameters & Required tests in addition to the common ones\\
\midrule
Lemma~\ref{claim:D}, one edge
& $s_0,\nu,\lceil\bar u\rceil,\lceil y\rceil$
& Both raw counts at least $B$, both $U\ge\mathsf{R}^{100}\mathsf{X}$,
loss at most $\mathsf{R}$. At one endpoint require both signs and all $s_0$ separated heights up to $\lceil\bar u\rceil$.\\[4pt]
Section~\ref{sec:app-configurations}, Case 1.
High path with anchor, $d$ last
& $A,M,m,\bar u,y,z,k_j,\rho$
& Sign sequences on the suffix. Joint height test with $s_0=\lfloor m/4\rfloor$ and cutoff $\bar u$.\\[4pt]
Section~\ref{sec:app-configurations}, Case 2.
High path with anchor, $d$ on suffix
& Same parameters, plus $E,\mathsf{H}_0$ and position $w_0$
& As in Case 1, with the extra bounds at $w_0$, the last visit and throughout the suffix that imply $\kappa_f\ge\mathsf{Q}\mathsf{V}$.\\
\midrule
One vertex, three branches & $P_0,Y$ & Count at least $Y/B^2$. Third terminal unused for corrections.\\[4pt]
Two vertices, three branches & $P_0,X,Y$ & Count at least $X/B^2$. At least $Y/B^2$ triples at $v$, magnitudes at most $U_v$, absolute differences in $[1,X]$.\\[4pt]
Packets, three branches & $P_0,Y,Z$ & Count at least $Z/B^2$. At the third terminal, $\lfloor T/30\rfloor$ separated heights at most $\log_B Z$.\\
\bottomrule
\end{tabular}
\end{table}

\subsection{Two bounds on the layers visited by trajectories}\label{sec:app-trajectories}

\topic{Standing assumptions and goal.}
Retain the grid and size assumptions of Section~\ref{sec:app-heights},
including $\psi\le T^2$. Assume that the grid admits
no balanced exchange, and work in the representative selected in
Section~\ref{sec:app-ordering}.
A trajectory can return to the same row many times. Each return at a
greater height makes the earlier, smaller gains available as corrections
on that row. We use this observation twice. First we bound the
concentration of visits of one trajectory on a few rows. Then we bound
the number of its visits whose rows a second, higher trajectory can reach.

\subsubsection{Low visits and their second moment}\label{sec:app-marks}
We will count visits in a height interval by row. Bounding the sum of the squares of these counts will control how many visits can be concentrated on a prescribed set of rows.

The increase in \eqref{app:20} compares visits two steps apart.
Consequently we consider a portion of a trajectory consisting of at most
$T$ consecutive pairs of visits. Read the visits in increasing order of
time, starting at any time, and pair the first two, the next two, and so
on. In each pair choose a visit of minimum height, breaking ties arbitrarily.
We call it the \emph{low visit} of the pair. For pair $j$,
denote its time by $\tau_j$, its row by $w_j$, and its height by
$b_j=a_{\tau_j}$.

For example, if consecutive pairs have heights $(4,8)$ and $(11,10)$, the smaller entry changes position. To compare the minima we first compare entries in corresponding positions.
Each visit in pair $j$ exceeds the corresponding visit in pair $j-1$
in height by more than one. Also, the visit immediately before the low visit belongs
either to pair $j-1$ or to pair $j$. Thus \eqref{app:20}
and \eqref{app:21} give, whenever the preceding pair exists,
\begin{equation}
   b_j>b_{j-1}+1,\qquad
   \mu_{w_j}(\tau_j)=a_{\tau_j-1}\ge b_{j-1}.
   \label{app:24}
\end{equation}
The first inequality separates the available packet heights. The second
guarantees a supply of corrections of each sign
at the low visit.

If a row contains $m$ low visits in a short interval of heights, we can use
the first quarter of them for packets and a middle low visit for the two
signs. At a late low visit we can then apply Lemma~\ref{claim:B} to just
one edge, unless the last increase in height is large. We show that
these increases account for a total length of order $m^2$.

\begin{lemma}\label{claim:D}
Select any subset of the low visits whose heights belong to an interval of
length ${\mathcal W}$. Let $m_i$ be the number selected on row $i$. For an
absolute constant $K_1$,
\begin{equation}
                    \sum_i m_i^2\le K_1(1+{\mathcal W}).
                    \label{app:25}
\end{equation}
\end{lemma}

\begin{proof}
We charge each row with many selected visits a collection of disjoint intervals on the height axis. There will be order $m$ intervals of length at least a constant times $m$ on a row with $m$ selected visits.
Set $m_0=10^9$. Fix a row with $m\ge m_0$ selected low visits, of
indices $j_1<\cdots<j_m$. Fix $j=j_v$ with $v>3m/4$, and consider
the edge from time $\tau_j-1$ to time $\tau_j$. Write
\[
                    \nu=100+\lceil b_j-b_{j-1}\rceil .
\]
Here $v$ is a rank among the selected visits on one row, whereas $j$ is a pair index in the whole trajectory. In particular, $j-1$ need not be the index of a selected visit or even of a visit to this row.
The visits at times $\tau_j-2$ and $\tau_j-3$ have heights at least
$b_{j-1}$ and $b_{j-2}$, respectively. Since $j\ge v>3m/4$,
\eqref{app:24} gives $b_{j-2}\ge j-3>3m/4-3$. Thus by \eqref{app:19},
\eqref{app:20} and \eqref{app:23}, both raw counts $N^0$ exceed $B$,
the loss on the edge is at most $B^\nu$, and both grouped gains are at
least $B^{b_{j-2}-2}$.

For the loss estimate, the increment $d_{\tau_j}$ is at most $b_j-b_{j-1}$ because the visit two steps earlier belongs to pair $j-1$. The additive constant in $\nu$ absorbs the extra four in the loss exponent.
\paragraph*{Using the earlier low visits.}
Suppose that $\nu\le m/10^6$. Put
\[
 \begin{aligned}
   s_0&=\lfloor m/4\rfloor, & j^*&=j_{\lfloor m/2\rfloor},&
   {\bar u}&=b_{j_{s_0}}, & y&=b_{j^*},\\
   \mathsf{W}&=B^{\lceil {\bar u}\rceil+1}, & \mathsf{X}&=B^{\lceil y\rceil},&
   \mathsf{C}&=\mathsf{R}=B^\nu .
 \end{aligned}
\]
Here ${\bar u}$ is a height bound, as in Section~\ref{sec:app-packet-sizes}.
By the separation in \eqref{app:24},
\[
             b_{j-2}-y\ge m/4-3,\qquad
             b_{j^*-1}-{\bar u}\ge m/4-3.
\]
Each gap counts increments of more than one. For instance, there are at least $v-\lfloor m/2\rfloor$ steps from $j^*$ to $j$ in the full sequence of pairs. Moving back two indices still leaves at least $m/4-3$ steps.
The first gap, together with \eqref{app:20}, makes both raw gain
bounds $U$ at least $\mathsf{R}^{100}\mathsf{X}$. In particular the smaller grouped
gain $\mathsf{P}$ is at least $\mathsf{R}^{100}\mathsf{X}$. The second gap gives $\mathsf{X}\ge \mathsf{W}$.
Moreover, at the low visit of height $y$, \eqref{app:18} and
\eqref{app:24} give two sequences, one of each sign, of magnitudes at
most $\mathsf{X}$ and recorded counts of at least
\[
                       B^{b_{j^*-1}}/4\ge \mathsf{R}^{40}\mathsf{W} .
\]
Indeed, $b_{j^*-1}-\bar u\ge m/4-3$ and $\nu\le m/10^6$ give
$b_{j^*-1}\ge\lceil\bar u\rceil+1+40\nu+\log_B 4$,
allowing for the rounding of the counts.
All these corrections are on the row of the endpoint at time $\tau_j$ of our
edge. The first $s_0$ selected low visits on that row also supply $s_0$
separated heights at most ${\bar u}$, with $s_0\ge 10^4 \nu$.

The early, middle and late visits serve different purposes on this single row. They provide the packet heights, the two sign sequences and the large primary gain, respectively. Only the last visit and its immediate predecessor are vertices of the test tree.
\paragraph*{Applying the ordering argument.}
We specify the tests of Section~\ref{sec:app-ordering} to ensure that the
estimates survive when the two visits are placed in different
superblocks. Fix $s_0,\nu,\lceil {\bar u}\rceil,\lceil y\rceil$. Require
neighboring rows, both $N^0\ge B$, both $U\ge \mathsf{R}^{100}\mathsf{X}$, and loss at
most $\mathsf{R}$ throughout the ranges in \eqref{app:22}. At the position corresponding to the low visit,
require the two sign sequences with the stated bounds and
$s_0$ heights separated pairwise by at least one and bounded above by
$\lceil {\bar u}\rceil$. The height requirement is a test at a single vertex
in Section~\ref{sec:app-ordering}, so it is preserved in full.
These are tests at individual vertices and on one edge, with only
$T^{O(1)}$ choices of the fixed parameters. The two visits therefore label this test.

In any ordered realization, the heights at that endpoint supply the witnesses for
Section~\ref{sec:app-packet-sizes}, which gives \eqref{app:3} with
diameter $\mathsf{W}$. Use the same edge as the entire path, the distinguished
edge, and the anchor in Lemma~\ref{claim:B}. Its loss bound gives
\eqref{app:2}. Here and below the number of edges plus the largest
binary logarithm of a grouped gain is $O(T+T^3)<\mathsf{R}$, since every tree
used has $O(T)$ vertices, $U\le 2n$ and \eqref{app:22} holds.
Thus \eqref{app:1} holds.
Lemma~\ref{claim:B} gives \eqref{app:4}, which by
Section~\ref{sec:app-primary-gains} and Lemma~\ref{lem:visit-balance}
would give a balanced exchange. By Claim~\ref{claim:app-ordering},
the choice of the representative
therefore excludes $\nu\le m/10^6$.

\paragraph*{Adding the height increases.}
Since $m\ge m_0$ and $\nu\le101+b_j-b_{j-1}$, each of the at least $m/4$ indices
$j=j_v$ with $v>3m/4$ now satisfies
\[
                     b_j-b_{j-1}\ge m/(2\cdot 10^6).
\]
Thus the charge to this row is at least $(m/4)\cdot m/(2\cdot10^6)=m^2/(8\cdot10^6)$. We next check that the same length cannot be charged twice.
The interval $(b_{j-1},b_j]$ lies in the given height interval, since
an earlier selected low visit on this row precedes $j$. All the intervals
so obtained, even on different rows, are disjoint. Indeed, the pair
minima increase and each pair has just one low visit. Summing their lengths
bounds the contribution to $\sum_i m_i^2$ from these rows by
$8\cdot10^6 {\mathcal W}$. For the remaining rows use $m_i^2\le m_0m_i$.
There are at most $1+{\mathcal W}$ selected low visits by \eqref{app:24}, so
$K_1=m_0+8\cdot10^6$ suffices.
\end{proof}

By Cauchy--Schwarz, any $w$ rows together contain at most
$\sqrt{K_1 w(1+{\mathcal W})}$ low visits in a height interval of length ${\mathcal W}$.
Indeed, the square of the sum over these rows is at most $w$ times the sum of their squared counts. This is the form of the estimate used below.

\subsubsection{Low visits on rows reached by a higher trajectory}\label{sec:app-higher-trajectory}

Suppose now that a second trajectory visits a row carrying a low visit of
the first. We can use the corrections available at the low visit together
with the primary gains of the second trajectory. This allows us to
count the low visits reached by the second trajectory even when it visits
many different rows.

\begin{lemma}\label{claim:E}
Consider two portions of trajectories, each divided into at most $T$
complete pairs as above. Suppose that the first portion has all its
pair minima at most $M$ and the second has all its pair minima at
least $M+T$. Then at most $O(\sqrt \psi)$ low visits of the first portion
lie on rows visited in the second portion.
\end{lemma}

\begin{proof}
We may assume the first portion is nonempty and take $M$ to be its
largest pair minimum. Assign each low visit counted in the lemma to one pair
of the second portion visiting its row. Let $b_j$ and $b'_i$ denote
the minima of the first and second portions, respectively. A single
pair of the second portion may receive several assignments.
Choose just one receiving pair even if the second trajectory returns to the same row many times. The number of assignments is then exactly the number of low visits we wish to bound.

\paragraph*{Grouping the higher pairs by height.}
Partition the second portion into bands
\[
                        A\le b'_i<1.5A
\]
for powers $A$ of $1.5$. We shall bound the number of assignments in
each band by $O(\sqrt A)$. The desired bound will follow by summing a
geometric series, since $A\le \psi$.

Fix a nonempty band. Its indices form an interval $[l,h]$ by
\eqref{app:24}. In this proof write $\mathsf{H}=\max(A,M+T)$.
Both visits of every pair in the band have height at least $\mathsf{H}$.
The upper bound $1.5A$ applies only to the pair minimum. Thus
\[
          \mathsf{H}\le b'_i<1.5A,\qquad M<1.5A,\qquad A\ge 2T/3.
\]
Omit the first four pairs and the last pair of the band to leave room
for the neighboring visits used below. Together they visit at most ten
rows. By \eqref{app:25} applied to heights in $[0,M]$, they receive
only $O(\sqrt A)$ assignments. Omit also the first two low visits of the
first portion. We call each remaining pair of the band a \emph{site}.

A site is a pair of visits on the higher trajectory. We call it occupied if it receives at least one assignment. Since the two visits lie on adjacent rows, all low visits assigned to one site lie on at most two rows.
We will need an edge of small loss in each trajectory. For a low visit $j$
of the first portion we use the edge ending at that low visit. For site $i$
we use the edge ending at the low visit of the \emph{next} pair.
By \eqref{app:23}, the following two quantities bound the respective
base-$B$ logarithms of the losses.
\begin{equation}
             k_j=100+\lceil b_j-b_{j-2}\rceil,\qquad
             c_i=100+\lceil b'_{i+1}-b'_i\rceil .
             \label{app:26}
\end{equation}
Here $c_i$ denotes the cost of site $i$.
The sum of the $k_j$ over assigned low visits in this band is $O(A)$.
Indeed, the differences telescope separately on the two parities,
and the number of low visits is at most $1+M$ by \eqref{app:24}.
To see the telescoping explicitly, first include all indices $j\ge3$ of the first portion. The sum of $b_j-b_{j-2}$ leaves only the last two heights minus the first two and is at most $2M$. Restricting to assigned indices can only decrease this sum.

\subsubsection{Two impossible configurations}\label{sec:app-configurations}

We first show how a sufficiently large collection of assignments gives
a balanced exchange when both costs are small. The proof is easiest
when the last occupied site has small cost. If a cheaper site occurs
earlier, we will need an additional bound on the gains along the
remaining part of the higher trajectory.

The two orders used here are independent. We take quartiles in order of the lower trajectory, whereas the last occupied site is determined by the order of the higher trajectory.
Take $m$ assignments in the band, listed in order of the low visits of the
first portion. Write $Y_t$ for the height of the $t$th such low visit, and
put
\[
 \begin{aligned}
 {\bar u}&=Y_{\lfloor m/4\rfloor},&
 y&=Y_{\lfloor m/2\rfloor},&
 z&=Y_{\lfloor 3m/4\rfloor},&
 J&=\min(y-{\bar u},z-y).
 \end{aligned}
\]
Let $i_*$ be the largest index of a site receiving a chosen assignment.
To illustrate the two orders, suppose that eight low visits, listed in
the order of the first trajectory, are assigned to sites
$8,5,9,5,7,8,6,7$, respectively. The fourth visit, of height $y$,
is assigned to site $5$, where we will obtain the two signs. The sixth
visit, of height $z$, is assigned to site $8$. The edge ending at this
visit on the first trajectory will serve as the anchor. Yet $i_*=9$,
the site receiving the third assignment. This example illustrates
only the indexing.

For the argument below assume that $m\ge m_1=10^{12}$ and every chosen low visit satisfies
$k_j\le 10^{-12}m$. By \eqref{app:24}, $J\ge m/5$. We claim
that each of the following two cases is impossible.

\begin{enumerate}\setlength{\itemsep}{3pt}
\item The cost of the last such site satisfies $c_{i_*}\le 10^{-7}J$.
\item For some power $E\ge 10^4$ of $1.1$, every chosen site satisfies
 \begin{equation}
             E\le b'_{i+1}-b'_{l+1}<1.1E .
             \label{app:27}
 \end{equation}
 Let $i_0$ be the first site satisfying \eqref{app:27}, including
 sites with no assignments. All chosen sites have index at least
 $i_0+3$, and at least one chosen site $i_d$ satisfies
 $c_{i_d}\le 10^{-7}J$.
\end{enumerate}

The construction uses three of the height ranges just defined. Heights up to $\bar u$ provide many different packet gains, the height $y$ supplies corrections of both signs, and the height $z$ supplies the anchor at a larger scale.
\paragraph*{The path and its anchor.}
In Case 1 set $i_d=i_*$. In both cases take as the distinguished path
of Lemma~\ref{claim:B} all visits of the second trajectory from the
first visit of pair $l+1$ through the low visit of pair $i_*+1$,
in increasing time. Call it the high path. Its distinguished edge $d$
ends at the low visit of pair $i_d+1$.

In Case 1 let the suffix $F$ begin at the second visit of pair $l+1$.
Here $d$ is the last edge. In Case 2 let $F$ begin at the first visit
of pair $i_0+2$. In both cases $F$ contains $d$ and both visits of
every chosen site. Also every vertex of $F$, including its first
vertex, has a predecessor on the high path.

In particular, $d$ belongs to the high path. The anchor, which we now construct from the first trajectory, will be a different edge. The two edges need not be on the same pair of rows.
Let $j$ be the index of the first trajectory's low visit of height $z$.
Use the edge ending at that low visit as the anchor. Let $v$ be
its endpoint at height $z$ and let $w$ be a visit of its assigned
site on the same row as $v$. Join $v$ to a neighbor of $w$ on the
high path. This joins adjacent rows, since each trajectory step changes
the row by one. Only the chosen neighbor gains an edge on the high
path, so its degree becomes at most three. The two anchor vertices
lie off the high path.

We attach $v$ to a neighbor of $w$ because $v$ and $w$ themselves are on the same row. The attachment gives a branch of two edges, consisting of the new edge and the anchor.
The first $\lfloor m/4\rfloor$ chosen low visits supply separated packet
heights up to ${\bar u}$ on the rows of their assigned sites. At the site
assigned the low visit of height $y$, use the visit on that low visit's row for
the two correction sequences of opposite signs. This visit lies on $F$.

\paragraph*{Bounds needed for the integer exchange.}
Set
\[
 \begin{aligned}
 \rho&=200+\max(k_j,c_{i_d}), & \mathsf{R}&=B^\rho, & \mathsf{C}&=B^{k_j},\\
 \mathsf{W}&=B^{\lceil {\bar u}\rceil+1}, & \mathsf{X}&=B^{\lceil y\rceil}.
 \end{aligned}
\]
Since $m\ge m_1$, we have $\rho\le 200+\max(10^{-12}m,10^{-7}J)
\le 10^{-5}J$ by
$J\ge m/5$. We verify the hypotheses of Lemma~\ref{claim:B} with
diameter bound $\mathsf{W}$. All bounds on grouped gains and counts below
hold throughout the ranges in \eqref{app:22}.

\paragraph*{The minimum gain and the two edges off the path.}
By \eqref{app:23} and \eqref{app:26}, the anchor has loss at most $\mathsf{C}$,
both its gains are at least $B^{z-k_j-2}$, and its gain at the low visit is at
most $B^{z+2}$. Indeed, the heights two and three steps before that
low visit are at least $b_{j-2}\ge z-k_j$. Similarly the loss of $d$ is
at most $\mathsf{R}$. The two predecessors needed at every visit on the high
path lie in the band $[l,h]$. Hence all gains and counts on this
path are at least $B^{\mathsf{H}-2}$ by \eqref{app:23}. The raw counts on
the path and the anchor exceed $B$ by \eqref{app:19}, since
$\mathsf{H}\ge M+T$ and $z-k_j\ge y+J-k_j$.

To locate the minimum it suffices to compare one endpoint of the anchor with every high vertex. The designated endpoint has gain at most $B^{z+2}$, while every high gain is at least $B^{z+T-2}$.
Since $\mathsf{H}\ge M+T\ge z+T$, the minimum gain $\mathsf{P}$ in the tree is attained
on the anchor. Moreover,
\[
       \mathsf{P}\ge B^{z-k_j-2}\ge \mathsf{R}^{100} \mathsf{X},\qquad \mathsf{X}\ge \mathsf{W} ,
\]
using $z-y\ge J$, $y-{\bar u}\ge J$ and $\rho\le10^{-5}J$. Thus
\eqref{app:1} holds. For the attachment edge let $v$ be the designated
anchor vertex and $u$ its high neighbor. We have $p_u,N_u\ge p_v$
and $N_v\ge \mathsf{P}/\mathsf{C}$ by the loss bound on the anchor. Hence each of
$p_up_v,p_uN_u,p_vN_v$ is at least $\mathsf{P}p_v/\mathsf{R}$. On the anchor itself
the required off-path bound in \eqref{app:2} follows directly from
its loss bound.

\paragraph*{Capacities along the high path.}
Write $\mathsf{Q}$ for the smallest gain on this path and $\mathsf{V}$ for the gain at
its last visit. The last visit is a low visit, so $\mathsf{V}\le B^{1.5A+2}$.
Each capacity is at least $B^{2\mathsf{H}-4}\ge \mathsf{R}^3\mathsf{V}$, since
$2\mathsf{H}-1.5A\ge A/2$ and $\rho\le 10^{-5}J\le 1.5\cdot10^{-5}A$.

The preceding estimate controls the capacity in terms of the last gain $\mathsf V$. We also need a bound involving the gain immediately before each edge. For this we use the count at the later endpoint.
For consecutive visits at times $t-1,t$ on the path,
\eqref{app:19} gives $N_t^0\ge U_{t-1}/B$ for large $T$.
After grouping this gives $N_t\ge p_{t-1}/B^2$. Thus
$p_tN_t\ge \mathsf{P}p_{t-1}/B^2$. The other two terms in the capacity,
$p_{t-1}p_t$ and $p_{t-1}N_{t-1}$, are at least $\mathsf{P}p_{t-1}$,
since $B^{\mathsf{H}-2}\ge \mathsf{P}$. This proves the bound $\mathsf{P}p_{t-1}/\mathsf{R}$ on the
path. Every vertex of $F$ has a predecessor on the path, so its
count is at least $\mathsf{Q}/B^2$. Its gain is at least $\mathsf{Q}$. The same
three terms therefore give the bound $\mathsf{Q}p_{t-1}/\mathsf{R}$ on $F$.

The suffix starts strictly inside the high path so that this count estimate applies even at the first vertex of $F$. Without its predecessor we could not infer $N_t\ge\mathsf Q/B^2$ there from the consecutive-visit test.
It remains to check the stronger bound $\mathsf{Q}\mathsf{V}$ on edges after $d$.
There are no such edges in Case 1. In Case 2 put $\mathsf{H}_0=b'_{l+1}$.
The low visit of pair $l+1$ gives $\mathsf{Q}\le B^{\mathsf{H}_0+2}$.
By \eqref{app:27} at $i_*$, $\mathsf{V}\le B^{\mathsf{H}_0+1.1E+2}$.
The two predecessors of every suffix visit are in pairs with index
at least $i_0+1$. By \eqref{app:27} at $i_0$ their heights are at
least $\mathsf{H}_0+E$. Hence every gain and count on $F$ is at least
$B^{\mathsf{H}_0+E-2}$. Each capacity on $F$ is therefore at least
\[
       B^{2\mathsf{H}_0+2E-4}\ge B^{2\mathsf{H}_0+1.1E+4}\ge \mathsf{Q}\mathsf{V} .
\]
In the comparison of exponents we have a margin of $0.9E-8>0$. Both factors in each capacity benefit from the increase by $E$, whereas only the terminal factor in $\mathsf Q\mathsf V$ needs the upper allowance of $1.1E$.
This completes the verification of \eqref{app:2}.

\paragraph*{Corrections and ordering.}
The packet heights give \eqref{app:3} by
Section~\ref{sec:app-packet-sizes}, since
$\lfloor m/4\rfloor\ge 10^4 k_j$. For the low visit of height $y$,
the preceding pair minimum is at least $y-10^{-12}m$ by its cost
bound in \eqref{app:26}. Thus \eqref{app:18} and \eqref{app:24}
give two sign sequences of magnitudes at most $\mathsf{X}$, each with recorded count at
least
\[
           B^{y-10^{-12}m}/4\ge \mathsf{R}^{40}\mathsf{W} .
\]
Indeed, $y-\bar u\ge J\ge m/5$ and $\rho\le 10^{-5}J$ give
$y-10^{-12}m\ge\lceil\bar u\rceil+1+40\rho+\log_B 4$,
allowing for the rounding of both counts.

To apply Section~\ref{sec:app-ordering}, fix the parameters
$A,E,M,\mathsf{H}_0,m,{\bar u},y,z,k_j,\rho$ when applicable. Fix also the length
of the path, the attachment position, the distinguished edge, the
start of $F$, and the positions carrying the sign and individual
gain tests. There are only $T^{O(1)}$ choices, since the heights
are multiples of $1/T$ in $[0,\psi]$, $\psi\le T^2$, and $A,E$ range
over the specified powers.

Require the raw count bounds, the two loss bounds, adjacency of rows
on every edge, and the individual gain and count bounds just proved.
On consecutive high visits require $N_t^0\ge U_{t-1}/B$. In Case 2
fix also the position $w_0$ of the low visit of pair $l+1$.
In particular, the following tests must hold throughout the ranges
in~\eqref{app:22} in that case:
\[
\begin{aligned}
 p_{w_0}&\le B^{\mathsf{H}_0+2},\qquad \mathsf{V}\le B^{\mathsf{H}_0+1.1E+2},\\
 \min(p_w,N_w)&\ge B^{\mathsf{H}_0+E-2}\qquad(w\text{ on }F).
\end{aligned}
\]
Require the two sign sequences at the specified visit on the suffix
$F$. The $s_0=\lfloor m/4\rfloor$ separated heights up to $\bar u$
give a joint height requirement. Apply Claim~\ref{claim:app-ordering}
to the resulting labeling. The surviving packet heights may occur
anywhere on the tree, including outside $F$.
In any ordered realization, use the surviving integer parts in
Section~\ref{sec:app-packet-sizes} to obtain \eqref{app:3}.

For example, the test at $w_0$ is an upper bound on a single gain. Even if a different vertex minimizes the new path gains, the bound at $w_0$ still gives the required upper bound on that minimum.
Only the tree, its designated positions and the scalar thresholds
are fixed in advance. After ordering, we group the gains anew and
recompute the minima $\mathsf{P},\mathsf{Q}$ and the terminal gain
$\mathsf{V}$ from these groups.
The bounds on the high vertices and the designated anchor endpoint still
place $\mathsf{P}$ on the anchor. Each vertex of $F$ has a predecessor on the
high path, so the consecutive-visit test gives $N_t\ge \mathsf{Q}/B^2$ there.
In Case 2 the new minimum $\mathsf{Q}$ is at most $p_{w_0}$. Thus every suffix
edge $f$ satisfies
\[
 \kappa_f\ge B^{2\mathsf{H}_0+2E-4}\ge B^{2\mathsf{H}_0+1.1E+4}\ge \mathsf{Q}\mathsf{V} .
\]
In Case 1 there is no edge after $d$ on the path. Hence the required
bounds hold for the new minima in both cases.
Thus any ordered realization would give
\eqref{app:4} by Lemma~\ref{claim:B} and a balanced exchange by
Section~\ref{sec:app-primary-gains} and Lemma~\ref{lem:visit-balance}.
This excludes both cases in our representative.

\subsubsection{Counting assignments}\label{sec:app-assignments}

We return to the band $[l,h]$. The two exclusions let us count
assignments even if both kinds of costs vary widely.
First discard the assignments with $k_j>\sqrt A$. There are
$O(\sqrt A)$ of them because the sum of the $k_j$ is $O(A)$.

We use two different scales in the count. The outer band $A$ measures the height of the higher pair itself. Within it, the parameter $E$ measures the increase from the reference height $b'_{l+1}$ to the next pair minimum.
Group the sites according to \eqref{app:27}, now using all powers
$E$ of $1.1$ between $1$ and $A$. This covers every site, since
$1\le b'_{i+1}-b'_{l+1}\le A$. Measuring this difference up to
the next pair includes the increase charged to the site itself.
In particular, on a band of parameter $E$ we have
\[
              c_i\le 101+1.1E,\qquad \sum_i c_i=O(E),
\]
where the sum is over the sites in this band. Indeed their successive
increases telescope to at most $1.1E$ and each is greater than one.
There are therefore at most $1.1E$ sites. Counting each site once,
regardless of how many assignments it receives, gives
\[
 \sum_i c_i\le 101\,\#\{\text{sites in this band}\}+1.1E<113E.
\]
Put $m_2=10^{16}(K_1+1)$.

\paragraph*{Assignments with $k_j\le\sqrt E$.}
Fix $E$. Such an assignment requires $E\ge 10^4$. We count the
first three sites of this band even if some are unoccupied. Thus
every remaining site has index at least $i_0+3$, as required in
Case 2. Consider one of the first three sites, and let $m$ count the
assignments under consideration there. Each of the height intervals
$[{\bar u},y]$ and $[y,z]$ defined from these $m$ low visits contains at least
$m/5$ low visits on at most two rows for $m\ge m_1$. Suppose
$m>m_2\sqrt E$. By \eqref{app:25} and Cauchy--Schwarz,
$J\ge m^2/(50K_1)-1\ge m^2/(100K_1)$. Then
$k_j\le\sqrt E\le 10^{-12}m$ for every chosen low visit and
$c_{i_*}\le 101+1.1E\le 10^{-7}J$. This is Case 1 of
Section~\ref{sec:app-configurations}.
The factor $50$ in the estimate for $J$ comes from applying the bound on two rows to the shorter interval. We obtain $(m/5)^2\le2K_1(1+J)$ and solve for $J$.

Now take together all $m$ assignments under consideration at the
remaining sites of this band. Suppose they occupy $w>0$ sites.
Suppose $m>m_2\sqrt E$. Each of the same two height intervals contains
at least $m/5$ low visits on at most $2w$ rows. By the same argument,
$J\ge m^2/(50K_1w)-1\ge m^2/(100K_1w)$, using $w\le m$.
The factor $w$ now appears in both estimates. The lower bound on $J$ decreases by a factor of $w$, but averaging the total site cost over the occupied sites gives the same saving. This is why it suffices in Case 2 to find just one site of small cost.
One occupied site has cost at most $113E/w\le10^{-7}J$,
and all selected low visits satisfy $k_j\le10^{-12}m$.
The omission of the first three sites now gives Case 2 of
Section~\ref{sec:app-configurations}. We conclude that the whole
band contributes $O(\sqrt E)$ assignments of this kind. Summing
over $E$ gives $O(\sqrt A)$.

\paragraph*{Assignments with $\sqrt E<k_j\le\sqrt A$.}
We can now combine assignments from different values of $E$. In a fixed dyadic range for $k_j$, the inequality $\sqrt E<k_j$ bounds the cost of every occupied site in terms of that range.
Group the remaining assignments by dyadic ranges $k\le k_j<2k$.
For one such group of $m$ assignments all the corresponding values
of $E$ are less than $4k^2$. Thus the last occupied site has
$c_{i_*}\le101+4.4k^2$.

We claim that $J\ge mk/1000$ for $m\ge m_1$.
For $k\ge200$, consider the selected low visits in either of the two
middle quartile intervals. Omit the first two and take every other
one of those left. For each retained index $j$ the interval
$(b_{j-2},b_j]$ lies in the quartile interval, has length at least
$k-101$ by \eqref{app:26}, and is disjoint from the corresponding
intervals of the other retained indices. Each quartile interval
provides at least $m/12$ such indices and $k-101\ge k/3$.
For $k<200$ use $J\ge m/5$ from \eqref{app:24}.

Skipping the first two selected indices puts the left endpoint of each retained interval inside the quartile range. Taking alternate indices makes consecutive retained indices differ by at least two, which prevents overlap even when the selected visits were consecutive in the original trajectory.
If $m>m_2 k$, the bound
$k_j<2k$ and the estimate on $c_{i_*}$ would again give Case 1 of
Section~\ref{sec:app-configurations}. Hence this group contributes
$O(k)$ assignments. Summing over dyadic $k\le\sqrt A$ gives
$O(\sqrt A)$.

Including the discarded assignments, the bound for the fixed band
$A$ is $O(\sqrt A)$. Summing over the powers $A\le \psi$ of $1.5$
proves Lemma~\ref{claim:E}.
Indeed, measured backwards from the largest band, the square roots decrease by a factor $1/\sqrt{1.5}$ at each step, so their sum is bounded by a constant times $\sqrt \psi$.
\end{proof}

\subsection{Strict signs and a bounded sum of errors}\label{sec:app-signs}

\topic{Standing assumptions and goal.}
This section uses only the integer problem of
Section~\ref{sec:app-integer-exchange} with the specialization below.
We assume failure of all available corrections. We derive a common
phase and three determinant tests that rule out this failure for
the configurations used in Section~\ref{sec:app-finishing}.

The tree of visits gives us many possible corrections in its windows.
At one vertex we may have small gains of both signs. At another, two
choices using a common token may have large gains but a small difference.
We want to compare these gains and differences even when the choices
cannot all be made together.

Suppose there is no exchange. Lemma~\ref{claim:C} then forbids a certain
interval of phases for corrections of sufficiently small cost. We use
this restriction to find one rational phase that works for all the
windows. Apart from a bounded number of exceptions, the errors it gives
on small gains have a prescribed sign, and their absolute values have
bounded sum. The sum bound also holds for small differences. These two
facts will let us rule out three configurations by taking integer
determinants.

\subsubsection{The hypotheses}\label{sec:app-sign-hypotheses}
We specialize the tree parameters and describe which signed entries may be combined in one correction. The objective is a single phase that controls both small entries and small differences between alternatives.

Use the tree and hypotheses of Lemma~\ref{claim:C} with
\[
   \mathsf{W}=1,\qquad \mathsf{X}=\mathsf{P}/\mathsf{R}^{100},\qquad \mathsf{C}=\mathsf{R},\qquad
   \mathsf{R}\in\mathbb{Z},\quad \mathsf{R}\ge64,\quad \mathsf{P}\ge \mathsf{R}^{1000}.
\]
Retain the size condition on $\mathsf{R}$ in \eqref{app:1}. The path in
\eqref{app:2} consists of the distinguished edge alone, called the
\emph{root}. Keep the anchor and, at one endpoint of the root, the two
sequences of at least $\mathsf{R}^{40}$ entries each, one for each sign.
We do not assume \eqref{app:3}. Suppose that \eqref{app:4} has no
solution for any of the available corrections, including those
introduced below.

\paragraph*{The restriction on phases.}
Write $g=\gcd_v p_v$ and $\xi=\xi_o$, where $o$ is the anchor endpoint
of gain $\mathsf{P}$. By \eqref{app:5} on the root and \eqref{app:16} of
Lemma~\ref{claim:C}, the phases $\theta_v$ satisfy
\begin{equation}
    1\le g<\mathsf{R},\qquad
    \frac{\mathsf{P}}{16\mathsf{R}}\le\operatorname{den}(\xi)\le \mathsf{P},\qquad
    \|\sigma_v\theta_v-\xi\|\le\frac{16\mathsf{R}}{\mathsf{P}^2}.
    \label{app:S1}
\end{equation}
Put $\delta=\mathsf{R}^{28}/\mathsf{P}$. For a correction $e$ with costs $b_v$, recall
that $\operatorname{alt}(e)=\sum_v\sigma_v e_v$ and put
$\eta=\{\sum_v\theta_v e_v\}$, where braces denote fractional part.
By \eqref{app:17} no available correction can satisfy
\begin{equation}
   \begin{split}
      &g\mid \operatorname{alt}(e),\qquad 100\delta\le\eta\le 1/(64\mathsf{R}),\\
      &b_v\le \eta \kappa_{f_v}/(10^4\mathsf{R})
        \quad\text{for some edge $f_v$ incident to each affected $v$.}
   \end{split}
   \label{app:S2}
\end{equation}
The edge may be chosen separately at each vertex.

\paragraph*{Which entries can be used together.}
For example, two possible swaps may use the same token. We can represent them by adjacent vertices of the conflict graph. We may still compare their gains, even though an independent subsequence cannot select both swaps.
Let $\mathcal A$ be a sequence of signed integers, possibly including
zeros. Each entry $a$ is assigned to a vertex $v$ of the tree. Equal
entries are distinguished by their places in the sequence. A conflict
graph on these places has maximum degree at most 20. We require that
every independent subsequence gives an available correction, each
selected $a$ at $v$ adding $a$ to $e_v$ and $|a|$ to $b_v$. For each
vertex $v$ fix an incident edge $f_v$ such that
\begin{equation}
                \sum_{a\text{ at }v}|a|\le \kappa_{f_v}/\mathsf{R}^{200}.
                \label{app:S3}
\end{equation}

In this bound we charge every entry at the vertex, including mutually exclusive alternatives. It therefore bounds the cost there for any independent subsequence without having to determine which entries are used.
For phases $\eta$ in the smaller interval
$[\mathsf{R}^{-40},\mathsf{R}^{-2}]$, \eqref{app:S3} makes the cost
condition in \eqref{app:S2} automatic. When we prove the strict sign
assertion, the selected entries may give a much smaller positive phase.
We will then return to the full interval in \eqref{app:S2} and
check the cost of those entries directly.
Set $X_0=\mathsf{P}/\mathsf{R}^{400}$. The \emph{nearest signed error} of a phase $x$
is its representative in $[-1/2,1/2)$. We first bound the errors of
individual entries. For two alternatives at the same vertex, we will
also bound the error of their difference without using both in a
correction.

\begin{lemma}\label{claim:F}
Under these hypotheses there are integers $1\le\ell\le \mathsf{R}^5$ and $h$
such that the phase $\alpha=\ell\xi-h/g$ has the following properties
after at most $\mathsf{R}^{130}$ entries are discarded.
\begin{enumerate}
\item For each remaining entry $a$ at $v$ with $0<|a|\le X_0$, the
nearest signed error of $\sigma_v\alpha a$ is strictly negative.
The sum of the absolute values of all these errors is at most 100.
\item For every collection of disjoint pairs of remaining entries
$a,a'$ with both members of each pair at the same vertex and
$0<|a-a'|\le X_0$, we have
\[
                  \sum_{\text{pairs }a,a'}\|\alpha(a-a')\|\le100.
\]
\end{enumerate}
The entries in a pair may conflict and may individually exceed $X_0$
in absolute value. The same discards work for every pairing.
\end{lemma}

\subsubsection{A bounded subgroup}\label{sec:app-subgroup}
The first step is to approximate the residue and phase data by elements of a small finite group. Its size will bound the multiplier $\ell$ needed to remove the dependence on the residue.

\begin{proof}[Proof of Lemma~\ref{claim:F}]
An entry $a$ at $v$ contributes a residue and a phase,
\[
       \lambda_a=\sigma_v a\pmod g,\qquad
       \beta_a=\theta_v a\pmod1.
\]
If an independent subsequence has residue sum zero, its phase sum
cannot lie in the interval $[\mathsf{R}^{-40},\mathsf{R}^{-2}]$. Indeed, this interval
is contained in $[100\delta,1/(64\mathsf{R})]$, and for $\eta\ge \mathsf{R}^{-40}$
we have $\mathsf{R}^{-200}\le\eta/(10^4\mathsf{R})$. Thus \eqref{app:S3} would give
all the cost bounds in \eqref{app:S2}. We refer to $[\mathsf{R}^{-40},\mathsf{R}^{-2}]$
as the forbidden interval.

We first replace each frequently occurring residue and phase by a
residue and a nearby rational phase. The key point is that short sums
of these approximations can be realized to high accuracy by independent
entries. The forbidden interval will therefore restrict even the group
they generate.

\paragraph*{Approximating the phases.}
Divide the circle into $\mathsf{R}^{80}$ equal half-open intervals. Classify
the entries by $\lambda_a$ and by the interval containing $\beta_a$.
Discard all classes of size less than $\mathsf{R}^{40}$. There are at most
$g\mathsf{R}^{80}$ classes, so this discards at most $\mathsf{R}^{121}$ entries.

Fix a remaining class and a phase $\beta$ of an entry in it. Among
the $\mathsf{R}^4+1$ multiples $jg\beta$, $0\le j\le \mathsf{R}^4$, two lie in the same
one of $\mathsf{R}^4$ equal intervals. Hence some $1\le d\le \mathsf{R}^4$ satisfies
$\|dg\beta\|\le \mathsf{R}^{-4}$. We claim that in fact
$\|dg\beta\|\le \mathsf{R}^{-20}$.

We prove this improvement by contradiction. Repetition of the phase can move the sum into the forbidden interval, and taking a multiple of $g$ entries at a time will make the residue sum vanish.
Otherwise let $u$ be the nearest signed error of $dg\beta$. If
$u>0$, take the first $k$ with $ku\ge \mathsf{R}^{-3}$. If $u<0$, take
the first $k$ with $k|u|\ge1-2\mathsf{R}^{-3}$. Since
$\mathsf{R}^{-20}<|u|\le \mathsf{R}^{-4}$, in either case
\[
             1\le k\le2\mathsf{R}^{20},\qquad
             \mathsf{R}^{-3}\le\{kdg\beta\}\le2\mathsf{R}^{-3}.
\]
In the negative case we approach zero from below by accumulating a negative displacement of nearly one full turn. The last step has size at most $\mathsf R^{-4}$, so the fractional part is still at least $2\mathsf R^{-3}-\mathsf R^{-4}$ and at most $2\mathsf R^{-3}$.
Choose $kdg\le \mathsf{R}^{26}$ independent entries of the class. This is
possible because each choice excludes at most 21 entries, including
itself. The residue sum is zero, and the phase sum differs from
$kdg\beta$ by at most $\mathsf{R}^{26}\mathsf{R}^{-80}=\mathsf{R}^{-54}$ on the circle.
This puts it in the forbidden interval, proving the claim.

Rounding $dg\beta$ to the nearest integer and dividing by $dg$ now
gives a phase $\widehat\beta$ of denominator at most $\mathsf{R}^5$. Every
entry of the class has phase within $\mathsf{R}^{-20}+\mathsf{R}^{-80}\le2\mathsf{R}^{-20}$
of $\widehat\beta$. Write $\widehat\beta_a$ for the approximation
assigned to the class of $a$.

\paragraph*{Bounding the group.}
Write ${\mathcal G}$ locally for the subgroup of
$\mathbb{Z}_g\times(\mathbb{R}/\mathbb{Z})$ generated by the class
representatives $(\lambda,\widehat\beta)$. It is finite since all
the phases are rational. We claim
\begin{equation}
                         |{\mathcal G}|\le \mathsf{R}^5.
                         \label{app:S4}
\end{equation}
Each generator has order at most $g\mathsf{R}^5\le \mathsf{R}^6$. If we adjoin the
generators one by one, the first subgroup of size greater than $\mathsf{R}^5$,
if it exists, therefore has size at most $\mathsf{R}^{11}$. Its projection to
$\mathbb{Z}_g$ has image of size at most $g$, so its kernel has size
greater than $\mathsf{R}^4$. A finite subgroup of the circle of order $m$
consists of the multiples of $1/m$, since multiplication by $m$
annihilates every element. Hence this kernel contains an element
$(0,\gamma)$ with $\gamma\in[\mathsf{R}^{-3},2\mathsf{R}^{-3}]$.

Here the kernel consists of the elements whose first coordinate is zero. If its order is $m>\mathsf R^4$, consecutive second coordinates are spaced by $1/m<\mathsf R^{-4}$. This spacing is smaller than the length of the target interval.
In a finite group of order $m$, any element is a sum of at most $m$
generators, allowing repetitions. Inverses are positive multiples of
generators, and a shortest such sum has no repeated partial sums.
We can thus express $(0,\gamma)$ using at most $\mathsf{R}^{11}$ generators
from the classes already adjoined. Choose one independent entry
for each occurrence of a generator, always avoiding all previous
choices and their conflicts. Each required class has at least $\mathsf{R}^{40}$
entries and fewer than $21\mathsf{R}^{11}$ places have been excluded at any
step. The phase error is at most $2\mathsf{R}^{11}\mathsf{R}^{-20}=2\mathsf{R}^{-9}$. Again we
obtain a residue sum of zero and a phase in the forbidden interval.
This proves \eqref{app:S4}.

We now have a common finite group, but the approximating phase may still depend on the class of an entry. We remove this dependence in two steps, first for entries with the same residue and then across different residues.
\paragraph*{Removing the dependence on the residue.}
Let $\ell$ be the order of the kernel of the projection of ${\mathcal G}$ to
$\mathbb{Z}_g$. Two elements with the same residue differ by an
element of this kernel. Thus $\ell\widehat\beta$ depends only on
$\lambda$ and is additive on the subgroup of residues attained.
If this subgroup has order $m$, its generator $g/m$ must map to
some $h/m$ modulo one. Consequently $\ell\widehat\beta=h\lambda/g$
on the whole subgroup, also when the subgroup is trivial.

Indeed, writing $\lambda=t(g/m)$ modulo $g$ gives image $t(h/m)=h\lambda/g$ modulo one. Subtracting this linear function of the residue will leave only the error of the approximation.
Take $\alpha=\ell\xi-h/g$. For each remaining entry define $\rho_a$
by taking the shortest real difference of the two phases below
\begin{equation}
   \begin{split}
       \rho_a&=\ell(\beta_a-\widehat\beta_a)
             \equiv(\ell\theta_v-\sigma_v h/g)a\pmod1,\\
       |\rho_a|&\le2\ell \mathsf{R}^{-20}\le2\mathsf{R}^{-15}.
   \end{split}
   \label{app:S5}
\end{equation}

\subsubsection{The sum of the errors}\label{sec:app-errors}

We will complete any independent subsequence to a prescribed element
of ${\mathcal G}$ by adding a few entries. Once the group element is fixed, the
only uncertainty in the phase sum comes from the errors $\rho_a/\ell$.

\paragraph*{Reserving entries.}
If the chosen subsequence has representative sum $x$ and we want sum $y$, we use the reserves to represent $y-x$. Removing neighbors of reserve entries in advance ensures that these additions cannot conflict with the original choice.
Reserve $\mathsf{R}^{11}$ entries of each remaining class. Remove the reserves
and all their neighbors from the sequence to be estimated, at a cost
of at most $21\mathsf{R}^{92}$ entries. By \eqref{app:S4} every element of ${\mathcal G}$
can be represented by at most $\mathsf{R}^5$ generators. Choose corresponding
reserve entries greedily, since $21\mathsf{R}^5<\mathsf{R}^{11}$. The chosen entries
are independent and have no conflicts with the sequence left for
estimation. Their total phase error is at most $2\mathsf{R}^5\mathsf{R}^{-20}=2\mathsf{R}^{-15}$.
The full reserve sets need not be independent.

\paragraph*{Positive and negative errors.}
Fix any independent subsequence of the entries left for estimation.
If its positive $\rho_a$ sum to at least $\ell \mathsf{R}^{-8}$, take just
the positive terms up to the first time their sum reaches this
threshold. By \eqref{app:S5} the overshoot is at most $2\mathsf{R}^{-15}$.
Use the reserves to bring the sum of the representatives
$(\lambda_a,\widehat\beta_a)$ to $(0,0)$. The actual phase sum is
then within $2\mathsf{R}^{-15}/\ell+2\mathsf{R}^{-15}\le4\mathsf{R}^{-15}$ of $\mathsf{R}^{-8}$,
which puts it in the forbidden interval.

The negative case needs a different target. Starting from representative sum zero, a small negative error would give a fractional part near one. Starting at $1/\ell$ instead lets us approach a small positive phase from above.
For the negative terms, suppose their absolute sum reaches
$1-\ell \mathsf{R}^{-8}$, which is positive by \eqref{app:S4}. Stop at its
first passage and use the reserves to bring the sum of the
representatives to $(0,1/\ell)$. This element belongs to the
kernel, even when $\ell=1$. The target phase is now
\[
               \frac1\ell-\frac{1-\ell \mathsf{R}^{-8}}{\ell}=\mathsf{R}^{-8}.
\]
The same bound of $4\mathsf{R}^{-15}$ on the error gives the same contradiction.
Thus on every independent subsequence the sum of $|\rho_a|$ is
less than $\ell \mathsf{R}^{-8}+(1-\ell \mathsf{R}^{-8})=1$. A greedy coloring of
the conflict graph uses at most 21 colors, so over all entries left
for estimation we have
\begin{equation}
                         \sum_a|\rho_a|\le21.
                         \label{app:S6}
\end{equation}

\paragraph*{Passing to the common phase.}
Up to this point $\rho_a$ uses the phase at the vertex carrying $a$. We now replace all these local phases by the same $\alpha$. We need the error of this replacement to be smaller than the distance of a nonzero small multiple of $\alpha$ from zero.
For every integer $d$ with $0<|d|\le X_0$ we have
\begin{equation}
            \|\alpha d\|\ge\frac{1}{g\mathsf{P}},\qquad
            \frac{16\ell \mathsf{R}|d|}{\mathsf{P}^2}<\frac{1}{4g\mathsf{P}}.
            \label{app:S7}
\end{equation}
Indeed, if $\alpha d$ were integral then $\operatorname{den}(\xi)$
would divide $\ell gd$. This is impossible by \eqref{app:S1} since
$0<|\ell gd|\le \mathsf{R}^6X_0<\mathsf{P}/(16\mathsf{R})$. The denominator of $\alpha$ is
at most $g\mathsf{P}$, giving the first inequality. The second follows from
$X_0=\mathsf{P}/\mathsf{R}^{400}$ and $\ell\le \mathsf{R}^5$.

Take either $d=a$ and $r=\rho_a$, or $d=a-a'$ and
$r=\rho_a-\rho_{a'}$ for two entries at the same vertex $v$.
In both cases suppose $0<|d|\le X_0$. Equations
\eqref{app:S1} and \eqref{app:S5} give
\[
         \|\sigma_v\alpha d-r\|\le 16\ell \mathsf{R}|d|/\mathsf{P}^2<1/(4g\mathsf{P}).
\]
The use of the same vertex for a pair is essential. Subtracting the two local expressions first makes the estimate proportional to $|a-a'|$. Bounding the two errors separately would require control of $|a|$ and $|a'|$.
Since $|r|\le4\mathsf{R}^{-15}$, the nearest signed error of
$\sigma_v\alpha d$ differs from $r$ by less than $1/(4g\mathsf{P})$
as a real number. By \eqref{app:S7} its magnitude is at least
$1/(g\mathsf{P})$. It therefore has the sign of $r$, its magnitude is at
most $2|r|$, and $|r|\ge1/(2g\mathsf{P})$. For single entries the sum of
these magnitudes is at most $2\sum_a|\rho_a|$. For disjoint pairs
it is at most $2\sum_{\rm pairs}(|\rho_a|+|\rho_{a'}|)$.
Both bounds are at most 42 by \eqref{app:S6}.

\paragraph*{Obtaining strict signs.}
It remains to discard the entries with $0<|a|\le X_0$ and $\rho_a>0$.
If there were at least $\mathsf{R}^{50}$ of them, we could select $\mathsf{R}^{45}$
independent ones greedily. As long as at least $|{\mathcal G}|$ selected entries
remain, consider the first $|{\mathcal G}|$ of them. Two of the $|{\mathcal G}|+1$ prefix
sums of their representatives in ${\mathcal G}$, including the empty sum,
coincide. Remove the intervening nonempty group of entries and
repeat. The union of the removed groups has representative sum zero
and contains at least $\mathsf{R}^{45}-\mathsf{R}^5$ entries.

The approximate phase of the union is now zero modulo one. All the actual errors have the same positive sign, so the lower bound for each entry adds without cancellation. Here we return to the original phase restriction, which allows smaller positive phases than the shorter forbidden interval used earlier.
The positive error bound for an independent subsequence shows that
the actual phase sum of this union is represented by a number below
$\mathsf{R}^{-8}$. Using the estimate for each $\rho_a$, we get
\[
    100\delta<
    \frac{\mathsf{R}^{45}-\mathsf{R}^5}{2g\mathsf{P}\ell}
       \le\eta=\frac{1}{\ell}\sum_{\rm union}\rho_a
       <\mathsf{R}^{-8}\le\frac1{64\mathsf{R}}.
\]
The union has residue sum zero. Its total cost is at most
$\mathsf{R}^{45}X_0=\mathsf{P}/\mathsf{R}^{355}$. Even at $\eta=100\delta$ the allowed cost at
each affected vertex is at least
$100\delta \mathsf{P}^2/(10^4\mathsf{R}^2)=\mathsf{P}\mathsf{R}^{26}/100$, since $\kappa_f\ge \mathsf{P}^2/\mathsf{R}$.
This contradicts \eqref{app:S2}.

We have discarded fewer than $\mathsf{R}^{121}+21\mathsf{R}^{92}+\mathsf{R}^{50}<\mathsf{R}^{130}$
entries. All remaining small nonzero entries have strictly negative
signed error, and the absolute bounds continue to hold after these
last discards.
\end{proof}

\subsubsection{Determinants}\label{sec:app-determinants}
We now turn the sign and sum estimates into three contradictions. Each time we find two integer arguments whose associated vectors have a nonzero determinant of absolute value less than one.

For an integer $a$, let $\varepsilon(a)$ be the nearest signed error
of $\alpha a$. The vectors $(a,\varepsilon(a))$ have a useful
integrality property. Writing $\varepsilon(a)=\alpha a-m_a$ with
$m_a\in\mathbb{Z}$, we get
\[
   \det\begin{pmatrix}a&\varepsilon(a)\\ d&\varepsilon(d)\end{pmatrix}
        =d m_a-a m_d\in\mathbb{Z}.
\]
This identity holds for any real representatives of the phases.
For each remaining small nonzero entry, \eqref{app:S5} and the
estimate following \eqref{app:S7} bound the absolute error by
$2|\rho_a|\le4\mathsf{R}^{-15}<1/2$, so changing the sign of the argument
negates its nearest signed error.
At a fixed vertex $v$, Lemma~\ref{claim:F} gives the same strict
sign $-\sigma_v$ to $\varepsilon(a)$ for all remaining small
nonzero entries. Thus a positive and a negative entry give two
linearly independent vectors. The sum bounds let us choose their
errors so small that an appropriate nonzero determinant has absolute
value less than one.
Write $V(a)=(a,\varepsilon(a))$. Once we have two independent vectors $V(a_+)$ and $V(a_-)$, any third vector $V(d)$ with $d\ne0$ must be independent of at least one of them. This observation lets us use a difference of gains or of packet totals as the third argument.

More explicitly, for $a>0$ and $d<0$ at the same vertex, $\varepsilon(a)$ and $\varepsilon(d)$ have the same nonzero sign. Thus $a\varepsilon(d)$ and $d\varepsilon(a)$ have opposite signs and their difference cannot vanish.
\begin{corollary}[Three determinant tests]\label{cor:det-tests}
Assume the setting of Section~\ref{sec:app-sign-hypotheses}, including
the root and anchor, the absence of an exchange for every available
correction, a conflict graph of maximum degree at most $20$ whose
independent subsequences give available corrections, and the cost
bound~\eqref{app:S3}. Put $X_0=\mathsf{P}/\mathsf{R}^{400}$ and let $B$ be sufficiently
large. Assume that every required count of entries of a given sign
or of disjoint pairs below is at least $10\mathsf{R}^{130}$ before discards.
Each of the following configurations is impossible.
\begin{enumerate}
\item \emph{One vertex.} At one vertex there are at least $B^2Y$
entries of each sign with $1\le|a|\le Y\le X_0$.
\item \emph{Two vertices.} At one vertex there are at least $B^2X$
entries of each sign with $1\le|a|\le Y$. At another vertex there
are at least $B^2Y$ disjoint pairs with $1\le|a-a'|\le X$.
Here $X,Y\le X_0$, and $X$ denotes the local bound on differences.
\item \emph{Reversible packets.} There are more than $2100\mathsf{R}^2$
distinct integer totals of diameter at most $BZ$. For every ordered
difference $q$ of two totals there is an available correction with
$\operatorname{alt}(e)=q$ and $\sum_v b_v\le BZ$. It may involve several vertices.
At one vertex there are also at least $B^2Z$ entries of each sign
with $1\le|a|\le Y$, where $\max(BZ,Y)\le X_0$. The packet
corrections and the sign entries may be used as alternatives.
\end{enumerate}
\end{corollary}

\begin{proof}
The discards of Lemma~\ref{claim:F} leave at least half of every
required count, since a discarded entry destroys at most one pair
in a disjoint pairing. Hence from a list of $N$ entries of one sign
we can select one with absolute error at most $200/N$. The same
estimate holds for the error of a difference selected from $N$
disjoint pairs.

The estimate $200/N$ is just averaging. At least $N/2$ objects survive, and the sum of their absolute errors is at most $100$. We can perform this selection separately in each list because we are comparing vectors, without combining the selected entries into a correction.
\paragraph*{One vertex.}
Choose one entry of each sign with absolute error at most $200/(B^2Y)$.
The two vectors are independent, but the absolute value of their
determinant is at most $2Y\cdot200/(B^2Y)=400/B^2<1$.

\paragraph*{Two vertices.}
The counts in this case are crossed. We use $X$ in the count of sign entries because the determinant multiplies their error by the size of a difference. We use $Y$ in the count of pairs for the corresponding reason.
Choose two independent sign vectors with absolute errors at most
$200/(B^2X)$ and a difference vector with absolute error at most
$200/(B^2Y)$. The difference vector $V(a-a')$ has nonzero first coordinate. Thus its determinant
with at least one of the sign vectors is nonzero. Both determinants
have absolute value at most
\[
                X\frac{200}{B^2X}+Y\frac{200}{B^2Y}
                  =\frac{400}{B^2}<1.
\]

\paragraph*{Reversible packets.}
Apply Corollary~\ref{cor:app-phase-difference} with
$\mathsf{C}=\mathsf{R}$ and $\mathsf{J}=BZ$. Indeed, $\sum_v|e_v|$ and each $b_v$ are at most
$\sum_v b_v\le BZ\le X_0\le \mathsf{P}/\mathsf{R}^{100}$, as required in
\eqref{app:3}. The argument allows $\mathsf{J}>\mathsf{W}$. It yields a difference
$q$ with
\[
            0<|q|\le BZ,\qquad g\mid q,\qquad
            1/\mathsf{P}\le\{\xi q\}\le10^4\delta.
\]
Here the packet difference plays the role of the difference vector in the preceding test. Its small error comes from the phase at the anchor, so we need no list of disjoint pairs realizing this particular difference.
As $hq/g$ is integral, $\|\alpha q\|\le10^4\ell\delta$. Choose two
independent sign vectors with absolute errors at most $200/(B^2Z)$.
The vector $(q,\varepsilon(q))$ has nonzero determinant with at least
one of them, whereas both determinants have absolute value at most
\[
      BZ\frac{200}{B^2Z}+10^4Y\ell\delta
         \le\frac{200}{B}+10^4\mathsf{R}^{-367}<1 .
\]
Here we used $Y\le \mathsf{P}/\mathsf{R}^{400}$, $\ell\le \mathsf{R}^5$ and $\delta=\mathsf{R}^{28}/\mathsf{P}$.
Thus in every case integrality gives a contradiction.
\end{proof}

In the last test the required count $B^2Z$ of each sign is only
$B$ times the diameter bound $BZ$. Once the count covers the
discards, no further factor depending on $\mathsf{R}$ is needed.

\subsection{Finishing the bound on the number of rows and columns}
\label{sec:app-finishing}

\topic{Standing assumptions and goal.}
We resume the grid argument of Section~\ref{sec:app-heights}.
We use the trajectory bounds and the determinant tests to prove
Lemma~\ref{lem:balanced-grid}, then deduce Theorem~\ref{claim:1a}.
We return to the grid of Definition~\ref{def:balanced-grid}. Suppose it
has $T^5+2$ rows and $B^{3000}$ columns, where $B=2^T$, and admits no
balanced exchange. We will show that
\[
                 T=O(\sqrt \psi),\qquad \psi=1+\lceil\log_B n\rceil .
\]
The point of the argument is to find a row on which the packet sizes
grow rapidly even if we stay on that row. The descent estimate
\eqref{app:20} gives growth along a trajectory, which can change rows at
every step. To transfer this estimate to a fixed row, we first find
several consecutive rows on which large primary gains and small
corrections are available together. The first two determinant tests
then force rapid growth on one of these rows. The resulting packet
sizes give precisely the configuration excluded by the third test.

Suppose, to the contrary, that there is a sequence of such grids with
$T/\sqrt \psi$ tending to infinity. We may assume $\psi\le T^2$, so
$\log_2 n\le T^3$. Put
\[
         r=100+\lceil\sqrt \psi\rceil,\qquad \rho=r+50,\qquad \mathsf{R}=B^\rho .
\]
In particular $\rho=o(T)$. Thus $B^{\varepsilon T}$ eventually exceeds
every fixed power of $\mathsf{R}$ for every fixed $\varepsilon>0$.

For example, to compare $B^{T/10}$ with $\mathsf R^{130}$, take logarithms to base $B$. The comparison becomes $T/10>130\rho$, which holds eventually. We will use the same argument for several fixed exponents.
Throughout Lemmas~\ref{lem:app-common-rows}--\ref{lem:app-fixed-growth}
and their proofs, we consider sufficiently late members of the assumed
sequence of counterexamples, so that the estimates using $\rho=o(T)$
hold simultaneously.
Before selecting a representative, include the tests of
Section~\ref{sec:app-trajectories} and the three tests of
Section~\ref{sec:app-trees} for every admissible choice of their
parameters. Section~\ref{sec:app-verification} verifies that there
are only $T^{O(1)}$ choices for the latter tests and that each ordered
realization gives a balanced exchange using only the stated local
conditions. This verification is independent of the trajectories
constructed below.

The table summarizes which data the ordering argument must preserve.
\begin{center}\small
\begin{tabular}{@{}>{\raggedright\arraybackslash}p{.20\linewidth}>{\raggedright\arraybackslash}p{.36\linewidth}>{\raggedright\arraybackslash}p{.36\linewidth}@{}}
\toprule
Test & Data kept & Later use\\
\midrule
Vertex test & Raw type, local signs, triples or packet heights & Supplies and correction costs\\
Edge test & Neighboring layers and bounds on ratios of gains to counts & Capacities after grouping\\
Joint test in Section~\ref{sec:app-configurations} & Colors of integer parts of heights at or below the prescribed cutoff & Distinct scales for Section~\ref{sec:app-packet-sizes}\\
\bottomrule
\end{tabular}
\end{center}

We may therefore apply Section~\ref{sec:app-ordering} once to the
whole family and fix one representative avoiding all these tests.
In this representative Lemmas~\ref{claim:D} and~\ref{claim:E} apply.
We shall now use trajectories in it to find labels meeting one of
the excluded tests.
We use integer times throughout, including in intervals with
nonintegral endpoints.

\subsubsection{Two trajectories in a common interval}
\label{sec:app-common-interval}

The first trajectory will locate the small corrections. Starting the
second trajectory over the middle of the first will keep it in the
same interval of rows long enough to supply the large gains.

We need two bounds at different times on the same interval. The later lower bound will provide large gains. The earlier upper bound, needed only on alternate rows, will keep the corrections small.
\begin{lemma}\label{lem:app-common-rows}
There are a row $i_0$, a height $M=u_{i_0}(2T)$ and a trajectory $Q$
with visits $v'_t$ and heights $a'_t$ having the following properties.
For $|i-i_0|\le10T$ and $2T\le t\le8T$,
\begin{equation}
       u_i(t)\ge M-1+\lfloor(t-2T)/2\rfloor . \label{app:28}
\end{equation}
All visits of $Q$ at times $6T+1,\ldots,8T$ lie in an interval of
rows within distance $T$ of $i_0$. On every row $i$ of this interval
of the same parity as $i_0$,
\begin{equation}
                         u_i(T+1)\le M. \label{app:29}
\end{equation}
The rows visited by $Q$ during $[7T,7.5T]$ form an interval $K$ of
at least $20$ rows.
\end{lemma}

\begin{proof}
Start at a central row of the $T^5$ interior rows. At time $2T$, move
to a row within distance $20T$ whenever this lowers the height by more
than one. The heights lie in $[0,\psi]$, so the total distance traveled
is at most $20T\psi\le20T^3$. At the final row $i_0$ we have
$u_i(2T)\ge M-1$ whenever $|i-i_0|\le20T$. There is ample room to
follow any of the trajectories below without reaching a boundary.

The margin of $20T$ allows for both the starting displacement of at most $10T$ and the at most $6T$ moves back to time $2T$ or $2T+1$.
From $(i,t)$ in \eqref{app:28}, descend to time $2T$ or $2T+1$,
whichever has the parity of $t$. The last row is within $20T$ of
$i_0$. Its height is at least $M-1$ by monotonicity in time. Each
two steps of descent decrease the height by more than one, by
\eqref{app:20}. This proves \eqref{app:28}. Descending instead to
time zero or one gives $u_i(t)\ge\lfloor t/2\rfloor$ for
$|i-i_0|\le10T$ and $0\le t\le8T$.

Take the first trajectory from $(i_0,2T)$. Its even-time heights are
at most $M$ by \eqref{app:20}. Among the pairs $(2j-1,2j)$ retain
those entirely in $[T+4,2T]$ and choose a low visit in each pair as in
Section~\ref{sec:app-marks}. There are $T/2-O(1)$ low visits of heights
at most $M$. Choose a row $z$ of a low visit whose index is a median of the
row indices of these low visits, counting repetitions, and start $Q$ at $(z,8T)$.
All these rows are within $T$ steps of $i_0$, since the visits
occur between times $T+4$ and $2T$.

Let $I$ be the interval from the smallest to the largest of the selected row indices. At least half the selected visits have row index at most $z$ and at least half have row index at least $z$. These counts include all visits on row $z$.
The portion of $Q$ from time $8T$ down to $6T+1$ stays within $4T$
of $i_0$ and has heights at least $M+T$ by \eqref{app:28}. If it
left $I$, it would visit the
rows of at least half the low visits, since it starts at their median and
moves one row per step. Lemma~\ref{claim:E} bounds this number by
$O(\sqrt \psi)=o(T)$. Thus $Q$ stays in the same interval. The first
trajectory visited every row of that interval during $[T+4,2T]$.
For rows of the parity of $i_0$ the visit was at an even time, so
monotonicity gives \eqref{app:29}.

The parity assertion uses that each step changes the row index by one. Starting at the even time $2T$ on row $i_0$, the first trajectory can visit a row of the same parity only at an even time. That visit is later than $T+1$.
Finally, $K$ is an interval by adjacency. If it had fewer than
$20$ rows, the complete pairs of $Q$ in $[7T,7.5T]$ would give
$T/4-O(1)$ low visits on at most $19$ rows. Applying \eqref{app:25} to
heights in $[0,\psi]$ and using Cauchy--Schwarz bounds their number by
$O(\sqrt \psi)$, a contradiction.
\end{proof}

\subsubsection{Comparing large gains with old corrections}
\label{sec:app-old-corrections}

We shall choose an intermediate gain scale $P_0$ and show that each row in $K$ supplies many swaps in a larger gain bin. Their endpoints will lie on opposite sides of the earlier tokens, allowing us to form two large gains with a controlled difference.
Choose $q_x\in[7T,7.5T]$ with $v'_{q_x}=x$ for each $x\in K$.
We will attach a new visit on row $x$ to the visit of $Q$ at time
$q_x+1$. We need its primary swaps to span the positions used at
times at most $T+1$. We call groups of tokens from the supply
construction at such times \emph{old groups}.

\paragraph*{The root and the anchor.}
On any trajectory the sum of the differences $a_t-a_{t-2}$ is at
most $2\psi$, by telescoping on the two parities. They are positive, so
at most $2\psi/r=o(T)$ exceed $r$. Choose $t_0\in[7.75T,8T]$ with
$a'_{t_0}-a'_{t_0-2}\le r$. The edge between the visits at $t_0$
and $t_0-1$ will serve as the root.

Here $\psi/r\le\sqrt \psi=o(T)$. Thus the exceptional times cannot cover any interval of length a fixed positive fraction of $T$. We can apply this observation separately to each of the following trajectories.
For every $x\in K$ start a trajectory $A^x$ at $(x,5T)$ and denote its
heights by $a^x_t$. By the same argument choose
$b_x\in[4T+5,4.5T]$ with $a^x_{b_x}-a^x_{b_x-2}\le r$. Write $U^x_t$
for the upper endpoint of the primary gain bin at that visit. Put
\[
            P_0=\min_{x\in K}\min\{U^x_{b_x},U^x_{b_x-1}\},
\]
and choose $x_0$ attaining the minimum. The selected edge on $A^{x_0}$
will serve as the anchor. Choosing it at this intermediate time will
separate the scale of the old corrections from that of the new visits.

The minimum defining $P_0$ ranges over two consecutive times on every auxiliary trajectory. It therefore gives a starting lower bound on both parities for every $x\in K$, even though only one trajectory supplies the anchor.
\begin{lemma}\label{lem:app-separation}
We have
\begin{equation}
\begin{aligned}
          P_0&\ge B^{M+T/2},\\
          \min\{u_x(5T),\mu_x(5T)\}&\ge\log_B P_0+T/6
                                         &&(x\in K).
\end{aligned}\label{app:30}
\end{equation}
On $Q$ at times $7T+1,\ldots,t_0$ the two raw parameters $U,N^0$
are both at least $BP_0$. Moreover, each row $x\in K$ admits a
primary type with parameters
\begin{equation}
          BP_0\le U_x^*\le B^{u_x(q_x)},\qquad N_x^*\ge BP_0 .
          \label{app:31}
\end{equation}
In the chosen representative we can choose the witnessing swaps
so that each strictly encloses all old groups on row $x$.
\end{lemma}

\begin{proof}
The trajectories $A^x$ stay within $10T$ of $i_0$. The times two
steps before either endpoint of the selected edge are at least
$4T+2$. By \eqref{app:28} the heights there are at least $M+T$.
The estimate for $U_t$ in \eqref{app:20} gives the first inequality
of \eqref{app:30}. At both endpoints of every selected edge the
height is at least $\log_B P_0$, since $U_t\le B^{a_t}$.
From these endpoints advance on the two parities to $5T-1$ and
$5T$. There are at least $T/4-1$ two-step increases on each parity,
each greater than one. Since $a^x_{5T-1}=\mu_x(5T)$, this proves
the second inequality of \eqref{app:30}.

For $x=v'_{7T}\in K$, the two starting heights on $Q$ are
$a'_{7T}=u_x(7T)$ and $a'_{7T-1}=\mu_x(7T)$. By monotonicity of
$u_x$ and $\mu_x$ and the second inequality of \eqref{app:30}, we have
$a'_{7T},a'_{7T-1}\ge\log_B P_0+T/6$. Both inequalities persist
on the respective parities. Apply \eqref{app:19} and \eqref{app:20}
to obtain the assertion about $Q$, using $1+\log_2 n=O(T^3)$.

More explicitly, for $t\ge7T+1$ on this portion, $U_t$ uses the lower bound on $a'_{t-2}$ and $N_t^0$ uses that on $a'_{t-1}$. The extra factor $B^{T/6}$ in the latter bound more than covers both the loss from binning and the requested factor $B$.
\paragraph*{Finding swaps on opposite sides of the old groups.}
Fix $x\in K$ and put $W_*=B^5P_0$. This is a power of two and
$W_*\le B^{u_x(5T)}\le2n$ by \eqref{app:30} and $T/6\ge5$.
For each actual level $s\in[5.5T,6T]$ and $i\in\{x-1,x,x+1\}$,
\[
              P_i(I_{s-1})\ge P_i(I_{\ell_i(5T)})\ge W_* .
\]
Indeed $\ell_i(5T)\le5.25T$, and \eqref{app:30} bounds the
heights of both neighbors already at $5T-1$. Thus $I_{s-1}$
qualifies at threshold $W_*$ for row $x$. By the second selection
property of Section~\ref{sec:app-supplies}, at most $T/4$ levels
fail to provide qualifying siblings on both sides. Choose a
successful level and one such sibling on each side.

We apply the second selection property at the single threshold $W_*$. There are $T/2-O(1)$ levels to try and at most $T/4$ exceptions. The siblings must be on opposite sides so that every swap formed below crosses the whole chosen child.
Enlarge each of these siblings by one column at both ends. On the
left sibling the width on row $x-1$ is at least $W_*/2$, since
$P_{x-1}(I)\le2W_{x-1}(I)$. The supply condition of
Definition~\ref{def:balanced-grid} therefore supplies at least $W_*/2$
tokens of type $\uparrow$ on row $x$ in its enlargement. On the
right use row $x+1$ in the same way to obtain at least $W_*/2$ tokens
of type $\downarrow$.

Pair these two sets of tokens one to one, discarding any surplus.
The spacing of siblings puts $I_{s-1}$ strictly between the two
enlargements. It contains the intervals used by all old groups,
since $\ell_x(T+1)\le T+1+T/4$. Each gain is therefore at least
$W_x(I_{s-1})\ge W_*/2$. Both enlargements lie in the middle portion
of $I_{\ell_x(q_x)}$, since $\ell_x(q_x)\ge7T>s$ and the
intervals are nested. The gains are consequently at most
$P_x(I_{\ell_x(q_x)})=B^{u_x(q_x)}$. This upper bound is dyadic.
Take a most frequent dyadic bin and round its count down to a power
of two. The resulting count is at least
$W_*/O(1+\log_2 n)\ge BP_0$, proving \eqref{app:31}.
\end{proof}

\paragraph*{Obtaining two close gains.}
Suppose that two strictly separated old groups of the same type on
row $x$ each have at least $m$ tokens, where $m\le N_x^*$, and that
their combined span has width at most $X$. Take $m$ swaps witnessing
\eqref{app:31}. From each use the endpoint of the opposite type and
pair it in turn with one fresh token from each old group. This gives
$m$ disjoint triples. Each triple offers two alternative swaps of
magnitude at most $U_x^*$, since the old groups are between the
endpoints. The absolute difference of the two signed gains is the
distance between the two old tokens, an integer in $[1,X]$. After
ordering we only need this type of triple, with its count and
magnitude bounds.
For example, let the old tokens be up tokens at $a<b$ and use a down token at $c>b$ from a new swap. The gains are $c-a$ and $c-b$. Subtracting eliminates $c$, leaving $b-a$. Only one alternative can actually be used because they share the token at $c$.

\subsubsection{Trees for the three determinant tests}\label{sec:app-trees}

We now specify which data must survive the ordering of the visits.
One branch of the tree reaches the anchor and fixes the minimum
gain. The other two end at rows where we will test the available
corrections. This lets us use the same tree construction for all
three tests in Section~\ref{sec:app-determinants}.

Write $Q(t)$ for the visit at time $t$. Take three paths starting
at the same vertex $Q(t_0)$, each with its own copy of $Q(t_0-1)$.
The first edge of the first path is the designated root edge.
For a chosen $x\in K$, a path follows $Q$ in decreasing time as
far as $Q(q_x+1)$. Complete the three paths as follows.
\begin{enumerate}
\item Use $x=x_0$ and append the visits of $A^{x_0}$ from $5T$
      down to $b_{x_0}-1$. The last edge is the anchor.
\item Use any $x\in K$ and append a terminal on row $x$ of the
      type in \eqref{app:31}. It will supply both signs.
\item Use any $y\in K$ in place of $x$ and append a terminal on
      row $y$ of the type in \eqref{app:31}. It will supply triples,
      packet pairs or no corrections, depending on the test.
\end{enumerate}
The appended visit is always on a row neighboring the previous one,
since $v'_{q_x}=x$. Repeated visits are distinct vertices. The tree
has $O(T)$ edges and maximum degree three.

Even where the three paths follow the same stretch of $Q$, they share only their initial vertex in the tree. Keeping the copies separate lets us impose different correction requirements at their terminals.
The paths just described supply an initial labeling of a tree with
three branches. For the ordering argument, the branch lengths and
distinguished positions are fixed, and the labels need satisfy only
adjacency and the requirements below. Positions taken from the same
visit need no longer have identical labels.

\paragraph*{Conditions common to the tests.}
Require $P_0\ge \mathsf{R}^{1000}$, which holds by \eqref{app:30}. Orient the
edges other than the root away from the root edge. Call all vertices
except the two endpoints of the anchor \emph{high}. We impose the
following requirements on the raw types.
\begin{enumerate}
\item Each high vertex has $U_v\ge BP_0$ and $N_v^0\ge P_0/B$.
      The smaller of the two anchor values $U_v$ is $P_0$.
\item On the root and the anchor require $U_v\le (\mathsf{R}/B)N_w^0$
      in both directions. One endpoint of the root must have a
      sequence of each sign of length at least $\mathsf{R}^{40}$ and
      magnitudes at most $P_0/\mathsf{R}^{400}$. Fix this endpoint as part of the test.
\item On every other edge $wv$, including the one attaching the
      anchor, require $U_v\le BN_w^0$ if $v$ is the child of $w$.
\end{enumerate}

There are two kinds of ratio tests here. On the root and the anchor we need to control both ratios entering the loss. Elsewhere the capacity bound involves the child gain, so a bound on that gain relative to the parent count suffices.
We verify that these requirements hold in our representative.
Lemma~\ref{lem:app-separation} handles $Q$ and the special terminals.
On $A^{x_0}$ at times $t\ge b_{x_0}+1$ both preceding heights
are at least $\log_B P_0$ by the choice of the anchor and
\eqref{app:20}. Now \eqref{app:19} and \eqref{app:20} give the
required bounds for the remaining high vertices.

On a trajectory, \eqref{app:19} gives
$U_{t-1}/N_t^0\le B^{1/10}$ for large $T$, since
$\mu_{v_t}(t)=a_{t-1}$. In the opposite direction we have
\[
           U_t/N_{t-1}^0\le B^{a_t-a_{t-2}+1/10}.
\]
At the root and the anchor this is at most $B^{r+1/10}\le \mathsf{R}/B$.
At the end of a path following $Q$, the newly appended child of
$Q(q_x+1)$ has $U_v\le B^{u_x(q_x)}$, by \eqref{app:31} or by
$u_x(5T)\le u_x(q_x)$. Thus the same forward bound applies on
the joining edge.

On a joining edge, for example, the parent at $q_x+1$ has supply exponent $a'_{q_x}=u_x(q_x)$. This is exactly the exponent bounding the new child's raw gain, even though that child no longer follows $Q$.
Exactly one root endpoint lies on a row of the parity of $i_0$.
Use the sequences from \eqref{app:18} at time $T+1$ on that row.
Their magnitudes are at most $B^M$ by \eqref{app:29}, and each
sign occurs at least $B^{\lfloor T/2\rfloor}/2$ times by the
height bound at time $T$ on both neighboring rows. By
\eqref{app:30} and $\rho=o(T)$, the required bounds hold even
after rounding the counts down to powers of two.

\paragraph*{Additional conditions at the terminals.}
The root sequences just verified serve the phase argument in every test. The following sequences at the second terminal have a separate purpose. Their counts must be large enough for the determinant estimate appropriate to the third terminal.
Each parameter $X,Y,Z$ used in a test is dyadic and lies in the range
\begin{equation}
                  B^{T/10}\le X,Y,Z\le P_0/\mathsf{R}^{410}.
                  \label{app:32}
\end{equation}
The second terminal always offers a sequence of each sign with
magnitudes at most $Y$. The three tests specify its raw count
\emph{per sign} and the additional data at the third terminal.
\begin{enumerate}
\item \emph{One vertex.} Require count at least $Y/B^2$.
\item \emph{Two vertices.} Require count at least $X/B^2$.
      At the third terminal $v$ require at least $Y/B^2$ disjoint
      triples, with individual magnitudes at most $U_v$ and
      nonzero differences of absolute value at most $X$.
\item \emph{Packets.} Require count at least $Z/B^2$.
      On the row of the third terminal require $\lfloor T/30\rfloor$
      heights at most $\log_B Z$ with pairwise distances at least one.
\end{enumerate}

\subsubsection{Verification after ordering}\label{sec:app-verification}

The preceding construction used trajectories in a single
representative. Only the vertex and edge predicates are available
once we move the visits to distinct superblocks. We check that
these conditions alone suffice.

\begin{lemma}\label{lem:app-three-exclusions}
Every ordered realization of any of the three tests of
Section~\ref{sec:app-trees} yields a balanced exchange. Consequently
none of the three tests holds in the chosen representative.
\end{lemma}

\begin{proof}
The three path lengths, the root and anchor positions, the endpoint
providing the root corrections and the dyadic parameters
$P_0,X,Y,Z$ have only $T^{O(1)}$ choices, since $P_0\le2n$ and
$\log_2 n\le T^3$. Every condition is on a vertex or an edge. In
particular, all the separated heights in the packet test are required
at a single vertex, so the full height condition is preserved as a
unary test in Section~\ref{sec:app-ordering}. It therefore suffices
to consider an ordered realization in distinct superblocks.
We fix only the tree, its designated positions and the scalar
thresholds. We use the vertex and edge predicates without assuming
that any trajectory from the original representative survives.
After ordering, we group the gains anew and recompute the minimum
grouped gain $\mathsf{P}$. The raw threshold $P_0$ stays fixed.

We check the hypotheses in three stages. First we verify the primary gains and capacities on the ordered tree. Then we check the numbers, conflicts and costs of the terminal swaps. Finally we construct the additional alternatives needed for the packet test.
\paragraph*{Primary gains and edge capacities.}
All raw primary counts $N_v^0$ are at least $P_0/\mathsf{R}$, using both directions of the
inequality on the anchor. In particular they exceed $B$. Group the
primary choices by Section~\ref{sec:app-primary-gains}. By
\eqref{app:22}, the minimum grouped gain $\mathsf{P}$ occurs at an endpoint
of the anchor and satisfies
\[
                    P_0\le \mathsf{P}\le B^{1/10}P_0 .
\]
Indeed, each high vertex has grouped gain at least $BP_0$, while an anchor endpoint with raw bound $P_0$ has grouped gain at most $B^{1/10}P_0$. This separates the two possibilities even if the groups chosen after ordering differ from the original ones.
On the root and anchor, $p_v/N_w\le B^{1/5}U_v/N_w^0\le \mathsf{R}$ in
both directions, so their losses are at most $\mathsf{R}$. Hence on either
edge $f=wv$ we have $\kappa_f\ge p_wp_v/\mathsf{R}$. This verifies the conditions
of \eqref{app:2} on the root, taken as the entire distinguished
path and suffix, since $\mathsf{P}\ge \mathsf{R}^{1000}$. It also gives the required
bound on the anchor.

On any other edge $wv$ directed from $w$ to $v$,
$p_v\le B^{6/5}N_w$. Moreover $N_v\ge \mathsf{P}/\mathsf{R}$. For a high vertex
this follows from $N_v\ge P_0/B^{11/10}$ and $\mathsf{P}\le B^{1/10}P_0$.
For an anchor endpoint it follows from the loss bound on the anchor.
Thus
\[
 p_wp_v\ge \mathsf{P}p_v,\qquad
 p_wN_w\ge \mathsf{P}p_v/B^{6/5},\qquad
 p_vN_v\ge \mathsf{P}p_v/\mathsf{R} .
\]
The minimum of these three quantities is at least $\mathsf{P}p_v/\mathsf{R}$.
This completes the verification of \eqref{app:2}.

The number of edges is $s=O(T)$ and
$\max_v\log_2 p_v\le1+\log_2 n+T/10=O(T^3)$, so
$\mathsf{R}\ge s+\max_v\log_2 p_v$. The two root sequences have length
at least $\mathsf{R}^{40}$ and magnitudes at most $P_0/\mathsf{R}^{400}\le \mathsf{P}/\mathsf{R}^{100}$.
At the root we can use any subsequence of either sign, since the
swaps within a sequence are disjoint. Thus the hypotheses of
Section~\ref{sec:app-sign-hypotheses} on the tree and root are met.

\paragraph*{Terminal corrections.}
For example, in the two-vertex test each copy supplies at least $X/B^2$ entries per sign at the second terminal. Across $B^5$ disjoint copies this gives at least $B^3X$ entries per sign. We retain only $B^2X$ to keep the cost small. The same calculation with $Y$ applies to the triples.
Use the $B^5$ intervals offering each prescribed correction type
in its selected panel, as in Section~\ref{sec:app-supplies}.
These intervals are disjoint. In the three tests, respectively,
keep $B^2Y$, $B^2X$ or $B^2Z$ swaps of each sign at the second
terminal. In the two-vertex test keep $B^2Y$ triples at the third
terminal. The raw count bounds suffice since $B^5\ge B^4$.
All these counts exceed $10\mathsf{R}^{130}$ by \eqref{app:32} and
$\rho=o(T)$.

For each retained swap enter its signed gain in the sequence of
Lemma~\ref{claim:F}. Each triple contributes both alternatives.
Join two entries in the conflict graph if their swaps share a token.
A swap in a sign sequence conflicts with at most two swaps of the
opposite sign, since each sequence separately uses disjoint tokens.
Each swap of a triple conflicts only with its alternative. Distinct
visits use disjoint superblocks, and the primary choices at a visit
are outside its correction panel. Thus every independent subsequence
is a legal correction, with cost the sum of the absolute gains of
the selected swaps.

For the cost bound we count both alternatives of every triple. This gives an upper bound even before any independent subsequence has been chosen.
At the second terminal the total absolute gain of all entries is
at most
\[
          2B^2(P_0/\mathsf{R}^{410})^2\le \mathsf{P}^2/\mathsf{R}^{201}.
\]
At the third terminal $v$ the corresponding bound for the triples is
\[
          2B^2 Y U_v\le \mathsf{P}p_v/\mathsf{R}^{201}.
\]
In the second estimate use $U_v\le p_v$, $Y\le P_0/\mathsf R^{410}$ and $P_0\le\mathsf P$. The remaining factor $2B^2$ is smaller than $\mathsf R^{209}$. At the second terminal the bound is stronger because both the count parameter and the individual magnitude have the smaller scale.
The edge toward the root at each terminal has capacity at least
$\mathsf{P}p_v/\mathsf{R}$, so \eqref{app:S3} holds. Also $X,Y,BZ\le \mathsf{P}/\mathsf{R}^{400}$
whenever used, by \eqref{app:32}.

\paragraph*{Reversible corrections.}
For the packet test, take every other one of the specified heights
in increasing order. They are now separated by at least two.
For each retained height $h$ choose $\lfloor B^{1/10}\rfloor$
reversible packet pairs with magnitudes in $(B^h/2,B^h]$.
The choice uses the fixed packet in each open gap from
Section~\ref{sec:app-supplies}. Reserve the two \emph{entire gaps}
of every chosen pair. The $\lfloor B^{1/4}\rfloor$ candidates at
the next height use mutually disjoint gaps, so each earlier pair
rules out at most two candidates, regardless of how many tokens its
packets contain. At most $2T B^{1/10}=o(B^{1/4})$ candidates are
lost. All the chosen pairs can therefore use disjoint tokens.

At each height take any prefix of the selected pairs, orienting
each contribution to have positive alternating sum. These choices
give distinct totals. Indeed, at the largest height $h$ where
two prefix lengths differ, the difference in that contribution
exceeds $B^h/2$, whereas all lower heights together contribute at
most $TB^{1/10}B^{h-2}$. There are $\Omega(T)$ retained heights,
so the number of distinct totals is $B^{\Omega(T)}>2100\mathsf{R}^2$.
For an ordered difference of totals, cancel the common prefixes
and use Lemma~\ref{lem:reversible} to choose the required sign for
each remaining pair. In either direction the cost is its gain
magnitude, since all swaps realizing that direction have the same
sign. The total cost and the diameter of the totals are at most
$TB^{1/10}Z\le BZ$. These corrections are alternatives to the sign
corrections.

\paragraph*{Using the determinant tests.}
We argue here about the whole family of available corrections. If none gives an exchange, the phase lemma supplies one common phase for the retained entries. This is what allows us to compare alternatives that cannot be used simultaneously.
Suppose no available correction gives an integer exchange
\eqref{app:4}. All hypotheses of Section~\ref{sec:app-determinants}
have now been verified. In the first test the two sign sequences
give the one-vertex contradiction. In the second test the two
alternatives of each triple give the required pairs of entries at
the other vertex. In the third test the ordered differences above
give the reversible corrections. In each case the corresponding
determinant argument contradicts the assumed absence of an integer
exchange.

Thus \eqref{app:4} holds for some choice of corrections. By
Section~\ref{sec:app-primary-gains}, the positive primary gains
on either side of the correction panel keep every visit's partial
gain between zero and its final gain. The visits are ordered and
use disjoint tokens. Lemma~\ref{lem:visit-balance} turns the edge
amounts into a balanced exchange. This proves the claimed
exclusions by Section~\ref{sec:app-ordering}.
\end{proof}

\subsubsection{Growth on a fixed layer}\label{sec:app-growth}

We can now compare successive times on the same row. The one-vertex
test first forces a decrease upon moving to a minimizing neighbor.
If the height barely changes when we return to the original row,
that neighbor has enough tokens to give the forbidden pairs of
close gains.

The two conclusions differ in the row being compared. The first compares $x$ with a neighbor one step earlier. The second compares a particular row $j$ with itself two steps earlier, regardless of which neighbor minimizes at the intermediate time.
\begin{lemma}\label{lem:app-fixed-growth}
For $x\in K$ and $T/2\le t\le T+1$ we have
\begin{equation}
               u_x(t)\le M\quad\Longrightarrow\quad \mu_x(t)<u_x(t).
               \label{app:33}
\end{equation}
There are neighboring rows $j,l\in K$ such that
\[
 u_j(T)=\mu_l(T+1)<u_l(T+1)\le M
\]
and, for every $\lceil T/2\rceil\le t\le T$,
\begin{equation}
                       u_j(t)-u_j(t-2)>1. \label{app:34}
\end{equation}
\end{lemma}

\begin{proof}
For \eqref{app:33} take $Y=B^{u_x(t)}$. It satisfies
\eqref{app:32} by \eqref{app:30}, the fact that the heights are at least
$\lfloor t/2\rfloor$ and the estimate $\rho=o(T)$. If $\mu_x(t)\ge u_x(t)$,
\eqref{app:18} supplies at least $Y/2$ swaps of each sign of
magnitude at most $Y$. Rounding down the counts gives at least
$Y/B^2$ per sign. Take the second terminal on row $x$ and choose
the third branch arbitrarily as in Section~\ref{sec:app-trees},
with no corrections on that branch. This gives
the one-vertex test excluded by Lemma~\ref{lem:app-three-exclusions}.

We next choose the row on which to prove two-step growth. We first choose $l$ to obtain the upper bound at $T+1$, and only then take a minimizing neighbor $j$ at time $T$. The distance from the ends of $K$ leaves room for a further move from $j$ in either direction.
Choose $l\in K$ of the parity of $i_0$ at least four rows from
both ends of $K$. This is possible by Lemma~\ref{lem:app-common-rows}.
By \eqref{app:29} we have $u_l(T+1)\le M$. Set
\[
      C_*=\mu_l(T+1),\qquad Z=B^{C_*},\qquad
      j\in\{l-1,l+1\}\quad\text{with }u_j(T)=C_* .
\]
By \eqref{app:33}, $C_*<u_l(T+1)\le M$. For any time $t$ in
\eqref{app:34} take a neighbor $i$ attaining $\mu_j(t)$. Then
$i\in K$, and monotonicity and \eqref{app:33} give
\[
              u_i(t-1)=\mu_j(t)<u_j(t)\le C_* .
\]

The row $j$ is now fixed for the whole time interval. The intermediate row $i$ may depend on $t$. In particular, the argument does not require a trajectory to return to $j$ after visiting $i$.
Suppose \eqref{app:34} fails at this time. Set
$X=B^{u_i(t-1)}$ and $Y=B^{u_j(t)}$. Both satisfy \eqref{app:32}
by the same bounds as above. At $(j,t)$, \eqref{app:18} gives
at least $X/2$ swaps of each sign of magnitude at most $Y$.
At $(i,t-1)$ use the supply for the specific neighbor $j$ from
Section~\ref{sec:app-supplies}. It gives two strictly separated
groups in a span of width at most $X$, both of the type pointing
toward $j$. Each has at least
\[
            B^{u_j(t-2)}/2\ \ge\ Y/(2B)
\]
tokens. Here the last inequality is precisely the assumed failure
of \eqref{app:34}.

Thus a failure of growth has two consequences with complementary bounds. Row $j$ supplies many gains of both signs with magnitude at most $Y$, and row $i$ supplies many pairs of tokens separated by at most $X$. The next step turns each such pair into two alternative gains.
Choose a power of two $m$ between $Y/(4B)$ and $Y/(2B)$. Since
$N_i^*\ge BP_0$ and $Y\le P_0$, we can use the construction of
Section~\ref{sec:app-old-corrections} with these two old groups.
It gives $m\ge Y/B^2$ triples on row $i$ of individual magnitudes
at most $U_i^*$ and difference bound $X$. Taking terminals on
$j$ and $i$ now gives the excluded two-vertex test. This proves
\eqref{app:34}.
\end{proof}

The many distinct heights now available on the single row $j$ will give the packet test, with the neighboring row $l$ supplying the two signs.
\begin{proof}[Completion of the proof of Lemma~\ref{lem:balanced-grid}]
Take the neighboring rows $j,l$ given by Lemma~\ref{lem:app-fixed-growth}
and set $C_*=u_j(T)=\mu_l(T+1)$ and $Z=B^{C_*}$.
Taking every other time in \eqref{app:34} gives at least $T/4-O(1)$
heights on row $j$ separated by more than one, all at most
$C_*=\log_B Z$. On row $l$ at time $T+1$, \eqref{app:18} gives
both signs with magnitudes at most $Y=B^{u_l(T+1)}$ and raw counts
at least $Z/2$ before rounding. Both $Y$ and $Z$ satisfy
\eqref{app:32}. Thus row $l$ gives the required $Z/B^2$ terms of
each sign and row $j$ gives the required $\lfloor T/30\rfloor$
heights. This is the packet test of Section~\ref{sec:app-trees},
contrary to Lemma~\ref{lem:app-three-exclusions}.

This completes the contradiction within the chosen representative. It remains to translate the resulting bound on the ratio $T/\sqrt \psi$ into the numerical condition of the grid lemma.
We have ruled out a sequence of grids without balanced exchanges
for which $T/\sqrt \psi$ tends to infinity. Hence for some absolute
constant $K$ every such grid satisfies
\[
       T^2\le K\psi\le K\left(2+\frac{\log_2 n}{T}\right).
\]
The case $\psi>T^2$ is included by taking $K\ge1$. The same bound
applies to larger grids by restricting to the required number of
consecutive rows and columns. Supply and local balance persist
under this restriction, and an exchange using its interior windows
is valid in the original grid.

Rearranging gives $\log_2 n\ge T(T^2/K-2)$. Once $T^2\ge4K$, the expression in parentheses is at least $T^2/(2K)$ and the displayed inequality implies
$\log_2 n\ge T^3/(2K)$. Choose $0<c<1/(2K)$ and take $T_0$
sufficiently large. Every grid in Lemma~\ref{lem:balanced-grid}
with $T\ge T_0$ and $\log_2 n\le cT^3$ must therefore admit a
balanced exchange.
\end{proof}

\subsubsection{The algorithm}\label{sec:app-final-algorithm}
We now substitute the grid dimensions into the width bound for the contracted witness graph. The algorithm only needs the resulting numerical bound to run the block search. The trajectories and trees above were used to prove that this bound suffices.

\begin{proof}[Proof of Theorem~\ref{claim:1a}]
First perform the preliminary checks of Section~\ref{sec:paths} and
return the edgeless graph if all entries are zero, as in
Section~\ref{sec:matching}. Choose a fixed integer
$C\ge\max\{T_0,c^{-1/3}\}$ and put
\[
 T=\left\lceil C(1+\lceil\log_2 n\rceil)^{1/3}\right\rceil,\qquad H=T^5+2,\qquad q=2^{3000T}.
\]
Then $T\ge T_0$ and $\log n\le cT^3$ in Lemma~\ref{lem:balanced-grid}. Set
\[
                       k=100H(4(q+2)+2)+1 .
\]
Run the dynamic program of Lemma~\ref{lem:app-block-search} with this bound on the pathwidth of the contracted graph. By Corollary~\ref{cor:app-block-width} a suitable choice of blocks and certificate exists whenever $D$ has a bipartite realization. Conversely, any partition returned by the dynamic program is bigraphic. As in Section~\ref{sec:matching}, we recover the edges by an integral flow.
If the search fails, we reject, since a positive instance would have supplied a certificate within the prescribed width.

To track the two exponentials, take a base-two logarithm of the search time bound. This gives $O((k+1)(\log n)^2)$. Since $H$ is polynomial in $T$ and $q=2^{3000T}$, we have $k=2^{O(T)}$. Also $\log n=O(T^3)$, so the polynomial factor is absorbed into $2^{O(T)}$.
The dynamic program takes time $n^{O((k+1)\log n)}$. Since $k=2^{O(T)}$, this is $2^{\,2^{O((\log n)^{1/3})}}$, including the time to construct the graph. This proves Theorem~\ref{claim:1a}.
\end{proof}
\phantomsection
\addcontentsline{toc}{section}{AI Disclosure}
\section*{AI Disclosure}
The main results of this paper were obtained through extensive interaction between the authors and ChatGPT 6 Astra. The same model was used to prepare the initial draft of the paper and during the editing process. Claude Fable 5.2 was also used to check the mathematical arguments and assist in editing the manuscript. The authors plan to prepare a fully human-written exposition of the results.
\clearpage
\phantomsection
\addcontentsline{toc}{section}{References}
\bibliographystyle{abbrv}
\definecolor{bdradded}{RGB}{177,240,238}%
\sethlcolor{bdradded}%
\bibliography{references}

\end{document}